\documentclass[11pt,a4paper]{article}
\pdfoutput=1
\usepackage[T1]{fontenc}
\usepackage[utf8]{inputenc}
\usepackage{lmodern}
\usepackage{jheppub}
\usepackage{amsfonts,mathtools,braket}
\usepackage{booktabs,longtable,array,pdflscape}
\usepackage{xcolor,tikz,pgfplots}
\pgfplotsset{compat=1.18}
\usetikzlibrary{arrows.meta,calc}
\usepackage{capt-of}
\usepackage{microtype,placeins,bookmark}
\hypersetup{pdftitle={Relative entropy of mixtures of excited states in conformal field theory},pdfauthor={Nima Lashkari, Jignesh Mohanty, Bowen Shi, Yuntai Song, Zhencheng Wang},linkcolor=blue!45!black,citecolor=blue!45!black,urlcolor=blue!45!black}
\allowdisplaybreaks[2]
\renewcommand{\afterTocSpace}{\smallskip}
\renewcommand{\afterTocRuleSpace}{\clearpage}
\newcommand{\tr}{\operatorname{tr}}

\newcommand{\eps}{{\mathcal E}}
\newcommand{\p}{\partial}

\newcommand{\mO}{\mathcal O}
\newcommand{\nn}{\nonumber}
\newcommand{\lb}{\left(}
\newcommand{\rb}{\right)}

\title{Relative entropy of mixtures of excited states\\in conformal field theory}
\author[a]{Nima Lashkari,} 
\author[a]{Jignesh Mohanty,}
\author[b,c,d,e]{Bowen Shi,}
\author[c,d]{\\Yuntai Song}
\author[c,f]{and Zhencheng Wang}
\affiliation[a]{Department of Physics, Purdue University, West Lafayette, IN 47907, USA}
\affiliation[b]{Beijing Institute of Mathematical Sciences and Applications, Beijing 101408, China}
\affiliation[c]{Department of Physics, Grainger College of Engineering, \\University of Illinois at Urbana-Champaign, Urbana, IL 61801, USA}
\affiliation[d]{The Anthony J. Leggett Institute for Condensed Matter Theory, \\University of Illinois at Urbana-Champaign, Urbana, IL 61801, USA}
\affiliation[e]{Illinois Quantum Information Science and Technology Center, \\University of Illinois at Urbana-Champaign, Urbana, IL 61801, USA}
\affiliation[f]{Department of Physics, University of Colorado, Boulder, CO 80309, USA}
\emailAdd{lashkari@purdue.edu}
\emailAdd{jmohanty@purdue.edu}
\emailAdd{shibowen@bimsa.cn}
\emailAdd{yuntais2@illinois.edu}
\emailAdd{zhencheng.wang@colorado.edu}

\abstract{
We compute the universal terms in the relative entropy of mixtures of energy
eigenstates in 2d Conformal Field Theory (CFT) on a circle, in both the small and large interval limits. For small
intervals, relative entropy is governed by differences of
probability-averaged expectation values of primaries. For intervals approaching the
whole circle, it approaches classical relative entropy, with a leading
deficit controlled by transition OPE coefficients and an explicit universal function of
the component probabilities. For compact-boson vertex states with unit squared
charge difference, by mapping the problem to free fermions, we compute the binary mixture
relative entropy for every interval size and mixing probability. In this solution, as the weight of the second state tends to zero, the relative entropy vanishes quadratically for intervals shorter than half the circle. For longer intervals, the leading exponent equals the ratio of the circumference to the interval length. The modular spectral tail motivates a conjecture that, in general CFTs, this exponent survives for mixtures of vacuum and primaries. We test our perturbative analytic results against numerics for the compact free boson and Ising CFTs. We discuss how the expectation value and
transition data determine two distinct contributions to coherent information
loss in utilizing CFT as an approximate quantum error correction code.
}
\begin{document}
\maketitle
\clearpage
\section{Introduction}\label{sec:intro}

How much of the information distinguishing two global quantum states can be
recovered from a spatial subsystem? In a conformal field theory (CFT), this
question relates quantum distinguishability of reduced density matrices to the conformal data: the dimension of primaries and the OPE coefficients. A small
interval probes only the first few low-dimension primaries, whereas an interval
approaching the entire system can distinguish orthogonal global states. For
ensembles (classical mixtures) of such states, the large interval limit recovers the classical information
carried by their probability distributions. How much of this distinguishability survives when a small part of the circle is inaccessible, and which CFT data control the loss?  

We study this distinguishability using the relative entropy of mixtures of primary
energy eigenstates in a two-dimensional CFT on a circle, reduced to an interval $A$ with complement $A^c$. Consider the classical mixtures
\begin{equation}
 \rho_{\mathbf p}=\sum_i p_i\rho_i,\qquad \rho_{\mathbf q}=\sum_j q_j\rho_j,
 \qquad \rho_i=\tr_{A^c}|\Psi_i\rangle\langle\Psi_i|,
 \label{eq:ensemble-intro}
\end{equation}
where $\rho_i$ is the global state $\ket{\Psi_i}$ reduced to $A$, and the global states are normalized and orthogonal. Unless a subscript
indicates otherwise, all density matrices are reduced to $A$, and $x$ is the
fraction of the circle occupied by $A$ at $t=0$. In other words, the $x\to 0$ limit is an interval of vanishing size, whereas in the $x\to 1$ limit the interval encompasses the entire circle. The relative entropy of two density matrices is defined as
\begin{equation}
 S(\rho_{\mathbf p}\|\rho_{\mathbf q})
 =\tr\lb\rho_{\mathbf p}(\log\rho_{\mathbf p}-\log\rho_{\mathbf q})\rb.
 \label{eq:relative-definition}
\end{equation}
When both states are reduced to the interval $A$ we write $S_A(\rho_{\mathbf p}\|\rho_{\mathbf q})$, and likewise $S_{A^c}$ for the complement; $S$ without a region label denotes the relative entropy of generic density matrices or of global states. If there exists a $p_i\neq 0$ for which $q_i=0$, the relative entropy on the full circle diverges; therefore, in this paper, we will always assume that the probability distributions are chosen such that $q_i=0$ implies $p_i=0$\footnote{We comment on this at the end of Section~\ref{sec:large}.}.

Our main result is that the two ends of the interval-size dependence
probe different data. At small $x$, the leading relative entropy is
quadratic in differences of probability-averaged \emph{expectation values} of
the same primaries. At large $x$, the deficit from classical distinguishability is
controlled by \emph{transition} OPE coefficients between different component states. These two
mechanisms also determine the leading coherent-information loss of a code
subspace under erasure of a small interval.

For a unit-normalized Hermitian primary $\mO_L$, and with $\Psi_i^*$ the conjugate of the primary $\Psi_i$ that creates $\ket{\Psi_i}$, define the probability-averaged one-point coefficients
\begin{equation}
 C_{\mathbf p}^L=\sum_i p_i C_{\Psi_i\Psi_i^*}^{L},\qquad
 C_{\mathbf q}^L=\sum_j q_j C_{\Psi_j\Psi_j^*}^{L},
 \label{eq:averaged-data-intro}
\end{equation}
where $C_{\Psi_i\Psi_i^*}^{L}$ is the OPE coefficient responsible for the expectation value $\langle \Psi_i|\mathcal{O}_L|\Psi_i\rangle$.
The leading small-interval, $x\ll 1$, contribution is
\begin{equation}
 S_A(\rho_{\mathbf p}\|\rho_{\mathbf q})=\sum_L f_{\Delta_L}
 (C_{\mathbf p}^L-C_{\mathbf q}^L)^2(\pi x)^{2\Delta_L}+\cdots,
 \label{eq:short-summary}
\end{equation}
where $f_\Delta=\sqrt\pi\,\Gamma(\Delta+1)/\bigl(4\Gamma(\Delta+\tfrac32)\bigr)>0$ is a universal function of the dimension, and the sum runs over the lowest dimension primaries $\mO_L$ that appear in the OPE channel $\Psi_i \Psi^*_i$, with $\Delta_L$ denoting the scaling dimension of $\mO_L$. Thus the ensemble is visible locally through
averaged CFT data. The Virasoro descendants, including the stress tensor, also contribute to the sum above. We compute all the universal terms, including descendant
corrections, and the stress-tensor family (Virasoro identity block) terms up to order $x^6$.

For a binary mixture $\rho_y=y\rho_\Psi+(1-y)\rho_\Phi$ with probability $0< y< 1$, and $\rho_\Psi$ and $\rho_\Phi$ the reduced density matrices in pure global eigenstates $\ket{\Psi}$ and $\ket{\Phi}$, respectively, we denote the relative entropy by
\begin{equation}
 S_{\Psi\|\Phi}(x,y):=S_A(\rho_\Psi\|\rho_y)\ .
 \label{eq:binary-definition}
\end{equation}
In the large-interval limit, it approaches the classical value $-\log y$ (explained below). We write the correction in terms of $\epsilon=1-x$, the fraction of the circle outside the interval, and $\lambda=(1-y)/y$, the ratio of the weight of $\Phi$ to the weight of the source $\Psi$. It involves a universal function $m_\Delta(\lambda)$ of $\lambda$, given explicitly in Eq.~\eqref{eq:m-kernel}, and takes the form 

\begin{equation}
 S_{\Psi\|\Phi}(x,y)=-\log y
 -\sum_{L'}|C_{\Psi\Phi^*}^{L'}|^2
 (2\pi\epsilon)^{2\Delta_{L'}}m_{\Delta_{L'}}(\lambda)+\cdots,
 \label{eq:large-summary}
\end{equation}
where the OPE coefficient $C^{L'}_{\Psi\Phi^*}$ controls the transition from $\mO_{L'}\ket{\Psi}$ to $\ket{\Phi}$, and $m_\Delta(\lambda)>0$. Here $\Delta_{L'}$ denotes the scaling dimension of $\mO_{L'}$. The lightest transition field fixes the leading
power. In our notation, the source weight $y$ in
Eq.~\eqref{eq:binary-definition} stays attached to the source throughout this
paper. Interchanging the ordered pair $(\Psi,\Phi)$ at the same $y$ therefore changes the
mixture. To reverse the relative entropy against one fixed mixture, one must
instead send $y\mapsto1-y$:
\begin{align}
    S_{\Phi\|\Psi}(x,1-y)=S_A(\rho_\Phi\|\rho_y)\ .
\end{align}

The binary quantity $S_A(\rho_\Psi\|\rho_y)$ has already been studied in the quantum information literature, as quantum skew divergence~\cite{Audenaert_2014}. It was introduced to avoid the divergence of the
relative entropy for orthogonal or pure states. It obeys
$S_A(\rho_\Psi\|\rho_y)\le-\log y$, with equality if and only if
$\rho_\Psi\perp\rho_\Phi$. This is why $(-\log y)$ is the classical value
approached at large $x$. The Holevo information of an ensemble is an average of
such quantities. In this work, we compute the interval-size dependence of the skew
divergence in a CFT. More generally, we have the exact identity
\begin{equation}
 S_A(\rho_{\mathbf p}\|\rho_{\mathbf q})=\sum_i p_iS_A(\rho_i\|\rho_{\mathbf q})-\chi_{\mathbf p},
 \qquad \chi_{\mathbf p}=\sum_i p_i S_A(\rho_i\|\rho_{\mathbf p}).
 \label{eq:ensemble-identity}
\end{equation}
Here, $\chi_{\mathbf p}=S_{\rm vN}(\rho_{\mathbf p})-\sum_i p_iS_{\rm vN}(\rho_i)$
is the Holevo information of the reduced ensemble, where
$S_{\rm vN}(\rho)=-\operatorname{tr}(\rho\log\rho)$ denotes
the von Neumann entropy. Each term of $\chi_{\mathbf p}$
is a skew divergence with skewing parameter $p_i$, since
$\rho_{\mathbf p}=p_i\rho_i+(1-p_i)\rho_{\mathbf p}^{(i)}$ with
$\rho_{\mathbf p}^{(i)}=\sum_{j\ne i}p_j\rho_j/(1-p_i)$
\cite{Audenaert_2014}. 
The same decomposition applies to the first sum, with skewing parameter $q_i$. The skew divergence is thus the basic building block: once its dependence on the interval size is known, the relative entropy of arbitrary mixtures follows, as we show in Section~\ref{sec:large}.

To compute the relative entropy of excited states in CFT, we use the replica trick construction introduced in \cite{Lashkari_2014,Lashkari_2016}. For reduced density matrices of pure global states, the lowest-order contributions in
the small-subsystem expansion were studied in
\cite{S_rosi_2016,S_rosi_2018,Pasquale_Calabrese_2004,Alcaraz_2011}. For the free boson and 2d Ising CFTs, this replica trick was used to compute exact results for all subsystem sizes \cite{Ruggiero_2017,Nakagawa_2017}. Computing the relative entropy of mixtures requires
an additional sum over ordered {\it words} of primary insertions. Our results
organize this sum in terms of these two kinds of OPE data, extend it to finite ensembles,
and relate it to the CFT error-correction problem of
Ref.~\cite{song2026approximatequantumerrorcorrection}.

In this paper, most of our results focus on the universal contributions in the small- and large-interval-size limits. To complement these asymptotic statements, in the free compact-boson CFT, for 
vertex states with unit squared charge difference, we compute the function $S_{\Psi\|\Phi}(x,y)$ for every $x$ and $y$ (Sec.~\ref{sec:rank-one}, Eq.~\eqref{eq:exact-integral}). This result confirms our replica trick method, the analytic continuation, and shows the competing higher-order contributions in each asymptotic limit. It also exhibits a nonuniform limit as
$y\to1$. For $x<1/2$, this limit is controlled by the standard Fisher information metric (Section~\ref{sec:fisher}), which captures the quadratic expansion of the relative entropy of nearby states. In contrast, for
$x>1/2$, we obtain a nonanalytic leading dependence of the form $(1-y)^{1/x}$ (Sec.~\ref{subsec:nonuniform}); for a vacuum source, we conjecture that the exponent extends to every nonidentity primary (Sec.~\ref{subsec:universality}).

The rest of the paper is organized as follows. Section~\ref{sec:setup} defines the setup and the replica conventions.
Sections~\ref{sec:short} and \ref{sec:large} study the universal terms in the relative entropy of mixtures in the two asymptotic
regimes. In Section~\ref{sec:exact}, we present the exact result in the free boson theory.
Section~\ref{sec:numerics} compares the analytical predictions with numerical lattice
calculations on critical chains. Finally, in Section~\ref{sec:qec}, we provide a physical interpretation for the skew divergence we are computing, using the language of
approximate quantum error correction. Section~\ref{sec:discussion} discusses the scope of the results.
The appendices contain the derivations: exact pure-state results and the complementary-interval modular identity (Appendix~\ref{app:pure}), the replica map and its normalization factors (Appendix~\ref{app:normalization}), the small-interval expansion (Appendix~\ref{app:short}), the weighted replica sums and their continuation in $n$ for large intervals (Appendix~\ref{app:continuation}), the coherent-state current corrections (Appendix~\ref{app:boson}), the exact free-fermion calculation (Appendix~\ref{app:exact}), and the numerical methods and fit data (Appendix~\ref{app:num-methods}).

\section{Relative entropy of mixtures in CFT}\label{sec:setup}

Consider a 2d CFT on a cylinder of circumference $2\pi$, and the subregion (interval) $A=(-\pi x,\pi x)$ at $t=0$.
The state--operator correspondence associates the energy eigenstate $|\Psi_i\rangle$ with a
primary $\Psi_i$ of weights $(h_i,\bar h_i)$ and dimension $\Delta_i=h_i+\bar h_i$ that creates it, when acting at the center of radial quantization.
For normalized reduced states, we use the generalized replica trick introduced in \cite{Lashkari_2016}
\begin{equation}
 S_A(\rho_{\mathbf p}\|\rho_{\mathbf q})=\left.\partial_n\log\mathcal F_n\right|_{n=1},
 \qquad \mathcal F_n=\frac{\tr\rho_{\mathbf p}^n}{\tr(\rho_{\mathbf p}\rho_{\mathbf q}^{n-1})}.
 \label{eq:replica}
\end{equation}
To our knowledge, unlike the sandwiched and Petz Rényi relative entropies \cite{Petz1985QuasientropiesFS,M_ller_Lennert_2013}, away from the $n=1$ limit, there is no operational interpretation associated with this $\mathbb{Z}_n$-symmetry-breaking Rényi family.

For integer $n$, the reference mixture expands as an ordered sum,
\begin{equation}
 \rho_{\mathbf q}^{n-1}=\sum_{w_1,\ldots,w_{n-1}}
 \left(\prod_{k=1}^{n-1}q_{w_k}\right)
 \rho_{w_1}\cdots\rho_{w_{n-1}}.
 \label{eq:ordered-words}
\end{equation}
We refer to each sequence $\{w_1,\ldots,w_{n-1}\}$ as a word, and each entry $w_k$, the label of one component state, as a letter\footnote{A multinomial coefficient counts words
with a given number of letters; however, since in general the density matrices do not commute, the operators associated to each word depend on the order of the letters.}. The Euclidean path-integral that prepares each word has $n$ sheets and $2n$ operator insertions, where each density matrix $\rho_{w_i}$ corresponds to one sheet with a pair of insertions $\Psi_{w_i} \Psi_{w_i}^*$ for the primaries that create that ket $\ket{\Psi_{w_i}}$ and the bra $\bra{\Psi_{w_i}}$, respectively. 

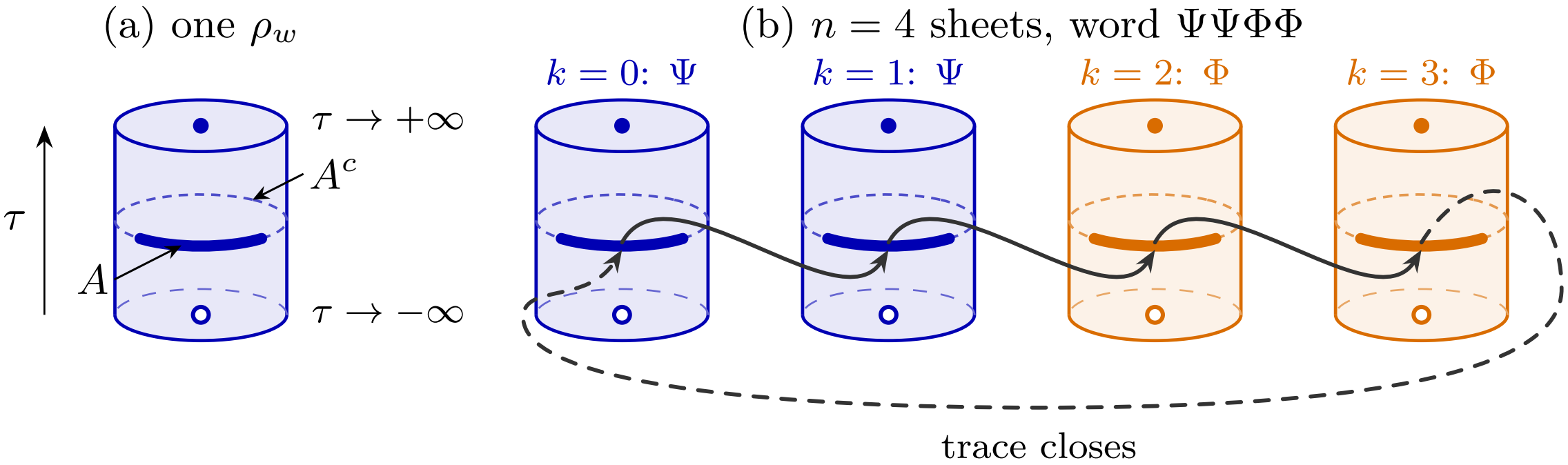
\begin{figure}[tb]
\centering
\resizebox{\linewidth}{!}{%
\begin{tikzpicture}[
    scale=.65, font=\footnotesize, >=Stealth,
    leader/.style={-{Stealth[length=3.5pt,width=3pt]}, line width=.45pt},
    glue/.style={-{Stealth[length=4.8pt,width=3.7pt]}, draw=black!80,
                 line width=.85pt, line cap=round},
    complement/.style={line width=.55pt, dash pattern=on 2pt off 1.5pt}
]
\colorlet{PsiC}{blue!70!black}
\colorlet{PhiC}{orange!85!black}

\newcommand{\replicaCylinder}[1]{%
  \fill[#1!9] (-1,0) rectangle (1,2.2);
  \fill[#1!9] (0,2.2) ellipse (1 and .3);
  \fill[#1!9] (0,0) ellipse (1 and .3);
  \draw[#1,line width=.7pt] (-1,0)--(-1,2.2) (1,0)--(1,2.2);
  \draw[#1,line width=.7pt] (0,2.2) ellipse (1 and .3);
  \draw[#1,line width=.7pt] (-1,0)
    arc[start angle=180,end angle=360,x radius=1,y radius=.3];
  \draw[#1!60,dashed] (1,0)
    arc[start angle=0,end angle=180,x radius=1,y radius=.3];
  \draw[#1!70,complement] (0,1.1) ++(315:1 and .3)
    arc[start angle=315,end angle=413,x radius=1,y radius=.3];
  \draw[#1!70,complement] (0,1.1) ++(53:1 and .3)
    arc[start angle=53,end angle=225,x radius=1,y radius=.3];
  \draw[#1,line width=2.4pt,line cap=round] (0,1.1) ++(225:1 and .3)
    arc[start angle=225,end angle=315,x radius=1,y radius=.3];
  \fill[#1] (0,2.2) circle (2.6pt);
  \draw[#1,fill=white,line width=.9pt] (0,0) circle (2.6pt);
}

\begin{scope}
  \node at (0,3.35) {(a) one $\rho_w$};
  \replicaCylinder{PsiC}
  \path (0,1.1) ++(257:1 and .3) coordinate (interval-target);
  \path (0,1.1) ++(53:1 and .3) coordinate (complement-target);
  \node[inner sep=1pt] (interval-label) at (-1.26,.41) {$A$};
  \node[inner sep=1pt] (complement-label) at (1.55,1.64) {$A^c$};
  \draw[leader] (interval-label.east) -- (interval-target);
  \draw[leader] (complement-label.west) -- (complement-target);
  \node[anchor=west,font=\scriptsize] at (1.08,2.27) {$\tau\to+\infty$};
  \node[anchor=west,font=\scriptsize] at (1.08,.02) {$\tau\to-\infty$};
  \draw[->] (-1.82,0)--(-1.82,2.2) node[midway,left] {$\tau$};
\end{scope}

\node at (9.55,3.35) {(b) $n=4$ sheets, word $\Psi\Psi\Phi\Phi$};
\foreach \k/\sheetcolor/\letter in
    {0/PsiC/\Psi,1/PsiC/\Psi,2/PhiC/\Phi,3/PhiC/\Phi}{
  \begin{scope}[shift={({4.90+3.10*\k},0)}]
    \replicaCylinder{\sheetcolor}
    \node[\sheetcolor,font=\scriptsize] at (0,2.83) {$k=\k$: $\letter$};
    \path (0,1.1) ++(270:1 and .3) coordinate (cut-\k);
  \end{scope}
}

\foreach \k/\nextsheet in {0/1,1/2,2/3}{
  \draw[glue] ([yshift=1.2pt]cut-\k)
    .. controls +(.52,.96) and +(-.55,-.90) .. ([yshift=-1.2pt]cut-\nextsheet);
}
\draw[glue,dashed] ([yshift=1.2pt]cut-3)
  .. controls +(.65,1.05) and (15.83,1.46) .. (15.83,.30)
  .. controls (15.83,-.86) and (12.60,-1.08) .. (9.75,-1.08)
  .. controls (6.90,-1.08) and (3.75,-.85) .. (3.75,-.03)
  .. controls (3.75,.37) and +(-.40,-.64) .. ([yshift=-1.2pt]cut-0);
\node[font=\scriptsize,anchor=north] at (9.75,-1.16) {trace closes};
\end{tikzpicture}%
}
\caption{Euclidean path integral for a word, drawn on the cylinder.
(a) For one density matrix $\rho_w$, the operator at $\tau\to-\infty$
(open dot) and its conjugate at $\tau\to+\infty$ (filled dot) prepare the
state. The thick arc marks the cut along $A$, and the dashed arc marks $A^c$.
(b) For the word $\Psi\Psi\Phi\Phi$, the arrows show the cyclic gluing
along $A$ at the same spatial point on successive sheets.
The dashed arrow glues sheet $3$ back to sheet $0$ and closes the trace.}
\label{fig:nsheet}
\end{figure}

Figure~\ref{fig:nsheet} shows this construction. The state $\rho_w$ is prepared by a path integral on the infinite
cylinder, with $\Psi_w$ and its conjugate inserted at $\tau\to\mp\infty$ in Euclidean time. The cut along $A$ at $\tau=0$ is
left open, so that the matrix elements of $\rho_w$ are the path-integral values with the field fixed on the two lips of the cut.
Multiplying density matrices glues the upper lip of the cut on sheet $k$ to the lower lip on sheet $k+1$,
and the trace glues the last sheet back to the first. The result is an $n$-sheeted cover $\Sigma_n$ of the cylinder, branched at the two
endpoints of $A$. A word fixes which primary sits on which sheet, and since the density matrices do not commute, the order of the letters matters.
Each sheet is normalized by the two-point function of its primary on the one-sheeted cylinder $\Sigma_1$,
\begin{equation}
 \frac{\tr(\rho_{w_1}\cdots\rho_{w_n})}{\tr\rho_{0,A}^{\,n}}=
 \frac{\big\langle\prod_{k=1}^n\Psi_{w_k}\Psi_{w_k}^*\big\rangle_{\Sigma_n}}
 {\prod_{k=1}^n\big\langle\Psi_{w_k}\Psi_{w_k}^*\big\rangle_{\Sigma_1}},
 \label{eq:word-correlator}
\end{equation}
where $\rho_{0,A}$ is the reduced vacuum and the brackets denote normalized correlators on the $n$-sheeted surface $\Sigma_n$. In the denominator of $\mathcal F_n$, one of the sheets carries $\rho_{\mathbf p}$.
The other $n-1$ sheets carry a word of $\rho_{\mathbf q}$.

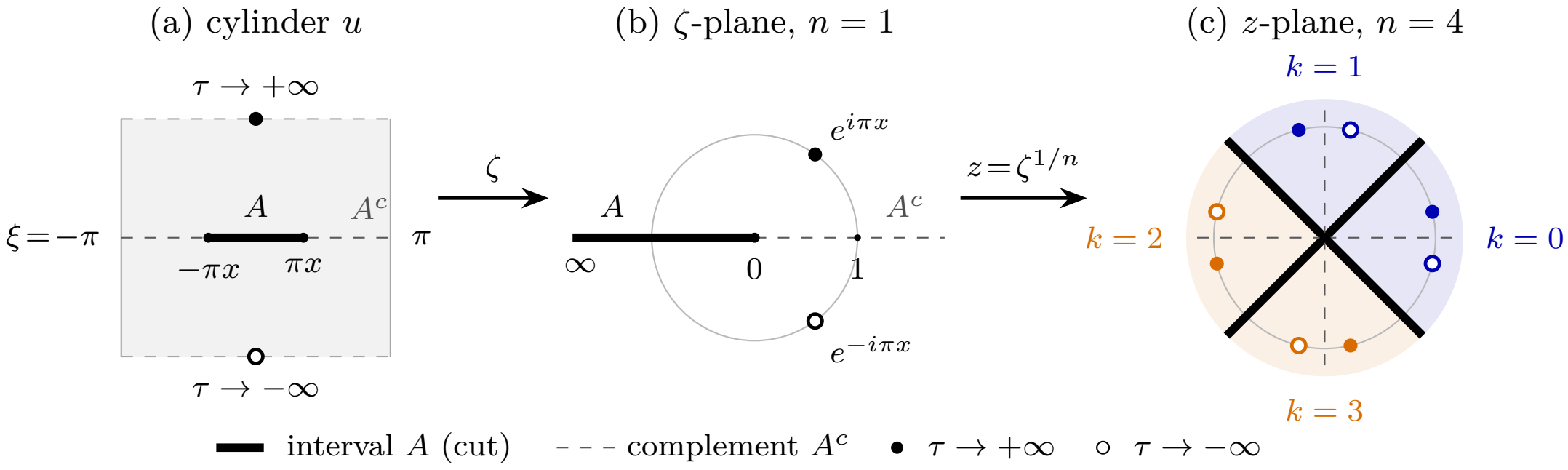
\begin{figure}[tb]
\centering
\begin{tikzpicture}[scale=.72,>=Stealth,font=\footnotesize]
\colorlet{PsiC}{blue!70!black}
\colorlet{PhiC}{orange!85!black}
\begin{scope}[shift={(0,0)}]
 \node at (1.7,4.2) {(a) cylinder $u$};
 \fill[gray!10] (0,0) rectangle (3.4,3.0);
 \draw[gray!70] (0,0)--(0,3.0) (3.4,0)--(3.4,3.0);
 \draw[gray!70,dashed] (0,0)--(3.4,0) (0,3.0)--(3.4,3.0);
 \draw[dashed,gray!70!black] (0,1.5)--(3.4,1.5);
 \draw[black,line width=2.2pt] (1.1,1.5)--(2.3,1.5);
 \node[anchor=south,font=\scriptsize] at (1.7,1.58) {$A$};
 \fill (1.1,1.5) circle (1.8pt); \fill (2.3,1.5) circle (1.8pt);
 \node[anchor=north,font=\scriptsize] at (1.1,1.42) {$-\pi x$};
 \node[anchor=north,font=\scriptsize] at (2.3,1.42) {$\pi x$};
 \node[anchor=south west,font=\scriptsize,gray!60!black] at (2.7,1.55) {$A^c$};
 \fill[black] (1.7,3.0) circle (2.5pt);
 \draw[black,fill=white,line width=.9pt] (1.7,0) circle (2.5pt);
 \node[anchor=south,font=\scriptsize] at (1.7,3.08) {$\tau\to+\infty$};
 \node[anchor=north,font=\scriptsize] at (1.7,-.08) {$\tau\to-\infty$};
 \node[font=\scriptsize,anchor=east] at (-.08,1.5) {$\xi\!=\!-\pi$};
 \node[font=\scriptsize,anchor=west] at (3.48,1.5) {$\pi$};
\end{scope}
\begin{scope}[shift={(8.0,1.5)}]
 \node at (0,2.7) {(b) $\zeta$-plane, $n=1$};
 \draw[gray!55] (0,0) circle (1.3);
 \draw[black,line width=2.2pt] (0,0)--(-2.3,0);
 \draw[dashed,gray!70!black] (0,0)--(2.4,0);
 \fill (0,0) circle (1.8pt);
 \node[anchor=north,font=\scriptsize] at (0,-.08) {$0$};
 \node[anchor=north,font=\scriptsize] at (-2.2,-.08) {$\infty$};
 \node[anchor=south,font=\scriptsize] at (-1.8,.08) {$A$};
 \node[anchor=south,font=\scriptsize,gray!60!black] at (1.9,.08) {$A^c$};
 \fill (1.3,0) circle (1.2pt);
 \node[anchor=north,font=\scriptsize] at (1.3,-.08) {$1$};
 \fill[black] ({1.3*cos(54)},{1.3*sin(54)}) circle (2.5pt);
 \draw[black,fill=white,line width=.9pt] ({1.3*cos(-54)},{1.3*sin(-54)}) circle (2.5pt);
 \node[anchor=south west,font=\scriptsize] at ({1.3*cos(54)},{1.3*sin(54)}) {$e^{i\pi x}$};
 \node[anchor=north west,font=\scriptsize] at ({1.3*cos(-54)},{1.3*sin(-54)}) {$e^{-i\pi x}$};
\end{scope}
\begin{scope}[shift={(15.2,1.5)}]
 \node at (0,2.7) {(c) $z$-plane, $n=4$};
 \foreach \k/\c in {0/PsiC,1/PsiC,2/PhiC,3/PhiC}{
   \pgfmathsetmacro{\a}{90*\k-45}
   \pgfmathsetmacro{\b}{90*\k+45}
   \fill[\c!10] (0,0)--(\a:1.75) arc (\a:\b:1.75)--cycle;
 }
 \draw[gray!55] (0,0) circle (1.4);
 \foreach \k in {0,1,2,3}{
   \pgfmathsetmacro{\a}{90*\k+45}
   \draw[black,line width=2.2pt] (0,0)--(\a:1.75);
   \pgfmathsetmacro{\c}{90*\k}
   \draw[dashed,gray!70!black] (0,0)--(\c:1.75);
 }
 \foreach \k/\c in {0/PsiC,1/PsiC,2/PhiC,3/PhiC}{
   \pgfmathsetmacro{\ap}{90*\k+13.5}
   \pgfmathsetmacro{\am}{90*\k-13.5}
   \fill[\c] (\ap:1.4) circle (2.5pt);
   \draw[\c,fill=white,line width=.9pt] (\am:1.4) circle (2.5pt);
 }
 \node[PsiC,font=\scriptsize,anchor=west] at (1.85,0) {$k=0$};
 \node[PsiC,font=\scriptsize,anchor=south] at (0,1.85) {$k=1$};
 \node[PhiC,font=\scriptsize,anchor=east] at (-1.85,0) {$k=2$};
 \node[PhiC,font=\scriptsize,anchor=north] at (0,-1.85) {$k=3$};
 \fill (0,0) circle (1.8pt);
\end{scope}
\draw[->,line width=.9pt] (4.0,2.0)--(5.4,2.0) node[midway,above,font=\scriptsize] {$\zeta$};
\draw[->,line width=.9pt] (10.6,2.0)--(12.2,2.0) node[midway,above,font=\scriptsize] {$z\!=\!\zeta^{1/n}$};
\begin{scope}[shift={(1.2,-1.15)},font=\scriptsize]
 \draw[black,line width=2.2pt] (0,0)--(.6,0);
 \node[anchor=west] at (.7,0) {interval $A$ (cut)};

 \draw[dashed,gray!70!black] (4.3,0)--(5.1,0);
 \node[anchor=west] at (5.0,0) {complement $A^c$};

 \fill[black] (8.6,0) circle (2.2pt);
 \node[anchor=west] at (8.8,0) {$\tau\to+\infty$};

 \draw[black,fill=white] (11.2,0) circle (2.2pt);
 \node[anchor=west] at (11.4,0) {$\tau\to-\infty$};
 \end{scope}
\end{tikzpicture}

\caption{From the cylinder to the plane. (a) The cylinder with coordinate $u=\xi+i\tau$. (b) The map $\zeta$ of Eq.~\eqref{eq:zeta-map} sends the endpoints of $A$ to $0$ and $\infty$, $A$ to the negative real axis and $A^c$ to the positive one. (c) For $n=4$, $z=\zeta^{1/n}$ turns the $n$ cut copies into $n$ sectors of a plane. The insertions of sheet $k$ sit at angles $(2\pi k\pm\pi x)/n$.}
\label{fig:uniformization}
\end{figure}

Uniformizing the $n$-sheeted surface $\Sigma_n$ requires a map from the cylinder to the plane, shown in Figure~\ref{fig:uniformization}.
In the cylinder coordinate $u=\xi+i\tau$ the interval is $\xi\in(-\pi x,\pi x)$ at $\tau=0$. The map has two steps. The first maps a single
copy of the cylinder to the plane,
\begin{equation}
 \zeta=\frac{\sin\frac{u-\pi x}{2}}{\sin\frac{u+\pi x}{2}}.
 \label{eq:zeta-map}
\end{equation}
The endpoints $u=\pm\pi x$ go to $\zeta=0,\infty$. The interval $A$ goes to the negative real axis and its complement
$A^c$ to the positive real axis. The far past and future, $\tau\to\mp\infty$, go to $\zeta=e^{\mp i\pi x}$.
The second step uses the fact that $\Sigma_n$ consists of $n$ copies of the $\zeta$-plane cut along $A$ and glued cyclically
along the cut. Taking the $n$-th root, $z=\zeta^{1/n}$, opens this surface onto a single plane. Sheet $k$ becomes the sector
with angles between $(2k-1)\pi/n$ and $(2k+1)\pi/n$, and the cuts become the rays at the sector boundaries.

The $2n$ operators are then inserted at the points
\begin{equation}
 z_{k,n}^{\pm}=\exp\!\left[\frac{i\pi}{n}(2k\pm x)\right],
 \qquad k=0,\ldots,n-1.
 \label{eq:replica-points}
\end{equation}
The two insertions of sheet $k$ sit on the unit circle at angles $(2\pi k\pm\pi x)/n$, symmetrically around the sheet center $z_{k,n}=e^{2\pi ik/n}$. The branch points of $\Sigma_n$ map to $0$ and $\infty$. In this way correlators on the $n$-sheeted cylinder become
correlators of primaries on the plane. The primaries acquire the Jacobians of the full map from
$u$ to $z$, given in Appendix~\ref{app:normalization}. 

Each word results in a normalized plane correlation function of the corresponding
primary pairs, including their conformal Jacobians. For more details of the map and normalization factors, see Appendix~\ref{app:normalization}. In general, the primaries can have non-vanishing spin $h_i-\bar{h}_i\neq 0$, which contributes to these conformal Jacobians\footnote{In Appendix~\ref{app:exact}, we show that for the special case of vertex operators of free boson theory, these phases cancel.}.

The words are defined only for integer $n$, and the number of letters $n-1$ changes with $n$.
Taking $n\to1$ in Eq.~\eqref{eq:replica} therefore requires an analytic continuation of the sum over words. We carry out this
continuation after summing over the letter on each sheet, with weight $p_i$ or $q_j$. Each sheet is then described by an average, which is an analytic function of $n$.
For a binary reference with
source $\Psi$ on one sheet, a word with $m$ letters $\Phi$ has weight $y^{n-1-m}(1-y)^m$.

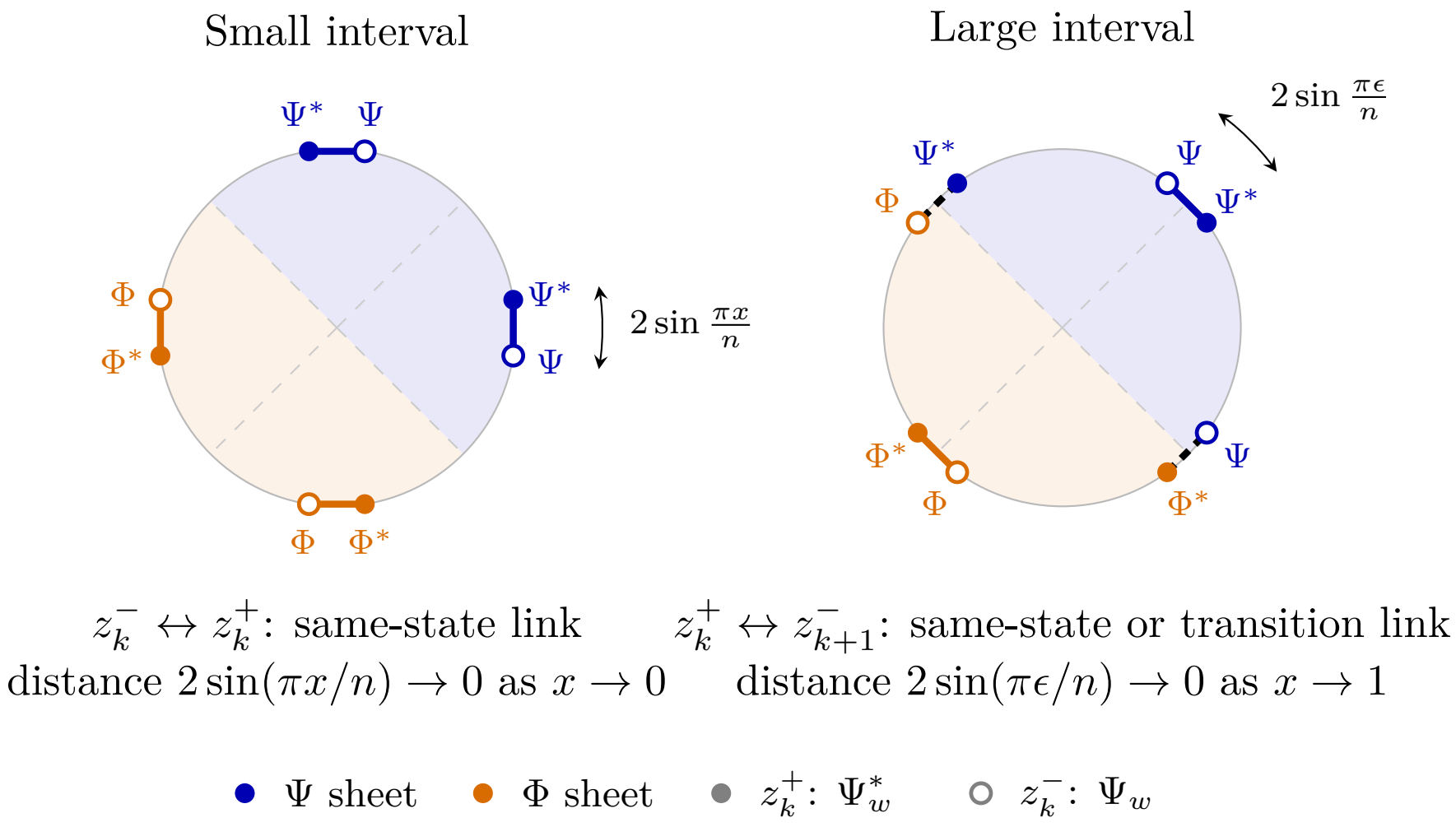
\begin{figure}[tb]
\centering
\begin{tikzpicture}[scale=.87,>=stealth]
\colorlet{PsiC}{blue!70!black}
\colorlet{PhiC}{orange!85!black}
\begin{scope}
 \fill[PsiC!9] (0,0) -- (-45:1.65) arc (-45:45:1.65) -- cycle;
 \fill[PsiC!9] (0,0) -- (45:1.65) arc (45:135:1.65) -- cycle;
 \fill[PhiC!9] (0,0) -- (135:1.65) arc (135:225:1.65) -- cycle;
 \fill[PhiC!9] (0,0) -- (225:1.65) arc (225:315:1.65) -- cycle;
 \draw[gray!55] (0,0) circle (1.65);
 \foreach \kk in {0,1,2,3}{\draw[gray!40,dashed] (0,0)--({90*\kk+45}:1.65);}
 \node at (0,2.75) {\small Small interval};
 \foreach \k/\col/\L in {0/PsiC/\Psi,1/PsiC/\Psi,2/PhiC/\Phi,3/PhiC/\Phi}{
  \pgfmathsetmacro{\ap}{90*(2*\k+.2)/2}
  \pgfmathsetmacro{\am}{90*(2*\k-.2)/2}
  \draw[\col,line width=1.6pt] (\am:1.65)--(\ap:1.65);
  \fill[\col] (\ap:1.65) circle (2.6pt);
  \draw[\col,fill=white,line width=.9pt] (\am:1.65) circle (2.6pt);
  \node[\col,font=\scriptsize] at (\ap:2.0) {$\L^*$};
  \node[\col,font=\scriptsize] at (\am:2.0) {$\L$};
 }
 \draw[<->,thin] (-9:2.45) arc (-9:9:2.45);
 \node[anchor=west,font=\scriptsize] at (0:2.55) {$2\sin\frac{\pi x}{n}$};
\end{scope}
\begin{scope}[xshift=6.7cm]
 \fill[PsiC!9] (0,0) -- (-45:1.65) arc (-45:45:1.65) -- cycle;
 \fill[PsiC!9] (0,0) -- (45:1.65) arc (45:135:1.65) -- cycle;
 \fill[PhiC!9] (0,0) -- (135:1.65) arc (135:225:1.65) -- cycle;
 \fill[PhiC!9] (0,0) -- (225:1.65) arc (225:315:1.65) -- cycle;
 \draw[gray!55] (0,0) circle (1.65);
 \foreach \kk in {0,1,2,3}{\draw[gray!40,dashed] (0,0)--({90*\kk+45}:1.65);}
 \node at (0,2.75) {\small Large interval};
 \foreach \k/\col/\nxt in {0/PsiC/PsiC,1/PsiC/PhiC,2/PhiC/PhiC,3/PhiC/PsiC}{
  \pgfmathsetmacro{\ap}{90*(2*\k+.8)/2}
  \pgfmathsetmacro{\bm}{90*(2*(\k+1)-.8)/2}
  \ifx\col\nxt
   \draw[\col,line width=1.6pt] (\ap:1.65)--(\bm:1.65);
  \else
   \draw[black,line width=1.6pt,dash pattern=on 2.5pt off 2pt] (\ap:1.65)--(\bm:1.65);
  \fi
 }
 \foreach \k/\col/\L in {0/PsiC/\Psi,1/PsiC/\Psi,2/PhiC/\Phi,3/PhiC/\Phi}{
  \pgfmathsetmacro{\ap}{90*(2*\k+.8)/2}
  \pgfmathsetmacro{\am}{90*(2*\k-.8)/2}
  \fill[\col] (\ap:1.65) circle (2.6pt);
  \draw[\col,fill=white,line width=.9pt] (\am:1.65) circle (2.6pt);
  \node[\col,font=\scriptsize] at (\ap:2.0) {$\L^*$};
  \node[\col,font=\scriptsize] at (\am:2.0) {$\L$};
 }
 \draw[<->,thin] (36:2.45) arc (36:54:2.45);
 \node[anchor=south west,font=\scriptsize] at (45:2.5) {$2\sin\frac{\pi\epsilon}{n}$};
\end{scope}
\node[align=center,font=\small] at (0,-3.0) {$z_k^-\leftrightarrow z_k^+$: same-state link\\ distance $2\sin(\pi x/n)\to0$ as $x\to0$};
\node[align=center,font=\small] at (6.7,-3.0) {$z_k^+\leftrightarrow z_{k+1}^-$: same-state or transition link\\ distance $2\sin(\pi\epsilon/n)\to0$ as $x\to1$};
\begin{scope}[shift={(-1.05,-4.3)},font=\footnotesize]
 \fill[PsiC] (0.2,0) circle (2.6pt); \node[anchor=west] at (0.4,0) {$\Psi$ sheet};
 \fill[PhiC] (2.4,0) circle (2.6pt); \node[anchor=west] at (2.6,0) {$\Phi$ sheet};
 \fill[gray] (4.6,0) circle (2.6pt); \node[anchor=west] at (4.8,0) {$z_k^+$: $\Psi_w^*$};
 \draw[gray,fill=white,line width=.9pt] (7.0,0) circle (2.6pt); \node[anchor=west] at (7.2,0) {$z_k^-$: $\Psi_w$};
\end{scope}
\useasboundingbox (-3.4,-4.9) rectangle (10.1,3.3);
\end{tikzpicture}
\caption{Insertion geometry in the $z$-plane for the word $\Psi\Psi\Phi\Phi$, at $x=0.2$ (left) and $x=0.8$ (right). Filled and open dots are $\Psi_w^*$ at $z_k^+$ and $\Psi_w$ at $z_k^-$, and color marks the component. As $x\to0$ the two insertions of one sheet collide (a same-state link). As $x\to1$ neighboring sheets collide, through a same-state (solid) or transition (dashed) link, so the two limits probe different OPE channels.}
\label{fig:channels}
\end{figure}

\paragraph{Two different OPE limits:} A key observation is that the small-interval ($x\to 0$) and large-interval ($x\to 1$) limits are governed by distinct OPE channels. As $x\to 0$, the two insertions on the same sheet approach each other. Since the same-state OPE $\Psi_i \Psi_i^*$ starts with the identity, this channel probes the expectation values of local observables in that state, $C_{\Psi_i\Psi_i^*}^L$. Such configurations contain OPEs from the same operators, resulting in the lowest order exponent $2\Delta_{L}$ in Eq.~\eqref{eq:short-summary}. In the opposite limit $x\to 1$, however, $z_{k,n}^+$ approaches $z_{k+1,n}^-$ on the neighboring sheet, creating junctions between potentially different letters. This expansion instead probes the transition OPE $\Psi_{w_k}^* \Psi_{w_{k+1}}$, which has no identity contribution for distinct orthogonal states. At leading order in $\epsilon = 1-x$, the expansion is dominated by words forming single contiguous blocks. Such configurations contain exactly two heterogeneous junctions, resulting in the lowest order exponent $2\Delta_{L'}$ in Eq.~\eqref{eq:large-summary}. Figure~\ref{fig:channels} illustrates the difference between these two OPE channels in the $z$-plane.

The next two Sections treat the two limits in turn. Section~\ref{sec:short} sums the same-state OPE over words to obtain the expansion at small $x$, and Section~\ref{sec:large} sums the transition OPE over words to obtain the expansion near $x=1$. In both cases the sum over words is carried out before the continuation in $n$.


\subsection{The $y\to 1$ limit}\label{sec:classical-guide}

As $y\to1$ the mixture $\rho_y$ approaches the source $\rho_\Psi$, and the relative entropy $S_A(\rho_\Psi\|\rho_y)$ vanishes. How fast it vanishes depends on how the two components are related, and this question organizes several results of this paper. To gain intuition about this limit, it is easiest to start with commuting states, that is, two probability distributions. 

\paragraph{Classical setup:}
Let $p_\Psi(i)$ and $p_\Phi(i)$ be two probability distributions over outcomes $i$, and let
\begin{equation}
 p_y(i)=y\,p_\Psi(i)+(1-y)\,p_\Phi(i)
\end{equation}
be their mixture, the classical analogue of $\rho_y$. For two distributions $p_a$ and $p_b$ we write
\begin{equation}
 \mathsf D_{a|b}(i)=\frac{p_a(i)}{p_b(i)}
 \label{eq:classical-rn}
\end{equation}
for the Radon--Nikodym derivative (likelihood ratio) of $p_a$ with respect to $p_b$. It is the classical counterpart of the relative modular operator introduced below. Two such ratios enter. The first, $\mathsf D_{\Phi|\Psi}$, compares the two components. The second, $\mathsf D_{y|\Psi}$, compares the mixture with the source. By the definition of the mixture, they are related linearly,
\begin{equation}
 \mathsf D_{y|\Psi}(i)=\frac{p_y(i)}{p_\Psi(i)}=y+(1-y)\,\mathsf D_{\Phi|\Psi}(i).
 \label{eq:mixture-ratio}
\end{equation}
We write $\mathbb E_\Psi[X]=\sum_ip_\Psi(i)X(i)$ for the average of a function $X$ of the outcome over the source. The relative entropy of the source with respect to the mixture is such an average,
\begin{equation}
 S\big(p_\Psi\,\|\,p_y\big)=\sum_ip_\Psi(i)\log\frac{p_\Psi(i)}{p_y(i)}
 =\mathbb E_\Psi\big[-\log\mathsf D_{y|\Psi}\big].
 \label{eq:classical-relative}
\end{equation}
It is convenient to make the averaged function nonnegative. When the support of $p_\Phi$ lies within that of $p_\Psi$, the average of $\mathsf D_{\Phi|\Psi}$ over the source is $\sum_ip_\Phi(i)=1$, so $\mathsf D_{y|\Psi}-1$ averages to zero and can be added under the average,
\begin{equation}
 S\big(p_\Psi\,\|\,p_y\big)=\mathbb E_\Psi\big[f(\mathsf D_{y|\Psi})\big],\qquad f(v)=v-1-\log v .
 \label{eq:classical-tail}
\end{equation}
The function $f$ is nonnegative. It vanishes quadratically at $v=1$, where $f(v)\simeq(v-1)^2/2$, and it grows linearly at large $v$. The behavior of the relative entropy as $y\to1$ is decided by how the values of $\mathsf D_{\Phi|\Psi}$ are distributed in the source. There are three cases.

\paragraph{Fisher regime:}
By Eq.~\eqref{eq:mixture-ratio}, the deviation of the mixture from the source is
\begin{equation}
 \mathsf D_{y|\Psi}-1=(1-y)\,\big(\mathsf D_{\Phi|\Psi}-1\big),
\end{equation}
which is small as $y\to1$ at every fixed value of $\mathsf D_{\Phi|\Psi}$. Expanding $f$ to second order under the average gives
\begin{equation}
 S\big(p_\Psi\,\|\,p_y\big)\simeq\frac{(1-y)^2}{2}\,\mathbb E_\Psi\big[(\mathsf D_{\Phi|\Psi}-1)^2\big].
 \label{eq:classical-fisher}
\end{equation}
The relative entropy is quadratic in $1-y$. Its coefficient, the second moment of $\mathsf D_{\Phi|\Psi}-1$, is the classical Fisher information. Note that the expansion above is legitimate only if this second moment is finite.

\paragraph{Orthogonal supports:}
At the opposite extreme the two distributions have disjoint supports. Then $\mathsf D_{\Phi|\Psi}=0$ on the support of the source, so $\mathsf D_{y|\Psi}=y$ there, and Eq.~\eqref{eq:classical-relative} gives
\begin{equation}
 S\big(p_\Psi\,\|\,p_y\big)=-\log y= 1-y +O((1-y)^2).
 \label{eq:classical-orthogonal}
\end{equation}
The relative entropy is linear in $1-y$, and it is independent of $p_\Phi$.

\paragraph{Heavy tails:}
Between these two cases, the supports coincide but the second moment of $\mathsf D_{\Phi|\Psi}$ diverges. The average weights each value of $\mathsf D_{\Phi|\Psi}$ by its probability in the source, so what matters is how fast this probability decays at large values. Suppose that it decays as a power law,
\begin{equation}
 p_\Psi(\mathsf D_{\Phi|\Psi}>\ell)\sim\ell^{-\alpha},\qquad \ell\to\infty,\qquad 1<\alpha<2 .
 \label{eq:tail-exponent}
\end{equation}
The density of the values $\ell$ of $\mathsf D_{\Phi|\Psi}$ in the tail is then order $\alpha\,\ell^{-1-\alpha}$. Its mean is finite because $\alpha>1$, but its second moment diverges because $\alpha<2$. The coefficient of $(1-y)^2$ in Eq.~\eqref{eq:classical-fisher} is infinite, and the Fisher expansion fails.

The correct behavior follows from a scaling argument. The Fisher expansion assumes that $\mathsf D_{y|\Psi}-1$ is small. By Eq.~\eqref{eq:mixture-ratio}, this fails once $\mathsf D_{\Phi|\Psi}$ is of order $1/(1-y)$. We therefore measure $\ell$ in this unit and set $s=(1-y)\,\ell$. In the tail $\mathsf D_{y|\Psi}\simeq1+s$, and the density becomes
\begin{equation}
 \alpha\,\ell^{-1-\alpha}\,d\ell=(1-y)^{\alpha}\,\alpha\,s^{-1-\alpha}\,ds .
\end{equation}
The average of $f$ over the tail is then
\begin{equation}
 S\big(p_\Psi\,\|\,p_y\big)\simeq(1-y)^{\alpha}\int_0^\infty ds\,\alpha\,s^{-1-\alpha}\,f(1+s),\qquad y\to1 .
 \label{eq:classical-power}
\end{equation}
The integral converges at small $s$ because $f(1+s)\simeq s^2/2$ and $\alpha<2$. It converges at large $s$ because $f(1+s)\simeq s$ and $\alpha>1$. These are the two conditions assumed in Eq.~\eqref{eq:tail-exponent}. The values of $\ell$ of order one, where the power law need not hold, contribute only at order $(1-y)^2$, which is subleading.

This result has a simple interpretation. For most outcomes $\mathsf D_{y|\Psi}$ is close to one, and the mixture is a small deformation of the source. The exceptions are the outcomes with $\mathsf D_{\Phi|\Psi}\gtrsim1/(1-y)$, where the minority component dominates the mixture despite its small weight. These outcomes are rare in the source: by Eq.~\eqref{eq:tail-exponent} their probability is of order $(1-y)^\alpha$. On them, however, $f$ is of order one, so they contribute $(1-y)^\alpha$ to the relative entropy. The outcomes just below this scale, where $f$ is still quadratic, contribute at the same order, because the second moment cut off at $\ell\sim1/(1-y)$ grows as $(1-y)^{\alpha-2}$. Since $\alpha<2$, the total exceeds the Fisher estimate $(1-y)^2$.

Two features of Eq.~\eqref{eq:classical-power} are used later. First, the exponent is the tail exponent of the Radon--Nikodym derivative, and it interpolates between the Fisher value $2$ and the value $1$ of orthogonal supports. Second, the function $f$ only sets the coefficient. Any function that vanishes quadratically at $v=1$ and grows more slowly than $v^\alpha$ at large $v$ gives the same power. For noninteger $\alpha>2$ the quadratic term is finite, and the tail gives a correction of order $(1-y)^\alpha$.

\paragraph{Quantum counterpart:}
The reduced states of a quantum field theory do not commute in general, but Eq.~\eqref{eq:classical-tail} has an exact quantum counterpart. The role of the Radon--Nikodym derivative is played by the relative modular operator~\cite{Araki1976}. For a global pure state $\ket\Psi$ with faithful reduced state on $A$ and a density matrix $\sigma_A$ on $A$, it is
\begin{equation}
 \hat\Delta_{\sigma|\Psi}=\sigma_A\otimes\rho_{\Psi,A^c}^{-1},
 \label{eq:relative-modular}
\end{equation}
where the inverse is taken on the support of $\rho_{\Psi,A^c}$ and the hat distinguishes it from a scaling dimension. The relative entropy is an expectation value in the source,
\begin{equation}
 S_A(\rho_\Psi\|\sigma)=-\bra\Psi\log\hat\Delta_{\sigma|\Psi}\ket\Psi
 =\bra\Psi f\big(\hat\Delta_{\sigma|\Psi}\big)\ket\Psi,
 \label{eq:araki}
\end{equation}
with the same function $f$. The two forms agree because $\bra\Psi\hat\Delta_{\sigma|\Psi}\ket\Psi=\tr\sigma_A=1$. For commuting states, $\hat\Delta_{\sigma|\Psi}$ acts as multiplication by the Radon--Nikodym derivative of the distribution of $\sigma_A$ with respect to that of $\rho_\Psi$, and Eq.~\eqref{eq:araki} reduces to Eq.~\eqref{eq:classical-tail}. In general, the distribution of $\mathsf D_{y|\Psi}$ in the source is replaced by the spectral measure of $\hat\Delta_{\sigma|\Psi}$ in the state $\ket\Psi$.

For the mixture, $\sigma_A=\rho_{y,A}$, the relative modular operator is linear in its first argument,
\begin{equation}
 \hat\Delta_{\rho_y|\Psi}=y\,\hat\Delta_{\Psi|\Psi}+(1-y)\,\hat\Delta_{\Phi|\Psi},
 \label{eq:modular-mixture}
\end{equation}
which is Eq.~\eqref{eq:mixture-ratio} with $\mathsf D_{\Phi|\Psi}$ replaced by $\hat\Delta_{\Phi|\Psi}$. There are two differences from the classical case. First, the modular operator $\hat\Delta_{\Psi|\Psi}$ is not the identity. It equals one only on the state $\ket\Psi$. Second, it does not commute with $\hat\Delta_{\Phi|\Psi}$. The spectral measure of the sum is therefore not a function of the spectral measure of $\hat\Delta_{\Phi|\Psi}$ alone.

The spectral measure of $\hat\Delta_{\Phi|\Psi}$ is a natural first object to compare with the classical tail. Its moments are
\begin{equation}
 \bra\Psi\hat\Delta_{\Phi|\Psi}^{\,k}\ket\Psi=\tr\big[\rho_{\Phi,A}^{\,k}\,\rho_{\Psi,A}^{\,1-k}\big],
 \label{eq:petz-moments}
\end{equation}
whose logarithms, divided by $k-1$, give the Petz--R\'enyi relative entropy of $\rho_{\Phi,A}$ with respect to $\rho_{\Psi,A}$~\cite{Petz1985QuasientropiesFS}. Because the relative modular operators do not commute, these moments alone do not determine the mixture's small-weight asymptotics.

The classical analysis also bounds the quantum problem, through measurements. A measurement on $A$ assigns to each state the probability distribution of its outcomes $i$, say $p_\Psi(i)$ and $p_\Phi(i)$ for the two components. The assignment is linear, so the mixture $\rho_{y,A}$ is assigned the mixture $p_y=y\,p_\Psi+(1-y)\,p_\Phi$. A measurement therefore turns the quantum problem into a classical problem of exactly the kind studied above. Relative entropy cannot increase under a measurement, so
\begin{equation}
 S_A(\rho_\Psi\|\rho_y)\ \ge\ S\big(p_\Psi\,\|\,p_y\big)
 \label{eq:measured-bound}
\end{equation}
for every measurement. The supremum of the right side over all measurements is called the measured relative entropy. The classical guide applies to the right side literally. In particular, if the outcomes of some measurement have a heavy tail with exponent $\alpha$, the quantum relative entropy cannot vanish faster than $(1-y)^\alpha$ as $y\to1$. The bound is not an equality unless the two reduced states commute.

In Section~\ref{subsec:universality}, a measurement of a single fermion mode gives a bound with exponent $1/x$. For the free-fermion pair of Section~\ref{sec:rank-one}, the exact relative entropy has the same exponent.

\paragraph{The three regimes in this paper:}
With this dictionary, all three regimes reappear below, as summarized in Table~\ref{tab:three-regimes}. The Fisher regime controls small intervals (Section~\ref{sec:fisher}). Orthogonal supports give the classical value $-\log y$ at $x=1$ (Section~\ref{sec:large}). The heavy tail appears in the exact solution for $x>1/2$, with tail exponent $\alpha=1/x$ (Section~\ref{subsec:nonuniform}).

\begin{table}[tb]\centering\small
\renewcommand{\arraystretch}{1.3}
\begin{tabular}{@{}llll@{}}
\toprule
Regime & $\mathsf D_{\Phi|\Psi}$ in the source & $S(p_\Psi\|p_y)$ as $y\to1$ & In this paper\\
\midrule
Fisher & finite second moment & $\propto(1-y)^2$ & small $x$, Section~\ref{sec:fisher}\\
Heavy tail & tail exponent $1<\alpha<2$ & $\propto(1-y)^{\alpha}$ & $x>1/2$, Section~\ref{subsec:nonuniform}\\
Orthogonal supports & vanishes & $-\log y\simeq1-y$ & $x=1$, Section~\ref{sec:large}\\
\bottomrule
\end{tabular}
\caption{The three behaviors of the relative entropy of the source with respect to the mixture as $y\to1$, Eqs.~\eqref{eq:classical-fisher}, \eqref{eq:classical-power} and \eqref{eq:classical-orthogonal} of the classical guide, and where each appears in this paper.}
\label{tab:three-regimes}
\end{table}

\section{Universal terms in small-interval expansion}\label{sec:short}

The small-interval limit of the relative entropy between excited states has been studied before.
Small-interval expansions of entanglement and relative entropies of primary states were developed in
Refs.~\cite{Alcaraz_2011,Lashkari_2016,S_rosi_2016,S_rosi_2018,Chen_Zhang_2013}. For two pure primary states, the
leading term of Eq.~\eqref{eq:short-summary} is quadratic in the difference of the one-point coefficients and has the interpretation of the Fisher metric~\cite{S_rosi_2016,Blanco_2013,S_rosi_2018}\footnote{For a discussion of this expansion in large-$c$ CFTs see~\cite{He_2017}.}. The relative entropy of two
disjoint subsystems was studied in Ref.~\cite{Ugajin_2017}. Exact pure-state results for the free boson
and Ising CFTs were computed in Refs.~\cite{Lashkari_2014,Lashkari_2016,S_rosi_2016,Ruggiero_2017,Nakagawa_2017}.

The novelty of the calculation in this Section is that we extend the results above to
mixtures of primary states, and compute all the universal terms, including the corrections coming from the descendants and from the contraction of three light primaries. For mixtures one must sum over replica words before continuing in $n$,
and this produces the averaged coefficients $C_{\mathbf p}^L,C_{\mathbf q}^L$ in Eq.~\eqref{eq:short-summary}.

\subsection{Averaged expectation values}
Choose an orthonormal basis of Hermitian local fields $\mO_L$. The real same-state OPE coefficient $C_i^L:=C^L_{\Psi_i\Psi^*_i}$ then multiplies a unit-normalized field, and for scalar primaries $\Psi_i$ the OPE can be written schematically as~\cite{yellowbook}
\begin{equation}\label{eq:same-state-ope}
 \Psi_i\times\Psi_i^*\sim\mathbf1+\sum_L C_i^L \mO_L+\cdots.
\end{equation}
This OPE coefficient is the expectation value of $\mO_L$ in $\ket{\Psi_i}$ on the circumference-$2\pi$ cylinder.

In this subsection, we show that summing the same-state OPEs over words reproduces Eq.~\eqref{eq:short-summary}, with the averaged coefficients of Eq.~\eqref{eq:averaged-data-intro}. To keep the notation light, we follow a single exchanged field $\mO_L$ through the replica computation, in four steps. The full calculation is in
Appendix~\ref{app:short-twopoint}.

\emph{Step 1: one sheet.} Consider sheet $k$ of a word, carrying the letter $w$.
As $x\to0$, the two operator insertions on this sheet, given in Eq.~\eqref{eq:replica-points}, approach each other. Their separation is
\begin{equation}
    |z^+_{k,n}-z^-_{k,n}|=2\sin(\pi x/n)\simeq\frac{2\pi x}{n}.
\end{equation}
We can then apply the OPE Eq.~\eqref{eq:same-state-ope} sheet by sheet,
\begin{equation}
 \Psi_w(z^-_{k,n})\Psi_w^*(z^+_{k,n})\;\longrightarrow\;
 D_{w,n}(x)\Big[\mathbf 1+\sum_L C_w^L\Big(\frac{2\pi x}{n}\Big)^{\Delta_L}
 \mO_L(z_{k,n})+\cdots\Big].
 \label{eq:sheet-ope}
\end{equation}
The factor $D_{w,n}(x)$ contains the identity coefficient and the conformal Jacobians (see
Eq.~\eqref{eq:same-state-factor} for an exact expression). It depends on the letter only through its
dimension, and is a pure normalization. It also has a direct meaning. For a word with one sheet in the state $i$ and the vacuum on all the others, the correlator is this factor alone, so that $\tr[\rho_i\rho_0^{\,n-1}]/\tr\rho_0^n=D_{i,n}(x)$, where $\rho_0$ is the reduced vacuum. Since $\rho_0^{\,n-1}=e^{-(n-1)K_0}$ with $K_0=-\log\rho_0$ the vacuum modular Hamiltonian of the interval, $D_{i,n}$ is the ratio of the vacuum modular-energy generating functions in $\rho_i$ and in the vacuum. We will use this fact in Section~\ref{subsec:universality}.

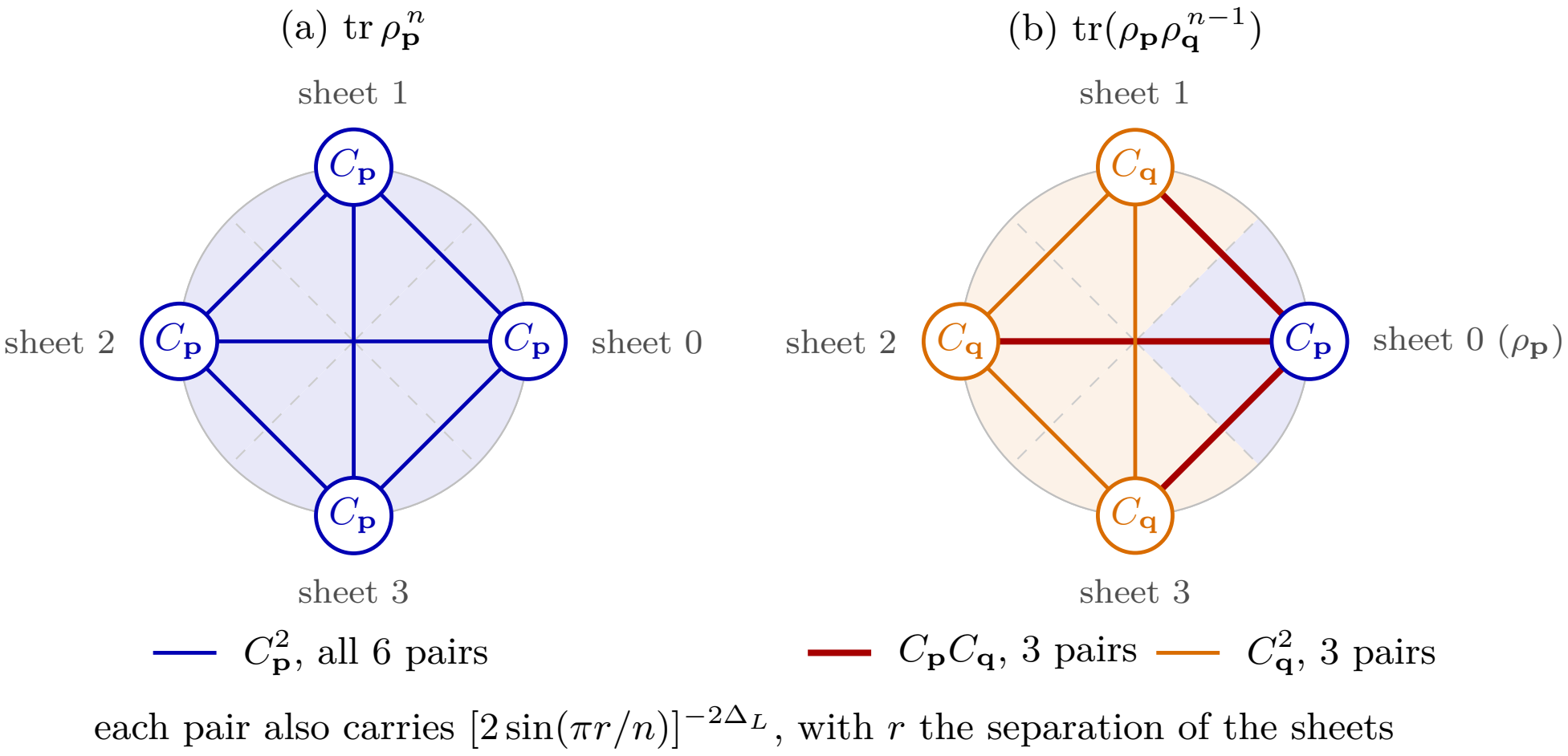
\begin{figure}[tb]
\centering
\begin{tikzpicture}[scale=.87,>=Stealth,font=\footnotesize]
\colorlet{pC}{blue!70!black}
\colorlet{qC}{orange!85!black}
\colorlet{mC}{red!65!black}
\tikzset{sh/.style={circle,draw,fill=white,line width=.9pt,inner sep=1.2pt,minimum size=15pt,font=\footnotesize}}
\begin{scope}[xshift=0cm]
 \draw[gray!50] (0,0) circle (1.65);
 \fill[pC!9] (0,0) -- (-45:1.65) arc (-45:45:1.65) -- cycle;
 \fill[pC!9] (0,0) -- (45:1.65) arc (45:135:1.65) -- cycle;
 \fill[pC!9] (0,0) -- (135:1.65) arc (135:225:1.65) -- cycle;
 \fill[pC!9] (0,0) -- (225:1.65) arc (225:315:1.65) -- cycle;
 \draw[gray!40,dashed] (0,0)--(45:1.65);
 \draw[gray!40,dashed] (0,0)--(135:1.65);
 \draw[gray!40,dashed] (0,0)--(225:1.65);
 \draw[gray!40,dashed] (0,0)--(315:1.65);
 \draw[gray!50] (0,0) circle (1.65);
 \draw[pC,line width=.9pt] (0:1.65)--(90:1.65);
 \draw[pC,line width=.9pt] (90:1.65)--(180:1.65);
 \draw[pC,line width=.9pt] (180:1.65)--(270:1.65);
 \draw[pC,line width=.9pt] (270:1.65)--(0:1.65);
 \draw[pC,line width=.9pt] (0:1.65)--(180:1.65);
 \draw[pC,line width=.9pt] (90:1.65)--(270:1.65);
 \node[sh,draw=pC,text=pC] at (0:1.65) {$C_{\mathbf p}$};
 \node[gray!60!black,font=\scriptsize,anchor=west] at (0:2.1) {sheet 0};
 \node[sh,draw=pC,text=pC] at (90:1.65) {$C_{\mathbf p}$};
 \node[gray!60!black,font=\scriptsize,anchor=south] at (90:2.1) {sheet 1};
 \node[sh,draw=pC,text=pC] at (180:1.65) {$C_{\mathbf p}$};
 \node[gray!60!black,font=\scriptsize,anchor=east] at (180:2.1) {sheet 2};
 \node[sh,draw=pC,text=pC] at (270:1.65) {$C_{\mathbf p}$};
 \node[gray!60!black,font=\scriptsize,anchor=north] at (270:2.1) {sheet 3};
 \node at (0,2.95) {(a) $\operatorname{tr}\rho_{\mathbf p}^{\,n}$};
\end{scope}
\begin{scope}[xshift=7.4cm]
 \draw[gray!50] (0,0) circle (1.65);
 \fill[pC!9] (0,0) -- (-45:1.65) arc (-45:45:1.65) -- cycle;
 \fill[qC!9] (0,0) -- (45:1.65) arc (45:135:1.65) -- cycle;
 \fill[qC!9] (0,0) -- (135:1.65) arc (135:225:1.65) -- cycle;
 \fill[qC!9] (0,0) -- (225:1.65) arc (225:315:1.65) -- cycle;
 \draw[gray!40,dashed] (0,0)--(45:1.65);
 \draw[gray!40,dashed] (0,0)--(135:1.65);
 \draw[gray!40,dashed] (0,0)--(225:1.65);
 \draw[gray!40,dashed] (0,0)--(315:1.65);
 \draw[gray!50] (0,0) circle (1.65);
 \draw[mC,line width=1.5pt] (0:1.65)--(90:1.65);
 \draw[qC,line width=.9pt] (90:1.65)--(180:1.65);
 \draw[qC,line width=.9pt] (180:1.65)--(270:1.65);
 \draw[mC,line width=1.5pt] (270:1.65)--(0:1.65);
 \draw[mC,line width=1.5pt] (0:1.65)--(180:1.65);
 \draw[qC,line width=.9pt] (90:1.65)--(270:1.65);
 \node[sh,draw=pC,text=pC] at (0:1.65) {$C_{\mathbf p}$};
 \node[gray!60!black,font=\scriptsize,anchor=west] at (0:2.1) {sheet 0 ($\rho_{\mathbf p}$)};
 \node[sh,draw=qC,text=qC] at (90:1.65) {$C_{\mathbf q}$};
 \node[gray!60!black,font=\scriptsize,anchor=south] at (90:2.1) {sheet 1};
 \node[sh,draw=qC,text=qC] at (180:1.65) {$C_{\mathbf q}$};
 \node[gray!60!black,font=\scriptsize,anchor=east] at (180:2.1) {sheet 2};
 \node[sh,draw=qC,text=qC] at (270:1.65) {$C_{\mathbf q}$};
 \node[gray!60!black,font=\scriptsize,anchor=north] at (270:2.1) {sheet 3};
 \node at (0,2.95) {(b) $\operatorname{tr}(\rho_{\mathbf p}\rho_{\mathbf q}^{\,n-1})$};
\end{scope}
\begin{scope}[shift={(0,-2.95)},font=\footnotesize]
 \draw[pC,line width=.9pt] (-1.9,0)--(-1.3,0); \node[anchor=west] at (-1.2,0) {$C_{\mathbf p}^2$, all 6 pairs};
\end{scope}
\begin{scope}[shift={(7.4,-2.95)},font=\footnotesize]
 \draw[mC,line width=1.5pt] (-3.1,0)--(-2.5,0); \node[anchor=west] at (-2.4,0) {$C_{\mathbf p}C_{\mathbf q}$, 3 pairs};
 \draw[qC,line width=.9pt] (.2,0)--(.8,0); \node[anchor=west] at (.9,0) {$C_{\mathbf q}^2$, 3 pairs};
\end{scope}
\node[font=\footnotesize] at (3.7,-3.65) {each pair also carries $[2\sin(\pi r/n)]^{-2\Delta_L}$, with $r$ the separation of the sheets};
\useasboundingbox (-2.9,-4.0) rectangle (10.3,3.3);
\end{tikzpicture}
\caption{Pairs of sheets at small $x$ ($n=4$). Each sheet is a field $\mO_L$ with coefficient $C_{\mathbf p}$ or $C_{\mathbf q}$, and each line joining two sheets is a two-point function. (a) In $\operatorname{tr}\rho_{\mathbf p}^n$ all pairs give $C_{\mathbf p}^2$. (b) In $\operatorname{tr}(\rho_{\mathbf p}\rho_{\mathbf q}^{n-1})$ the pairs that involve the $\rho_{\mathbf p}$ sheet, a fraction $2/n$ of all pairs, give $C_{\mathbf p}C_{\mathbf q}$ and the others give $C_{\mathbf q}^2$.}
\label{fig:pairs}
\end{figure}

\emph{Step 2: pairs of sheets.} The correlator of all $2n$ insertions is now the
product of the factors $D_{w_k,n}$ times a correlator of the fields $\mO_L$ placed
at the sheet centers $z_{k,n}$, which lie on the unit circle at equally spaced angles. A single $\mO_L$ has a vanishing one-point function, so the first nonvanishing term
comes from pairing two different sheets $j\neq k$. Two different orthonormal fields have a vanishing two-point function, so there are no cross terms between fields at this order. For a unit-normalized field the two-point function is $|z_{j,n}-z_{k,n}|^{-2\Delta_L}$. The sheet centers lie at the angles $2\pi k/n$, so the distance between sheets $j$ and $k$ is $2\sin(\pi|j-k|/n)$, and the pair contributes
\begin{equation}
 C_{w_j}^LC_{w_k}^L\Big(\frac{2\pi x}{n}\Big)^{2\Delta_L}
 \big[2\sin\big(\pi|j-k|/n\big)\big]^{-2\Delta_L}.
\end{equation}
Adding up the pairs of sheets at each separation $r=k-j$ gives
\begin{equation}
 \sum_{j<k}\big[2\sin(\pi(k-j)/n)\big]^{-2\Delta}
 =\frac n2\sum_{r=1}^{n-1}\big[2\sin(\pi r/n)\big]^{-2\Delta}
 \equiv\mathcal S_2(n,\Delta).
\end{equation}
The factor $n$ counts the choices of the first sheet, and the factor $1/2$ removes double counting.
In general the coefficients $C_{w_j}^LC_{w_k}^L$ differ from pair to pair, which is why we next need to sum over the
letters. Figure~\ref{fig:pairs} shows this pairing of sheets for $n=4$.

\emph{Step 3: sum over words.} We sum over all words, with their weights, before
continuing in $n$. In $\tr\rho_{\mathbf p}^n$ every sheet is drawn independently from
$\rho_{\mathbf p}$, so each sheet carries the same average coefficient $C_{\mathbf p}^L$. In $\tr(\rho_{\mathbf p}\rho_{\mathbf q}^{n-1})$ one sheet is drawn from
$\rho_{\mathbf p}$ and the other $n-1$ sheets from $\rho_{\mathbf q}$. A fraction $2/n$ of the
pairs of sheets contains the $\rho_{\mathbf p}$ sheet and contributes $C_{\mathbf p}^LC_{\mathbf q}^L$, while the remaining pairs
contribute $(C_{\mathbf q}^L)^2$ (Fig.~\ref{fig:pairs}b). Up to a common vacuum factor and the normalization factors, the two traces are therefore
\begin{align}
 \tr\rho_{\mathbf p}^n&\propto
 1+\Big(\frac{2\pi x}{n}\Big)^{2\Delta_L}\mathcal S_2(n,\Delta_L)\,
 (C_{\mathbf p}^L)^2+\cdots,\nonumber\\
 \tr(\rho_{\mathbf p}\rho_{\mathbf q}^{n-1})&\propto
 1+\Big(\frac{2\pi x}{n}\Big)^{2\Delta_L}\mathcal S_2(n,\Delta_L)
 \Big[\frac2n\,C_{\mathbf p}^LC_{\mathbf q}^L+\Big(1-\frac2n\Big)(C_{\mathbf q}^L)^2\Big]+\cdots.
\end{align}
Taking the ratio gives
\begin{equation}
 \log\mathcal F_n\simeq\Big(\frac{2\pi x}{n}\Big)^{2\Delta_L}\mathcal S_2(n,\Delta_L)
 \Big[(C_{\mathbf p}^L)^2-\frac2n\,C_{\mathbf p}^LC_{\mathbf q}^L-\Big(1-\frac2n\Big)(C_{\mathbf q}^L)^2\Big]+\cdots.
 \label{eq:log-Fn-short}
\end{equation}
Strictly speaking, each sheet is weighted by its factor $D_{i,n}(x)$, so the averages above are weighted averages that
depend on $n$. They reduce to $C_{\mathbf p}^L$ and $C_{\mathbf q}^L$ at $n=1$, and the normalization factors
contribute a term whose $n$-derivative at $n=1$ vanishes. Neither effect changes the result below; see Appendix~\ref{app:short-twopoint} for more detail.

\emph{Step 4: the limit $n\to1$.} For $n=1$ there is a single sheet and no pairs, so
$\mathcal S_2(1,\Delta)=0$. The derivative in Eq.~\eqref{eq:replica} therefore acts only on
$\mathcal S_2$, after analytic continuation in $n$, and is
multiplied by the bracket of Eq.~\eqref{eq:log-Fn-short} at $n=1$, which is the perfect square $(C_{\mathbf p}^L-C_{\mathbf q}^L)^2$. Hence
\begin{equation}
 \partial_n\log\mathcal F_n\big|_{n=1}
 =(2\pi x)^{2\Delta_L}\,\mathcal S_2'(1,\Delta_L)\,(C_{\mathbf p}^L-C_{\mathbf q}^L)^2
 =f_{\Delta_L}(C_{\mathbf p}^L-C_{\mathbf q}^L)^2(\pi x)^{2\Delta_L}.
\end{equation}
The value $\mathcal S_2'(1,\Delta)=2^{-2\Delta}f_\Delta$ follows from the standard analytic continuation of the sine sum~\cite{calabrese2011entanglement}, also recovered in
Eq.~\eqref{eq:Cardy Tonni analytic continuation} using modular flow,
\begin{equation}
 \partial_n\sum_{r=1}^{n-1}\big[\sin(\pi r/n)\big]^{-2\Delta}\Big|_{n=1}
 =\frac{\sqrt\pi\,\Gamma(\Delta+1)}{2\,\Gamma(\Delta+\frac32)}.
\end{equation}
As a check, for $\Delta=1$ the sum is elementary, $\mathcal S_2(n,1)=n(n^2-1)/24$, so that $\mathcal S_2'(1,1)=1/12=f_1/4$ with $f_1=1/3$. See Appendix~\ref{app:continuation} for more detail.

Two features of this result deserve comment. First, only the differences
$C_{\mathbf p}^L-C_{\mathbf q}^L$ survive, because the same-state normalizations and the common part of the two ensembles cancel in
the ratio $\mathcal F_n$. Second, the ensembles enter only through the averages
$C_{\mathbf p}^L$ and $C_{\mathbf q}^L$, and not through quantities
such as $\sum_ip_i(C_i^L)^2$. This is a consequence of summing over words before continuing
in $n$, since each sheet is averaged independently. Finally, $f_\Delta>0$, so each
term is independently nonnegative, as is required for a relative entropy.

Only fields with a nonzero such difference contribute to Eq.~\eqref{eq:short-summary}. The lightest such field
sets the leading power, which need not be the lightest field in
the theory. Degenerate fields are summed in the orthonormal basis.

Besides the primaries $\mO_L$, their Virasoro descendants also contribute. We start with the stress tensor, whose couplings are fixed by the Ward identity, so that its contribution depends only on the central charge and the weights. The remaining descendant corrections are derived in Section~\ref{sec:cubic}.
The contribution of the Virasoro identity block is
\begin{equation}
 S_{\rm vac}^{[4]}=\frac8{15}\left[
 \frac{(h_{\mathbf p}-h_{\mathbf q})^2}{c}
 +\frac{(\bar h_{\mathbf p}-\bar h_{\mathbf q})^2}{\bar c}
 \right](\pi x)^4,
 \label{eq:short-stress}
\end{equation}
where $c,\bar c$ are the central charges, $h_{\mathbf p}=\sum_i p_i h_i$, and similarly for the other
averages. Here and below, a superscript $[k]$ marks the contribution of order $x^k$. The result is the same as inserting the holomorphic and antiholomorphic stress tensors $T$ and $\bar T$ into Eq.~\eqref{eq:short-summary}: the unit-normalized fields $T/\sqrt{c/2}$ and
$\bar T/\sqrt{\bar c/2}$ have dimension two, and their same-state coefficients are fixed by the Ward identity in terms of the weights and the central charge. The Virasoro identity block exists in every CFT, so this is a universal contribution whenever the two ensembles have different average weights. If no lighter field distinguishes the ensembles and the weight differences are nonzero, it is the leading answer. At dimension
two, non-vacuum primaries and the stress tensor contribute at the same
order, and both must be retained. If all these differences vanish,
one proceeds to the next nonzero OPE data.

As an example, consider $\rho_{\mathbf p}=\rho_\Psi$ and the binary mixture $\rho_{\mathbf q}=\rho_y=y \rho_\Psi+(1-y) \rho_\Phi$. The averages are
$C_{\mathbf p}^L=C_\Psi^L$ and $C_{\mathbf q}^L=yC_\Psi^L+(1-y)C_\Phi^L$, so the difference is
$(1-y)(C_\Psi^L-C_\Phi^L)$. Therefore,
\begin{equation}
 S_{\Psi\|\Phi}(x,y)
 =(1-y)^2\sum_L f_{\Delta_L}(C_\Psi^L-C_\Phi^L)^2
 (\pi x)^{2\Delta_L}+\cdots,
 \label{eq:short-binary}
\end{equation}
and the same factor $(1-y)^2$ multiplies Eq.~\eqref{eq:short-stress}. 
For two mixtures of the same pair with source weights $y_1,y_2$, this
factor becomes $(y_1-y_2)^2$,
\begin{equation}
 S_A(\rho_{y_1}\|\rho_{y_2})=(y_1-y_2)^2\sum_L f_{\Delta_L}
 (C_\Psi^L-C_\Phi^L)^2(\pi x)^{2\Delta_L}+\cdots,
 \label{eq:binary-mixtures-short-restored}
\end{equation}
with the corresponding stress-family replacement when it leads.

\subsection{Local indistinguishability and the Fisher metric}\label{sec:fisher}

The quadratic form in Eq.~\eqref{eq:short-summary} has a general origin, which also explains why only differences of averaged coefficients appear. Monotonicity of relative entropy implies that as the size of the interval shrinks, the distinguishability of states goes down. In the limit of vanishing size, the reduced density matrix of any state approaches that of the vacuum, and the relative entropy vanishes,
\begin{equation}
 \lim_{x\to 0}S_A(\rho_{\mathbf p}\|\rho_{\mathbf q})=0.
\end{equation}
The leading behavior is then controlled by the second-order response of the relative entropy, which is the Fisher information metric. To see this, consider perturbing the reduced vacuum state $\rho_0$ as
\begin{equation}
 \rho_i=\rho_0+\sum_LC_i^L\,\delta_L+\cdots,\qquad \delta_L=O(x^{\Delta_L}),
 \label{eq:state-perturbation}
\end{equation}
where $\delta_L$ is a traceless operator on $A$ that depends on the primary $\mO_L$ and on the interval. Averaging is linear, so the difference of the two mixtures is
\begin{equation}
 \rho_{\mathbf p}-\rho_{\mathbf q}=\sum_L(C_{\mathbf p}^L-C_{\mathbf q}^L)\,\delta_L+\cdots.
\end{equation}
For two states close to $\rho_0$, the relative entropy is
half the Bogoliubov--Kubo--Mori norm of their difference, which defines the quantum information metric,
\begin{equation}
 S_A(\rho_{\mathbf p}\|\rho_{\mathbf q})
 =\tfrac12\,g_{\rho_0}\big(\rho_{\mathbf p}-\rho_{\mathbf q},\rho_{\mathbf p}-\rho_{\mathbf q}\big)+\cdots,
 \qquad
 g_\rho(\delta,\delta)=\int_0^\infty\!ds\,\tr\big[\delta(\rho+s)^{-1}\delta(\rho+s)^{-1}\big].
 \label{eq:fisher-quadratic}
\end{equation}
Comparing with Eq.~\eqref{eq:short-summary} shows that this metric is diagonal in the orthonormal
basis of fields,
\begin{equation}
 g_{\rho_0}(\delta_L,\delta_L)=2f_{\Delta_L}(\pi x)^{2\Delta_L}.
\end{equation}
Note that locally all the components $\rho_i$ are close to each other, so the states being compared are close even though the
classical distributions $\mathbf p$ and $\mathbf q$ are not.

The properties of the Fisher information metric allow us to interpret our small-interval result:
\begin{itemize}
\item The answer depends only on the difference $\rho_{\mathbf p}-\rho_{\mathbf q}$, and hence on
 $C_{\mathbf p}^L-C_{\mathbf q}^L$. Swapping the ensembles flips the sign of this difference and leaves
 the quadratic norm unchanged, so the leading term is symmetric.
\item For a binary family, the difference is proportional to $\rho_\Psi-\rho_\Phi$, with a prefactor $(1-y)$ for $S_A(\rho_\Psi\|\rho_y)$ and $(y_1-y_2)$ for $S_A(\rho_{y_1}\|\rho_{y_2})$. This gives the prefactors
 $(1-y)^2$ and $(y_1-y_2)^2$ above.
\item The metric is evaluated at $\rho_0$ and not at the reference mixture. The difference
 is of relative order $x^{\Delta}$ and, together with the cubic term of the relative entropy,
 gives the corrections of the next subsection. These are the first terms that distinguish
 $S_A(\rho_{\mathbf p}\|\rho_{\mathbf q})$ from $S_A(\rho_{\mathbf q}\|\rho_{\mathbf p})$.
\end{itemize}
The quadratic approximation holds for small $x$. At fixed $x$ and $y\to1$, the same Fisher
metric can fail to exist, for the reason given in the classical guide of Section~\ref{sec:setup}. We see this happen explicitly in our exact solution in Section~\ref{sec:exact}.

\subsection{Cubic terms and the first family corrections}\label{sec:cubic}

The quadratic term is the first in an expansion in $x$. Two kinds of corrections follow.
Terms of order $x^{\Sigma}$ come from three-point functions of three different
exchanged fields, where $\Sigma$ is the sum of their dimensions. Terms of relative order $x^2$
beyond the leading two-point term come from descendants and from the stress tensor, whose
couplings are fixed by conformal symmetry. We discuss the cubic terms first.

Their structure can be read off from a finite-dimensional picture. Consider a line of traceless perturbations of a density matrix, $\rho(t)=\rho+t\,\delta\rho$, and let $S_{\rm vN}(t)=-\tr[\rho(t)\log\rho(t)]$ be the entanglement entropy of $\rho(t)$.
The relative entropy is the Bregman divergence of the negative entropy, so between two points on this line it is
\begin{equation}
 S\big(\rho(a)\|\rho(b)\big)=S_{\rm vN}(b)-S_{\rm vN}(a)+(a-b)\,S_{\rm vN}'(b),
\end{equation}
where $S'_{\rm vN}(t)=\partial_t S_{\rm vN}(t)$.
The cubic part of the relative entropy above is proportional to the cubic Taylor coefficient of $S_{\rm vN}(t)$ times
\begin{equation}
 a^3-b^3-3b^2(a-b)=(a-b)^2(a+2b).
\end{equation}
This combination is not symmetric under $a\leftrightarrow b$, so the cubic term is the first correction
that distinguishes $S_A(\rho_{\mathbf p}\|\rho_{\mathbf q})$ from $S_A(\rho_{\mathbf q}\|\rho_{\mathbf p})$.
The polynomial below is the version of this combination for three different fields. For brevity, in the cubic and
family formulas of this subsection we write $a_L\equiv C_{\mathbf p}^L$ and $b_L\equiv C_{\mathbf q}^L$,
which play the roles of $a$ and $b$, and drop the index $L$ when there is a single field.

For three nonidentity scalar fields let $\Sigma=\Delta_L+\Delta_M+\Delta_N$
and define
\begin{align}
 \mathcal Y_{LMN}(a,b)
 ={}&a_La_Ma_N-a_Lb_Mb_N-b_La_Mb_N-b_Lb_Ma_N
       +2b_Lb_Mb_N,\label{eq:cubic-polynomial}\\
 f_{LMN}={}&-\frac{\sqrt\pi}{12}
 \frac{\Gamma(\Delta_L+1)\Gamma(\Delta_M+1)\Gamma(\Delta_N+1)}
 {\Gamma(1+\frac{\Delta_L+\Delta_M-\Delta_N}{2})
  \Gamma(1+\frac{\Delta_M+\Delta_N-\Delta_L}{2})}
 \nonumber\\[-1ex]
 &\hspace{20mm}\times
 \frac{1}{\Gamma(1+\frac{\Delta_N+\Delta_L-\Delta_M}{2})
 \Gamma(\frac{\Sigma+3}{2})}.
 \label{eq:f-three}
\end{align}
The coefficient $f_{LMN}$ plays the role for three fields that $\mathcal S_2'(1,\Delta)$ played for two. It is the $n$-derivative at $n=1$ of the replica sum $\mathcal T_{n,LMN}$ of the three-point function of $\mO_L,\mO_M,\mO_N$ over triples of distinct sheets, normalized as in Appendix~\ref{app:short-cubic-kernel}, so that $f_{LMN}=\mathcal T'_{1,LMN}$. Like $\mathcal S_2$, the sum $\mathcal T_{n,LMN}$ vanishes at $n=1$, because a single sheet has no triples.
The cubic primary contribution is an ordered sum over all label triples $(L,M,N)$, so that $\{T,L,L\}$ occurs three times for $L\ne T$. With $C_{LMN}$ the three-point OPE coefficient of the unit-normalized fields $\mO_L$, $\mO_M$, $\mO_N$, it is
\begin{equation}
 S^{[3]}=\sum_{L,M,N}^{\rm ord}f_{LMN}C_{LMN}
 \mathcal Y_{LMN}(a,b)(\pi x)^\Sigma.
 \label{eq:short-cubic-general}
\end{equation}
The derivation of the formula above is in Appendix~\ref{app:short-cubic-kernel}. For a single field of dimension $\Delta$, this becomes
\begin{equation}
 S^{[3\Delta]}=-K_\Delta C_{LLL}(a-b)^2(a+2b)(\pi x)^{3\Delta},
 \qquad
 K_\Delta=\frac{2^{3\Delta}\Gamma(\frac{1+\Delta}{2})^3}
 {12\pi\Gamma(\frac{3+3\Delta}{2})}>0,
 \label{eq:short-cubic}
\end{equation}
where the negative sign comes from $f_{LLL}=\mathcal T'_{1,LLL}=-K_\Delta$. For $L=M=N$ we write $\mathcal T_n\equiv\mathcal T_{n,LLL}$. For the binary reference $\rho_{\mathbf p}=\rho_\Psi$ and
$\rho_{\mathbf q}=\rho_y$, the polynomial $(a-b)^2(a+2b)$ equals
\begin{equation}
 (1-y)^2(C_\Psi-C_\Phi)^2\big[(1+2y)C_\Psi+2(1-y)C_\Phi\big],
\end{equation}
in terms of the two component coefficients of $\mO_L$.

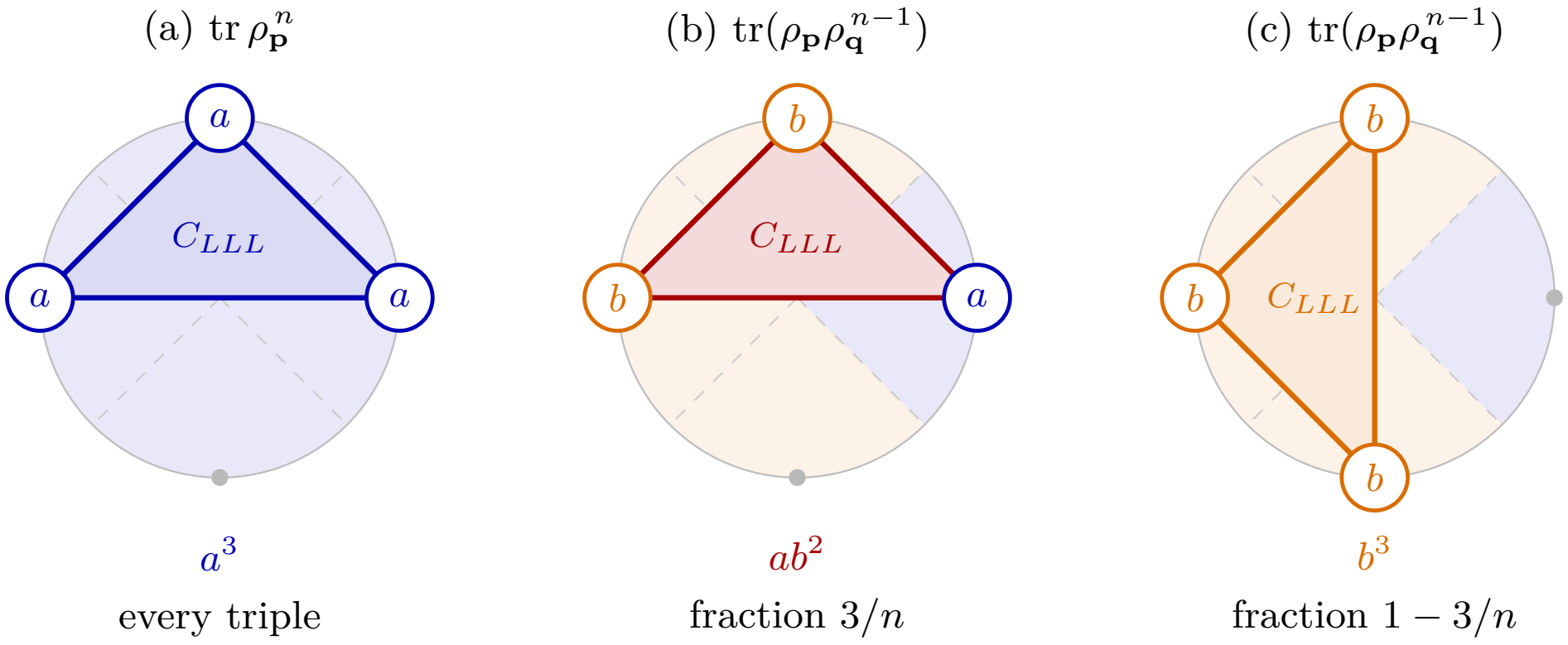
\begin{figure}[tb]
\centering
\begin{tikzpicture}[scale=.87,>=Stealth,font=\footnotesize]
\colorlet{pC}{blue!70!black}
\colorlet{qC}{orange!85!black}
\colorlet{mC}{red!65!black}
\tikzset{sh/.style={circle,draw,fill=white,line width=.9pt,inner sep=1.2pt,minimum size=15pt,font=\footnotesize}}
\begin{scope}[xshift=0cm]
 \draw[gray!50] (0,0) circle (1.65);
 \fill[pC!9] (0,0) -- (-45:1.65) arc (-45:45:1.65) -- cycle;
 \fill[pC!9] (0,0) -- (45:1.65) arc (45:135:1.65) -- cycle;
 \fill[pC!9] (0,0) -- (135:1.65) arc (135:225:1.65) -- cycle;
 \fill[pC!9] (0,0) -- (225:1.65) arc (225:315:1.65) -- cycle;
 \draw[gray!40,dashed] (0,0)--(45:1.65);
 \draw[gray!40,dashed] (0,0)--(135:1.65);
 \draw[gray!40,dashed] (0,0)--(225:1.65);
 \draw[gray!40,dashed] (0,0)--(315:1.65);
 \draw[gray!50] (0,0) circle (1.65);
 \fill[pC!14] (0:1.65)--(90:1.65)--(180:1.65)--cycle; \draw[pC,line width=1.2pt] (0:1.65)--(90:1.65)--(180:1.65)--cycle;
 \node[sh,draw=pC,text=pC] at (0:1.65) {$a$};
 \node[sh,draw=pC,text=pC] at (90:1.65) {$a$};
 \node[sh,draw=pC,text=pC] at (180:1.65) {$a$};
 \fill[gray!55] (270:1.65) circle (2.2pt);
 \node[font=\scriptsize,pC] at (0.000,0.550) {$C_{LLL}$};
 \node at (0,2.45) {(a) $\operatorname{tr}\rho_{\mathbf p}^{\,n}$};
 \node[align=center] at (0,-2.65) {\textcolor{pC}{$a^3$}\\[1pt]every triple};
\end{scope}
\begin{scope}[xshift=5.3cm]
 \draw[gray!50] (0,0) circle (1.65);
 \fill[pC!9] (0,0) -- (-45:1.65) arc (-45:45:1.65) -- cycle;
 \fill[qC!9] (0,0) -- (45:1.65) arc (45:135:1.65) -- cycle;
 \fill[qC!9] (0,0) -- (135:1.65) arc (135:225:1.65) -- cycle;
 \fill[qC!9] (0,0) -- (225:1.65) arc (225:315:1.65) -- cycle;
 \draw[gray!40,dashed] (0,0)--(45:1.65);
 \draw[gray!40,dashed] (0,0)--(135:1.65);
 \draw[gray!40,dashed] (0,0)--(225:1.65);
 \draw[gray!40,dashed] (0,0)--(315:1.65);
 \draw[gray!50] (0,0) circle (1.65);
 \fill[mC!14] (0:1.65)--(90:1.65)--(180:1.65)--cycle; \draw[mC,line width=1.2pt] (0:1.65)--(90:1.65)--(180:1.65)--cycle;
 \node[sh,draw=pC,text=pC] at (0:1.65) {$a$};
 \node[sh,draw=qC,text=qC] at (90:1.65) {$b$};
 \node[sh,draw=qC,text=qC] at (180:1.65) {$b$};
 \fill[gray!55] (270:1.65) circle (2.2pt);
 \node[font=\scriptsize,mC] at (0.000,0.550) {$C_{LLL}$};
 \node at (0,2.45) {(b) $\operatorname{tr}(\rho_{\mathbf p}\rho_{\mathbf q}^{\,n-1})$};
 \node[align=center] at (0,-2.65) {\textcolor{mC}{$ab^2$}\\[1pt]fraction $3/n$};
\end{scope}
\begin{scope}[xshift=10.6cm]
 \draw[gray!50] (0,0) circle (1.65);
 \fill[pC!9] (0,0) -- (-45:1.65) arc (-45:45:1.65) -- cycle;
 \fill[qC!9] (0,0) -- (45:1.65) arc (45:135:1.65) -- cycle;
 \fill[qC!9] (0,0) -- (135:1.65) arc (135:225:1.65) -- cycle;
 \fill[qC!9] (0,0) -- (225:1.65) arc (225:315:1.65) -- cycle;
 \draw[gray!40,dashed] (0,0)--(45:1.65);
 \draw[gray!40,dashed] (0,0)--(135:1.65);
 \draw[gray!40,dashed] (0,0)--(225:1.65);
 \draw[gray!40,dashed] (0,0)--(315:1.65);
 \draw[gray!50] (0,0) circle (1.65);
 \fill[qC!14] (90:1.65)--(180:1.65)--(270:1.65)--cycle; \draw[qC,line width=1.2pt] (90:1.65)--(180:1.65)--(270:1.65)--cycle;
 \fill[gray!55] (0:1.65) circle (2.2pt);
 \node[sh,draw=qC,text=qC] at (90:1.65) {$b$};
 \node[sh,draw=qC,text=qC] at (180:1.65) {$b$};
 \node[sh,draw=qC,text=qC] at (270:1.65) {$b$};
 \node[font=\scriptsize,qC] at (-0.550,0.000) {$C_{LLL}$};
 \node at (0,2.45) {(c) $\operatorname{tr}(\rho_{\mathbf p}\rho_{\mathbf q}^{\,n-1})$};
 \node[align=center] at (0,-2.65) {\textcolor{qC}{$b^3$}\\[1pt]fraction $1-3/n$};
\end{scope}
\useasboundingbox (-2.8,-3.4) rectangle (13.4,2.9);
\end{tikzpicture}
\caption{Three-sheet terms for one field ($n=4$), with $a=C_{\mathbf p}^L$ and $b=C_{\mathbf q}^L$. (a) In $\operatorname{tr}\rho_{\mathbf p}^n$ every triple gives $a^3$. (b) In $\operatorname{tr}(\rho_{\mathbf p}\rho_{\mathbf q}^{n-1})$ a fraction $3/n$ of the triples contains the $\rho_{\mathbf p}$ sheet and gives $ab^2$, and (c) the rest give $b^3$.}
\label{fig:triples}
\end{figure}

For $L=M=N$ the
three insertions sit on three different sheets. In $\tr\rho_{\mathbf p}^n$ each of them contributes $a$. In
$\tr(\rho_{\mathbf p}\rho_{\mathbf q}^{n-1})$ a fraction $3/n$ of the triples contains the $\rho_{\mathbf p}$ sheet,
which contributes $a\,b^2$, and the other triples contribute $b^3$ (Fig.~\ref{fig:triples}). In terms of $\mathcal T_n$, the numerator coefficient is $a^3$ and the denominator coefficient is
$b^3+(3/n)(ab^2-b^3)$. Since $\mathcal T_1=0$, only the derivative of $\mathcal T_n$ survives at $n=1$,
\begin{equation}
 \partial_n\log\mathcal F_n\Big|_{n=1}
 =\Big[a^3-b^3-3\big(ab^2-b^3\big)\Big]\,\mathcal T_1'\,C_{LLL}(\pi x)^{3\Delta}
 =(a-b)^2(a+2b)\,\mathcal T_1'\,C_{LLL}(\pi x)^{3\Delta}.
\end{equation}
With $\mathcal T_1'=-K_\Delta$ this is Eq.~\eqref{eq:short-cubic}. For $L=M=N$ the general coefficient $f_{LMN}$ of
Eq.~\eqref{eq:f-three} reduces to $-K_\Delta$; see 
Appendix~\ref{app:short-cubic-kernel} for a derivation.

The sign has a simple meaning. Take $C_{LLL}>0$ and $a>b>0$. The cubic term is then negative for both
orderings, and it is more negative for $S_A(\rho_{\mathbf q}\|\rho_{\mathbf p})$. This is why
$S_A(\rho_{\mathbf p}\|\rho_{\mathbf q})$ exceeds $S_A(\rho_{\mathbf q}\|\rho_{\mathbf p})$ by
$K_\Delta C_{LLL}(a-b)^3(\pi x)^{3\Delta}$.

Next we turn to the corrections of relative order $x^2$ to the two-point term.
They come from the level-two descendant of $\mO_L$, from the geometric dependence of the
distance and Jacobian factors on $x$, and from stress-tensor exchange. The stress-tensor sector
is fixed by the Ward identity in terms of the weights $h_L,\bar h_L$ of $\mO_L$ and the central charge.
The combined geometric and level-two correction from the two-point
family is
\begin{equation}
 \frac{\Delta_L^2 f_{\Delta_L}}{3(2\Delta_L+3)}
 (a_L-b_L)^2(\pi x)^{2\Delta_L+2}.
 \label{eq:descendant-two}
\end{equation}
It must be combined with the $T \mO_L\mO_L$ and $\bar T \mO_L\mO_L$ exchanges. The level-two term and the $T\mO_L\mO_L$ kernel are derived in Appendix~\ref{appendix: level two descendants}.
The stress-tensor exchange is controlled by
\begin{equation}
 B_{TLL}=\frac2c(a_L-b_L)
 \bigl[h_{\mathbf p}(a_L+b_L)-2h_{\mathbf q}b_L\bigr],
 \label{eq:BTLL}
\end{equation}
together with the analogous barred expression $B_{\bar TLL}$. The complete contribution of these
sectors is then
\begin{equation}
 S_{L,\rm fam}^{[2\Delta_L+2]}
 =\frac{\Delta_L f_{\Delta_L}}{2\Delta_L+3}
 \left[\frac{\Delta_L}{3}(a_L-b_L)^2
       -4h_L B_{TLL}-4\bar h_L B_{\bar TLL}\right]
 (\pi x)^{2\Delta_L+2}.
 \label{eq:short-family}
\end{equation}
The stress family through sixth order is especially simple (see Appendix~\ref{app:stress-derivation}),
\begin{align}
 S_{\rm vac}^{[6]}=\frac{32}{315}\Bigg[
 &\frac{(h_{\mathbf p}-h_{\mathbf q})^2}{c}
 \left(1-\frac{8(h_{\mathbf p}+2h_{\mathbf q})}{c}\right)
 \nonumber\\
 +{}&\frac{(\bar h_{\mathbf p}-\bar h_{\mathbf q})^2}{\bar c}
 \left(1-\frac{8(\bar h_{\mathbf p}+2\bar h_{\mathbf q})}{\bar c}\right)
 \Bigg](\pi x)^6.
 \label{eq:short-stress-six}
\end{align}

Table~\ref{tab:small-x-contributions} lists which sectors are retained for each range of $\Delta_L$, and the full ordering is given in Appendix~\ref{app:short-ordering}. Note that we have not included the odd-level descendants in Table~\ref{tab:small-x-contributions}, since they vanish in the mid-point OPEs (see Appendix \ref{appendix: general midpoint OPE} for details). Four-point exchange starts at order $x^{4\Delta_L}$, and a
different primary or a mixed three-point function can appear earlier.
For $\Delta_L=1$, four-point exchange, stress tensors, and descendant
terms all contribute at order $x^4$; the exact result in
Section~\ref{sec:exact} resolves this competition in one case. A level-four two-point descendant cannot precede both candidate
cutoffs: $2\Delta_L+4<4\Delta_L$ requires $\Delta_L>2$, and hence it appears after the four-point function of the stress tensor, whereas $2\Delta_L+4<8$ requires $\Delta_L<2$, in which case it appears after the four-point function of $\mO_L$.
For the analogous small-interval expansion of Rényi entropies, including quasi-primary and stress-tensor contributions, see Ref.~\cite{Chen_Zhang_2013}.

\begin{table}[tb]
\centering
\footnotesize
\setlength{\tabcolsep}{4pt}
\renewcommand{\arraystretch}{1.35}
\begin{tabular}{c|c|c|c|c|c}
\hline\hline
Range of $\Delta_L$
&
$\mO_L\mO_L$
&
$\mO_L\mO_L\mO_L$
&
$TT$
&
$[\mO_L\mO_L]_{\rm sub.},\;[\mO_L\mO_L]_{\rm level\,2},\; T\mO_L\mO_L$
&
$[TT]_{\rm sub.},\; T\partial^2T,\; TTT$
\\
\hline
\emph{power of $x$}
&
$2\Delta_L$
&
$3\Delta_L$
&
$4$
&
$2\Delta_L+2$
&
$6$
\\
\hline

$0<\Delta_L\leq1$
&
$\checkmark$
&
$\checkmark$
& $\times$ 
& $\times$ 
&$\times$
\\

$1<\Delta_L\leq\frac{3}{2}$
&
$\checkmark$
&
$\checkmark$
&
$\checkmark$
&
$\checkmark$
& $\times$
\\

$\frac{3}{2}<\Delta_L<\frac{8}{3}$
&
$\checkmark$
&
$\checkmark$
&
$\checkmark$
&
$\checkmark$
&
$\checkmark$
\\


$\frac{8}{3}\leq\Delta_L<3$
&
$\checkmark$
& $\times $
&
$\checkmark$
&
$\checkmark$
&
$\checkmark$
\\

$3\leq\Delta_L<4$
&
$\checkmark$
& $\times$
&
$\checkmark$
&$\times$
&
$\checkmark$
\\

$ 4 \leq \Delta_L$
&$\times$
&$\times $
&
$\checkmark$
&$\times$
&
$\checkmark$
\\

\hline\hline
\end{tabular}
\caption{Sectors retained in the small-interval expansion, for each range of the dimension $\Delta_L$ of the lightest same-state primary. The second row gives the power of $x$ of each column. Here $[\cdot]_{\rm sub.}$ is the subleading geometric (distance and Jacobian) correction, `level 2' is the level-two descendant of $\mO_L$, and $T\partial^2T$ and $TTT$ are stress-tensor terms of order $x^6$. A sector is retained ($\checkmark$) if its power is below the first uncomputed four-point order, $\gamma=\min(4\Delta_L,8)$, set by four-point exchange of $\mO_L$ or $T$. A cross does not mean that the correlator vanishes, only that it enters beyond this order. Antiholomorphic counterparts are implicit.}
\label{tab:small-x-contributions}
\end{table}

\section{Universal terms in large-interval expansion}\label{sec:large}

In the previous Section the interval was small, and the two insertions on each sheet approached each other. We now turn to the opposite limit, $\epsilon=1-x\to0$, in which the interval almost fills the circle. As the right panel of Figure~\ref{fig:channels} shows, it is now $z_{k,n}^+$ and $z_{k+1,n}^-$ on neighboring sheets that approach each other, so the relevant OPE channel is the transition OPE between two different component primaries, and not the same-state OPE. The calculation has the same structure as before: we follow one exchanged field through the replica computation, sum over words, and continue in $n$. This time the sum over words organizes into a weighted sum over contiguous blocks of letters, and its continuation gives the kernel $m_\Delta$ of Eq.~\eqref{eq:large-summary}. We present the main steps here and leave the details to Appendix~\ref{app:continuation}.

\subsection{Classical distinguishability and its deficit}
For $x\to1$ the interval contains almost all of the system, and distinct component states become perfectly distinguishable. For orthogonal global components and assuming $p_i>0\Rightarrow q_i>0$, the relative entropy of the global mixtures $\rho_{\mathbf p}^{\rm global}=\sum_ip_i|\Psi_i\rangle\langle\Psi_i|$ and $\rho_{\mathbf q}^{\rm global}$ is classical,
\begin{equation}
 S(\rho_{\mathbf p}^{\rm global}\|\rho_{\mathbf q}^{\rm global})
 =D_{\rm KL}(\mathbf p\|\mathbf q)=\sum_i p_i\log\frac{p_i}{q_i}.
 \label{eq:classical-limit}
\end{equation}
By data processing, this value bounds the relative entropy of the reduced states on the interval, and as the
complement shrinks, the OPE calculation recovers it. For the binary family, both the bound and the limiting value are $(-\log y)$, which is the skew-divergence bound we mentioned in the Introduction. Therefore, in this Section, we study the nonnegative deficit
\begin{equation}
 \mathcal D_{\Psi\|\Phi}(\epsilon,y)
 =-\log y-S_{\Psi\|\Phi}(1-\epsilon,y).
 \label{eq:deficit}
\end{equation}

\subsection{The universal weighted kernel}
We repeat the logic of the four steps of Section~\ref{sec:short}, with the roles of the two channels exchanged. As $\epsilon\to0$, insertions on neighboring
sheets approach each other, with separation
$2\sin(\pi\epsilon/n)\simeq2\pi\epsilon/n$.
The corresponding transition OPE is
\begin{equation}
\begin{aligned}
&\Psi(z^-_{k+1,n})\Phi^*(z^+_{k,n})
\longrightarrow
\sqrt{D_{\Psi,n}(\epsilon)D_{\Phi,n}(\epsilon)}
\left(
\sum_{L'}C_{\Psi\Phi^*}^{L'}
\left(\frac{2\pi\epsilon}{n}\right)^{\Delta_{L'}}
\mO_{L'}(w_{k,n})+\cdots
\right),
\end{aligned}
\label{eq:transition-sheet-ope}
\end{equation}
where $w_{k,n}=e^{i\pi(2k+1)/n}$
is the angular center of the junction.
The reversed junction follows by exchanging
$\Psi$ and $\Phi$.

\begin{figure}[tb]
\centering
\begin{tikzpicture}[scale=.87,>=Stealth,font=\footnotesize]
\colorlet{pC}{blue!70!black}
\colorlet{qC}{orange!85!black}
\colorlet{mC}{red!65!black}
\tikzset{sh/.style={circle,draw,fill=white,line width=.9pt,inner sep=1.2pt,minimum size=15pt,font=\footnotesize}}
\begin{scope}[xshift=0cm]
 \draw[gray!50] (0,0) circle (1.65);
 \fill[pC!9] (0,0) -- (-30:1.65) arc (-30:30:1.65) -- cycle;
 \fill[qC!9] (0,0) -- (30:1.65) arc (30:90:1.65) -- cycle;
 \fill[pC!9] (0,0) -- (90:1.65) arc (90:150:1.65) -- cycle;
 \fill[pC!9] (0,0) -- (150:1.65) arc (150:210:1.65) -- cycle;
 \fill[pC!9] (0,0) -- (210:1.65) arc (210:270:1.65) -- cycle;
 \fill[pC!9] (0,0) -- (270:1.65) arc (270:330:1.65) -- cycle;
 \draw[gray!40,dashed] (0,0)--(30:1.65);
 \draw[gray!40,dashed] (0,0)--(90:1.65);
 \draw[gray!40,dashed] (0,0)--(150:1.65);
 \draw[gray!40,dashed] (0,0)--(210:1.65);
 \draw[gray!40,dashed] (0,0)--(270:1.65);
 \draw[gray!40,dashed] (0,0)--(330:1.65);
 \draw[gray!50] (0,0) circle (1.65);
 \draw[gray!60!black,dashed,line width=.8pt] (30:1.65)--(90:1.65);
 \draw[black,line width=1.3pt] (30:1.45)--(30:1.85);
 \draw[black,line width=1.3pt] (90:1.45)--(90:1.85);
 \node[sh,draw=pC,text=pC] at (0:1.65) {$\Psi$};
 \node[sh,draw=qC,text=qC] at (60:1.65) {$\Phi$};
 \node[sh,draw=pC,text=pC] at (120:1.65) {$\Psi$};
 \node[sh,draw=pC,text=pC] at (180:1.65) {$\Psi$};
 \node[sh,draw=pC,text=pC] at (240:1.65) {$\Psi$};
 \node[sh,draw=pC,text=pC] at (300:1.65) {$\Psi$};
 \draw[pC,line width=.6pt] (0:1.65) circle (11.5pt);
 \node at (0,2.45) {$r=1$};
 \node[align=center,font=\scriptsize] at (0,-2.3) {weight $\lambda^{1}$\\ distance $2\sin(\pi/6)$};
\end{scope}
\begin{scope}[xshift=5.3cm]
 \draw[gray!50] (0,0) circle (1.65);
 \fill[pC!9] (0,0) -- (-30:1.65) arc (-30:30:1.65) -- cycle;
 \fill[qC!9] (0,0) -- (30:1.65) arc (30:90:1.65) -- cycle;
 \fill[qC!9] (0,0) -- (90:1.65) arc (90:150:1.65) -- cycle;
 \fill[pC!9] (0,0) -- (150:1.65) arc (150:210:1.65) -- cycle;
 \fill[pC!9] (0,0) -- (210:1.65) arc (210:270:1.65) -- cycle;
 \fill[pC!9] (0,0) -- (270:1.65) arc (270:330:1.65) -- cycle;
 \draw[gray!40,dashed] (0,0)--(30:1.65);
 \draw[gray!40,dashed] (0,0)--(90:1.65);
 \draw[gray!40,dashed] (0,0)--(150:1.65);
 \draw[gray!40,dashed] (0,0)--(210:1.65);
 \draw[gray!40,dashed] (0,0)--(270:1.65);
 \draw[gray!40,dashed] (0,0)--(330:1.65);
 \draw[gray!50] (0,0) circle (1.65);
 \draw[gray!60!black,dashed,line width=.8pt] (30:1.65)--(150:1.65);
 \draw[black,line width=1.3pt] (30:1.45)--(30:1.85);
 \draw[black,line width=1.3pt] (150:1.45)--(150:1.85);
 \node[sh,draw=pC,text=pC] at (0:1.65) {$\Psi$};
 \node[sh,draw=qC,text=qC] at (60:1.65) {$\Phi$};
 \node[sh,draw=qC,text=qC] at (120:1.65) {$\Phi$};
 \node[sh,draw=pC,text=pC] at (180:1.65) {$\Psi$};
 \node[sh,draw=pC,text=pC] at (240:1.65) {$\Psi$};
 \node[sh,draw=pC,text=pC] at (300:1.65) {$\Psi$};
 \draw[pC,line width=.6pt] (0:1.65) circle (11.5pt);
 \node at (0,2.45) {$r=2$};
 \node[align=center,font=\scriptsize] at (0,-2.3) {weight $\lambda^{2}$\\ distance $2\sin(2\pi/6)$};
\end{scope}
\begin{scope}[xshift=10.6cm]
 \draw[gray!50] (0,0) circle (1.65);
 \fill[pC!9] (0,0) -- (-30:1.65) arc (-30:30:1.65) -- cycle;
 \fill[qC!9] (0,0) -- (30:1.65) arc (30:90:1.65) -- cycle;
 \fill[qC!9] (0,0) -- (90:1.65) arc (90:150:1.65) -- cycle;
 \fill[qC!9] (0,0) -- (150:1.65) arc (150:210:1.65) -- cycle;
 \fill[pC!9] (0,0) -- (210:1.65) arc (210:270:1.65) -- cycle;
 \fill[pC!9] (0,0) -- (270:1.65) arc (270:330:1.65) -- cycle;
 \draw[gray!40,dashed] (0,0)--(30:1.65);
 \draw[gray!40,dashed] (0,0)--(90:1.65);
 \draw[gray!40,dashed] (0,0)--(150:1.65);
 \draw[gray!40,dashed] (0,0)--(210:1.65);
 \draw[gray!40,dashed] (0,0)--(270:1.65);
 \draw[gray!40,dashed] (0,0)--(330:1.65);
 \draw[gray!50] (0,0) circle (1.65);
 \draw[gray!60!black,dashed,line width=.8pt] (30:1.65)--(210:1.65);
 \draw[black,line width=1.3pt] (30:1.45)--(30:1.85);
 \draw[black,line width=1.3pt] (210:1.45)--(210:1.85);
 \node[sh,draw=pC,text=pC] at (0:1.65) {$\Psi$};
 \node[sh,draw=qC,text=qC] at (60:1.65) {$\Phi$};
 \node[sh,draw=qC,text=qC] at (120:1.65) {$\Phi$};
 \node[sh,draw=qC,text=qC] at (180:1.65) {$\Phi$};
 \node[sh,draw=pC,text=pC] at (240:1.65) {$\Psi$};
 \node[sh,draw=pC,text=pC] at (300:1.65) {$\Psi$};
 \draw[pC,line width=.6pt] (0:1.65) circle (11.5pt);
 \node at (0,2.45) {$r=3$};
 \node[align=center,font=\scriptsize] at (0,-2.3) {weight $\lambda^{3}$\\ distance $2\sin(3\pi/6)$};
\end{scope}
\begin{scope}[shift={(1.4,-3.35)},font=\scriptsize]
 \draw[pC,line width=.6pt] (0,0) circle (4.5pt); \node[anchor=west] at (.3,0) {source sheet};
 \draw[black,line width=1.3pt] (3.2,-.13)--(3.2,.13); \node[anchor=west] at (3.35,0) {junction};
 \draw[gray!60!black,dashed,line width=.8pt] (5.6,0)--(6.3,0); \node[anchor=west] at (6.4,0) {distance between the two junctions};
\end{scope}
\useasboundingbox (-2.8,-3.8) rectangle (13.4,2.9);
\end{tikzpicture}
\caption{Leading large-interval words for $n=6$. The letters $\Phi$ form one block of $r$ sheets, with two junctions a distance $2\sin(\pi r/n)$ apart. The block has weight $\lambda^r$, and with the source sheet fixed (the double circled $\Psi$), it has $n-r$ placements.}
\label{fig:blocks}
\end{figure}
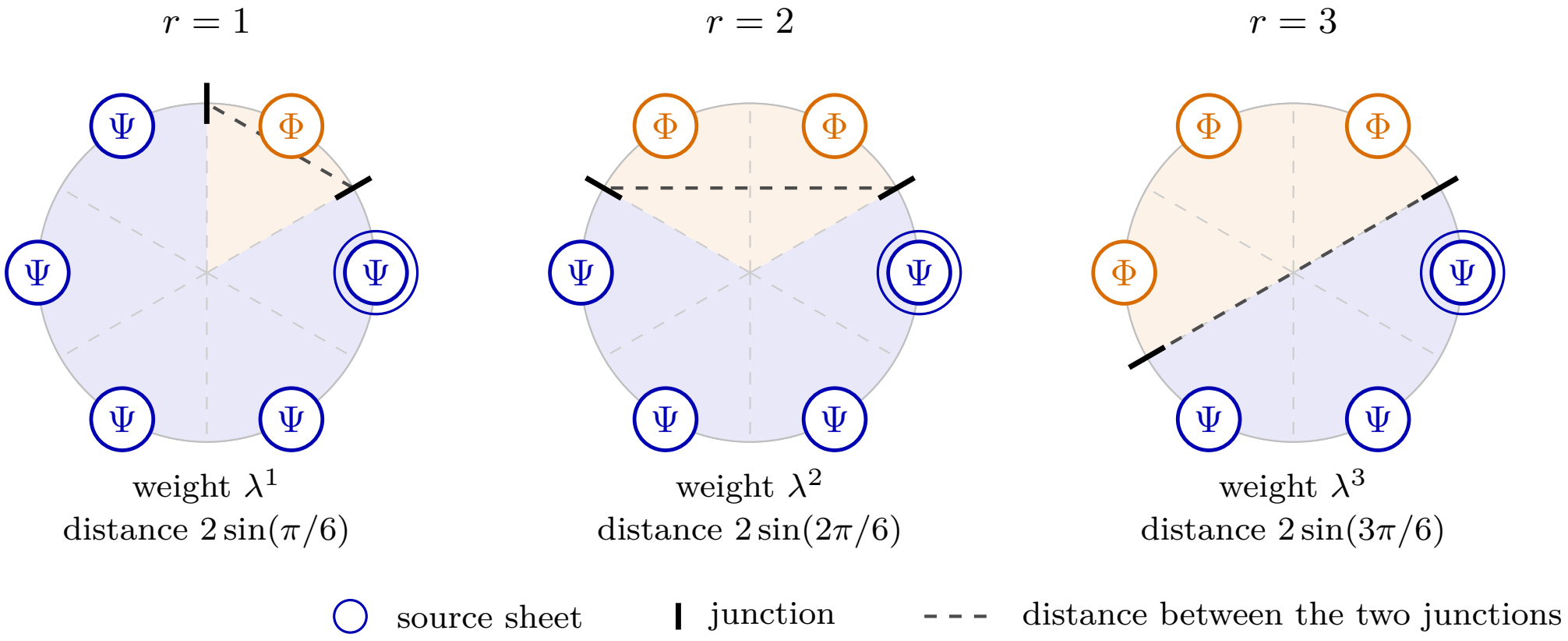

\emph{Step 1: junctions.} To leading order in $\epsilon$, the dominant words in $\tr(\rho_\Psi\rho_y^{n-1})$ are those in which the letters $\Phi$ form a single contiguous block of $r$ reference sheets, while all other sheets carry $\Psi$. Such a block has exactly two junctions where the letter changes, which are the dashed links in Figure~\ref{fig:channels}. Each junction is a transition link, and its OPE has no identity term. Applying the transition OPE at each junction, as in Eq.~\eqref{eq:transition-sheet-ope}, produces two fields $\mO_{L'}$ with coefficients $C_{\Psi\Phi^*}^{L'}$ and $C_{\Phi\Psi^*}^{L'}$, whose product is $|C_{\Psi\Phi^*}^{L'}|^2$ in magnitude. Words with more junctions are suppressed by higher powers of $\epsilon$. Figure~\ref{fig:blocks} illustrates the leading words in the expansion.

\emph{Step 2: weights and placements.} Each $\Phi$ sheet carries the weight $1-y$ and each $\Psi$ reference sheet the weight $y$. Relative to the word with no junctions, a block of $r$ sheets therefore has weight $\lambda^r$, with $\lambda=(1-y)/y$. With the distinguished source sheet fixed, the block can be placed in $n-r$ ways. The two junctions are $r$ sheets apart, so their two-point function brings the same distance factor as in Section~\ref{sec:short}. Summing over blocks, for a transition field of dimension $\Delta$, gives the weighted sum
\begin{equation}
 M_{n,\Delta}(\lambda)=\sum_{r=1}^{n-1}
 \frac{(n-r)\lambda^r}{[2\sin(\pi r/n)]^{2\Delta}}.
 \label{eq:weighted-sum}
\end{equation}

\emph{Step 3: normalization.} Each sheet also carries a normalization factor $D_{w,n}(x)$, which depends on the letter through its dimension, as in Step~1 of Section~\ref{sec:short}. A block of $r$ sheets then has weight $\lambda_n^r$ instead of $\lambda^r$, where $\lambda_n=\lambda D_{\Phi,n}/D_{\Psi,n}$, so the true sum is $M_{n,\Delta}(\lambda_n)$. At $n=1$ there is a single sheet and $D_{w,1}=1$, hence $\lambda_1=\lambda$. Moreover, at $n=1$ the sum over $r$ is empty, so $M_{1,\Delta}(\lambda')=0$ for every $\lambda'$. The $n$-dependence of $\lambda_n$ therefore enters the derivative only through $\partial_\lambda M_{1,\Delta}\,\partial_n\lambda_n=0$, and the leading replica derivative is the one at fixed $\lambda$; see Appendices~\ref{app:normalization} and \ref{app:kernel}. The same mechanism removed the $n$-dependence of the normalization in Step~3 of Section~\ref{sec:short}.

\emph{Step 4: the limit $n\to1$.} The sum is continued in $n$ by writing the sine factors as a modular-flow integral (Appendix~\ref{app:kernel}), which gives the kernel
\begin{align}
 m_\Delta(\lambda)&=\left.\partial_nM_{n,\Delta}(\lambda)\right|_{n=1}
 \nonumber\\
 &=\frac{\sqrt\lambda}{\Gamma(2\Delta+2)}
 \left|\Gamma\left(\Delta+1+\frac{i\log\lambda}{2\pi}\right)\right|^2
 \left[\frac12+\frac1\pi\operatorname{Im}
 \psi\left(\Delta+1+\frac{i\log\lambda}{2\pi}\right)\right],
 \label{eq:m-kernel}
\end{align}
where $\psi$ is the digamma function. Combining the steps, the deficit is
\begin{equation}
 \mathcal D_{\Psi\|\Phi}(\epsilon,y)
 =\sum_{L'}|C_{\Psi\Phi^*}^{L'}|^2
 (2\pi\epsilon)^{2\Delta_{L'}}m_{\Delta_{L'}}(\lambda)+\cdots.
 \label{eq:large-binary}
\end{equation}
The kernel depends on the probabilities only through $\lambda$, and it is the large-interval counterpart of the factor $\mathcal S_2'(1,\Delta)$ of Section~\ref{sec:short}. In fact, at equal weights $\lambda=1$ the weights drop out, and the symmetry $r\to n-r$ of the sine shows that $M_{n,\Delta}(1)=\mathcal S_2(n,\Delta)$, the same sine sum as before. Hence $m_\Delta(1)=2^{-2\Delta}f_\Delta$, and the duplication formula reduces Eq.~\eqref{eq:large-binary} at $y=1/2$ to
\begin{equation}
 \mathcal D_{\Psi\|\Phi}(\epsilon,1/2)
 =\sum_{L'}f_{\Delta_{L'}}|C_{\Psi\Phi^*}^{L'}|^2
 (\pi\epsilon)^{2\Delta_{L'}}+\cdots.
 \label{eq:large-half}
\end{equation}
This form resembles that of the small-interval result Eq.~\eqref{eq:short-summary}, with the same function $f_\Delta$, but the difference of same-state averages is replaced by a transition coefficient. The leading term is invariant under exchanging the two components at
fixed source weight. This does not imply an all-orders symmetry in a
general CFT.

\subsection{Finite ensembles and the scope of the expansion}
The binary result extends to finite ensembles through the exact identity Eq.~\eqref{eq:ensemble-identity}, which only requires the deficit of each component. For a component $i$ included with nonzero weight $r_i$ in
$\rho_{\mathbf r}=\sum_jr_j\rho_j$, define
\begin{equation}
 \mathcal D_i^{\mathbf r}=-\log r_i-S_A(\rho_i\|\rho_{\mathbf r}).
 \label{eq:component-deficit}
\end{equation}
For ensembles with common support, the ensemble identity gives the exact relation
\begin{equation}
 S_A(\rho_{\mathbf p}\|\rho_{\mathbf q})=D_{\rm KL}(\mathbf p\|\mathbf q)
 +\sum_i p_i(\mathcal D_i^{\mathbf p}-\mathcal D_i^{\mathbf q}).
 \label{eq:common-support}
\end{equation}

Likewise, writing $\mathsf H(\mathbf p)=-\sum_ip_i\log p_i$ for the Shannon entropy, for a single
reference component $\rho_\alpha$,
\begin{equation}
 S_A(\rho_{\mathbf p}\|\rho_\alpha)=\sum_i p_iS_A(\rho_i\|\rho_\alpha)
 -\mathsf H(\mathbf p)+\mathsf H(\mathbf p\,|\,A),\qquad
 \mathsf H(\mathbf p\,|\,A)=\sum_i p_i\mathcal D_i^{\mathbf p}.
 \label{eq:mixture-component}
\end{equation}
Here $\mathsf H(\mathbf p\,|\,A)=\mathsf H(\mathbf p)-\chi_{\mathbf p}$ is the remaining
uncertainty in the global component label after observing the interval. It vanishes as the label becomes fully visible, so the leading large-interval correction measures how much of the classical information is still missing.

At the leading two-junction level, each deficit is a sum over the other components $j$ of the binary kernel, with $\lambda$ replaced by the ratio of weights.
Fixing component $i$ on the distinguished sheet and summing
over blocks with labels $j\ne i$ gives the kernel derived in
Eq.~\eqref{eq:m-kernel}.
With $C_{ij}^{L'}$ denoting the transition OPE
coefficient and $\Delta_{ij,L'}$ its dimension,
we obtain,
\begin{equation}
 \mathcal D_i^{\mathbf r}
 =\sum_{j\ne i,L'}|C_{ij}^{L'}|^2
 (2\pi\epsilon)^{2\Delta_{ij,L'}}
 m_{\Delta_{ij,L'}}(r_j/r_i)+\cdots
 \label{eq:ensemble-deficit}
\end{equation}
 which represents the
leading pairwise transition contributions.
The higher-order terms include higher-order corrections
within each pair sector and replica words involving
three or more distinct component labels.
The latter may compete with sub-leading pairwise
terms, so the displayed sum is not an unconditional
expansion through every order shown.
Eqs.~\eqref{eq:ensemble-deficit} and \eqref{eq:common-support}
therefore give an explicit pairwise correction to the classical divergence. 

\paragraph{Different supports:}\label{sec:different-support}
The expansion above assumes $q_i>0$ whenever $p_i>0$. If the source has components $\mathcal U$ that are absent from the reference, the classical relative entropy is infinite, and $S_A(\rho_{\mathbf p}\|\rho_{\mathbf q})$ diverges as $x\to1$. Writing $\mathcal C$ for the common components, Eq.~\eqref{eq:ensemble-identity} still gives exactly
\begin{align}
 S_A(\rho_{\mathbf p}\|\rho_{\mathbf q})={}&\sum_{i\in\mathcal U}p_iS_A(\rho_i\|\rho_{\mathbf q})
 -\mathsf H(\mathbf p)-\sum_{c\in\mathcal C}p_c\log q_c
 \nonumber\\
 &+\mathsf H(\mathbf p\,|\,A)-\sum_{c\in\mathcal C}p_c \mathcal D_c^{\mathbf q},
 \label{eq:different-support-exact}
\end{align}
so the divergence sits entirely in the source-only terms. These obey
\begin{equation}
 S_A(\rho_i\|\rho_{\mathbf q})\le S_A(\rho_i\|\rho_j)-\log q_j
 \quad\text{for every reference component }j,
 \label{eq:mixture-bound}
\end{equation}
which follows from $\rho_{\mathbf q}\ge q_j\rho_j$, so the divergence is no stronger than the weakest pairwise one. We do not know the exact coefficient. A uniform sum over reference words violates this bound, and the continuation of the mixed words remains an open problem. 

\subsection{Subleading sectors and nonuniform probability limits}
The leading term Eq.~\eqref{eq:large-binary} receives several types of corrections, which must be compared before declaring a correction
complete. Two transition fields and a same-state field give order
$\epsilon^{2\Delta_{L'}+\Delta_L}$. Level-one transition descendants can
give order $\epsilon^{2\Delta_{L'}+1}$ corrections, because unequal external
weights need not have even midpoint exchange parity (Appendix~\ref{appendix: general midpoint OPE}). Four
junctions start at order $\epsilon^{4\Delta_{L'}}$ for a binary pair.
Their replica kernels appear in Subsections~\ref{app:muG} and \ref{app:ising-block} of Appendix~\ref{app:continuation}.

A concrete example where these corrections are calculable is the Ising CFT, the $c=\bar c=1/2$ minimal model that describes the critical point of the transverse-field Ising chain. 

It has three primary fields: the identity $\mathbf 1$, the spin field $\sigma$ of weights $(1/16,1/16)$, and the energy field $\eps$ of weights $(1/2,1/2)$, so that $\Delta_\eps=1$. We mix the vacuum $\ket{0}$ with the energy state $\ket{\eps}$ created by $\eps$. The fusion rule $\eps\times\eps=\mathbf 1$ makes $\eps$ itself the transition field, with $\Delta_{L'}=1$ and unit coefficient, while the lightest nontrivial same-state field is the stress tensor ($\Delta_L=2$). The same-state and four-junction corrections therefore both start at order $\epsilon^4$, and the first correction is the cubic, level-one descendant term. With
$\lambda=(1-y)/y$, put
\begin{equation}
 a(\lambda)=\frac{\sqrt\lambda}{6}\left|\Gamma\left(2+\frac{i\log\lambda}{2\pi}\right)\right|^2,
 \qquad b(\lambda)=\frac{\log\lambda\,m_1(\lambda)-a(\lambda)}{4\pi}.
 \label{eq:ising-b}
\end{equation}
Then, with $\epsilon=1-x$,
\begin{align}
 S_{0\|\eps}(1-\epsilon,y)
 &=-\log y-(2\pi\epsilon)^2m_1(\lambda)
 -(2\pi\epsilon)^3b(\lambda)+O(\epsilon^4),\label{eq:ising-cubic-vac}\\
 S_{\eps\|0}(1-\epsilon,y)
 &=-\log y-(2\pi\epsilon)^2m_1(\lambda)
 +(2\pi\epsilon)^3b(\lambda)+O(\epsilon^4).
 \label{eq:ising-cubic-energy}
\end{align}
The cubic term changes sign under exchanging the two states at fixed $y$, whereas the leading term is invariant.

At equal weight, $y=\tfrac12$, these become
\begin{equation}
 \begin{aligned}
  S_{0\|\eps}(1-\epsilon,\tfrac12)&=\log2-\frac{\pi^2}{3}\epsilon^2+\frac{\pi^2}{3}\epsilon^3+O(\epsilon^4),\\
  S_{\eps\|0}(1-\epsilon,\tfrac12)&=\log2-\frac{\pi^2}{3}\epsilon^2-\frac{\pi^2}{3}\epsilon^3+O(\epsilon^4),
 \end{aligned}
 \label{eq:ising-cubic-half}
\end{equation}
so the cubic term has opposite signs for the vacuum source and the energy source, as verified numerically in Section~\ref{sec:num-representative} and Fig.~\ref{fig:num-directional-cancellation}.

All large-interval expansions here hold at fixed nonzero component
weights. For $y\to0$ (Appendix~\ref{app:kernel-asymptotics}) the kernel behaves as
\begin{equation}
 m_\Delta(\lambda)
 \sim\frac{(\log\lambda)^{2\Delta+1}}{(2\pi)^{2\Delta}\Gamma(2\Delta+2)},
 \label{eq:small-y-kernel}
\end{equation}
so the expansion loses its ordering when $\epsilon\log(1/y)$ is of order one.
At $y\to1$, the coefficient itself has the asymptotic form
\begin{equation}
 (2\pi)^{2\Delta}m_\Delta(\lambda)
 \sim\frac{(1-y)|\log(1-y)|^{2\Delta}}{\Gamma(2\Delta+1)}.
 \label{eq:near-one-kernel-restored}
\end{equation}
Higher interval orders must be resummed to recover the vanishing
relative entropy in this limit. The exact solution of the next Section resolves the latter
limit, and shows explicitly when a finite Fisher metric exists.

\section{Exact result for compact free boson}\label{sec:exact}

In the previous two Sections, we studied the asymptotic limits of small and large subsystem sizes and how their universal terms are controlled by OPE data. To test the validity of these OPE regimes, in this Section, we turn to a theory in which the relative entropy of mixtures can be computed at every interval size: the compact free boson, restricted to vertex states. 

The compact free boson has a chiral field $\varphi(z)$ and an antichiral field $\bar\varphi(\bar z)$. Its basic operators are the currents $J=i\partial\varphi$ and $\bar J=i\bar\partial\bar\varphi$, normalized by 
\begin{align}
 \langle J(z)J(w)\rangle=(z-w)^{-2},
\end{align}
and likewise for $\bar J$, and the vertex operators of charges $(\alpha,\bar\alpha)$:
\begin{align}
    &V_{\alpha,\bar\alpha}={:}e^{i\alpha\varphi+i\bar\alpha\bar\varphi}{:},\qquad J(z)V(w)\sim\alpha V(w)/(z-w)
 \label{eq:boson-vertex-operator}
\end{align}
with conformal weights $(\alpha^2/2,\bar\alpha^2/2)$. By the state--operator correspondence each vertex operator creates an energy eigenstate $\ket{\alpha,\bar\alpha}$ on the circle, and these states are the components $\Psi_i$ of the mixtures. The vacuum is $\alpha=\bar\alpha=0$, states of different charge are orthogonal, and $J,\bar J$ are the dimension-one primaries whose expectation values distinguish them, since the expectation value of $J$ in $\ket{\alpha,\bar\alpha}$ is proportional to the charge $\alpha$. The compactification radius of the boson restricts the allowed charges to a lattice. 

All correlators of vertex operators follow from Wick's theorem; see the exponential OPE of Appendix~\ref{app:boson-master}. This makes it possible to evaluate the replica words exactly at every $x$. For pure vertex states, by analytically continuing this expression, the exact relative entropy was computed in Refs.~\cite{Lashkari_2014,Lashkari_2016,S_rosi_2016,Ruggiero_2017,Nakagawa_2017}. As we review in Subsection \ref{subsec:chargediff}, in the case of pure vertex operators, the local modular Hamiltonian is known explicitly. The simple form of this expression, and an exact exchange symmetry, allow us to reduce the calculation of an arbitrary binary relative entropy of mixtures to the case of the mixture between the vacuum and a vertex operator. 

However, the modular Hamiltonian of the mixture $-\log\rho_y$ is still difficult to compute. For general $(\alpha,\bar{\alpha})$ we cannot perform the summation over all words in closed form, as needed for analytic continuation in $n$. In Subsection \ref{sec:rank-one}, we show that the case $(\alpha,\bar{\alpha})=(1,0)$ is an exception. In this special case, we note that the vertex operators behave like free fermions (as expected from bosonization), and this results in an important simplification: the modular Hamiltonian of the mixture remains Gaussian in the fermion basis\footnote{Note that the mixture $\rho_y$ is not Gaussian in the original boson basis.}. This allows us to compute the relative entropy of the mixture in this case exactly. In Subsection \ref{subsec:asymptcoeff}, we use this exact expression to check the large interval kernel Eq.~\eqref{eq:m-kernel} and the small-interval coefficients of Eq.~(\ref{eq:short-binary}) independently of the replica continuation, and observe which competing OPE sectors enter at higher orders in each limit. Then, in Subsection \ref{subsec:nonuniform}, we see that this exact answer exposes the nonuniform limit $y\to1$ announced in the Introduction. In Subsection~\ref{subsec:universality}, we examine vacuum modular-energy data, derive the finite Fisher metric for $x<1/2$, and conjecture the exponent $1/x$ for other nonidentity primaries with a vacuum source. The details of many derivations are in Appendices~\ref{app:boson} and \ref{app:exact}.

\subsection{Charge differences and exact exchange symmetry}\label{subsec:chargediff}
Two symmetries of the vertex states simplify the problem before any replica calculation. The first is a shift of all charges by a common amount, and the second is charge conjugation. Together they reduce a pair of vertex states to a single charge difference, and they make the relative entropy symmetric under exchanging the source and the reference.

\paragraph{Vertex states as coherent states:} In modes, $J(z)=\sum_nJ_nz^{-n-1}$ with $[J_m,J_n]=m\,\delta_{m+n,0}$, which is equivalent to the normalization $\langle J(z)J(w)\rangle=(z-w)^{-2}$. The OPE $J(z)V(w)\sim\alpha V(w)/(z-w)$ means that $\ket{\alpha,\bar\alpha}$ is an eigenstate of the zero mode, $J_0\ket{\alpha,\bar\alpha}=\alpha\ket{\alpha,\bar\alpha}$, and is annihilated by the positive modes $J_{n>0}$. The oscillators $J_{n\neq0}$ therefore act on it exactly as they act on the vacuum, and the only difference is the value of $J_0$. As a result, every correlator of currents in a vertex state is a vacuum correlator with a c-number shift of the current,
\begin{equation}
 \bra{\alpha,\bar\alpha}J(z_1)\cdots J(z_k)\ket{\alpha,\bar\alpha}
 =\bra{0}\Big(J(z_1)+\frac{\alpha}{z_1}\Big)\cdots\Big(J(z_k)+\frac{\alpha}{z_k}\Big)\ket{0},
 \label{eq:coherent-current}
\end{equation}
and likewise for $\bar J$ with $\bar\alpha/\bar z$. To see this, split $J(z)=J_0/z+\sum_{n\neq0}J_nz^{-n-1}$. Since $J_0$ commutes with all the other modes, it can be replaced by $\alpha$ wherever it appears, while the oscillator part has the same matrix elements as on the vacuum, where $J_0=0$. In particular, the one-point function is $\bra{\alpha,\bar\alpha}J(z)\ket{\alpha,\bar\alpha}=\alpha/z$, and the connected two-point function is the vacuum one, $(z-w)^{-2}$, independent of $\alpha$. On the unit circle $z=e^{i\theta}$, the shift $\alpha/z$ is a uniform charge density $\alpha/2\pi$, of total charge $\alpha$. A vertex state is thus the vacuum with a uniform background charge added and with unchanged fluctuations. In this sense the vertex states are coherent states of the current.

\paragraph{The charge shift is a local unitary:} We argued above that, as far as the currents are concerned, two vertex states differ only by a uniform background charge. On a single interval, a uniform shift like (\ref{eq:coherent-current}) can be produced by a unitary built from the current itself. To construct it, we work on the unit circle $z=e^{i\theta}$ and use the chiral charge density
\begin{equation}
 j(\theta)=\frac{zJ(z)}{2\pi}=\frac1{2\pi}\sum_nJ_n\,e^{-in\theta},
 \qquad
 [j(\theta),j(\theta')]=\frac{i}{2\pi}\,\delta'(\theta-\theta').
 \label{eq:circle-current}
\end{equation}
The integral of $j$ over the circle is the charge $J_0$, and in a vertex state its expectation value is the uniform density $\alpha/2\pi$. The commutator follows from the mode algebra. Because it is a c-number, the exponential of a smeared current acts on the current by a pure c-number shift, with no further operator corrections. For a shift $\gamma$ and a smooth real function $h(\theta)$ supported in a small neighborhood of $A$, to be specified below, we define
\begin{equation}
 U_A=\exp\Big(-i\gamma\int d\theta\,h(\theta)\,j(\theta)\Big).
 \label{eq:UA}
\end{equation}
Conjugation by this unitary shifts the current and multiplies each vertex operator by a phase,
\begin{equation}
 U_A^\dagger\,j(\theta)\,U_A=j(\theta)+\frac{\gamma}{2\pi}\,h'(\theta),
 \qquad
 U_A^\dagger\,V_{\beta,\bar\beta}(\theta)\,U_A=e^{i\gamma\beta h(\theta)}\,V_{\beta,\bar\beta}(\theta).
 \label{eq:UA-action}
\end{equation}
The first relation follows from the commutator in Eq.~\eqref{eq:circle-current}, and the second from the OPE of $J$ with a vertex operator, which makes the commutator of $j(\theta)$ with $V_{\beta,\bar\beta}(\theta')$ proportional to $\beta\,\delta(\theta-\theta')$.

Since we want to shift $j(\theta)$ by a constant, we choose $h'(\theta)=1$ on region $A$, meaning that $h(\theta)=\theta$ for $\theta$ in $A$. Inside $A$, the first relation in Eq.~\eqref{eq:UA-action} then adds exactly the uniform density $\gamma/2\pi$ to the current. By Eq.~\eqref{eq:coherent-current}, this is the only difference between the current correlators in $\ket{\alpha+\gamma,\bar\alpha}$ and in $\ket{\alpha,\bar\alpha}$. The second relation produces the phase $e^{i\gamma\beta\theta}$, which is precisely the angular phase by which vertex correlators in the two states differ. For example, the two-point function of $V_\beta$ and $V_{-\beta}$ in $\ket{\alpha,\bar\alpha}$ carries the factor $e^{i\alpha\beta(\theta_1-\theta_2)}$, and the shift of $\alpha$ by $\gamma$ multiplies it by $e^{i\gamma\beta(\theta_1-\theta_2)}$. Therefore every correlator of operators inside $A$ in the shifted state equals the correlator of the conjugated operators in the original state. The antichiral sector is treated in the same way, with a second function $\bar h$ and the shift $\bar\gamma$.

Outside $A$ the function $h$ must return to zero. It cannot do so abruptly at the endpoints, because a jump in $h$ would make the vacuum fluctuations of the smeared current in Eq.~\eqref{eq:UA} diverge logarithmically, and $U_A$ would not be well defined. We therefore let $h$ return to zero within a small distance of the endpoints, so that $U_A$ acts on a neighborhood of $A$ that can be made arbitrarily close to $A$. This smoothing does not change the action of $U_A$ on operators inside $A$. Since the reduced density matrix is fixed by the correlators of the operators in $A$, the charge-shift automorphism $(\alpha,\bar\alpha)\to(\alpha+\gamma,\bar\alpha+\bar\gamma)$ is implemented on the interval by a local unitary,
\begin{equation}
 \rho_{\alpha+\gamma,\bar\alpha+\bar\gamma}=U_A\,\rho_{\alpha,\bar\alpha}\,U_A^\dagger,
 \label{eq:charge-shift}
\end{equation}
where $U_A$ depends on the shift $(\gamma,\bar\gamma)$ but not on the state it acts on. More precisely, what the argument uses is that conjugation by $U_A$ maps operators in $A$ to operators in $A$. It is therefore an automorphism of the operator algebra of $A$, and the relative entropy is invariant under such automorphisms, independently of how $h$ is smoothed outside $A$. For a lattice regularization, Eq.~\eqref{eq:charge-shift} is understood in the continuum scaling limit.

This works only on an interval. On the full circle $h$ would have to be periodic, so $\oint h'=0$ and the shift cannot be uniform. Equivalently, the total charge $J_0$ commutes with every $J_n$, so no unitary built from the currents changes it. Globally the two states lie in different charge sectors, but on any interval they differ only by a unitary rotation. For the same reason the compactification lattice, which constrains the global charges, places no constraint on the local shift $\gamma$. A first consequence is that every vertex state has the entanglement entropy of the vacuum~\cite{Alcaraz_2011}.

Because the same $U_A$ acts on every component, it maps a mixture to the correspondingly shifted mixture. The relative entropy is invariant under a common unitary, $S(U\rho U^\dagger\|U\sigma U^\dagger)=S(\rho\|\sigma)$. For a binary mixture $\rho_y=y\rho_{\alpha,\bar\alpha}+(1-y)\rho_{\beta,\bar\beta}$ of two vertex states, this gives
\begin{equation}
 S_A\big(\rho_{\alpha+\gamma,\bar\alpha+\bar\gamma}\,\big\|\,y\rho_{\alpha+\gamma,\bar\alpha+\bar\gamma}+(1-y)\rho_{\beta+\gamma,\bar\beta+\bar\gamma}\big)
 =S_A(\rho_{\alpha,\bar\alpha}\|\rho_y),
\end{equation}
and the same argument applies to mixtures with any number of components, and to mixtures compared with mixtures. We write $S_{\alpha,\bar\alpha\|\beta,\bar\beta}(x,y)=S_A(\rho_{\alpha,\bar\alpha}\|\rho_y)$, with the weight $y$ attached to the source as before. Choosing the shift $(\gamma,\bar\gamma)=-(\alpha,\bar\alpha)$ moves the source to the vacuum, and the pair reduces to the vacuum and a state
of charge difference $(\delta,\bar\delta)$,
\begin{equation}
 S_{\alpha,\bar\alpha\|\beta,\bar\beta}(x,y)
 =S_{0,0\|\delta,\bar\delta}(x,y),\qquad
 (\delta,\bar\delta)=(\beta-\alpha,\bar\beta-\bar\alpha).
 \label{eq:charge-reduction}
\end{equation}
Only the charge difference of the pair enters, and not the individual charges. This leaves a two-parameter family of pairs labeled by $(\delta,\bar\delta)$, which Eq.~\eqref{eq:d-charge} below reduces to a single number.

\paragraph{The modular Hamiltonian of a vertex state:} The local unitary $U_A$ also makes the modular Hamiltonian $K_\rho=-\log\rho$ of every vertex state on $A$ explicit. We take $A=(-\pi x,\pi x)$. The vacuum modular Hamiltonian of an interval is geometric~\cite{Casini_2011,CardyTonni2016}. It is the energy density weighted by the conformal Killing vector that preserves $A$, Eq.~\eqref{eq:vacuum-modular-integral}, 
\begin{equation}
K_0=2\pi\int_Ad\theta\,\beta(\theta)\,\big[T(\theta)+\bar T(\theta)\big]+\log Z_A,
 \qquad
 \beta(\theta)=\frac{\cos\theta-\cos\pi x}{\sin\pi x}.
 \label{eq:K0-boson}
\end{equation}
The weight $\beta$ vanishes at the endpoints of $A$, and near each endpoint it equals the distance to it (it approximates the boost generator). For the free boson, the energy density is quadratic in the charge density. In the normalization of Eq.~\eqref{eq:circle-current}, the Sugawara construction gives the holomorphic stress tensor
\begin{equation}
T(\theta)=\pi\,{:}j(\theta)^2{:},
 \qquad
 \int_0^{2\pi}d\theta\,T(\theta)=L_0,
\end{equation}
up to the Casimir constant, and likewise $\bar T=\pi{:}\bar j^2{:}$. The vacuum modular Hamiltonian is therefore a quadratic form in the currents on $A$.

The modular Hamiltonian of $\ket{\gamma,\bar\gamma}$ on $A$ follows by conjugation. Taking the logarithm of Eq.~\eqref{eq:charge-shift} gives $K_{\gamma,\bar\gamma}=U_AK_0U_A^\dagger$. This requires the inverse of the first relation in Eq.~\eqref{eq:UA-action}, which on $A$, where $h'=1$, reads
\begin{equation}
 U_A\,j(\theta)\,U_A^\dagger=j(\theta)-\frac{\gamma}{2\pi},
 \qquad \theta\in A.
\end{equation}
To conjugate $K_0$ in Eq.~\eqref{eq:K0-boson} by $U_A$ we need to consider the following three facts. First, $K_0$ contains only operators in $A$, so the smoothing of $h$ outside $A$ never enters. Second, normal ordering subtracts the vacuum contraction of the currents, which is a c-number and is not affected by the shift, so ${:}j^2{:}$ goes to ${:}(j-\gamma/2\pi)^2{:}$. Third, $U_A$ is unitary, so the normalization $Z_A$ is unchanged. Treating the antichiral sector in the same way, we find the exact expression
\begin{equation}
 K_{\gamma,\bar\gamma}
 =2\pi\int_Ad\theta\,\beta(\theta)
 \Big[\pi\,{:}\Big(j-\frac{\gamma}{2\pi}\Big)^2{:}
 +\pi\,{:}\Big(\bar j-\frac{\bar\gamma}{2\pi}\Big)^2{:}\Big]
 +\log Z_A .
 \label{eq:K-vertex}
\end{equation}
It has a simple interpretation. By Eq.~\eqref{eq:coherent-current}, a vertex state is the vacuum with a uniform background charge density $\gamma/2\pi$ and unchanged fluctuations. Its modular Hamiltonian is the vacuum one, evaluated on the fluctuation $j-\langle j\rangle_\gamma$ of the charge density about this background. Expanding the square, and using 
\begin{align}
    \int_A\beta\,d\theta=2(1-\pi x\cot(\pi x))
\end{align}
 gives the equivalent form
\begin{equation}
 K_{\gamma,\bar\gamma}
 =K_0-2\pi\int_Ad\theta\,\beta(\theta)\,\big[\gamma\,j(\theta)+\bar\gamma\,\bar j(\theta)\big]
 +(\gamma^2+\bar\gamma^2)\,(1-\pi x\cot(\pi x)).
 \label{eq:K-vertex-linear}
\end{equation}
The difference from the vacuum is a local operator, linear in the currents and weighted by the same function $\beta$. The constant is fixed by unitarity. Indeed, $\langle j\rangle_\gamma=\gamma/2\pi$ and $\langle T\rangle_\gamma-\langle T\rangle_0=\gamma^2/4\pi$, so the expectation value of Eq.~\eqref{eq:K-vertex-linear} in $\ket{\gamma,\bar\gamma}$ equals that of $K_0$ in the vacuum, as it must.

Equation~\eqref{eq:K-vertex-linear} gives the relative entropy of two vertex states without any replica calculation. The two states have the same entanglement entropy, so by the identity $S(\psi\|\phi)=\Delta K_\phi-\Delta S_{\rm vN}$, each relative entropy is a difference of expectation values of a modular Hamiltonian $\Delta K_\phi$. The linear term has zero vacuum expectation value, so
\begin{equation}
 S_A(\rho_0\|\rho_{\gamma,\bar\gamma})
 =\tr(\rho_0 (K_{\gamma,\bar\gamma}-K_0))
 =(\gamma^2+\bar\gamma^2)\,(1-\pi x\cot(\pi x)),
\end{equation}
and in the other direction the uniform excess energy density of $\ket{\gamma,\bar\gamma}$ gives
\begin{align}
 S_A(\rho_{\gamma,\bar\gamma}\|\rho_0)
 &=\tr(\rho_{\gamma,\bar\gamma} K_0)-\tr(\rho_0 K_0)
 =2\pi\cdot\frac{\gamma^2+\bar\gamma^2}{4\pi}\int_A\beta\,d\theta\nn\\
 &
 =(\gamma^2+\bar\gamma^2)\,(1-\pi x\cot(\pi x)).
\end{align}

Equation~\eqref{eq:K-vertex} shows that each vertex state on $A$ is a displaced Gaussian state of the currents, since its modular Hamiltonian is quadratic in $j$ and $\bar j$. However, importantly for us, a mixture $\rho_y=y\,e^{-K_0}+(1-y)\,e^{-K_{\gamma,\bar\gamma}}$ is not of this form. The two exponents do not commute, because the linear term does not commute with $K_0$, and $-\log\rho_y$ has no closed form in terms of the currents.

\paragraph{Charge conjugation and exchange symmetry:} The second symmetry is charge conjugation, $\varphi\to-\varphi$ and $\bar\varphi\to-\bar\varphi$. It maps $J\to-J$, $\bar J\to-\bar J$ and $V_{\alpha,\bar\alpha}\to V_{-\alpha,-\bar\alpha}$, so it sends $\ket{\alpha,\bar\alpha}$ to $\ket{-\alpha,-\bar\alpha}$ and fixes the vacuum. Unlike the charge shift, it is a global symmetry. It acts pointwise on the field, so it factorizes as $C=C_A\otimes C_{A^c}$ between the interval and its complement, and therefore $\rho_{-\alpha,-\bar\alpha}=C_A\,\rho_{\alpha,\bar\alpha}\,C_A^\dagger$. Hence $S_{0,0\|\delta,\bar\delta}=S_{0,0\|-\delta,-\bar\delta}$. Exchanging the source and the reference only flips the sign of the charge difference in Eq.~\eqref{eq:charge-reduction}, so the two symmetries together give
\begin{equation}
 S_{\beta,\bar\beta\|\alpha,\bar\alpha}(x,y)
 =S_{0,0\|-\delta,-\bar\delta}(x,y)
 =S_{0,0\|\delta,\bar\delta}(x,y)
 =S_{\alpha,\bar\alpha\|\beta,\bar\beta}(x,y)
 \label{eq:boson-symmetry}
\end{equation}
for every $x,y$, with $y$ attached to the source on both sides. Written out, this states
\begin{equation}
 S_A\big(\rho_{\alpha,\bar\alpha}\,\big\|\,y\rho_{\alpha,\bar\alpha}+(1-y)\rho_{\beta,\bar\beta}\big)
 =S_A\big(\rho_{\beta,\bar\beta}\,\big\|\,y\rho_{\beta,\bar\beta}+(1-y)\rho_{\alpha,\bar\alpha}\big).
\end{equation}
At $y=0$ it reduces to $S_A(\rho_{\alpha,\bar\alpha}\|\rho_{\beta,\bar\beta})=S_A(\rho_{\beta,\bar\beta}\|\rho_{\alpha,\bar\alpha})$, a symmetry that relative entropy does not have in general. In the free boson, this exchange symmetry is exact. In a general CFT we only found it for the leading terms of the small- and large-interval expansions, Eqs.~\eqref{eq:short-binary} and \eqref{eq:large-binary}. Without a symmetry relating the two states it can fail at higher orders, as in the Ising vacuum--energy pair, whose cubic large-interval term changes sign under the exchange (Eqs.~\eqref{eq:ising-cubic-vac} and \eqref{eq:ising-cubic-energy}).

\subsection{Vertex operator of unit charge}\label{sec:rank-one}
Section~\ref{sec:exact} has so far reduced every pair of vertex states to the vacuum and a single state of charge difference $(\delta,\bar\delta)$, and has shown that the result is symmetric under exchanging the two. What remains is to compute $S_{0,0\|\delta,\bar\delta}(x,y)$ at every interval size. We do not know how to do this in closed form for a general charge difference. It can be done in one case, because of two facts. The replica calculation depends on the charge difference through a single number, the dimension $\Delta_{L'}$ of the transition vertex operator. And for $\Delta_{L'}=1/2$ bosonization turns the pair into the vacuum and a state with one added free fermion, whose mixture is a Gaussian state.

\paragraph{The charge difference enters through one number:} Recall that a replica word places one component state on each sheet of the replica surface, normalized as in Eq.~\eqref{eq:word-correlator}. After the uniformizing map, a word of vertex states is a neutral correlator of $2n$ vertex operators, two for each sheet, inserted on the unit circle at the points of Eq.~\eqref{eq:replica-points}. This correlator is a product of pairwise factors $(z_u-z_v)^{q_uq_v}$ and their antiholomorphic counterparts, multiplied by the conformal Jacobians of the insertions. The angular phases of the pairwise factors cancel against the phases of the Jacobians, and what remains is a positive product that depends only on the charge differences between the sheets. For the words of a binary mixture, whose letters are the two states of the pair, it depends on the pair only through the dimension of the transition vertex operator,
\begin{equation}
 \Delta_{L'}=\frac{\delta^2+\bar\delta^2}{2}.
 \label{eq:d-charge}
\end{equation}
The exact word formula is derived in Appendix~\ref{app:boson}, and the phase cancellation in Appendix~\ref{app:exact}. The relative entropy is a replica sum of these words, with weights that depend only on $n$ and $y$. Two pairs with the same $\Delta_{L'}$ therefore have identical replica sums, term by term, and hence the same relative entropy for all $x$ and $y$. 


\paragraph{One added fermion:}
Vertex operators of integer charge are local in the free Dirac fermion~\cite{yellowbook}. In particular $V_{1,0}=\psi^\dagger$ and $V_{-1,0}=\psi$ are the chiral fermion of weight $1/2$, with current $J={:}\psi^\dagger\psi{:}$, and a vertex operator of charge $q$ is a product of $|q|$ fermions and their derivatives. On the unit circle $z=e^{i\theta}$ of radial quantization the fermion has the mode expansion
\begin{align}
    \psi(\theta)=\sum_{r\in\mathbb{Z}+1/2}\zeta_r(\theta)\, c_r,\qquad \zeta_r(\theta)=\frac{e^{ir\theta}}{\sqrt{2\pi}},
    \qquad \{c_r,c_s^\dagger\}=\delta_{rs}.
    \label{eq:fermion-modes}
\end{align}
Each mode is a two-level system, empty or occupied. The vacuum $\ket\Omega$ is the Fermi sea, in which the modes with $r<0$ are occupied and those with $r>0$ are empty. The vertex state of charge $q>0$ is the Fermi sea with the Fermi level moved from $0$ to $q$,
\begin{align}
    \ket{(q,0)}=V_{q,0}(z=0)\ket\Omega\ \propto\ c^\dagger_{q-\frac12}\cdots c^\dagger_{\frac32}\,c^\dagger_{\frac12}\ket\Omega ,
\end{align}
and its weight is the sum of the mode numbers, $h=q^2/2$.

A single mode with occupation probability $g$ is in the state
\begin{align}
    \rho[g]=(1-g)\ket{0}\bra{0}+g\ket{1}\bra{1}=(1-g)\,e^{-\epsilon_g c^\dagger c},\qquad \epsilon_g=\log\frac{1-g}{g},
    \label{eq:thermal-mode}
\end{align}
which is a thermal state of the mode at inverse temperature $\epsilon_g$. Its entropy is
\begin{align}
\mathsf H(g)=-g\log g-(1-g)\log(1-g).
\end{align}
A state is Gaussian when it is a product of such single-mode states in some basis of modes, or equivalently the exponential of an operator quadratic in the fermions. The Fermi sea and the vertex states are the limits in which every $g$ is $0$ or $1$.

The states $\ket\Omega$ and $\ket{(q,0)}$ differ in the $q$ modes $0<r<q$, which are empty in the first and occupied in the second. All other modes are in the same definite state in both. For $q=1$ the two states differ in the single mode $r=\tfrac12$, and their mixture puts this mode in the state $\rho[1-y]$. The mixture is a product of single-mode states, so it is Gaussian. For $q\ge2$ the mixture puts the $q$ modes in the state $y\ket{0\cdots0}\bra{0\cdots0}+(1-y)\ket{1\cdots1}\bra{1\cdots1}$. Their occupations are perfectly correlated, which violates Wick's theorem, and the mixture is not Gaussian although each component is. By Eq.~\eqref{eq:d-charge}, the numerical pairs with $\Delta_{L'}=1$ and $5/2$ share their replica sums with the vacuum--$V_{1,1}$ and vacuum--$V_{2,1}$ pairs, which add two and three fermions, respectively; their transition operators need not coincide. Gaussianity here refers to the fermion. In the currents each vertex state is Gaussian, by Eq.~\eqref{eq:K-vertex}, but the mixture is not.

From here on we consider $q=1$, the vacuum and the state
\begin{equation}
 \ket1\equiv V_{1,0}(z=0)\ket\Omega=c^\dagger_{1/2}\ket\Omega .
\end{equation}
The wave function of the added fermion is $\zeta(\theta)\equiv\zeta_{1/2}(\theta)=e^{i\theta/2}/\sqrt{2\pi}$. It has constant modulus, so the fermion is spread uniformly over the circle.

\paragraph{Gaussian states and their relative entropy:}
A Gaussian state is determined by its two-point function~\cite{Peschel2003,Casini_2009,numPeschelEisler}. Let $\psi(u)$ be the fermion on a region $R$, the whole circle or an interval, and let
\begin{equation}
 G(u,v)=\langle\psi^\dagger(v)\psi(u)\rangle_\rho,\qquad u,v\in R,
 \label{eq:ff-kernel-def}
\end{equation}
be its kernel, regarded as a Hermitian operator on one-particle wave functions on $R$. If $\phi_l$ are the modes in which the state is a product, and $g_l$ their occupation probabilities, then
\begin{equation}
 \rho_G=\bigotimes_l\rho[g_l]_l,\qquad G=\sum_lg_l\ket{\phi_l}\bra{\phi_l}.
 \label{eq:ff-product-modes}
\end{equation}
The eigenvalues of the kernel are the occupation probabilities, and they lie in $[0,1]$. Below, the spectrum always means the spectrum of a kernel, and $\tr$ denotes the trace over one-particle wave functions, $\tr\vartheta(G)=\sum_l\vartheta(g_l)$. By Eq.~\eqref{eq:thermal-mode}, the modular Hamiltonian $K_G=-\log\rho_G$ is quadratic in the fermion, and the entropy is a sum over modes,
\begin{align}
 K_G&=\int_{u,v}\psi^\dagger(u)\,h(u,v)\,\psi(v)-\tr\log(1-G),
 \qquad
 h=\log\frac{1-G}{G}=\mathsf H'(G),\nonumber\\
 S_{\rm vN}(\rho_G)&=\tr\mathsf H(G).
 \label{eq:ff-modular-quadratic}
\end{align}
The eigenvalues $\epsilon_l=\log[(1-g_l)/g_l]$ of $h$ are the one-particle modular energies.

The relative entropy $S(\rho\|\sigma)$ of two Gaussian states is the expectation value of $K_\sigma$ in $\rho$ minus the entropy of $\rho$. With $-\log(1-g)=\mathsf H(g)-g\,\mathsf H'(g)$ this is
\begin{equation}
 S(\rho\|\sigma)
 =\tr\!\left[\mathsf H(G_\sigma)-\mathsf H(G_\rho)+(G_\rho-G_\sigma)\,\mathsf H'(G_\sigma)\right].
 \label{eq:ff-gaussian-relative}
\end{equation}
It depends on the two states only through their kernels. When the kernels commute they have common modes, and Eq.~\eqref{eq:ff-gaussian-relative} is a sum over modes of classical relative entropies,
\begin{equation}
 S(\rho\|\sigma)=\sum_l\Big[a_l\log\frac{a_l}{b_l}+(1-a_l)\log\frac{1-a_l}{1-b_l}\Big],
 \label{eq:ff-commuting-modes}
\end{equation}
where $a_l$ and $b_l$ are the occupation probabilities of the mode $l$ in $\rho$ and in $\sigma$. This is the classical case of Section~\ref{sec:setup}. Each mode is an independent coin, and the two states assign it different biases.

On the whole circle the vacuum and the mixture are of this kind. Their occupations are $1$ for $r<0$ and $0$ for $r>\tfrac12$, and the mode $r=\tfrac12$ has occupation $0$ in the vacuum and $1-y$ in the mixture, so that
\begin{equation}
 G_y=G_0+(1-y)\,P,\qquad G_0=\sum_{r<0}\ket{\zeta_r}\bra{\zeta_r},\qquad P=\ket\zeta\bra\zeta ,
 \label{eq:slater-kernels}
\end{equation}
and Eq.~\eqref{eq:ff-commuting-modes} gives $-\log y$. The restriction to the interval $A=(-\pi x,\pi x)$ is immediate in this language. The correlators of fermions in $A$ are those of the global state, so the reduced state of a Gaussian state is Gaussian, with the kernel restricted to $A$,
\begin{equation}
 G_{y,A}=G_{{\rm vac},A}+(1-y)|\zeta_A\rangle\langle\zeta_A|,
 \qquad \|\zeta_A\|^2=\int_A du\,|\zeta(u)|^2=x.
 \label{eq:rank-one}
\end{equation}
Here $\zeta_A$ is the restriction of the added mode, and its norm is the probability of finding the added fermion in $A$. The two kernels still differ by a rank-one operator, but on the interval they no longer commute.

\paragraph{The vacuum kernel and the added mode:}
The vacuum modular flow of an interval is geometric~\cite{Casini_2011}, and this diagonalizes $G_{{\rm vac},A}$ explicitly~\cite{Casini_2009}. Its eigenfunctions $\phi_\omega$ are labeled by a real number $\omega$, the modular frequency, and (Appendix~\ref{app:exact-resolvent})
\begin{equation}
 G_{{\rm vac},A}\,\phi_\omega=g(\omega)\,\phi_\omega,\qquad
 g(\omega)=\frac{1}{1+e^{2\pi\omega}},\qquad \omega\in\mathbb R .
 \label{eq:ff-vac-spectrum}
\end{equation}
The mode $\omega$ has the one-particle modular energy $2\pi\omega$. This is an eigenvalue of $h$ in Eq.~\eqref{eq:ff-modular-quadratic}, not of the vacuum modular Hamiltonian itself, whose eigenvalues on the Fock space are sums of $2\pi\omega$ over the occupied modes. Modes with $\omega\to-\infty$ are filled, and modes with $\omega\to+\infty$ are empty. The spectrum of $G_{{\rm vac},A}$ is the whole interval $[0,1]$ for every interval size, and $x$ enters only through the eigenfunctions.

The added mode $\zeta_A$ is not one of these eigenfunctions. It is spread over all of them, with the weight
\begin{align}
 \varrho(\omega)=|\langle\phi_\omega|\zeta_A\rangle|^2
 &=\frac{\sin\pi x}{2}\,\frac{e^{2\pi x\omega}}{\cosh^2\pi\omega}
 =2\sin(\pi x)\,e^{2\pi x\omega}\,g(\omega)\big(1-g(\omega)\big),\nonumber\\
 \int_{-\infty}^{\infty}d\omega\,\varrho(\omega)&=x .
 \label{eq:ff-spectral-measure-main}
\end{align}
This is the probability density for finding the added fermion in $A$ with modular frequency $\omega$, and it carries all the dependence on $x$. At large $\omega$ it decays as $e^{-2\pi\epsilon\omega}$, with $\epsilon=1-x$, while the vacuum occupation $g(\omega)$ decays as $e^{-2\pi\omega}$. Because $\varrho$ is not concentrated at a single $\omega$, the two kernels in Eq.~\eqref{eq:rank-one} do not commute, and their relative entropy is not of the form Eq.~\eqref{eq:ff-commuting-modes}.

The evaluation below uses two more variables, $z$ and $t$, which label points away from the spectrum. The four variables are easy to confuse, and Table~\ref{tab:ff-variables} lists them.

\begin{table}[tb]\centering
\renewcommand{\arraystretch}{1.3}
\begin{tabular}{@{}c>{\raggedright\arraybackslash}p{0.56\textwidth}l@{}}
\toprule
Variable & Meaning & Range\\
\midrule
$g$ & eigenvalue of a kernel $G$, an occupation probability & $[0,1]$\\
$\omega$ & vacuum modular frequency: eigenvalue of the one-particle generator $\hat\omega=-i\partial_s$ of the vacuum modular flow, which labels the eigenvalues $g(\omega)$ of $G_{{\rm vac},A}$, Eq.~\eqref{eq:ff-vac-spectrum}; $2\pi\omega$ is the one-particle modular energy & $\mathbb R$\\
$z$ & real point outside the spectrum of $G$, where the resolvent $(G-z)^{-1}$ exists & $(-\infty,0)\cup(1,\infty)$\\
$t$ & coordinate on the two half-lines of $z$, Eq.~\eqref{eq:ff-t-variable} & $\mathbb R$\\
\bottomrule
\end{tabular}
\caption{The variables of the free-fermion calculation. The first two describe the spectrum of the kernels. The last two describe its complement, over which the relative entropy is integrated.}
\label{tab:ff-variables}
\end{table}

\paragraph{The resolvent representation:}
Equation~\eqref{eq:ff-gaussian-relative} contains the functions $\mathsf H$ and $\mathsf H'$ of two kernels that do not commute. We trade them for resolvents $(G-z)^{-1}$, which change in a simple way under a rank-one perturbation. The resolvent exists when $z$ is outside the spectrum. For a fermion kernel this includes every real $z$ outside $[0,1]$, that is, the two half-lines $z<0$ and $z>1$. They enter through the identity
\begin{equation}
 \mathsf H''(g)=-\frac1g-\frac1{1-g}=\int_{\mathbb R\setminus[0,1]}dz\;\partial_g^2\log|z-g| ,\qquad 0<g<1,
 \label{eq:ff-H-superposition}
\end{equation}
in which the half-line $z<0$ gives the term singular at $g=0$, and the half-line $z>1$ the term singular at $g=1$. Equation~\eqref{eq:ff-gaussian-relative} is linear in $\mathsf H$, and it vanishes when $\mathsf H$ is replaced by a linear function of $g$. It therefore depends on $\mathsf H$ only through $\mathsf H''$. We may replace $\mathsf H(g)$ by $\log|z-g|$, and hence $\mathsf H'(g)$ by $-(z-g)^{-1}$, and integrate over $z$. With $\tr\log|z-G|=\log|\det(z-G)|$ this gives
\begin{equation}
 S(\rho\|\sigma)
 =\int_{\mathbb R\setminus[0,1]}dz\,
 \Big\{\log\Big|\det\big[(z-G_\sigma)(z-G_\rho)^{-1}\big]\Big|
 -\tr\big[(G_\rho-G_\sigma)\,(z-G_\sigma)^{-1}\big]\Big\}.
 \label{eq:ff-det-form}
\end{equation}
For $z$ outside the spectrum all the operators here are bounded, which $\log G$ and $\log(1-G)$ are not, and the integrand decays as $1/z^2$.

Before we use this formula, it is instructive to apply it to a single mode with occupation $a$ in $\rho$ and $b$ in $\sigma$. The determinant is $(z-b)/(z-a)$, and Eq.~\eqref{eq:ff-det-form} becomes
\begin{equation}
 a\log\frac ab+(1-a)\log\frac{1-a}{1-b}
 =\int_{\mathbb R\setminus[0,1]}dz\;f\Big(\frac{z-a}{z-b}\Big),\qquad f(v)=v-1-\log v ,
 \label{eq:ff-commuting}
\end{equation}
with the function $f$ of the classical guide, Eq.~\eqref{eq:classical-tail}. The two formulas write the same classical relative entropy in different ways. Equation~\eqref{eq:classical-tail} is an average over the outcomes of the source, of $f$ of the ratio of $\sigma$ to $\rho$. Equation~\eqref{eq:ff-commuting} is an integral over points $z$ that are not outcomes, with no probability weight, of $f$ of the inverse ratio. The inverse argument of $f$ in the result below is thus a property of the resolvent representation. It is not an effect of noncommutativity.

\paragraph{Rank-one evaluation:}
We now take $\rho=\rho_{{\rm vac},A}$ and $\sigma=\rho_{y,A}$ in Eq.~\eqref{eq:ff-det-form}. Both terms are fixed by a single function of $z$, built from the matrix element of the vacuum resolvent in the added mode,
\begin{equation}
 v_y(z)=y+(1-y)\,v_0(z),
 \qquad v_0(z)=1+\langle\zeta_A|(G_{{\rm vac},A}-z)^{-1}|\zeta_A\rangle .
 \label{eq:ff-v-def}
\end{equation}
The subscript of $v_0$ is the value $y=0$, at which the mixture is the pure state $\ket1$. It does not refer to the vacuum. The operator inside the determinant is the identity plus a rank-one operator,
\begin{equation}
 (z-G_{y,A})(z-G_{{\rm vac},A})^{-1}
 =1+(1-y)\,|\zeta_A\rangle\langle\zeta_A|\,(G_{{\rm vac},A}-z)^{-1},
\end{equation}
so its determinant is one plus the trace of the rank-one term, which is $v_y(z)$. This function is called the perturbation determinant of the two kernels. For the second term, the Sherman--Morrison formula gives the resolvent of $G_{y,A}$ in the added mode,
\begin{equation}
 \langle\zeta_A|(G_{y,A}-z)^{-1}|\zeta_A\rangle=\frac{v_0(z)-1}{v_y(z)} ,
 \label{eq:ff-sherman-morrison}
\end{equation}
and since $G_\rho-G_\sigma=-(1-y)|\zeta_A\rangle\langle\zeta_A|$, the second term equals $1/v_y-1$. Adding the two terms, we obtain
\begin{equation}
 S_A(\rho_{\rm vac}\|\rho_y)
 =\int_{\mathbb R\setminus[0,1]}dz\,
 \left[\log v_y(z)+\frac1{v_y(z)}-1\right]
 =\int_{\mathbb R\setminus[0,1]}dz\;f\Big(\frac{1}{v_y(z)}\Big).
 \label{eq:ff-z-integral}
\end{equation}
This holds for any rank-one change of a Gaussian kernel. The integrand is nonnegative, and it vanishes quadratically where $v_y=1$.

The interval enters only through $v_0$. In the eigenbasis of the vacuum kernel the matrix element is an integral over the spectrum, weighted by $\varrho$, and it can be done in closed form (Appendix~\ref{app:exact-resolvent}),
\begin{equation}
 v_0(z)=1+\int_{-\infty}^{\infty}d\omega\,\frac{\varrho(\omega)}{g(\omega)-z}
 =\left(\frac{z-1}{z}\right)^x,
 \qquad z\notin[0,1].
 \label{eq:ff-resolvent-main}
\end{equation}
On both half-lines the ratio $(z-1)/z$ is positive, so $v_0$ and $v_y$ are real and positive. There are two checks. At large $|z|$ the formula gives $v_0-1\simeq-x/z$, which is the normalization of $\varrho$. At $x=1$ the vacuum kernel annihilates the added mode, and indeed $v_0-1=-1/z$.

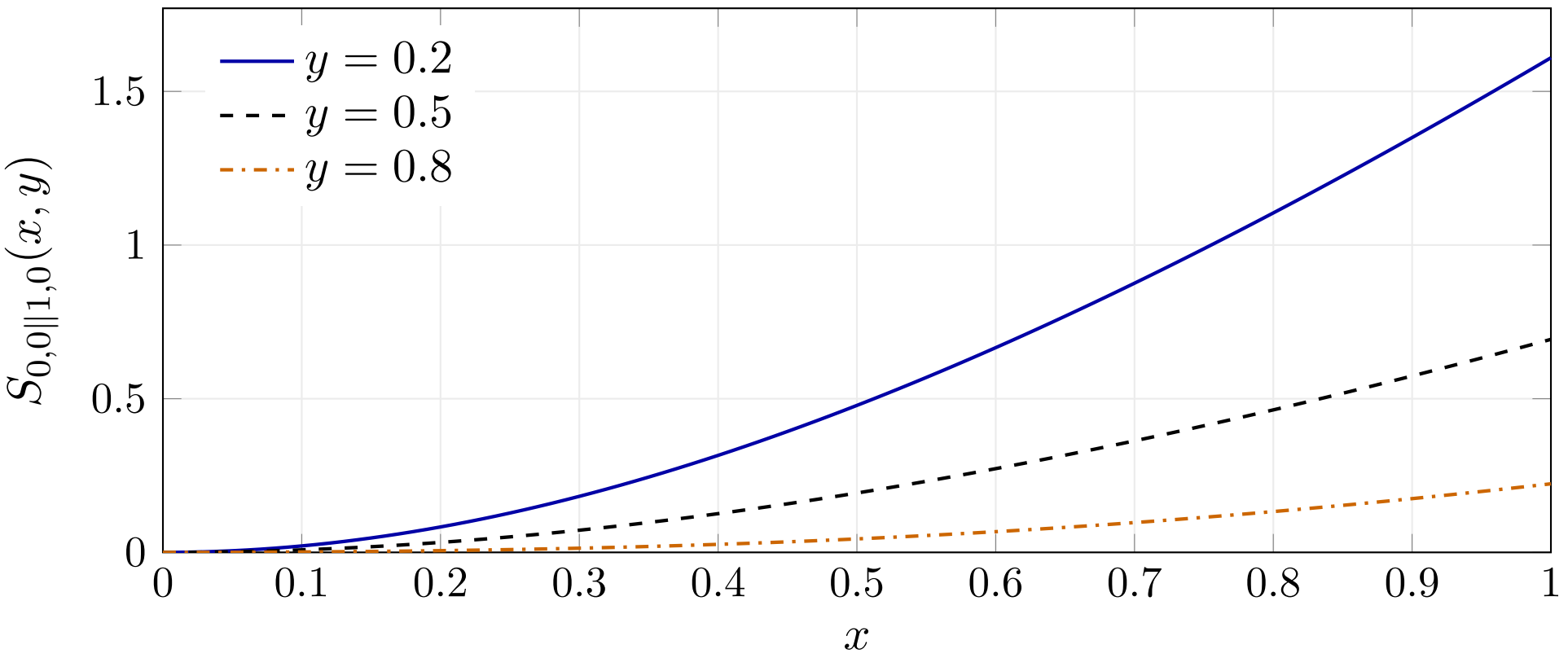
\begin{figure}[tb]\centering
\begin{tikzpicture}
\begin{axis}[width=.85\linewidth,height=6cm,xlabel={$x$},ylabel={$S_{0,0\|1,0}(x,y)$},
 xmin=0,xmax=1,ymin=0,grid=major,grid style={gray!15},
 legend style={at={(.03,.97)},anchor=north west,draw=none},
 tick label style={font=\small},legend cell align=left]
\addplot[thick,blue!65!black,solid] coordinates {(0.00000,0.0000000000) (0.01000,0.0002105421) (0.02000,0.0008420555) (0.03000,0.0018942013) (0.04000,0.0033664149) (0.05000,0.0052579072) (0.06000,0.0075676654) (0.07000,0.0102944549) (0.08000,0.0134368212) (0.09000,0.0169930929) (0.10000,0.0209613855) (0.11000,0.0253396057) (0.12000,0.0301254566) (0.13000,0.0353164441) (0.14000,0.0409098837) (0.15000,0.0469029086) (0.16000,0.0532924777) (0.17000,0.0600753854) (0.18000,0.0672482709) (0.19000,0.0748076285) (0.20000,0.0827498184) (0.21000,0.0910710770) (0.22000,0.0997675280) (0.23000,0.1088351933) (0.24000,0.1182700036) (0.25000,0.1280678094) (0.26000,0.1382243908) (0.27000,0.1487354683) (0.28000,0.1595967121) (0.29000,0.1708037513) (0.30000,0.1823521833) (0.31000,0.1942375822) (0.32000,0.2064555062) (0.33000,0.2190015061) (0.34000,0.2318711314) (0.35000,0.2450599375) (0.36000,0.2585634917) (0.37000,0.2723773786) (0.38000,0.2864972054) (0.39000,0.3009186068) (0.40000,0.3156372490) (0.41000,0.3306488339) (0.42000,0.3459491026) (0.43000,0.3615338385) (0.44000,0.3773988702) (0.45000,0.3935400740) (0.46000,0.4099533760) (0.47000,0.4266347543) (0.48000,0.4435802402) (0.49000,0.4607859203) (0.50000,0.4782479371) (0.51000,0.4959624902) (0.52000,0.5139258371) (0.53000,0.5321342938) (0.54000,0.5505842352) (0.55000,0.5692720956) (0.56000,0.5881943684) (0.57000,0.6073476066) (0.58000,0.6267284225) (0.59000,0.6463334876) (0.60000,0.6661595322) (0.61000,0.6862033452) (0.62000,0.7064617735) (0.63000,0.7269317216) (0.64000,0.7476101509) (0.65000,0.7684940795) (0.66000,0.7895805810) (0.67000,0.8108667841) (0.68000,0.8323498719) (0.69000,0.8540270807) (0.70000,0.8758957001) (0.71000,0.8979530711) (0.72000,0.9201965861) (0.73000,0.9426236878) (0.74000,0.9652318681) (0.75000,0.9880186677) (0.76000,1.0109816747) (0.77000,1.0341185241) (0.78000,1.0574268970) (0.79000,1.0809045194) (0.80000,1.1045491615) (0.81000,1.1283586369) (0.82000,1.1523308016) (0.83000,1.1764635531) (0.84000,1.2007548300) (0.85000,1.2252026106) (0.86000,1.2498049122) (0.87000,1.2745597907) (0.88000,1.2994653392) (0.89000,1.3245196877) (0.90000,1.3497210019) (0.91000,1.3750674828) (0.92000,1.4005573658) (0.93000,1.4261889198) (0.94000,1.4519604467) (0.95000,1.4778702806) (0.96000,1.5039167870) (0.97000,1.5300983622) (0.98000,1.5564134328) (0.99000,1.5828604546) (1.00000,1.6094379124)};
\addlegendentry{$y=0.2$}
\addplot[thick,black,dashed] coordinates {(0.00000,0.0000000000) (0.01000,0.0000822440) (0.02000,0.0003289436) (0.03000,0.0007400015) (0.04000,0.0013152566) (0.05000,0.0020544843) (0.06000,0.0029573980) (0.07000,0.0040236505) (0.08000,0.0052528359) (0.09000,0.0066444918) (0.10000,0.0081981010) (0.11000,0.0099130943) (0.12000,0.0117888531) (0.13000,0.0138247117) (0.14000,0.0160199600) (0.15000,0.0183738466) (0.16000,0.0208855810) (0.17000,0.0235543368) (0.18000,0.0263792540) (0.19000,0.0293594417) (0.20000,0.0324939807) (0.21000,0.0357819261) (0.22000,0.0392223095) (0.23000,0.0428141412) (0.24000,0.0465564128) (0.25000,0.0504480989) (0.26000,0.0544881592) (0.27000,0.0586755407) (0.28000,0.0630091791) (0.29000,0.0674880004) (0.30000,0.0721109231) (0.31000,0.0768768591) (0.32000,0.0817847153) (0.33000,0.0868333950) (0.34000,0.0920217992) (0.35000,0.0973488271) (0.36000,0.1028133782) (0.37000,0.1084143525) (0.38000,0.1141506514) (0.39000,0.1200211792) (0.40000,0.1260248431) (0.41000,0.1321605546) (0.42000,0.1384272294) (0.43000,0.1448237888) (0.44000,0.1513491598) (0.45000,0.1580022755) (0.46000,0.1647820758) (0.47000,0.1716875079) (0.48000,0.1787175264) (0.49000,0.1858710938) (0.50000,0.1931471806) (0.51000,0.2005447659) (0.52000,0.2080628375) (0.53000,0.2157003919) (0.54000,0.2234564349) (0.55000,0.2313299813) (0.56000,0.2393200554) (0.57000,0.2474256910) (0.58000,0.2556459314) (0.59000,0.2639798297) (0.60000,0.2724264484) (0.61000,0.2809848603) (0.62000,0.2896541475) (0.63000,0.2984334022) (0.64000,0.3073217265) (0.65000,0.3163182321) (0.66000,0.3254220407) (0.67000,0.3346322838) (0.68000,0.3439481026) (0.69000,0.3533686480) (0.70000,0.3628930808) (0.71000,0.3725205712) (0.72000,0.3822502992) (0.73000,0.3920814541) (0.74000,0.4020132348) (0.75000,0.4120448495) (0.76000,0.4221755158) (0.77000,0.4324044604) (0.78000,0.4427309193) (0.79000,0.4531541374) (0.80000,0.4636733686) (0.81000,0.4742878757) (0.82000,0.4849969303) (0.83000,0.4957998128) (0.84000,0.5066958119) (0.85000,0.5176842250) (0.86000,0.5287643580) (0.87000,0.5399355248) (0.88000,0.5511970479) (0.89000,0.5625482574) (0.90000,0.5739884920) (0.91000,0.5855170977) (0.92000,0.5971334289) (0.93000,0.6088368472) (0.94000,0.6206267220) (0.95000,0.6325024304) (0.96000,0.6444633566) (0.97000,0.6565088923) (0.98000,0.6686384364) (0.99000,0.6808513948) (1.00000,0.6931471806)};
\addlegendentry{$y=0.5$}
\addplot[thick,orange!80!black,dashdotted] coordinates {(0.00000,0.0000000000) (0.01000,0.0000131620) (0.02000,0.0000526783) (0.03000,0.0001186398) (0.04000,0.0002111972) (0.05000,0.0003305609) (0.06000,0.0004769995) (0.07000,0.0006508387) (0.08000,0.0008524597) (0.09000,0.0010822973) (0.10000,0.0013408378) (0.11000,0.0016286165) (0.12000,0.0019462150) (0.13000,0.0022942582) (0.14000,0.0026734114) (0.15000,0.0030843765) (0.16000,0.0035278890) (0.17000,0.0040047144) (0.18000,0.0045156444) (0.19000,0.0050614934) (0.20000,0.0056430949) (0.21000,0.0062612981) (0.22000,0.0069169643) (0.23000,0.0076109635) (0.24000,0.0083441715) (0.25000,0.0091174664) (0.26000,0.0099317262) (0.27000,0.0107878258) (0.28000,0.0116866346) (0.29000,0.0126290141) (0.30000,0.0136158159) (0.31000,0.0146478793) (0.32000,0.0157260304) (0.33000,0.0168510796) (0.34000,0.0180238206) (0.35000,0.0192450294) (0.36000,0.0205154627) (0.37000,0.0218358572) (0.38000,0.0232069292) (0.39000,0.0246293730) (0.40000,0.0261038614) (0.41000,0.0276310447) (0.42000,0.0292115503) (0.43000,0.0308459830) (0.44000,0.0325349243) (0.45000,0.0342789328) (0.46000,0.0360785439) (0.47000,0.0379342702) (0.48000,0.0398466014) (0.49000,0.0418160047) (0.50000,0.0438429248) (0.51000,0.0459277845) (0.52000,0.0480709848) (0.53000,0.0502729055) (0.54000,0.0525339053) (0.55000,0.0548543225) (0.56000,0.0572344752) (0.57000,0.0596746619) (0.58000,0.0621751619) (0.59000,0.0647362359) (0.60000,0.0673581261) (0.61000,0.0700410572) (0.62000,0.0727852367) (0.63000,0.0755908551) (0.64000,0.0784580869) (0.65000,0.0813870907) (0.66000,0.0843780097) (0.67000,0.0874309726) (0.68000,0.0905460934) (0.69000,0.0937234725) (0.70000,0.0969631970) (0.71000,0.1002653407) (0.72000,0.1036299652) (0.73000,0.1070571200) (0.74000,0.1105468429) (0.75000,0.1140991607) (0.76000,0.1177140892) (0.77000,0.1213916340) (0.78000,0.1251317905) (0.79000,0.1289345447) (0.80000,0.1327998734) (0.81000,0.1367277443) (0.82000,0.1407181167) (0.83000,0.1447709419) (0.84000,0.1488861631) (0.85000,0.1530637160) (0.86000,0.1573035294) (0.87000,0.1616055249) (0.88000,0.1659696175) (0.89000,0.1703957161) (0.90000,0.1748837232) (0.91000,0.1794335359) (0.92000,0.1840450456) (0.93000,0.1887181385) (0.94000,0.1934526955) (0.95000,0.1982485930) (0.96000,0.2031057028) (0.97000,0.2080238923) (0.98000,0.2130030246) (0.99000,0.2180429591) (1.00000,0.2231435513)};
\addlegendentry{$y=0.8$}
\end{axis}\end{tikzpicture}
\caption{The exact CFT result at $\Delta_{L'}=1/2$ from Eq.~\eqref{eq:exact-integral}. Each curve vanishes at $x=0$ and approaches $-\log y$ at $x=1$.}
\label{fig:exact-curves}
\end{figure}

\paragraph{The exact result:}
A single real variable $t$ covers the two half-lines,
\begin{equation}
 \frac{z-1}{z}=e^t,\qquad dz=\frac{dt}{4\sinh^2(t/2)},
 \label{eq:ff-t-variable}
\end{equation}
with $t>0$ on $z<0$ and $t<0$ on $z>1$. In this variable
\begin{equation}
 v_0=e^{xt},\qquad v_y=y+(1-y)\,e^{xt},
 \label{eq:ff-vy-t}
\end{equation}
and Eq.~\eqref{eq:ff-z-integral} becomes the free-fermion relative entropy, which in the notation of Eq.~\eqref{eq:charge-reduction} is $S_{0,0\|\delta,\bar\delta}$ at $(\delta,\bar\delta)=(1,0)$,
\begin{equation}
 S_{0,0\|1,0}(x,y)=\int_{-\infty}^{\infty}
 \frac{dt}{4\sinh^2(t/2)}
 \left[\log\bigl(y+(1-y)e^{xt}\bigr)
 +\frac{1}{y+(1-y)e^{xt}}-1\right].
 \label{eq:exact-integral}
\end{equation}
This integral holds for $0<x\le1$ and $0<y\le1$, and by the argument above it is the complete CFT result for every vertex pair with $\Delta_{L'}=1/2$. No replica trick is needed in the fermionic theory. The bracket vanishes quadratically at $t=0$, so the integral converges. Figure~\ref{fig:exact-curves} plots the result as a function of the interval size.

The two limits of Eq.~\eqref{eq:exact-integral} agree with the previous sections. At $x=1$ it gives $-\log y$, the classical value of Section~\ref{sec:large}. At fixed $x<1$, the limit $y\to0$ gives the pure-component answer $1-\pi x\cot(\pi x)$, which is the factor multiplying $\gamma^2+\bar\gamma^2$ in Eq.~\eqref{eq:K-vertex-linear}.

The variable $t$ is not a modular energy, because $z$ is never an eigenvalue. The two are related by continuation. On the spectrum $t=2\pi\omega\pm i\pi$, and the weight $1/4\sinh^2(t/2)$ continues to $-g(1-g)$ (Appendix~\ref{app:exact-resolvent}). Large positive $t$ thus corresponds to large modular frequency.

\paragraph{Entropy and modular energy:}
Relative entropy is the sum of a modular-energy difference and an entropy difference. We define
\begin{equation}
 \Delta\langle K_y\rangle=\tr\big[(\rho_{{\rm vac},A}-\rho_{y,A})K_{y,A}\big],
 \qquad
 E(x,y)=S_{\rm vN}(\rho_{y,A})-S_{\rm vN}(\rho_{{\rm vac},A}),
\end{equation}
where the trace is over the Fock space and $K_{y,A}=-\log\rho_{y,A}$. Then
\begin{equation}
 S_A(\rho_{\rm vac}\|\rho_y)
 =\Delta\langle K_y\rangle+E(x,y),\qquad
 \Delta\langle K_y\rangle=(1-y)\,\partial_y E(x,y).
 \label{eq:ff-entropy-split}
\end{equation}
These are the two terms of Eq.~\eqref{eq:ff-z-integral}: the term $1/v_y-1$ integrates to $\Delta\langle K_y\rangle$, and the term $\log v_y$ to the excess entropy $E$ (Appendix~\ref{app:exact-contour}). The excess entropy has the explicit form Eq.~\eqref{eq:ff-mixture-excess-entropy}, which is invariant under $y\leftrightarrow1-y$. Consequently $\Delta\langle K_{1/2}\rangle=0$, and at equal mixing the relative entropy equals the excess entropy for \emph{every} interval size,
\begin{align}
 S_{0,0\|1,0}(x,1/2)
 &=\int_0^\infty ds\,\frac{\log\cosh(xs)}{\sinh^2s}\nonumber\\
 &=\log2-x\int_0^\infty ds\,
 \frac{\sinh((1-x)s)}{\sinh s\cosh(xs)}.
 \label{eq:exact-half}
\end{align}
In particular, $S_{0,0\|1,0}(1/2,1/2)=\log2-1/2$.

\subsection{Asymptotic coefficients and competing OPE sectors}\label{subsec:asymptcoeff}
We now expand the exact integral Eq.~\eqref{eq:exact-integral} at both ends of the range of interval sizes and compare with the OPE results of Sections~\ref{sec:short} and \ref{sec:large}. The comparison checks the OPE coefficients, in particular the kernel $m_\Delta(\lambda)$ of Eq.~\eqref{eq:m-kernel}, without the replica continuation. It also shows which OPE sectors compete at subleading order. We write $t_y=1-y$ and $\lambda=(1-y)/y$, as in Section~\ref{sec:large}.

\paragraph{Small intervals:} Expanding the integral at small $x$ gives (Appendix~\ref{app:exact-asymptotics})
\begin{equation}
 S_{0,0\|1,0}(x,y)=\frac{t_y^2}{3}(\pi x)^2
 +t_y^2\left(\frac7{45}-\frac{8t_y}{15}
 +\frac{2t_y^2}{5}\right)(\pi x)^4
 +O(x^6).
 \label{eq:exact-small}
\end{equation}
At equal mixing,
\begin{equation}
 S_{0,0\|1,0}(x,1/2)=\frac{(\pi x)^2}{12}
 -\frac{(\pi x)^4}{360}+\frac{(\pi x)^6}{1890}+O(x^8).
 \label{eq:exact-small-half}
\end{equation}
The leading term is the small-interval formula Eq.~\eqref{eq:short-binary}. The fields that distinguish the two states are the currents $J$ and $\bar J$, of dimension one, whose same-state coefficients differ by $(\delta,\bar\delta)$. With $f_1=1/3$ and $\delta^2+\bar\delta^2=2\Delta_{L'}=1$ the coefficient is $t_y^2/3$. The coefficient of $(\pi x)^4$ is the sum of the four-current, stress-tensor and descendant contributions of Section~\ref{sec:short}, each of which the OPE fixes only within a truncation. It is not quadratic in $t_y$, and it changes sign at $y=(2\pm\sqrt2)/6$.

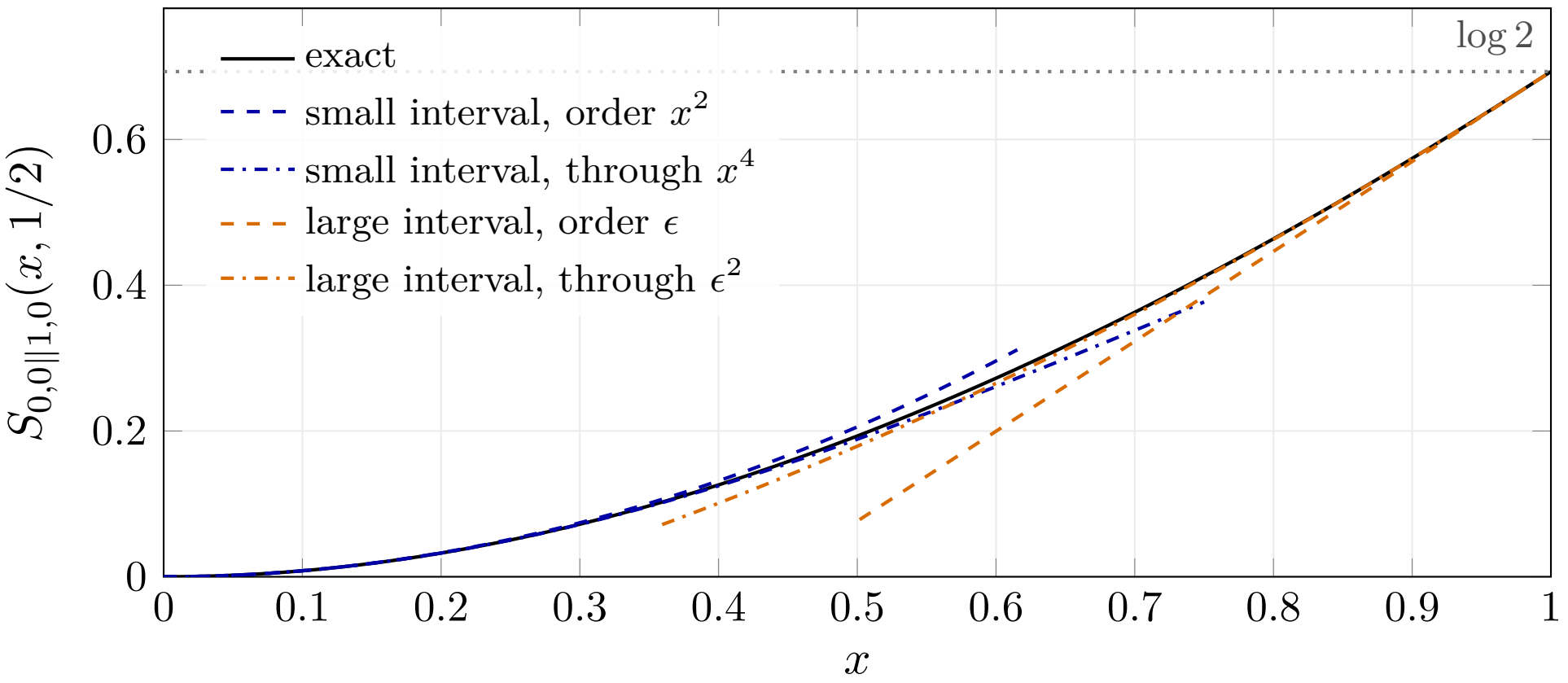
\begin{figure}[tb]\centering
\begin{tikzpicture}
\begin{axis}[width=.85\linewidth,height=6.2cm,xlabel={$x$},ylabel={$S_{0,0\|1,0}(x,1/2)$},
 xmin=0,xmax=1,ymin=0,ymax=0.78,grid=major,grid style={gray!15},
 legend style={at={(.03,.97)},anchor=north west,draw=none,fill=white,fill opacity=.85,text opacity=1,font=\footnotesize},
 tick label style={font=\small},legend cell align=left]
\addplot[thick,black,solid] coordinates {(0.000000e+00,0.000000e+00) (1.000000e-02,8.224400e-05) (2.000000e-02,3.289436e-04) (3.000000e-02,7.400015e-04) (4.000000e-02,1.315257e-03) (5.000000e-02,2.054484e-03) (6.000000e-02,2.957398e-03) (7.000000e-02,4.023650e-03) (8.000000e-02,5.252836e-03) (9.000000e-02,6.644492e-03) (1.000000e-01,8.198101e-03) (1.100000e-01,9.913094e-03) (1.200000e-01,1.178885e-02) (1.300000e-01,1.382471e-02) (1.400000e-01,1.601996e-02) (1.500000e-01,1.837385e-02) (1.600000e-01,2.088558e-02) (1.700000e-01,2.355434e-02) (1.800000e-01,2.637925e-02) (1.900000e-01,2.935944e-02) (2.000000e-01,3.249398e-02) (2.100000e-01,3.578193e-02) (2.200000e-01,3.922231e-02) (2.300000e-01,4.281414e-02) (2.400000e-01,4.655641e-02) (2.500000e-01,5.044810e-02) (2.600000e-01,5.448816e-02) (2.700000e-01,5.867554e-02) (2.800000e-01,6.300918e-02) (2.900000e-01,6.748800e-02) (3.000000e-01,7.211092e-02) (3.100000e-01,7.687686e-02) (3.200000e-01,8.178472e-02) (3.300000e-01,8.683340e-02) (3.400000e-01,9.202180e-02) (3.500000e-01,9.734883e-02) (3.600000e-01,1.028134e-01) (3.700000e-01,1.084144e-01) (3.800000e-01,1.141507e-01) (3.900000e-01,1.200212e-01) (4.000000e-01,1.260248e-01) (4.100000e-01,1.321606e-01) (4.200000e-01,1.384272e-01) (4.300000e-01,1.448238e-01) (4.400000e-01,1.513492e-01) (4.500000e-01,1.580023e-01) (4.600000e-01,1.647821e-01) (4.700000e-01,1.716875e-01) (4.800000e-01,1.787175e-01) (4.900000e-01,1.858711e-01) (5.000000e-01,1.931472e-01) (5.100000e-01,2.005448e-01) (5.200000e-01,2.080628e-01) (5.300000e-01,2.157004e-01) (5.400000e-01,2.234564e-01) (5.500000e-01,2.313300e-01) (5.600000e-01,2.393201e-01) (5.700000e-01,2.474257e-01) (5.800000e-01,2.556459e-01) (5.900000e-01,2.639798e-01) (6.000000e-01,2.724264e-01) (6.100000e-01,2.809849e-01) (6.200000e-01,2.896541e-01) (6.300000e-01,2.984334e-01) (6.400000e-01,3.073217e-01) (6.500000e-01,3.163182e-01) (6.600000e-01,3.254220e-01) (6.700000e-01,3.346323e-01) (6.800000e-01,3.439481e-01) (6.900000e-01,3.533686e-01) (7.000000e-01,3.628931e-01) (7.100000e-01,3.725206e-01) (7.200000e-01,3.822503e-01) (7.300000e-01,3.920815e-01) (7.400000e-01,4.020132e-01) (7.500000e-01,4.120448e-01) (7.600000e-01,4.221755e-01) (7.700000e-01,4.324045e-01) (7.800000e-01,4.427309e-01) (7.900000e-01,4.531541e-01) (8.000000e-01,4.636734e-01) (8.100000e-01,4.742879e-01) (8.200000e-01,4.849969e-01) (8.300000e-01,4.957998e-01) (8.400000e-01,5.066958e-01) (8.500000e-01,5.176842e-01) (8.600000e-01,5.287644e-01) (8.700000e-01,5.399355e-01) (8.800000e-01,5.511970e-01) (8.900000e-01,5.625483e-01) (9.000000e-01,5.739885e-01) (9.100000e-01,5.855171e-01) (9.200000e-01,5.971334e-01) (9.300000e-01,6.088368e-01) (9.400000e-01,6.206267e-01) (9.500000e-01,6.325024e-01) (9.600000e-01,6.444634e-01) (9.700000e-01,6.565089e-01) (9.800000e-01,6.686384e-01) (9.900000e-01,6.808514e-01) (1.000000e+00,6.931472e-01)};
\addlegendentry{exact}
\addplot[thick,blue!65!black,dashed] coordinates {(0.000000e+00,0.000000e+00) (1.923077e-02,3.041668e-04) (3.846154e-02,1.216667e-03) (5.769231e-02,2.737501e-03) (7.692308e-02,4.866669e-03) (9.615385e-02,7.604170e-03) (1.153846e-01,1.095000e-02) (1.346154e-01,1.490417e-02) (1.538462e-01,1.946668e-02) (1.730769e-01,2.463751e-02) (1.923077e-01,3.041668e-02) (2.115385e-01,3.680418e-02) (2.307692e-01,4.380002e-02) (2.500000e-01,5.140419e-02) (2.692308e-01,5.961669e-02) (2.884615e-01,6.843753e-02) (3.076923e-01,7.786670e-02) (3.269231e-01,8.790421e-02) (3.461538e-01,9.855004e-02) (3.653846e-01,1.098042e-01) (3.846154e-01,1.216667e-01) (4.038462e-01,1.341376e-01) (4.230769e-01,1.472167e-01) (4.423077e-01,1.609042e-01) (4.615385e-01,1.752001e-01) (4.807692e-01,1.901043e-01) (5.000000e-01,2.056168e-01) (5.192308e-01,2.217376e-01) (5.384615e-01,2.384668e-01) (5.576923e-01,2.558043e-01) (5.769231e-01,2.737501e-01) (5.961538e-01,2.923043e-01) (6.153846e-01,3.114668e-01)};
\addlegendentry{small interval, order $x^2$}
\addplot[thick,blue!65!black,dashdotted] coordinates {(0.000000e+00,0.000000e+00) (1.923077e-02,3.041298e-04) (3.846154e-02,1.216075e-03) (5.769231e-02,2.734504e-03) (7.692308e-02,4.857195e-03) (9.615385e-02,7.581041e-03) (1.153846e-01,1.090204e-02) (1.346154e-01,1.481532e-02) (1.538462e-01,1.931509e-02) (1.730769e-01,2.439471e-02) (1.923077e-01,3.004661e-02) (2.115385e-01,3.626236e-02) (2.307692e-01,4.303264e-02) (2.500000e-01,5.034723e-02) (2.692308e-01,5.819503e-02) (2.884615e-01,6.656405e-02) (3.076923e-01,7.544141e-02) (3.269231e-01,8.481335e-02) (3.461538e-01,9.466520e-02) (3.653846e-01,1.049814e-01) (3.846154e-01,1.157456e-01) (4.038462e-01,1.269404e-01) (4.230769e-01,1.385476e-01) (4.423077e-01,1.505482e-01) (4.615385e-01,1.629221e-01) (4.807692e-01,1.756484e-01) (5.000000e-01,1.887055e-01) (5.192308e-01,2.020706e-01) (5.384615e-01,2.157202e-01) (5.576923e-01,2.296299e-01) (5.769231e-01,2.437745e-01) (5.961538e-01,2.581276e-01) (6.153846e-01,2.726622e-01) (6.346154e-01,2.873503e-01) (6.538462e-01,3.021631e-01) (6.730769e-01,3.170707e-01) (6.923077e-01,3.320427e-01) (7.115385e-01,3.470473e-01) (7.307692e-01,3.620523e-01) (7.500000e-01,3.770242e-01)};
\addlegendentry{small interval, through $x^4$}
\addplot[thick,orange!85!black,dashed] coordinates {(5.016949e-01,7.838792e-02) (5.135593e-01,9.302505e-02) (5.254237e-01,1.076622e-01) (5.372881e-01,1.222993e-01) (5.491525e-01,1.369364e-01) (5.610169e-01,1.515735e-01) (5.728814e-01,1.662107e-01) (5.847458e-01,1.808478e-01) (5.966102e-01,1.954849e-01) (6.084746e-01,2.101220e-01) (6.203390e-01,2.247592e-01) (6.322034e-01,2.393963e-01) (6.440678e-01,2.540334e-01) (6.559322e-01,2.686706e-01) (6.677966e-01,2.833077e-01) (6.796610e-01,2.979448e-01) (6.915254e-01,3.125819e-01) (7.033898e-01,3.272191e-01) (7.152542e-01,3.418562e-01) (7.271186e-01,3.564933e-01) (7.389831e-01,3.711304e-01) (7.508475e-01,3.857676e-01) (7.627119e-01,4.004047e-01) (7.745763e-01,4.150418e-01) (7.864407e-01,4.296789e-01) (7.983051e-01,4.443161e-01) (8.101695e-01,4.589532e-01) (8.220339e-01,4.735903e-01) (8.338983e-01,4.882274e-01) (8.457627e-01,5.028646e-01) (8.576271e-01,5.175017e-01) (8.694915e-01,5.321388e-01) (8.813559e-01,5.467759e-01) (8.932203e-01,5.614131e-01) (9.050847e-01,5.760502e-01) (9.169492e-01,5.906873e-01) (9.288136e-01,6.053244e-01) (9.406780e-01,6.199616e-01) (9.525424e-01,6.345987e-01) (9.644068e-01,6.492358e-01) (9.762712e-01,6.638729e-01) (9.881356e-01,6.785101e-01) (1.000000e+00,6.931472e-01)};
\addlegendentry{large interval, order $\epsilon$}
\addplot[thick,orange!85!black,dashdotted] coordinates {(3.593220e-01,7.154073e-02) (3.711864e-01,7.998395e-02) (3.830508e-01,8.854295e-02) (3.949153e-01,9.721772e-02) (4.067797e-01,1.060083e-01) (4.186441e-01,1.149146e-01) (4.305085e-01,1.239367e-01) (4.423729e-01,1.330745e-01) (4.542373e-01,1.423282e-01) (4.661017e-01,1.516976e-01) (4.779661e-01,1.611828e-01) (4.898305e-01,1.707837e-01) (5.016949e-01,1.805005e-01) (5.135593e-01,1.903330e-01) (5.254237e-01,2.002813e-01) (5.372881e-01,2.103453e-01) (5.491525e-01,2.205252e-01) (5.610169e-01,2.308208e-01) (5.728814e-01,2.412321e-01) (5.847458e-01,2.517593e-01) (5.966102e-01,2.624022e-01) (6.084746e-01,2.731609e-01) (6.203390e-01,2.840354e-01) (6.322034e-01,2.950256e-01) (6.440678e-01,3.061317e-01) (6.559322e-01,3.173535e-01) (6.677966e-01,3.286910e-01) (6.796610e-01,3.401444e-01) (6.915254e-01,3.517135e-01) (7.033898e-01,3.633984e-01) (7.152542e-01,3.751991e-01) (7.271186e-01,3.871155e-01) (7.389831e-01,3.991477e-01) (7.508475e-01,4.112957e-01) (7.627119e-01,4.235595e-01) (7.745763e-01,4.359390e-01) (7.864407e-01,4.484343e-01) (7.983051e-01,4.610454e-01) (8.101695e-01,4.737722e-01) (8.220339e-01,4.866149e-01) (8.338983e-01,4.995733e-01) (8.457627e-01,5.126474e-01) (8.576271e-01,5.258374e-01) (8.694915e-01,5.391431e-01) (8.813559e-01,5.525646e-01) (8.932203e-01,5.661019e-01) (9.050847e-01,5.797549e-01) (9.169492e-01,5.935238e-01) (9.288136e-01,6.074084e-01) (9.406780e-01,6.214087e-01) (9.525424e-01,6.355249e-01) (9.644068e-01,6.497568e-01) (9.762712e-01,6.641045e-01) (9.881356e-01,6.785679e-01) (1.000000e+00,6.931472e-01)};
\addlegendentry{large interval, through $\epsilon^2$}
\addplot[gray,dotted,thick] coordinates {(0,0.693147) (1,0.693147)};
\node[font=\footnotesize,gray!60!black,anchor=south east] at (axis cs:1,0.693) {$\log 2$};
\end{axis}\end{tikzpicture}
\caption{Exact $S_{0,0\|1,0}(x,1/2)$ together with the expansions Eq.~\eqref{eq:exact-small-half} at small $x$ and Eq.~\eqref{eq:exact-large-half} at small $\epsilon=1-x$. The curve approaches $\log2$ at $x=1$.}
\label{fig:asymptotics}
\end{figure}

\paragraph{Large intervals:} Near $x=1$ the relative entropy approaches the classical value $-\log y$, and the deficit is controlled by the transition OPE of Section~\ref{sec:large}. With $\epsilon=1-x$, the exact integral gives (Appendix~\ref{app:exact-asymptotics})
\begin{align}
 -\log y-S_{0,0\|1,0}(1-\epsilon,y)
 &=c_0(y)\epsilon+c_1(y)\epsilon^2+O(\epsilon^3),\label{eq:exact-large}\\
 c_0(y)&=\frac{(1-y)^2}{2}
 \left[\pi^2+\log^2\frac{1-y}{y}\right]
 -(1-y)\log\frac{1-y}{y},\label{eq:exact-c0}\\
 c_1(y)&=-\frac{\lambda^2}{2}\int_0^\infty du\,
 \frac{u(2u+\lambda u-1)\log^2u}{(u-1)^2(1+\lambda u)^3},
 \qquad \lambda=\frac{1-y}{y}.\label{eq:exact-c1}
\end{align}
The leading coefficient is exactly $c_0(y)=2\pi\,m_{1/2}(\lambda)$. This is the deficit Eq.~\eqref{eq:large-binary} for a single transition field of dimension $\Delta_{L'}=1/2$ with unit OPE coefficient. The exact solution therefore confirms the kernel Eq.~\eqref{eq:m-kernel} at every $y$, independently of the replica continuation that produced it. The limit $y\to1$ of the kernel is treated in Appendix~\ref{app:kernel-asymptotics}. At equal mixing,
\begin{equation}
 S_{0,0\|1,0}(1-\epsilon,1/2)
 =\log2-\frac{\pi^2}{8}\epsilon
 +\frac{\pi^2}{24}\epsilon^2+O(\epsilon^3).
 \label{eq:exact-large-half}
\end{equation}
Figure~\ref{fig:asymptotics} compares both expansions with the exact curve.

\paragraph{Competing sectors:} The subleading coefficient $c_1$ exhibits the competition between sectors discussed in Section~\ref{sec:large}. The current three-point sector alone would give a deficit proportional to $1-4\epsilon/3$. At $\Delta_{L'}=1/2$, broken words with four junctions enter at the same order in $\epsilon$ and change this factor to $1-\epsilon/3$, which is the exact ratio $c_1/c_0=-1/3$ at equal mixing, Eq.~\eqref{eq:exact-large-half}.

\paragraph{Larger charge differences:} For $\Delta_{L'}>1/2$ the four-junction words are suppressed by a higher power of $\epsilon$, and the first correction to the leading deficit comes from the current sector alone. For a binary vertex pair this correction is complete,
\begin{align}
 \mathcal D_{\alpha\|\beta}(\epsilon,y)
 &= (2\pi\epsilon)^{2\Delta_{L'}}
m_{\Delta_{L'}}(\lambda)
\left[
1-\mathcal R_{\Delta_{L'}}(\lambda)\epsilon
\right]
+o(\epsilon^{2\Delta_{L'}+1}),
 \label{eq:boson-current}
\end{align}
where $\mathcal{R}_{\Delta_{L'}}(\lambda)$ is given in Eq.~(\ref{eq:corrected-current-ratio}).
The same pairwise sector occurs in a general coherent-state ensemble, but there additional label cycles must be checked, as in Section~\ref{sec:large}, before it can be taken as the complete ensemble correction. The derivation and the ensemble formulas are in Appendix~\ref{app:boson}, which starts from the exact exponential OPE of vertex operators (Appendix~\ref{app:boson-master}).

Both expansions above are taken at fixed $y$. The exact integral also controls the opposite order of limits, $y\to1$ at fixed $x$, where the OPE expansions do not apply uniformly. We turn to this next.

\subsection{Nonperturbative scaling at large interval sizes}
\label{subsec:nonuniform}

We now take $y\to1$ at fixed $x$, in which the mixture approaches the vacuum. When the Fisher metric $g_\sigma$ of Section~\ref{sec:fisher} is finite, the relative entropy is quadratic~\cite{Petz1996Monotone,Lashkari_VanRaamsdonk_2016},
\begin{align}\label{Fishinfolimit}
S(\sigma\|y\sigma+(1-y)\rho)=\frac{(1-y)^2}{2}\,g_\sigma(\rho-\sigma,\rho-\sigma)+o((1-y)^2).
\end{align}
When instead $\rho$ and $\sigma$ are orthogonal, it equals $-\log y\simeq1-y$, independently of $\rho$. In our problem $\sigma=\rho_{{\rm vac},A}$ and $\rho=\rho_{1,A}$, the reduced state of $\ket1$. The two have the same support for every $x<1$, and they are orthogonal at $x=1$. The exact result shows that the quadratic form holds only for $x<1/2$, and that for $x>1/2$ it is replaced by the power law $(1-y)^{1/x}$, which reaches the linear behavior at $x=1$. These are the three regimes of the classical guide of Section~\ref{sec:setup}.

Both regimes follow from two properties of the integrand of Eq.~\eqref{eq:exact-integral}, which is $f(1/v_y)$ with
\begin{equation}
 v_y(t)-1=(1-y)\,\big(e^{xt}-1\big).
 \label{eq:ff-mixture-ratio}
\end{equation}
The deviation of $v_y$ from one is linear in $1-y$ and grows as $e^{xt}$ at large $t$, and the weight $1/4\sinh^2(t/2)$ decays as $e^{-t}$.

\paragraph{The Fisher regime, $x<1/2$:}
At fixed $t$ the deviation is small as $y\to1$, and $f(1/v_y)\simeq(v_y-1)^2/2$. This gives
\begin{align}
 S_{0,0\|1,0}(x,y)&=\frac{(1-y)^2}{2}\int_{-\infty}^{\infty}\frac{dt\,(e^{xt}-1)^2}{4\sinh^2(t/2)}+o((1-y)^2)\nonumber\\
 &=\frac{(1-y)^2}{2}
 \left[\frac{2\pi x}{\sin(2\pi x)}-1\right]
 +o((1-y)^2).
 \label{eq:fisher-exact}
\end{align}
The integrand behaves as $e^{(2x-1)t}$ at large $t$, so the integral exists only for $x<1/2$. The bracket is the Fisher metric of Eq.~\eqref{eq:fisher-quadratic}, evaluated at the reduced vacuum along $\rho_{1,A}-\rho_{{\rm vac},A}$~\cite{Audenaert_2014}. It diverges as $x\to1/2^-$, so the quadratic behavior cannot persist beyond half the circle.

At half the circle, the leading behavior has a logarithmic enhancement,
\begin{equation}
 S_{0,0\|1,0}(1/2,y)=(1-y)^2\log\frac{1}{1-y}+O((1-y)^2).
 \label{eq:fisher-half-circle}
\end{equation}

\begin{figure}[tb]\centering
\begin{tikzpicture}
\begin{axis}[width=.85\linewidth,height=6.2cm,xmode=log,ymode=log,xlabel={$1-y$},ylabel={$S_{0,0\|1,0}(x,y)$},
 grid=major,grid style={gray!15},
 legend style={at={(.97,.05)},anchor=south east,draw=none,font=\footnotesize},
 tick label style={font=\small},legend cell align=left]
\addplot[thick,blue!65!black,solid] coordinates {(1.140625e-04,6.382628e-09) (1.711328e-04,1.436197e-08) (2.567579e-04,3.231109e-08) (3.852248e-04,7.267377e-08) (5.779693e-04,1.633968e-07) (8.671520e-04,3.671816e-07) (1.301025e-03,8.245077e-07) (1.951984e-03,1.849504e-06) (2.928645e-03,4.142736e-06) (4.393971e-03,9.261024e-06) (6.592462e-03,2.064766e-05) (9.890952e-03,4.587179e-05) (1.483982e-02,1.014434e-04) (2.226481e-02,2.230332e-04) (3.340485e-02,4.868458e-04) (5.011872e-02,1.053641e-03)};
\addlegendentry{$x=0.3$, slope $2$}
\addplot[thick,black,dashed] coordinates {(1.000000e-05,9.911361e-08) (1.500343e-05,1.768164e-07) (2.251028e-05,3.153789e-07) (3.377314e-05,5.623980e-07) (5.067128e-05,1.002609e-06) (7.602429e-05,1.786761e-06) (1.140625e-04,3.182811e-06) (1.711328e-04,5.666569e-06) (2.567579e-04,1.008183e-05) (3.852248e-04,1.792266e-05) (5.779693e-04,3.182953e-05) (8.671520e-04,5.645841e-05) (1.301025e-03,9.999722e-05) (1.951984e-03,1.767997e-04) (2.928645e-03,3.119369e-04) (4.393971e-03,5.490178e-04) (6.592462e-03,9.635508e-04) (9.890952e-03,1.685644e-03) (1.483982e-02,2.938401e-03) (2.226481e-02,5.102740e-03) (3.340485e-02,8.827122e-03) (5.011872e-02,1.521533e-02)};
\addlegendentry{$x=0.7$, slope $1/x\simeq1.43$}
\addplot[thick,orange!85!black,dashdotted] coordinates {(1.000000e-05,2.839619e-06) (1.500343e-05,4.456687e-06) (2.251028e-05,6.994532e-06) (3.377314e-05,1.097736e-05) (5.067128e-05,1.722768e-05) (7.602429e-05,2.703602e-05) (1.140625e-04,4.242688e-05) (1.711328e-04,6.657581e-05) (2.567579e-04,1.044629e-04) (3.852248e-04,1.638964e-04) (5.779693e-04,2.571153e-04) (8.671520e-04,4.032979e-04) (1.301025e-03,6.324843e-04) (1.951984e-03,9.917109e-04) (2.928645e-03,1.554601e-03) (4.393971e-03,2.436363e-03) (6.592462e-03,3.817287e-03) (9.890952e-03,5.979653e-03) (1.483982e-02,9.366056e-03) (2.226481e-02,1.467249e-02) (3.340485e-02,2.299938e-02) (5.011872e-02,3.610308e-02)};
\addlegendentry{$x=0.9$, slope $1/x\simeq1.11$}
\end{axis}\end{tikzpicture}
\caption{The limit $y\to1$ at $\Delta_{L'}=1/2$. The slope is $2$ for $x<1/2$ (Fisher regime, Eq.~\eqref{eq:fisher-exact}) and $1/x$ for $x>1/2$, which tends to $1$ as $x\to1$.}
\label{fig:exponent}
\end{figure}
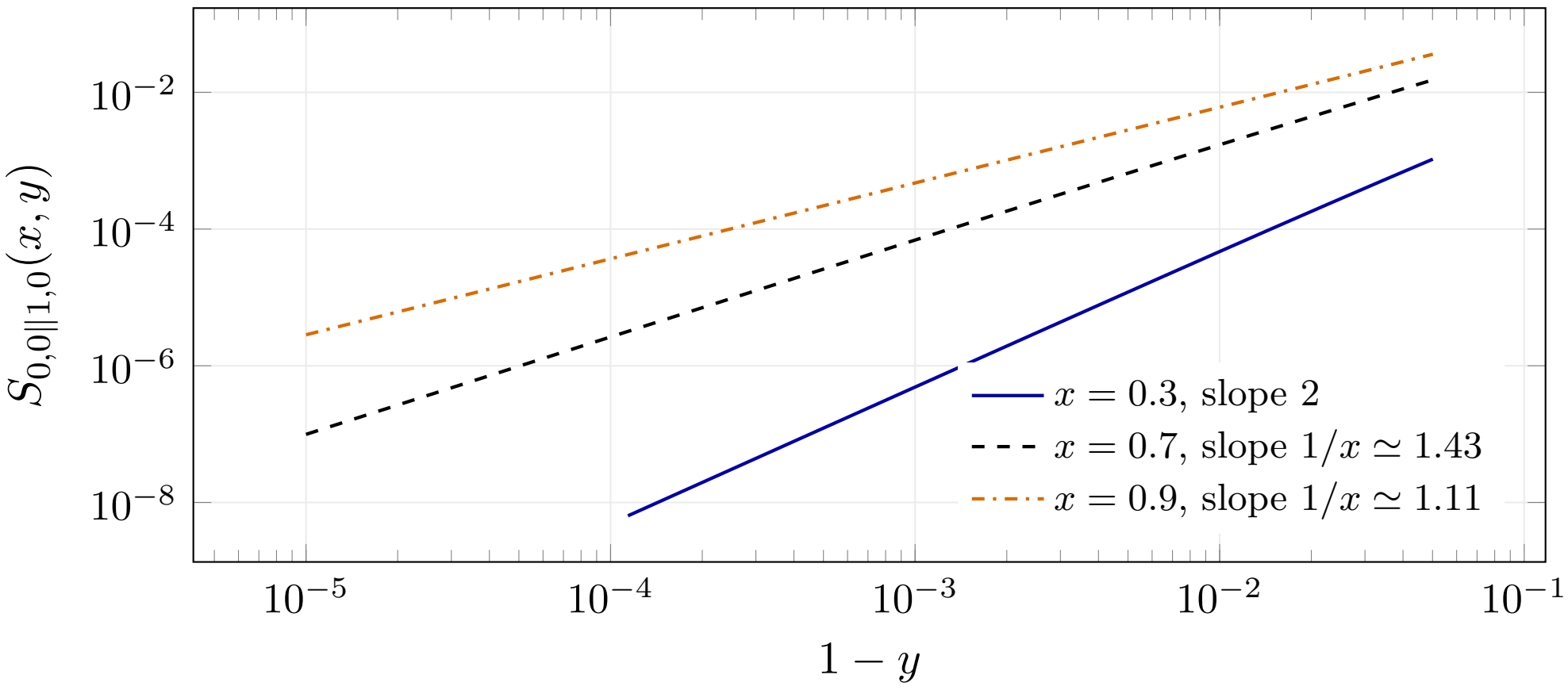

\paragraph{The nonanalytic regime, $x>1/2$:}
For $x>1/2$ the expansion fails in the region where $(1-y)\,e^{xt}$ is of order one. We set $s=(1-y)\,e^{xt}$ there, so that $v_y\simeq1+s$, and the weight becomes
\begin{equation}
 e^{-t}\,dt=(1-y)^{1/x}\,\frac1x\,s^{-1-1/x}\,ds .
\end{equation}
The result is a power law,
\begin{equation}
 S_{0,0\|1,0}(x,y)\simeq c(x)\,(1-y)^{1/x},\qquad y\to1,
 \label{eq:nonanalytic}
\end{equation}
with the coefficient
\begin{equation}
 c(x)=\frac1x\int_0^\infty ds\,s^{-1-1/x}\,f\Big(\frac{1}{1+s}\Big)
 =\frac{\pi\epsilon/x}{\sin(\pi\epsilon/x)},\qquad \epsilon=1-x .
 \label{eq:c-closed}
\end{equation}
The integral converges at small $s$ because $x>1/2$, and at large $s$ because $f(1/(1+s))\simeq\log s$. The coefficient tends to $1$ as $x\to1$ and diverges as $x\to1/2^+$ (Appendix~\ref{app:exact-asymptotics}). Numerical integration of Eq.~\eqref{eq:exact-integral} confirms the exponent $1/x$ for $x=0.6,\dots,0.9$ (Fig.~\ref{fig:exponent}).

The exponent $1/x$ interpolates between the Fisher value $2$ at $x=1/2$ and the value $1$ of orthogonal states at $x=1$. It cannot leave this range. By the trace-distance bounds of Ref.~\cite{Audenaert_2014},
\begin{equation}
 2(1-y)^2T^2\le S_{\Psi\|\Phi}\le-T\log y,
\end{equation}
where $T=\tfrac12\|\rho_\Psi-\rho_\Phi\|_1$ is the trace distance between the two components. The lower bound is quadratic in $1-y$, and the upper bound is linear.

\subsection{General primaries and a scaling conjecture}\label{subsec:universality}

We first exhibit the fermion's heavy tail through a measurement, then compare it with vacuum modular-energy data for general primaries.

\paragraph{A measurement that sees the tail:}
By Eq.~\eqref{eq:measured-bound}, every measurement on $A$ defines a classical problem, and its relative entropy is a lower bound on the quantum one. The simplest measurement asks whether a single mode is occupied. Let $\phi$ be a normalized wave function in $A$. The probability that the mode $\phi$ is occupied is $\langle\phi|G|\phi\rangle$, and by Eq.~\eqref{eq:rank-one} it equals
\begin{equation}
\begin{aligned}
 &a\equiv \langle\phi|G_{{\rm vac},A}|\phi\rangle\quad\text{in the vacuum},\\
 &a+(1-y)\,w\quad\text{in the mixture},\qquad \text{where} \quad w=|\langle\phi|\zeta_A\rangle|^2 .
 \label{eq:mode-test}
\end{aligned}
\end{equation}
This is a classical problem with two outcomes, and Eq.~\eqref{eq:measured-bound} reads
\begin{equation}
 S_A(\rho_{\rm vac}\|\rho_y)\ \ge\ a\log\frac{a}{a+(1-y)\,w}+(1-a)\log\frac{1-a}{1-a-(1-y)\,w}.
 \label{eq:mode-bound}
\end{equation}
We take $\phi$ to be the part of the added mode $\zeta_A$ with modular frequency above $\omega_c$, normalized. For large $\omega_c$, Eq.~\eqref{eq:ff-spectral-measure-main} gives
\begin{equation}
 a\simeq\frac{\epsilon}{1+\epsilon}\,e^{-2\pi\omega_c},\qquad
 w\simeq\frac{\sin\pi x}{\pi\epsilon}\,e^{-2\pi\epsilon\omega_c},\qquad \epsilon=1-x .
 \label{eq:mode-rates}
\end{equation}
A fermion at high modular frequency is rare in the vacuum. It is also rare in the state $\ket1$, but there it is more likely than in the vacuum by the factor $1+w/a\simeq w/a\propto e^{2\pi x\omega_c}$. On the outcome ``occupied'' this factor is the Radon--Nikodym derivative $\mathsf D_{\Phi|\Psi}$ of the classical guide. An outcome on which it is of order $\ell$ has probability of order $\ell^{-1/x}$ in the vacuum. This is the heavy tail of Eq.~\eqref{eq:tail-exponent}, with $\alpha=1/x$.

For small $a$ the right side of Eq.~\eqref{eq:mode-bound} is $a\,f(1+s)$ with $s=(1-y)\,w/a$, which is the classical formula Eq.~\eqref{eq:classical-tail} on the rare outcome. As $y\to1$ we choose $\omega_c$ such that $s$ is of order one. This is the frequency at which the minority component changes the occupation of the mode by a factor of order one, and there $a$ is of order $(1-y)^{1/x}$. Hence
\begin{equation}
 S_A(\rho_{\rm vac}\|\rho_y)\ \ge\ {\rm const}\times(1-y)^{1/x},\qquad y\to1 .
 \label{eq:mode-power}
\end{equation}
For $x>1/2$ the right side is larger than $(1-y)^2$, so the relative entropy cannot be quadratic. The exact result Eq.~\eqref{eq:nonanalytic} shows that the bound has the correct exponent. Numerically, with the best choice of $\omega_c$ this single yes-or-no measurement accounts for about $37\%$ of the relative entropy at $x=0.7$, and for about $76\%$ at $x=0.9$, as $y\to1$. The mechanism is the one described below Eq.~\eqref{eq:classical-power}. The relative entropy comes from outcomes that are rare in the source, on which the minority component dominates the mixture despite its small weight. The power law comes from two rates, one for the vacuum and $\epsilon$ for the excitation.

\paragraph{General primaries:}
Consider a nonidentity primary state $\ket{\Phi}$ of dimension
$\Delta_\Phi>0$. For a single interval $A$, the vacuum modular
Hamiltonian $K_{0,A}=-\log\rho_{{\rm vac},A}$ generates a geometric
flow~\cite{Casini_2011,CardyTonni2016}. To probe large modular
energies, we compare the moment-generating functions
$\langle e^{\beta K_{0,A}}\rangle_\Phi$ and
$\langle e^{\beta K_{0,A}}\rangle_0$ of the same observable in the
primary state and in the vacuum. Their ratio follows from the replica
normalization factor in Eq.~\eqref{eq:same-state-factor} by setting $n=1-\beta$:
\begin{equation}
 D_{\Phi,1-\beta}(x)
 =\frac{\tr\big[\rho_{\Phi,A}\,\rho_{{\rm vac},A}^{-\beta}\big]}{\tr\big[\rho_{{\rm vac},A}^{\,1-\beta}\big]}
 =\frac{\langle e^{\beta K_{0,A}}\rangle_\Phi}{\langle e^{\beta K_{0,A}}\rangle_0}
 =\left[\frac{\sin\pi x}{(1-\beta)\sin\frac{\pi x}{1-\beta}}\right]^{2\Delta_\Phi},
 \quad \beta<\epsilon=1-x .
 \label{eq:modular-tail}
\end{equation}
The numerator and the denominator each depend on the short-distance cutoff. Their ratio does not depend on the cutoff, since it is given by a two-point function of $\Phi$, which is fixed by conformal symmetry.

\begin{figure}[tb]\centering
\begin{tikzpicture}[scale=1.55,>=Stealth]
 \fill[gray!22] (0,0) -- (126:1.5) arc (126:234:1.5) -- cycle;
 \draw[gray!60!black,dashed] (0,0) -- (126:1.5);
 \draw[gray!60!black,dashed] (0,0) -- (234:1.5);
 \draw[thick] (0,0) -- (180:1.5);
 \node[anchor=east,font=\footnotesize] at (180:1.55) {$A$};
 \draw[gray,dotted,thick] (0,0) -- (0:1.5);
 \node[above,font=\footnotesize] at (0:0.95) {$A^c$};
 \fill (0,0) circle (0.035); \node[below right,font=\scriptsize] at (0,0) {$\partial A$};
 \fill (54:1) circle (0.045); \node[above right,font=\footnotesize] at (54:1) {$\Phi^*$};
 \fill (-54:1) circle (0.045); \node[below right,font=\footnotesize] at (-54:1) {$\Phi$};
 \draw[->,blue!60!black] (-54:1.18) arc (-54:54:1.18);
 \node[blue!60!black,font=\scriptsize,right] at (0:1.22) {$2\pi x$};
 \draw[red!60!black] (54:1.18) arc (54:126:1.18);
 \draw[red!60!black] (234:1.18) arc (234:306:1.18);
 \node[red!60!black,font=\scriptsize] at (90:1.36) {$\pi(\epsilon-\beta)$};
 \node[red!60!black,font=\scriptsize] at (270:1.36) {$\pi(\epsilon-\beta)$};
 \node[font=\scriptsize,align=center] at (180:0.78) {removed\\ $2\pi\beta$};
 \node[font=\footnotesize] at (0,-1.75) {$\Phi$ sheet, coordinate $\zeta$};
\end{tikzpicture}
\hspace{1.2cm}
\begin{tikzpicture}[scale=1.55,>=Stealth]
 \draw[thick] (0,0) circle (1);
 \draw[thick] (0,0) -- (180:1); \node[above,font=\footnotesize] at (180:0.5) {$A$};
 \draw[gray,dotted,thick] (0,0) -- (0:1); \node[above,font=\footnotesize] at (0:0.5) {$A^c$};
 \fill (0,0) circle (0.035);
 \fill (77.1:1) circle (0.045); \node[above,font=\footnotesize] at (77.1:1.08) {$\Phi^*$};
 \fill (-77.1:1) circle (0.045); \node[below,font=\footnotesize] at (-77.1:1.08) {$\Phi$};
 \draw[dashed] (77.1:1) -- (-77.1:1);
 \draw[->,blue!60!black] (-77.1:1.18) arc (-77.1:77.1:1.18);
 \node[blue!60!black,font=\scriptsize,right] at (0:1.22) {$\frac{2\pi x}{n}$};
 \draw[->,red!60!black] (77.1:1.18) arc (77.1:282.9:1.18);
 \node[red!60!black,font=\scriptsize,left] at (180:1.22) {$\frac{2\pi(\epsilon-\beta)}{n}$};
 \node[font=\footnotesize] at (0,-1.75) {after $z=\zeta^{1/n}$, $n=1-\beta$};
\end{tikzpicture}
\caption{The numerator of Eq.~\eqref{eq:modular-tail} as a path integral, drawn for $x=0.3$ and $\beta=0.3$. Left: the $\Phi$ sheet in the coordinate $\zeta$ of Eq.~\eqref{eq:zeta-map}, in which the endpoints of $A$ sit at $0$ and $\infty$ and $A$ is the ray at angle $\pi$. The insertions $\Phi$ and $\Phi^*$ are separated by the angle $2\pi x$ through $A^c$ and by $2\pi\epsilon$ through $A$. The factor $\rho_{{\rm vac},A}^{-\beta}$ removes the shaded wedge of angle $2\pi\beta$, centered on $A$, and glues its two edges, which leaves the angle $2\pi(\epsilon-\beta)$ on the side of the cut. Right: after $z=\zeta^{1/n}$ the surface is a plane and the two insertions sit on the unit circle at angular distances $2\pi x/n$ and $2\pi(\epsilon-\beta)/n$. The trace is their two-point function, a power of the dashed chord of length $2\sin(\pi x/n)$. As $\beta\to\epsilon$ the wedge reaches the insertions and they collide, which is the divergence of Eq.~\eqref{eq:modular-tail}.}
\label{fig:wedge}
\end{figure}
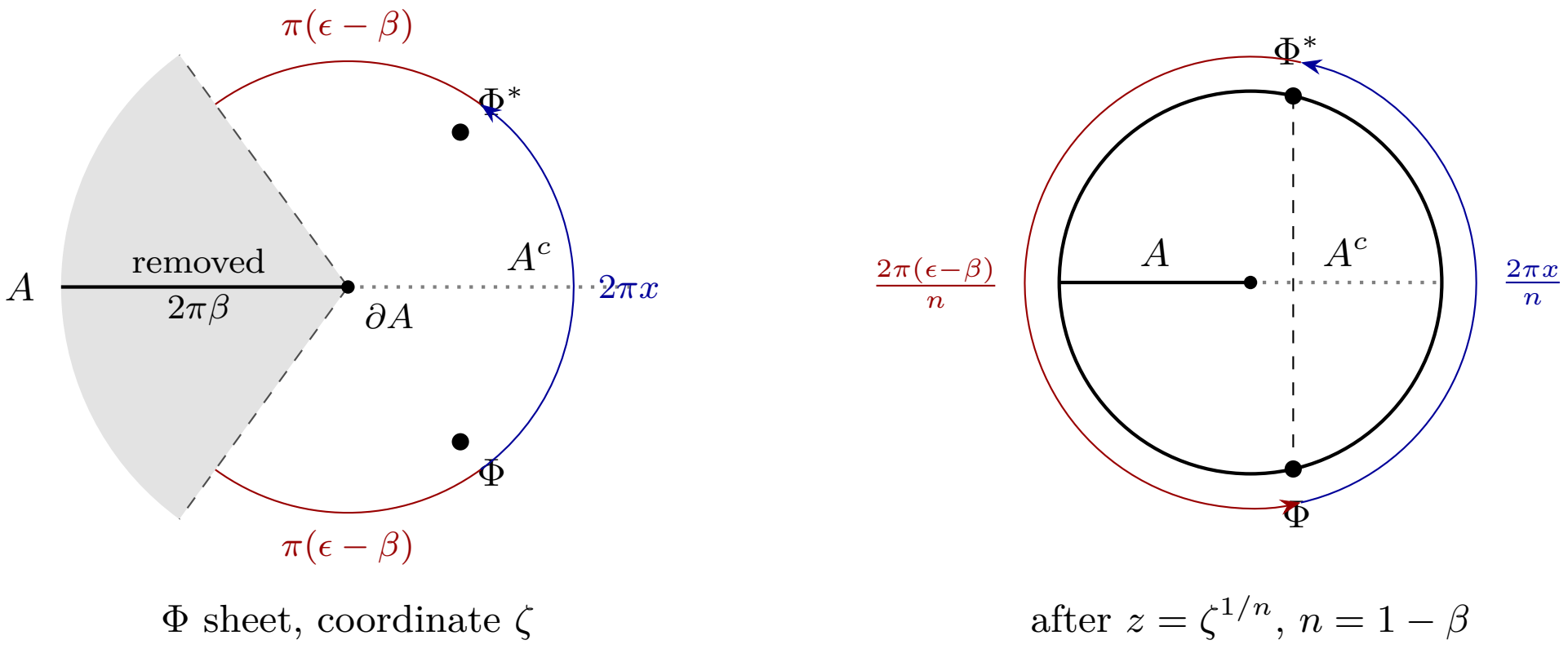

The replica calculations of the previous sections use this function at integer $n\ge2$, where $\beta<0$, and at $n\to1$, where its derivative is the excess modular energy $2\Delta_\Phi F(x)$ of Eq.~\eqref{eq:vacuum-modular-energy}. Large modular energies are probed instead by $\beta>0$, that is, by fewer than one sheet. The factor $\rho_{{\rm vac},A}^{-\beta}$ removes a wedge of angle $2\pi\beta$ from the $\Phi$ sheet (Fig.~\ref{fig:wedge}). The wedge eats into the arc of angle $2\pi\epsilon$ that separates the two insertions on the side of $A$, and at $\beta=\epsilon$ the insertions collide. Near this point the function diverges as $[\sin(\pi x)/\pi(\epsilon-\beta)]^{2\Delta_\Phi}$, which is the two-point singularity of the colliding insertions.

Let $\mathsf q_\Phi(\kappa)$ be the inverse Laplace transform of the cutoff-independent ratio in Eq.~\eqref{eq:modular-tail}. The singularity at $\beta=\epsilon$ gives this auxiliary function the tail
\begin{equation}
 \mathsf q_\Phi(\kappa)\simeq\Big(\frac{\sin\pi x}{\pi}\Big)^{2\Delta_\Phi}\,\frac{\kappa^{2\Delta_\Phi-1}}{\Gamma(2\Delta_\Phi)}\,e^{-\epsilon \kappa},\qquad \kappa\to\infty .
 \label{eq:modular-tail-density}
\end{equation}
The decay rate $\epsilon$ is fixed by the insertion geometry, while the primary dimension sets the power of $\kappa$.

For $\Delta_\Phi=1/2$ we have checked that the free-fermion determinant of Appendix~\ref{app:exact} reproduces Eq.~\eqref{eq:modular-tail} at every $\beta<\epsilon$. The one-particle measure $\varrho$ of Eq.~\eqref{eq:ff-spectral-measure-main} has a different generating function,
\begin{equation}
 \int_{-\infty}^{\infty}d\omega\,\varrho(\omega)\,e^{2\pi\beta\omega}
 =\frac{(x+\beta)\sin\pi x}{\sin\pi(x+\beta)},\qquad -1-x<\beta<1-x,
 \label{eq:one-particle-generating}
\end{equation}
because it refers to the one-particle energy $2\pi\omega$ and not to the many-body eigenvalue $\kappa$. The two functions have the same derivative at $\beta=0$, the excess modular energy $1-\pi x\cot\pi x$, and the same simple pole at $\beta=\epsilon$.

We conjecture that, with the vacuum as the source, the fermion exponent extends to every nonidentity primary,
\begin{equation}
 S_A(\rho_{\rm vac}\|\rho_y)\propto(1-y)^{1/x}\,|\log(1-y)|^{(2\Delta_\Phi-1)/x},
 \qquad y\to1,\quad x>\tfrac12 .
 \label{eq:exponent-general}
\end{equation}
This conjecture includes a dimension-dependent logarithmic factor and agrees with the exact vertex-state result at $\Delta_\Phi=1/2$. The generating-function ratio alone does not determine the relative entropy of the noncommuting reduced states. The general crossover at fixed $x$ and the case of an excited source remain open.

\paragraph{Measuring the vacuum modular Hamiltonian:}
With a short-distance cutoff in place, let $p_\Phi(\kappa)$ and $p_0(\kappa)$ be the distributions of the outcomes of measuring $K_{0,A}$. Their generating functions are the numerator and denominator of Eq.~\eqref{eq:modular-tail}; formally, $p_\Phi=p_0*\mathsf q_\Phi$. The measurement bound is
\begin{equation}
 S_A(\rho_{\rm vac}\|\rho_y)\ \ge\ S\big(p_0\,\|\,yp_0+(1-y)p_\Phi\big).
 \label{eq:classical-lower-bound}
\end{equation}
This cutoff-dependent bound does not by itself establish the continuum exponent or the range of finiteness of the Fisher metric.

\paragraph{The Fisher metric below half the circle:}
For $x<1/2$ the metric along $\delta=\rho_{\Phi,A}-\rho_{{\rm vac},A}$ is finite and has an exact representation in terms of the four-point function of $\Phi$. Writing $\int_0^\infty ds\,(a+s)^{-1}(b+s)^{-1}=\frac\pi2\int d\nu\,\cosh^{-2}(\pi\nu)\,a^{-\frac12-i\nu}b^{-\frac12+i\nu}$ in Eq.~\eqref{eq:fisher-quadratic} gives
\begin{equation}
 g_{\rho_{{\rm vac},A}}(\delta,\delta)
 =\frac\pi2\int_{-\infty}^{\infty}\frac{d\nu}{\cosh^2\pi\nu}
 \Big(\tr\big[\rho_{\Phi,A}\,\rho_{{\rm vac},A}^{-\frac12-i\nu}\,\rho_{\Phi,A}\,\rho_{{\rm vac},A}^{-\frac12+i\nu}\big]-1\Big).
 \label{eq:fisher-modular}
\end{equation}
The trace is a path integral on two $\Phi$ sheets joined by two wedges of complex angle $-\pi\mp2\pi i\nu$. The total angle is $2\pi$, so no uniformization is needed: the trace is the four-point function of $\Phi$ on the plane, in which the second pair of insertions is obtained from the first by the complex rotation $z\to-e^{2\pi\nu}z$, $\bar z\to-e^{-2\pi\nu}\bar z$. Its cross-ratio is real, $\eta_\nu=\sin^2(\pi x)/\cosh^2(\pi\nu)$. With $\langle\Phi^*(z_1)\Phi(z_2)\Phi^*(z_3)\Phi(z_4)\rangle=|z_{12}|^{-2\Delta_\Phi}|z_{34}|^{-2\Delta_\Phi}\,\mathsf G_\Phi(\eta,\bar\eta)$ and $\eta=z_{12}z_{34}/(z_{13}z_{24})$,
\begin{equation}
 g_{\rho_{{\rm vac},A}}(\delta,\delta)
 =\frac\pi2\int_{-\infty}^{\infty}\frac{d\nu}{\cosh^2\pi\nu}
 \big[\mathsf G_\Phi(\eta_\nu,\eta_\nu)-1\big],
 \qquad \eta_\nu=\frac{\sin^2\pi x}{\cosh^2\pi\nu},\qquad x<\tfrac12 .
 \label{eq:fisher-fourpoint}
\end{equation}
This formula connects the two limits studied in this paper. As $x\to0$, $\eta_\nu\to0$ and the same-state OPE, $\mathsf G_\Phi=1+\sum_L(C^L_{\Phi\Phi^*})^2\eta^{\Delta_L}+\cdots$, gives
\begin{equation}
 g_{\rho_{{\rm vac},A}}(\delta,\delta)\simeq\sum_L(C^L_{\Phi\Phi^*})^2(\pi x)^{2\Delta_L}\,\frac\pi2\int_{-\infty}^{\infty}\frac{d\nu}{\cosh^{2+2\Delta_L}\pi\nu}
 =\sum_L2f_{\Delta_L}(C^L_{\Phi\Phi^*})^2(\pi x)^{2\Delta_L},
\end{equation}
which is the Fisher metric of Section~\ref{sec:fisher}, with the same function $f_\Delta$. As $x\to1/2^-$, $\eta_0\to1$ and the identity in the crossed channel, $\mathsf G_\Phi\simeq(1-\eta)^{-2\Delta_\Phi}$, dominates the integral near $\nu=0$, where $1-\eta_\nu\simeq\pi^2[(x-\tfrac12)^2+\nu^2]$. This gives
\begin{equation}
 g_{\rho_{{\rm vac},A}}(\delta,\delta)\simeq
 \frac{2^{4\Delta_\Phi-2}\,\pi^{\frac32-4\Delta_\Phi}\,\Gamma(2\Delta_\Phi-\tfrac12)}{\Gamma(2\Delta_\Phi)}\,
 (1-2x)^{1-4\Delta_\Phi},\qquad \Delta_\Phi>\tfrac14.
 \label{eq:fisher-threshold}
\end{equation}
At $x=1/2$, the singularity is integrable for $\Delta_\Phi<1/4$; the metric diverges logarithmically at $\Delta_\Phi=1/4$ and as a power for larger dimensions. For the free-fermion primary, $\Delta_\Phi=1/2$ and $\mathsf G_\Phi=(1-\eta)^{-1}$, so Eq.~\eqref{eq:fisher-fourpoint} integrates to $2\pi x/\sin(2\pi x)-1$, reproducing Eq.~\eqref{eq:fisher-exact} for $x<1/2$. Equation~\eqref{eq:fisher-fourpoint} is outside its domain for $x>1/2$ and cannot be used there to infer the metric.

\section{Numerical tests in critical lattice models}\label{sec:numerics}

In this section, we study numerically how the universal and theory-dependent features of relative entropy emerge in critical lattice models. We consider the compact free
boson at radius $R=\sqrt{2}$ and the Ising CFT.

For the compact free boson at radius $R=\sqrt{2}$,
we use lattice wavefunctions constructed from conformal
blocks~\cite{numHerwerth}, as given in
Eq.~\eqref{eq:num-boson-wavefunction}.
For the Ising CFT, we use the primary states of the
critical transverse-field Ising chain.

At equal mixing $y=1/2$, we test the leading and subleading contributions in both the small and large interval limits. In particular, we compare examples that share the same leading behavior but have qualitatively different subleading corrections. By varying the mixing weight $y$, we also demonstrate the universality of the large-interval kernel $m_\Delta(\lambda)$ in Eq.~\eqref{eq:m-kernel} across different CFTs.

\subsection{Analytical predictions for the boson and Ising models}
We specialize the asymptotic expansions of Sections~\ref{sec:short}--\ref{sec:exact} to the two lattice models. In the notation $S_{\Psi\|\Phi}(x,y)$ and $\mathcal D_{\Psi\|\Phi}(\epsilon,y)=-\log y-S_{\Psi\|\Phi}(1-\epsilon,y)$ of Eqs.~\eqref{eq:binary-definition} and~\eqref{eq:deficit},
we parameterize the equal-mixing ($y=1/2$) expansions
in terms of the leading and subleading exponents
$r_0<r_1$ and their corresponding coefficients
$(c_0^{\rm CFT},c_1^{\rm CFT})$, 
\begin{equation}
    S_{\Psi\|\Phi}(x,1/2)=c_0^{\rm CFT}x^{r_0}+c_1^{\rm CFT}x^{r_1}+\cdots
\end{equation} at small intervals and 
\begin{equation}
    \mathcal D_{\Psi\|\Phi}(\epsilon,1/2)=c_0^{\rm CFT}\epsilon^{r_0}+c_1^{\rm CFT}\epsilon^{r_1}+\cdots
\end{equation}
at large intervals.  
The leading exponent $r_0$ and coefficient $c_0^{\rm CFT}$ are invariant under the exchange $\Psi\leftrightarrow\Phi$
in both the small and the large interval limits, as follows from Eqs.~\eqref{eq:short-binary} and \eqref{eq:large-binary}.
Table~\ref{tab:predictions} summarizes the leading exponents $r_0$ and coefficients $c_0^{\rm CFT}$ given by the analytical results. The subleading contributions, however, need not share
this symmetry, as we shall discuss in
Section~\ref{sec:num-representative}.

At compactification radius $R=\sqrt{2}$, we consider the three vertex states $\ket{0,0}$, $\ket{s,s}$, and $\ket{3s,s}$, where $s=1/\sqrt{2}$. The two entries in each ket are the charges $(\alpha,\bar\alpha)$ of the vertex operator $V_{\alpha,\bar\alpha}$ in Eq.~\eqref{eq:boson-vertex-operator}. For $\Psi=V_{\alpha,\bar\alpha}$ and $\Phi=V_{\beta,\bar\beta}$ the charge difference is $(\delta,\bar\delta)=(\beta-\alpha,\bar\beta-\bar\alpha)$, as in Eq.~\eqref{eq:charge-reduction}. By Eq.~\eqref{eq:d-charge}, the transition dimension $\Delta_{L'}=(\delta^2+\bar\delta^2)/2$ equals $1/2$, $1$, and $5/2$ for $((0,0),(s,s))$, $((s,s),(3s,s))$, and $((0,0),(3s,s))$, respectively. At small intervals, the lightest operators distinguishing these primaries are the $U(1)$ currents $J,\bar J$ of scaling dimension $\Delta_L=1$. Evaluating the one-point coefficient difference $(C_\Psi^J-C_\Phi^J)^2+(C_\Psi^{\bar J}-C_\Phi^{\bar J})^2=\delta^2+\bar\delta^2=2\Delta_{L'}$ in Eq.~\eqref{eq:short-binary} yields
\begin{equation}
 S_{\Psi\|\Phi}(x,y) = \frac{2\pi^2}{3}\Delta_{L'}(1-y)^2 x^2 + O(x^4),
\end{equation}
giving $r_0=2$ and $c_0^{\rm CFT}=\Delta_{L'}\pi^2/6$ at $y=1/2$. At equal mixing, the vertex-word expansion in Appendix~\ref{app:num-fitting} (Eq.~\eqref{eq:num-boson-quartic}) yields the quartic coefficients $c_1^{\rm CFT}=\pi^4\Delta_{L'}(1-3\Delta_{L'})/90$ in either source orientation, namely $-\pi^4/360$, $-\pi^4/45$, and $-13\pi^4/72$ for $\Delta_{L'}=1/2,1,5/2$.

At large intervals the ordered OPE $\Psi\Phi^*$ contains $V_{-\delta,-\bar\delta}$, while $\Phi\Psi^*$ contains $V_{\delta,\bar\delta}$, by Eq.~\eqref{eq:vertex-ope-general}. Both vertices have dimension $\Delta_{L'}$ and unit OPE coefficient, so Eqs.~\eqref{eq:large-binary} and~\eqref{eq:large-half} give the same leading deficit exponent $r_0=2\Delta_{L'}\in\{1,2,5\}$ and coefficient $c_0^{\rm CFT}=f_{\Delta_{L'}}\pi^{2\Delta_{L'}}$ in both orientations. For $\Delta_{L'}=1/2$, the complete CFT result across all interval sizes is given by the exact integral Eq.~\eqref{eq:exact-integral}, whose equal-weight expansion in Eq.~\eqref{eq:exact-large-half} gives $\mathcal D=(\pi^2/8)\epsilon-(\pi^2/24)\epsilon^2+O(\epsilon^3)$. For $\Delta_{L'}>1/2$, four-junction words are suppressed to higher order and the first subleading correction comes purely from the current sector; at $y=1/2$ ($\lambda=1$), Eqs.~\eqref{eq:boson-current} and~\eqref{eq:boson-current-ratio-half} give
\begin{equation}
 \frac{c_1^{\rm CFT}}{c_0^{\rm CFT}}=-\mathcal R_{\Delta_{L'}}(1)
 =-\frac{2\Delta_{L'}(2\Delta_{L'}+1)}{\Delta_{L'}+1},\qquad r_1=2\Delta_{L'}+1,
 \label{eq:num-boson-large-current-half}
\end{equation}
which yields $c_1^{\rm CFT}=-\pi^2$ for $\Delta_{L'}=1$ and $-75\pi^6/112$ for $\Delta_{L'}=5/2$.

In the Ising CFT ($c=\bar c=1/2$), as in Section~\ref{sec:large}, the primary fields are the identity $\mathbf 1$ (whose state we denote by $\ket 0$), the spin field $\sigma$ of weights $(1/16,1/16)$ ($\Delta_\sigma=1/8$), and the energy field $\eps$ of weights $(1/2,1/2)$ ($\Delta_\eps=1$), with $C_{\sigma\sigma\eps}=1/2$ (Appendix~\ref{app:ising-block}). At small intervals, the predictions separate into two cases:
\begin{itemize}
 \item For $0\leftrightarrow\eps$, the fusion rule $\eps\times\eps=\mathbf 1$ leaves no non-identity primary to distinguish the states. The leading behavior is governed entirely by the stress-tensor family: the $x^4$ term follows from Eq.~\eqref{eq:short-stress} and the $x^6$ correction from Eq.~\eqref{eq:short-stress-six}. Specializing to $h_0=0$, $h_\eps=1/2$, and $c=1/2$ gives
 \begin{align}
  S_{0\|\eps}(x,y)
  &=\frac8{15}(1-y)^2(\pi x)^4
  +\frac{32}{315}(1-y)^2(16y-15)(\pi x)^6+O(x^8),
  \label{eq:ising-small-vac}\\
  S_{\eps\|0}(x,y)
  &=\frac8{15}(1-y)^2(\pi x)^4
  -\frac{32}{315}(1-y)^2(7+16y)(\pi x)^6+O(x^8).
  \label{eq:ising-small-energy}
 \end{align}
 At $y=1/2$, both orientations have $r_0=4$ and $c_0^{\rm CFT}=2\pi^4/15$, while the sextic coefficients ($r_1=6$) distinguish source from reference, with $c_1^{\rm CFT}=-8\pi^6/45$ for $(0,\eps)$ and $-8\pi^6/21$ for $(\eps,0)$.
 \item For $0\leftrightarrow\sigma$ and $\sigma\leftrightarrow\eps$, the lightest distinguishing operator is $\eps$ ($\Delta_\eps=1$). Since $(C_\Psi^\eps-C_\Phi^\eps)^2=C_{\sigma\sigma\eps}^2=1/4$, Eq.~\eqref{eq:short-binary} gives $S_{\Psi\|\Phi}(x,y)=\frac{1}{12}(1-y)^2(\pi x)^2+O(x^4)$, so $r_0=2$ and $c_0^{\rm CFT}=\pi^2/48$ at $y=1/2$. The quartic coefficients ($r_1=4$) are obtained in Appendix~\ref{app:num-fitting} (Eq.~\eqref{eq:num-ising-spin-quartic}): $c_1^{\rm CFT}=\pi^4/1152$ in both vacuum--spin orientations, $773\pi^4/5760$ for $(\sigma,\eps)$, and $581\pi^4/5760$ for $(\eps,\sigma)$.
\end{itemize}
At large intervals, Eqs.~\eqref{eq:large-binary} and~\eqref{eq:large-half} likewise yield two regimes:
\begin{itemize}
 \item For pairs involving $\sigma$ ($0\leftrightarrow\sigma$ and $\sigma\leftrightarrow\eps$), the fusion rules $\mathbf 1\times\sigma=\sigma$ and $\sigma\times\eps=\sigma$ select $\mathcal O_{L'}=\sigma$ as the lightest transition operator, giving $r_0=2\Delta_\sigma=1/4$. The squared transition coefficients $|C_{\Psi\Phi^*}^\sigma|^2$ equal $1$ for $0\leftrightarrow\sigma$ and $C_{\sigma\sigma\eps}^2=1/4$ for $\sigma\leftrightarrow\eps$, so $c_0^{\rm CFT}=\pi^{1/4}f_{1/8}$ and $\pi^{1/4}f_{1/8}/4$, respectively (Table~\ref{tab:predictions}). By the four-junction counting of Section~\ref{sec:large}, the next allowed power is $r_1=4\Delta_\sigma=1/2$.
 \item For $0\leftrightarrow\eps$, the transition operator is $\eps$ itself ($\Delta_\eps=1$, $|C_{\mathbf 1\eps^*}^\eps|^2=1$), giving $r_0=2$ and $c_0^{\rm CFT}=\pi^2/3$. Its subleading cubic correction ($r_1=3$) comes from the level-one transition descendant of Eq.~\eqref{eq:ising-cubic-half}, with opposite coefficients $c_1^{\rm CFT}=-\pi^2/3$ for $(0,\eps)$ and $+\pi^2/3$ for $(\eps,0)$.
\end{itemize}

\begin{table}[tb]\centering\small
\begin{tabular}{llcccc}\toprule
 & & \multicolumn{2}{c}{Small interval} & \multicolumn{2}{c}{Large interval}\\
 & Pair & $r_0$ & $c_0^{\rm CFT}$ & $r_0$ & $c_0^{\rm CFT}$\\\midrule
Boson & $(0,0),(s,s)$ & 2 & $\pi^2/12$ & 1 & $\pi^2/8$\\
 & $(0,0),(3s,s)$ & 2 & $5\pi^2/12$ & 5 & $5\pi^6/64$\\
 & $(s,s),(3s,s)$ & 2 & $\pi^2/6$ & 2 & $\pi^2/3$\\\midrule
Ising & $0,\sigma$ & 2 & $\pi^2/48$ & $1/4$ & $\pi^{1/4}f_{1/8}$\\
 & $0,\eps$ & 4 & $2\pi^4/15$ & 2 & $\pi^2/3$\\
 & $\sigma,\eps$ & 2 & $\pi^2/48$ & $1/4$ & $\pi^{1/4}f_{1/8}/4$\\\bottomrule
\end{tabular}
\caption{Leading predictions at $y=1/2$. Small intervals have $S_{\Psi\|\Phi}(x,1/2)=c_0^{\rm CFT}x^{r_0}+\cdots$; large intervals have
$\mathcal D_{\Psi\|\Phi}(\epsilon,1/2)=c_0^{\rm CFT}\epsilon^{r_0}+\cdots$, where $\mathcal D_{\Psi\|\Phi}$ is the deficit defined in Eq.~\eqref{eq:deficit}. The leading entries apply in both source orientations.}
\label{tab:predictions}
\end{table}

Table~\ref{tab:predictions} illustrates how the two interval
limits probe different conformal data. For the compact boson,
all three pairs have the same small-interval exponent,
but distinct large-interval exponents. For the Ising
vacuum--spin and spin--energy pairs, the leading small-interval
contributions are identical, whereas the leading large-interval
contributions have the same exponent but coefficients that
differ by a factor of four.

\subsection{Lattice implementation and summary of fits}

Our numerical analysis focuses on three quantities in
the asymptotic expansions: the leading scaling exponents, the leading coefficients, and the subleading coefficients. The leading exponents test our identification of the dominant OPE channels, while the leading coefficients test their quantitative contributions to the relative entropy. The subleading coefficients probe corrections to the leading universal behavior, including the breaking of exchange symmetry.

We evaluate the relative entropy and large-interval deficit directly from exact wavefunctions on periodic chains of total length $N$, reserving Appendix~\ref{app:num-methods} for full technical details. Let $l$ denote the length of the short computational block ($x=l/N$ for small intervals $A$, $\epsilon=l/N$ for large intervals whose complement $A^c$ has $l$ sites). We obtain subsystem reduced density and transition matrices using free-Majorana covariance matrices~\cite{numPeschelEisler} for the critical transverse-field Ising chain (Appendix~\ref{app:num-ising}) and Jastrow conformal-block wavefunctions~\cite{numHerwerth} with exact Pfaffian contraction of the environment~\cite{numStephan} for the $R=\sqrt{2}$ compact boson (Appendix~\ref{app:num-boson}). For large intervals, the Schmidt rank across the cut is bounded by $2^l$, reducing the evaluation of $\mathcal D_{\Psi\|\Phi}$ to a $2^{l+1}\times 2^{l+1}$ Gram matrix (Appendix~\ref{app:num-gram}). In both regimes, matrix divided differences~\cite{numHigham} avoid floating-point cancellation, resolving small-interval relative entropies down to $5.9\times 10^{-11}$ and large-interval deficits down to $1.6\times 10^{-14}$ (Appendix~\ref{app:num-precision}).

To reach deep into the asymptotic regimes ($0<x\le 0.02$ and $0<\epsilon\le 0.0025$) while keeping the matrix dimension fixed, we hold $l\in\{6,\ldots,12\}$ fixed and sample $N$ in steps of $4$ up to $N_{\max}(12)=8192$ (Ising) and $16384$ (boson), rescaling the range of $N$ proportionally with $l$ so that all block sizes sample a common target window down to $12/N_{\max}(12)$, subject to grid availability (Appendix~\ref{app:num-fitting}). At each $l$, we perform two regressions: a single-term \emph{free-exponent fit} $C(l)(l/N)^{r(l)}$ to extract the effective exponent $r(l)$ and prefactor $C(l)$, and a two-term \emph{fixed-exponent fit} $c_0(l)(l/N)^{r_0}+c_1(l)(l/N)^{r_1}$ using the analytical powers $(r_0,r_1)$ (Appendix~\ref{app:num-fitting}, Table~\ref{tab:num-powers}) to isolate $c_0(l)$ and $c_1(l)$. We quantify agreement with the CFT values via the signed percentage discrepancies $\eta_r(l)=100[r(l)/r_0-1]$ and $\eta_j(l)=100[c_j(l)/c_j^{\rm CFT}-1]$ ($j=0,1$). The complete $l=12$ results appear in Appendix~\ref{app:num-tables}, and the full $l=6,\ldots,12$ dependence in Appendix~\ref{app:num-lengths}. Across all six pairs in both models, the $l=12$ fits verify the CFT scaling:
\begin{enumerate}
 \item \emph{Leading scaling exponents.} For small intervals, the free exponents $r(12)$ match $r_0=2$ within $0.062\%$ for the boson and $0.92\%$ for Ising pairs involving $\sigma$, while the stress-tensor-dominated Ising pair $(0,\eps)$ gives $3.9937$ and $3.9866$ in the two orientations (within $0.34\%$ of $r_0=4$). For large intervals, the boson exponents agree within $0.35\%$ with $r_0=2\Delta_{L'}\in\{1,2,5\}$, and the Ising vacuum--energy pair gives $1.9981$ and $2.0019$ (within $0.10\%$ of $r_0=2$). For the Ising spin pairs, where $r_0=1/4$ is small and the subleading four-junction power $r_1=1/2$ is suppressed by only $\epsilon^{1/4}$, a single-term power law absorbs part of the subleading term into an effective exponent: this yields $r(12)\simeq 0.2663$ ($6.5\%$ above $1/4$) for $0\leftrightarrow\sigma$, where $c_1(12)\simeq 0.205$ is sizable, and $0.2495$ and $0.2566$ for $\sigma\leftrightarrow\eps$, where the subleading term is much smaller.
 \item \emph{Leading coefficients.} Once the subleading power is included in the fixed-exponent fit, $c_0(12)$ agrees closely with Table~\ref{tab:predictions} across every pair; at large intervals, $(0,\sigma)$ and $(\sigma,0)$ are both within $0.88\%$ of $\pi^{1/4}f_{1/8}$. Across all channels, $|c_0(12)/c_0^{\rm CFT}-1|$ is at most $3.27\%$ (small) and $2.13\%$ (large) for the boson, and $0.35\%$ (small) and $1.14\%$ (large) for Ising.
 \item \emph{Subleading coefficients.} At small intervals (Tables~\ref{tab:num-boson-small} and~\ref{tab:num-ising-small}), the fitted $c_1(12)$ reproduces the quartic and sextic predictions within $5.54\%$ for the boson and within $2.48\%$ for five of the six Ising channels; for $(0,\sigma)$, where $c_1^{\rm CFT}=\pi^4/1152\simeq 0.0846$ is over two orders of magnitude smaller than in the other four Ising channels, $\eta_1(12)=+9.17\%$ and $c_1(l)$ decreases steadily toward $c_1^{\rm CFT}$ with increasing $l$ (Table~\ref{tab:num-fixed-length-c1}). At large intervals, the boson fits recover $c_1^{\rm CFT}=-75\pi^6/112$ at $\Delta_{L'}=5/2$ within $1.29\%$ ($c_1(12)=-635.51$ and $-639.08$ in the two orientations) and $-\pi^2/24$ at $\Delta_{L'}=1/2$ within $4.12\%$. The two remaining channels with $r_0=2$ and $r_1=3$---the $\Delta_{L'}=1$ boson pair and the Ising vacuum--energy pair---are examined next.
\end{enumerate}

For the large-interval Ising pairs involving $\sigma$,
the numerical fits also provide estimates of the
subleading coefficients that have not yet been
calculated analytically
(see Table~\ref{tab:num-ising-large}).

\subsection{Exchange symmetry and its breaking at subleading order}\label{sec:num-representative}

At equal mixing, the compact-boson pair $\ket{s,s},\ket{3s,s}$ ($\Delta_{L'}=1$) and the Ising pair $\ket{0},\ket{\eps}$ ($\Delta_\eps=1$) share the same leading large-interval deficit, $\mathcal D=(\pi^2/3)\epsilon^2+\cdots$. However, their cubic $O(\epsilon^3)$ corrections respond oppositely to exchanging source and reference: exact charge-shift and charge-conjugation symmetry preserves the continuum boson deficit with $c_1^{\rm CFT}=-\pi^2$ in both orientations (Eq.~\eqref{eq:boson-symmetry}), whereas the Ising level-one transition descendant reverses sign between $(0,\eps)$ and $(\eps,0)$, giving $c_1^{\rm CFT}=\mp\pi^2/3$ (Eq.~\eqref{eq:ising-cubic-half}). Comparing these two pairs directly tests the subleading source--reference asymmetry.

Two-term fits at $y=1/2$ confirm this contrast (Tables~\ref{tab:num-boson-large}, \ref{tab:num-ising-large}, and~\ref{tab:num-fixed-length-c0}--\ref{tab:num-fixed-length-c1}). Both pairs reproduce the leading coefficient $c_0^{\rm CFT}=\pi^2/3$, giving $c_0(12)=3.27615$ (within $0.42\%$) for the boson and $3.2904,\,3.2905$ (within $0.021\%$) for Ising. At cubic order, however, the boson fits yield negative coefficients in both orientations, $c_1(12)=-9.5907$ and $-9.6854$ (within $2.83\%$ and $1.87\%$ of $-\pi^2$), whereas the Ising fits give opposite signs, $c_1(12)=-3.2221$ for $(0,\eps)$ and $+3.1367$ for $(\eps,0)$ (within $2.07\%$ and $4.66\%$ of $\mp\pi^2/3$). Across $l=6,\ldots,12$, the subleading discrepancy $|\eta_1(l)|$ decreases monotonically in both orientations of both pairs.

\begin{figure}[!htbp]
\centering
\includegraphics[width=\linewidth]{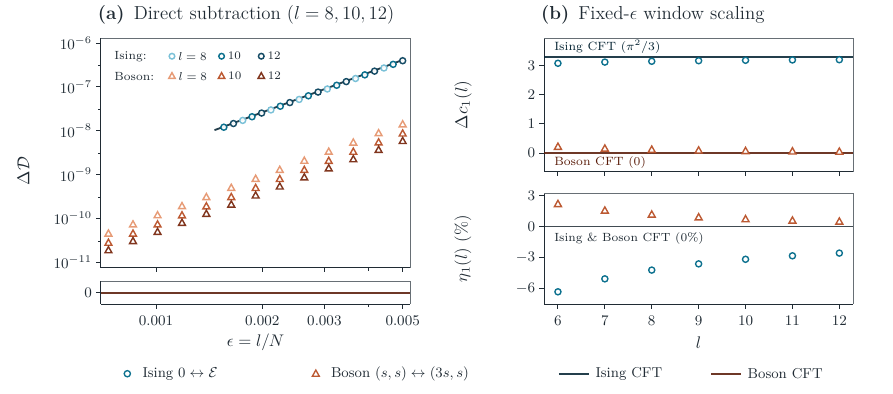}
\caption[Direct directional subtraction for the Ising model and compact free boson]{%
Direct directional subtraction $\Delta\mathcal D(\epsilon)$ at $y=1/2$ comparing the Ising pair $(0,\eps)$ ($\Delta\mathcal D=\tfrac{1}{2}[\mathcal D_{\eps\|0}-\mathcal D_{0\|\eps}]$) with the $\Delta_{L'}=1$ compact-boson pair $((s,s),(3s,s))$ ($\Delta\mathcal D=\tfrac{1}{2}[\mathcal D_{(s,s)\|(3s,s)}-\mathcal D_{(3s,s)\|(s,s)}]$; Appendix~\ref{app:num-fitting}). (a) Representative lattice points at $l=8,10,12$ (light to dark shades) on the proportionally rescaled windows $12/N_{\max}(12)\le\epsilon\le 0.005$ ($N\in[200l,\lfloor (l/12)N_{\max}(12)\rfloor]$), compared with the Ising CFT prediction $(\pi^2/3)\epsilon^3$ (Eq.~\eqref{eq:ising-cubic-half}, dark blue) and the vanishing boson CFT difference (Eq.~\eqref{eq:boson-symmetry}, dark orange line in the lower $\Delta\mathcal D=0$ strip). At matched $\epsilon$, the boson points move monotonically downward toward zero as $l$ increases while the Ising points (interlaced in $\epsilon$ for visibility) track the CFT prediction. (b) Fitted cubic coefficients $\Delta c_1(l)$ (top)
and their normalized discrepancies $\eta_1(l)$ (bottom)
for $l=6,\ldots,12$ on a common fitting window.
The discrepancies are normalized by $\pi^2/3$ for Ising
and $\pi^2$ for the compact boson
(see Appendix~\ref{app:num-fitting}).
As $l$ increases, the numerical results approach the
nonzero Ising prediction $\Delta c_1^{\rm CFT}=\pi^2/3$
and the exact compact-boson prediction
$\Delta c_1^{\rm CFT}=0$, respectively.}  
\label{fig:num-directional-cancellation}
\end{figure}

To isolate the exchange asymmetry from the shared
$(\pi^2/3)\epsilon^2$ background,
Figure~\ref{fig:num-directional-cancellation} plots
the directional half-differences $\Delta\mathcal D(\epsilon)$.
For the two models, we define
$\Delta\mathcal D_{\rm Ising}
=\tfrac{1}{2}[\mathcal D_{\eps\|0}(\epsilon,1/2)
-\mathcal D_{0\|\eps}(\epsilon,1/2)]$
and
$\Delta\mathcal D_{\rm boson}
=\tfrac{1}{2}[\mathcal D_{(s,s)\|(3s,s)}(\epsilon,1/2)
-\mathcal D_{(3s,s)\|(s,s)}(\epsilon,1/2)]$,
respectively.
Although the Ising and compact-boson pairs share
identical leading large-interval contributions,
their exchange properties are qualitatively different.
The continuum predictions for the half-differences are
\begin{align}
\Delta\mathcal D_{\rm Ising}(\epsilon)
&=\frac{\pi^2}{3}\epsilon^3+O(\epsilon^4),\\
\Delta\mathcal D_{\rm boson}(\epsilon)&=0.
\end{align}
Figure~\ref{fig:num-directional-cancellation} also shows
the cubic coefficient $\Delta c_1(l)$ obtained from an
unweighted single-term fit
$\Delta\mathcal D(\epsilon)=\Delta c_1(l)\epsilon^3$
(Appendix~\ref{app:num-fitting}).

Across $l\in\{8,10,12\}$ on the proportionally rescaled window $12/N_{\max}(12)\le\epsilon\le 0.005$ (Figure~\ref{fig:num-directional-cancellation}(a)), exchange symmetry suppresses the boson difference by one to two orders of magnitude relative to Ising---with cubic coefficients dropping from $\Delta c_1=0.1129$ at $l=8$ to $0.0470$ at $l=12$, compared with $3.1214$ to $3.1751$ for Ising---and shifts the boson points monotonically downward toward the vanishing CFT prediction. As $l$ increases from $6$ to $12$ on the common window $\epsilon\le 0.0025$ (Figure~\ref{fig:num-directional-cancellation}(b)), the Ising coefficient $\Delta c_1(l)$ increases monotonically from $3.0827$ to $3.2057$ toward $\Delta c_1^{\rm CFT}=\pi^2/3$ (with $|\eta_1|$ decreasing from $6.30\%$ to $2.56\%$), while the boson difference decays from $0.2152$ to $0.0476$ toward $\Delta c_1^{\rm CFT}=0$ (with $\eta_1$ decreasing from $2.18\%$ to $0.48\%$ of the single-orientation scale $\pi^2$).

\FloatBarrier

\subsection{Weight dependence of the universal kernel \texorpdfstring{$m_{\Delta}$}{m\_Delta}}\label{sec:num-kernel}

One of the central predictions of this work is that the
mixing-weight dependence of the leading large-interval
deficit is governed by the universal function
in Eq.~\eqref{eq:m-kernel},
\begin{equation*}
m_\Delta(\lambda)
=
\frac{\sqrt{\lambda}}{\Gamma(2\Delta+2)}
\left|\Gamma\left(\Delta+1+
\frac{i\log\lambda}{2\pi}\right)\right|^2
\left[
\frac12+\frac1\pi\operatorname{Im}
\psi\left(\Delta+1+\frac{i\log\lambda}{2\pi}\right)
\right],
\end{equation*}
where $\lambda=(1-y)/y$.
To express the prediction in terms of the source weight $y$, we write
$\widetilde m_\Delta(y)\equiv m_\Delta\bigl((1-y)/y\bigr)$.
Remarkably, this function depends only on the scaling
dimension of the transition operator, and not on the
other conformal data of the theory.
We now test this prediction numerically in both the
compact boson and the Ising CFT.

We evaluate $\mathcal D_{\Psi\|\Phi}(\epsilon,y)$
at complement length $l=10$ for $57$ source weights
$y\in[0.1,0.9]$ on the rescaled windows of
Eq.~\eqref{eq:num-fixed-l-data}.
From the fitted leading coefficient $c_0(l;y)$,
we extract the kernel by dividing out the squared
transition OPE coefficient and the geometric factor
in Eq.~\eqref{eq:large-binary},
\begin{equation}
\widehat m_\Delta(y)
=\frac{c_0(l;y)}
{|C_{\Psi\Phi^*}^{L'}|^2(2\pi)^{2\Delta}},
\qquad \Delta=\Delta_{L'}.
\end{equation}
The details of the fitting procedure are given in
Appendix~\ref{app:num-fitting}.

Because
$|C_{\Psi\Phi^*}^{L'}|
=|C_{\Phi\Psi^*}^{(L')^\dagger}|$,
exchanging the two components at fixed source weight $y$
preserves the leading deficit.
By contrast, choosing the other component as the source
of the same mixture sends $y\mapsto 1-y$.
The kernel $\widetilde m_\Delta(y)$ is asymmetric under
$y\mapsto 1-y$ and decreases monotonically with $y$.

\begin{figure}[!htbp]
\centering
\includegraphics[width=\linewidth]{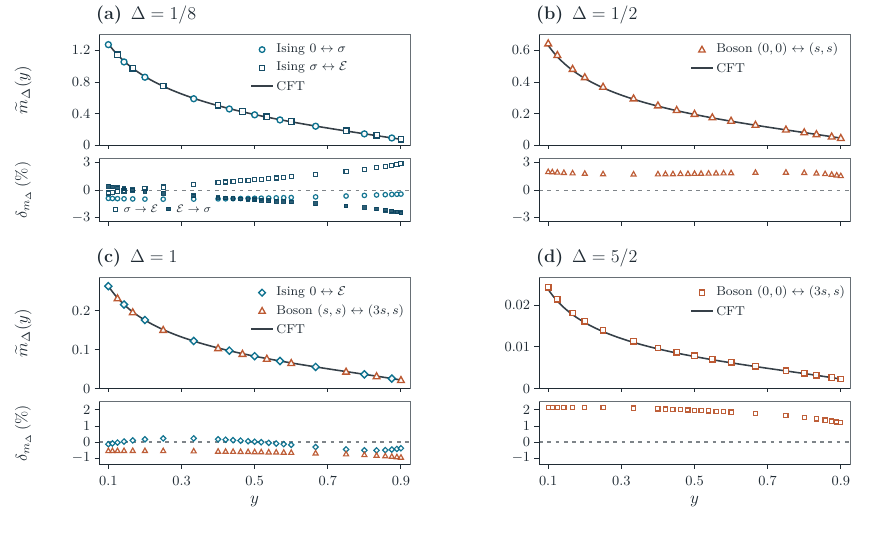}
\caption[Universal large-interval kernel across mixing weights]{%
Universal large-interval kernel $\widetilde m_\Delta(y)\equiv m_\Delta\bigl((1-y)/y\bigr)$ (Eq.~\eqref{eq:m-kernel}) across $57$ source weights $y\in[0.1,0.9]$ at $l=10$ on the rescaled windows of Eq.~\eqref{eq:num-fixed-l-data} (Appendix~\ref{app:num-fitting}).
In the upper subpanels, open markers show representative fitted values $\widehat m_\Delta(y)$ from two-term fixed-exponent fits. The solid black line beneath them shows the parameter-free CFT prediction $\widetilde m_\Delta(y)$. In (a) and (c), the two channels are sampled at staggered weights for legibility, as their differences at fixed $y$ are visually indistinguishable on this scale.
The lower subpanels show the percentage deviation $\delta_{m_\Delta}(y)=100[\widehat m_\Delta(y)/\widetilde m_\Delta(y)-1]$ at $27$ representative weights (all $16$ outer rational weights in $y<0.4$ and $y>0.6$, together with $11$ uniformly spaced samples across $[0.4,0.6]$). In (a), open and filled squares separate $(\sigma,\eps)$ and $(\eps,\sigma)$.}
\label{fig:num-kernel-m-delta}
\end{figure}
\FloatBarrier

Figure~\ref{fig:num-kernel-m-delta} compares the numerically
extracted kernel $\widehat m_\Delta(y)$ with the analytical
prediction $\widetilde m_\Delta(y)$ across four transition dimensions $\Delta\in\{1/8,1/2,1,5/2\}$.
For $0\leftrightarrow\sigma$, $0\leftrightarrow\eps$, and all three compact-boson pairs, the two source orientations agree within $0.009\%$ and match the CFT prediction within $2.17\%$ across all $57$ weights.

Panel (a) illustrates the universality of the kernel for pairs
with different transition OPE coefficients within the same CFT.
More strikingly, panel (c) demonstrates its universality across
two different CFTs, the Ising CFT and the compact boson.
These are precisely the two pairs whose qualitatively different
subleading contributions were demonstrated in
Figure~\ref{fig:num-directional-cancellation}.
Thus, despite their different exchange properties at subleading
order, the two pairs exhibit the same mixing-weight dependence
at leading order.

For the spin--energy pair in
Figure~\ref{fig:num-kernel-m-delta}(a),
the two source orientations exhibit small deviations
on opposite sides of the analytical curve at larger $y$,
reaching $+2.87\%$ and $-2.45\%$ at $y=0.9$.
Remarkably, the average of the two fitted kernels agrees
with the analytical prediction within $0.21\%$
across all $57$ weights.
The splitting may originate from exchange-asymmetric
higher-order contributions not captured by the two-term
fits, as well as finite-size effects.

\section{Application to approximate quantum error correction}\label{sec:qec}

In this paper, we studied how well a single region distinguishes the components of a mixture of excited states. This question has a direct operational meaning in the language of quantum error correction. Suppose that the logical information of a code is stored in a set of CFT states, and that an interval $A$ is erased. How much of the information survives in the complement $A^c$, and how much leaks into $A$? The relative entropies that we computed answer both questions. 
The small-interval expansion of Section~\ref{sec:short}
and the large-interval expansion of Section~\ref{sec:large}
determine the diagonal and off-diagonal contributions to
the coherent-information loss, respectively.

In this section we combine the two into a single measure of the failure of the code, read off how it scales with the size of the erased region, and evaluate it exactly for the free-boson code of Section~\ref{sec:exact}.

\paragraph{Coherent-information loss:}
Consider a code subspace $\mathbb V=\operatorname{span}\{|\Psi_1\rangle,\ldots,|\Psi_{D_c}\rangle\}$ spanned by $D_c$ primary states, and the maximally mixed code state
\begin{equation}
 \rho_{\rm mix}=\frac1{D_c}\sum_i|\Psi_i\rangle\langle\Psi_i| .
\end{equation}
We purify it with a reference system $R_c$. After erasing $A$, the coherent information that remains in $A^c$ is
\begin{equation}
 I_c=S_{\rm vN}(\rho_{{\rm mix},A^c})-S_{\rm vN}(\rho_{{\rm mix},A}).
\end{equation}
The failure of the code is measured by the coherent-information loss $\mathcal L(A;\mathbb V)=\log D_c-I_c$. It vanishes when the erasure can be perfectly corrected. It can be written as a sum of relative entropies of the kind studied above,
\begin{equation}
 \mathcal L(A;\mathbb V)=\log D_c+\frac1{D_c}\sum_i
 \left[S_A(\rho_i\|\rho_{\rm mix})
       -S_{A^c}(\rho_i\|\rho_{\rm mix})\right].
 \label{eq:qec-identity}
\end{equation}
The equality holds because each codeword is pure, so its two subsystem entropies agree, which is the same step as in Eq.~\eqref{eq:full-modular-identity}. Equivalently, the loss is the mutual information $I(R_c:A)$ in the purification. This is the quantity used in Refs.~\cite{song2026approximatequantumerrorcorrection,Sang:2024lzm}.

\paragraph{Two contributions to the loss:}
The two contributions to the coherent-information loss in
Eq.~\eqref{eq:qec-identity} can be understood in terms of the
diagonal and off-diagonal blocks of the reduced density matrix
\begin{equation}
 \rho_{R_c A}
 =\frac{1}{D_c}\sum_{i,j}|i\rangle\langle j|_{R_c}
 \otimes\operatorname{tr}_{A^c}
 \big(|\Psi_i\rangle\langle\Psi_j|\big).
\end{equation}

The diagonal blocks ($i=j$) are proportional to the reduced
density matrices of the individual codewords, while the
off-diagonal blocks ($i\ne j$) are proportional to the
reduced transition operators.
For a local operator $\mO_L$ supported in $A$, we have
\begin{equation}
 \operatorname{tr}_A\left[
 \left(\operatorname{tr}_{A^c}
 |\Psi_i\rangle\langle\Psi_j|\right)\mO_L
 \right]
 =\langle\Psi_j|\mO_L|\Psi_i\rangle.
\end{equation}
Thus, the diagonal and off-diagonal blocks encode the
expectation values and transition matrix elements of
local operators, respectively.
The average relative entropy on $A$ in
Eq.~\eqref{eq:qec-identity} is the mutual information
between $R_c$ and $A$ obtained by retaining only the
diagonal blocks of $\rho_{R_c A}$. The remaining
contribution is the additional mutual information due
to the off-diagonal blocks.
We therefore refer to them as the diagonal and
off-diagonal contributions, respectively.

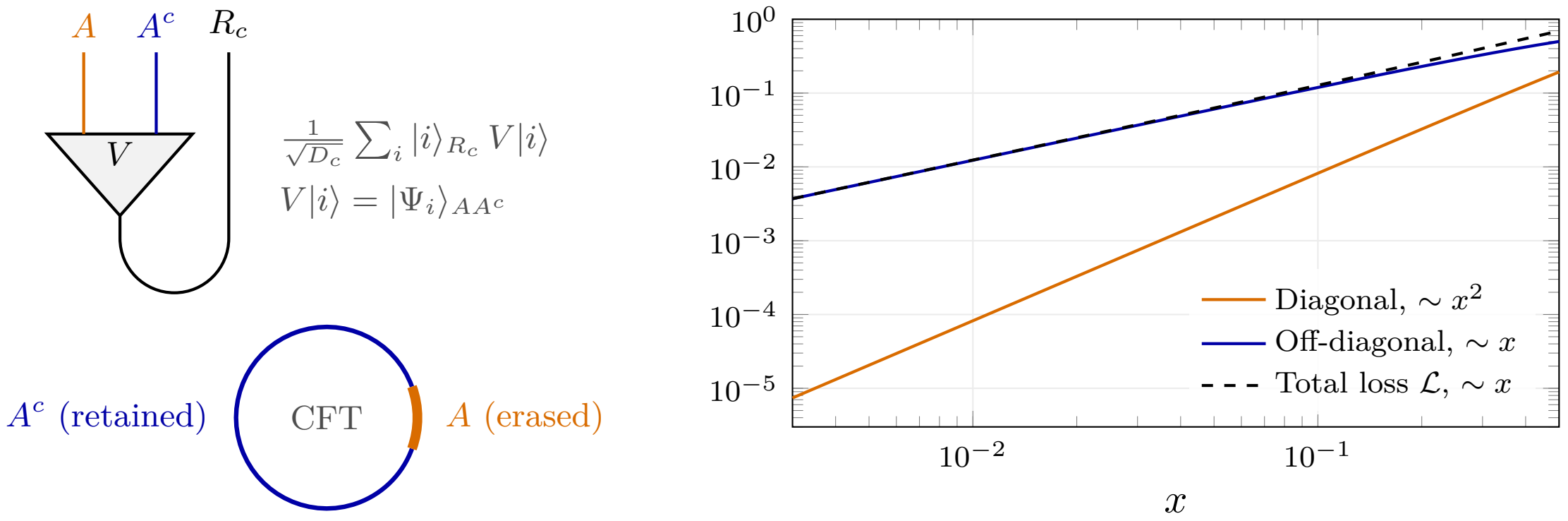
\begin{figure}[!htb]\centering
\begin{minipage}[c]{0.40\linewidth}\centering
\begin{tikzpicture}[font=\footnotesize,scale=0.85]
\draw[thick,fill=gray!10] (-0.8,0.2) -- (0.8,0.2) -- (0,-0.7) -- cycle;
\node at (0,-0.02) {$V$};
\draw[thick,orange!85!black] (-0.4,0.2) -- (-0.4,1.1) node[above] {$A$};
\draw[thick,blue!65!black] (0.4,0.2) -- (0.4,1.1) node[above] {$A^c$};
\draw[thick] (0,-0.7) -- (0,-0.95) arc (180:360:0.6) -- (1.2,1.1) node[above] {$R_c$};
\node[gray!60!black,anchor=west,align=left] at (1.6,0.1) {$\frac1{\sqrt{D_c}}\sum_i|i\rangle_{R_c}\,V|i\rangle$};
\node[gray!60!black,anchor=west,align=left] at (1.6,-0.55) {$V|i\rangle=|\Psi_i\rangle_{AA^c}$};
\end{tikzpicture}\\[4pt]
\begin{tikzpicture}[font=\footnotesize,scale=0.85]
\node[gray!60!black] at (0,0) {CFT};
\draw[blue!65!black,very thick] (20:1.0) arc (20:340:1.0);
\draw[orange!85!black,line width=2.6pt] (-20:1.0) arc (-20:20:1.0);
\node[orange!85!black,anchor=west] at (1.15,0) {$A$ (erased)};
\node[blue!65!black,anchor=east] at (-1.15,0) {$A^c$ (retained)};
\end{tikzpicture}
\end{minipage}\hfill
\begin{minipage}[c]{0.58\linewidth}\centering
\begin{tikzpicture}
\begin{axis}[width=\linewidth,height=5.4cm,xmode=log,ymode=log,xlabel={$x$},
 xmin=0.003,xmax=0.5,ymin=3e-6,ymax=1,grid=major,grid style={gray!15},
 legend style={at={(.97,.03)},anchor=south east,draw=none,fill=white,fill opacity=.85,text opacity=1,font=\scriptsize},
 tick label style={font=\scriptsize},legend cell align=left]
\addplot[thick,orange!85!black,solid] coordinates {(3.00000e-03,7.40218e-06) (3.47218e-03,9.91567e-06) (4.01869e-03,1.32826e-05) (4.65120e-03,1.77929e-05) (5.38328e-03,2.38346e-05) (6.23058e-03,3.19278e-05) (7.21123e-03,4.27691e-05) (8.34624e-03,5.72915e-05) (9.65989e-03,7.67450e-05) (1.11803e-02,1.02804e-04) (1.29400e-02,1.37710e-04) (1.49767e-02,1.84467e-04) (1.73340e-02,2.47099e-04) (2.00622e-02,3.30994e-04) (2.32199e-02,4.43367e-04) (2.68746e-02,5.93881e-04) (3.11045e-02,7.95477e-04) (3.60002e-02,1.06548e-03) (4.16664e-02,1.42707e-03) (4.82245e-02,1.91127e-03) (5.58148e-02,2.55961e-03) (6.45997e-02,3.42758e-03) (7.47673e-02,4.58935e-03) (8.65353e-02,6.14396e-03) (1.00155e-01,8.22353e-03) (1.15919e-01,1.10041e-02) (1.34164e-01,1.47196e-02) (1.55281e-01,1.96807e-02) (1.79722e-01,2.62985e-02) (2.08009e-01,3.51150e-02) (2.40748e-01,4.68424e-02) (2.78641e-01,6.24115e-02) (3.22497e-01,8.30323e-02) (3.73256e-01,1.10267e-01) (4.32005e-01,1.46122e-01) (5.00000e-01,1.93147e-01)};
\addlegendentry{Diagonal, $\sim x^2$}
\addplot[thick,blue!65!black,solid] coordinates {(3.00000e-03,3.69740e-03) (3.47218e-03,4.27867e-03) (4.01869e-03,4.95121e-03) (4.65120e-03,5.72929e-03) (5.38328e-03,6.62942e-03) (6.23058e-03,7.67068e-03) (7.21123e-03,8.87508e-03) (8.34624e-03,1.02681e-02) (9.65989e-03,1.18790e-02) (1.11803e-02,1.37416e-02) (1.29400e-02,1.58951e-02) (1.49767e-02,1.83842e-02) (1.73340e-02,2.12609e-02) (2.00622e-02,2.45845e-02) (2.32199e-02,2.84235e-02) (2.68746e-02,3.28563e-02) (3.11045e-02,3.79729e-02) (3.60002e-02,4.38760e-02) (4.16664e-02,5.06829e-02) (4.82245e-02,5.85273e-02) (5.58148e-02,6.75606e-02) (6.45997e-02,7.79541e-02) (7.47673e-02,8.99006e-02) (8.65353e-02,1.03615e-01) (1.00155e-01,1.19337e-01) (1.15919e-01,1.37329e-01) (1.34164e-01,1.57875e-01) (1.55281e-01,1.81278e-01) (1.79722e-01,2.07851e-01) (2.08009e-01,2.37906e-01) (2.40748e-01,2.71733e-01) (2.78641e-01,3.09566e-01) (3.22497e-01,3.51535e-01) (3.73256e-01,3.97585e-01) (4.32005e-01,4.47356e-01) (5.00000e-01,5.00000e-01)};
\addlegendentry{Off-diagonal, $\sim x$}
\addplot[thick,black,dashed] coordinates {(3.00000e-03,3.70480e-03) (3.47218e-03,4.28859e-03) (4.01869e-03,4.96449e-03) (4.65120e-03,5.74708e-03) (5.38328e-03,6.65326e-03) (6.23058e-03,7.70261e-03) (7.21123e-03,8.91785e-03) (8.34624e-03,1.03254e-02) (9.65989e-03,1.19557e-02) (1.11803e-02,1.38444e-02) (1.29400e-02,1.60328e-02) (1.49767e-02,1.85687e-02) (1.73340e-02,2.15080e-02) (2.00622e-02,2.49155e-02) (2.32199e-02,2.88669e-02) (2.68746e-02,3.34502e-02) (3.11045e-02,3.87684e-02) (3.60002e-02,4.49414e-02) (4.16664e-02,5.21100e-02) (4.82245e-02,6.04386e-02) (5.58148e-02,7.01202e-02) (6.45997e-02,8.13817e-02) (7.47673e-02,9.44899e-02) (8.65353e-02,1.09759e-01) (1.00155e-01,1.27561e-01) (1.15919e-01,1.48333e-01) (1.34164e-01,1.72594e-01) (1.55281e-01,2.00958e-01) (1.79722e-01,2.34149e-01) (2.08009e-01,2.73021e-01) (2.40748e-01,3.18575e-01) (2.78641e-01,3.71978e-01) (3.22497e-01,4.34567e-01) (3.73256e-01,5.07852e-01) (4.32005e-01,5.93477e-01) (5.00000e-01,6.93147e-01)};
\addlegendentry{Total loss $\mathcal L$, $\sim x$}
\end{axis}\end{tikzpicture}
\end{minipage}
\caption{Setup and exact example for the error-correction application. Top left: the purification of the code mixture. The reference $R_c$ carries the logical label, the isometry $V$ encodes it into a CFT state on $A\cup A^c$, so that the three legs $A$, $A^c$, $R_c$ form a pure tripartite state, and the erasure of $A$ leaves $R_cA^c$. The loss $\mathcal L$ is the mutual information $I(R_c:A)$. 
Bottom left: the interval $A$ is erased from the circle on which the CFT lives. Right: the two contributions to the coherent-information loss
in Eq.~\eqref{eq:qec-identity} for the $\Delta_{L'}=1/2$ boson binary code, on logarithmic axes. The diagonal and off-diagonal
contributions are given by $S_{0,0\|1,0}(x,\tfrac12)$ and $\log2-S_{0,0\|1,0}(1-x,\tfrac12)$, respectively, with leading exponents $\alpha=2$ and $\beta=1$. Their sum gives the total coherent-information loss $\mathcal L$ of Eq.~\eqref{eq:qec-exact}, which is dominated by the smaller exponent.}

\label{fig:qec}
\end{figure}

Although their sum is a basis-independent property of the code subspace, the two contributions separately depend on the choice of logical basis. Figure~\ref{fig:qec} illustrates the two contributions.
For a small erased fraction $x$, we write

\begin{alignat}{2}
 &\text{Diagonal contribution:}\qquad &
 \frac1{D_c}\sum_i S_A(\rho_i\|\rho_{\rm mix})
 &\sim c_\alpha x^\alpha,
 \label{eq:qec-alpha}\\
 &\text{Off-diagonal contribution:}\qquad &
 \log D_c-\frac1{D_c}\sum_i
 S_{A^c}(\rho_i\|\rho_{\rm mix})
 &\sim c_\beta x^\beta.
 \label{eq:qec-beta}
\end{alignat}

The leading behavior of the diagonal and off-diagonal
contributions is governed by the expectation values and
transition matrix elements of local operators in the
chosen logical basis, respectively.
Both terms are nonnegative, so they cannot cancel. For nonzero leading coefficients, the smaller exponent dominates,
\begin{equation}
 \mathcal L(A;\mathbb V)\sim c_\alpha x^\alpha+c_\beta x^\beta
 \sim x^{\min\{\alpha,\beta\}}.
 \label{eq:qec-exponent}
\end{equation}
A smaller exponent means that the coherent-information loss
vanishes more slowly as $x\to0$, making the code less robust
against small erasures.


A different piece of CFT data fixes each exponent. For the erased interval, the small-interval formula gives
\begin{equation}
 \frac1{D_c}\sum_i S_A(\rho_i\|\rho_{\rm mix})
 =\sum_L f_{\Delta_L}\operatorname{Var}_{\mathbb V}(C^L)
 (\pi x)^{2\Delta_L}+\cdots.
 \label{eq:qec-variance}
\end{equation}
Here $\operatorname{Var}_{\mathbb V}(a)$ denotes the variance
of a quantity $a_i$ across the primary states spanning the code
subspace,
\begin{equation}
 \operatorname{Var}_{\mathbb V}(a)
 =\frac{1}{D_c}\sum_i a_i^2
 -\left(\frac{1}{D_c}\sum_i a_i\right)^2.
\end{equation}
Thus $\alpha$ is twice the lowest dimension of a local field whose expectation value varies across the code. If the stress tensor leads, the result is
\begin{equation}
 \frac1{D_c}\sum_i S_A(\rho_i\|\rho_{\rm mix})
 =\frac8{15}\left[\frac{\operatorname{Var}_{\mathbb V}(h)}c
 +\frac{\operatorname{Var}_{\mathbb V}(\bar h)}{\bar c}\right]
 (\pi x)^4+\cdots.
 \label{eq:qec-stress}
\end{equation}

For the off-diagonal contribution,
Eq.~\eqref{eq:ensemble-deficit} shows that $\beta$ is twice
the dimension of the lightest local field with a nonzero
transition matrix element between distinct codewords.
Table~\ref{tab:qec} lists both exponents for the binary codes studied in this paper.

\begin{table}[tb]\centering
\begin{tabular}{llccc}\toprule
CFT & Binary code & $\alpha$ & $\beta$ & $\min\{\alpha,\beta\}$\\\midrule
Boson & $(0,0),(s,s)$ & 2 & 1 & 1\\
 & $(0,0),(3s,s)$ & 2 & 5 & 2\\
 & $(s,s),(3s,s)$ & 2 & 2 & 2\\\midrule
Ising & $0,\sigma$ & 2 & $1/4$ & $1/4$\\
 & $0,\eps$ & 4 & 2 & 2\\
 & $\sigma,\eps$ & 2 & $1/4$ & $1/4$\\\bottomrule
\end{tabular}
\caption{Same-state and transition exponents for the primary-state binary
codes considered here. The displayed leading coefficients are nonzero.}
\label{tab:qec}
\end{table}

For the $\Delta_{L'}=1/2$ boson binary code, exact exchange symmetry makes the two codewords contribute equally, and the complete loss is
\begin{equation}
 \mathcal L(A;\mathbb V)=\log2+S_{0,0\|1,0}(x,1/2)-S_{0,0\|1,0}(1-x,1/2).
 \label{eq:qec-exact}
\end{equation}
For small $x$ it behaves as
\begin{equation}
 \mathcal L(A;\mathbb V)=\frac{\pi^2}{8}x+\frac{\pi^2}{24}x^2+O(x^3).
 \label{eq:qec-exact-small}
\end{equation}
This gives an all-interval realization of the two-part mechanism. The leading term is linear in $x$, as predicted by $\beta=1$ in Table~\ref{tab:qec}.

\FloatBarrier
\section{Discussion}\label{sec:discussion}

We have computed the universal terms in the relative entropy of
mixtures of primary states on an interval, at both ends of the
range of interval sizes. The two limits probe different conformal
data. The leading small-interval relative entropy is governed by
differences of probability-averaged expectation values,
Eq.~\eqref{eq:short-summary}, through the Fisher metric of the
reduced vacuum. An interval that approaches the full circle
recovers the classical relative entropy of the probabilities,
with a deficit controlled by transition OPE coefficients and the
universal kernel of Eq.~\eqref{eq:m-kernel}. At equal mixing,
Eq.~\eqref{eq:large-half}, the same universal function $f_\Delta$
appears in both limits, multiplying combinations of diagonal and
off-diagonal matrix elements of local operators, respectively.

There is no universal ordering between the leading power-law
exponents in the two limits. The examples studied in this paper
realize all three possibilities: the small-interval exponent can
be larger than, equal to, or smaller than the large-interval
exponent. Thus, how rapidly two states become indistinguishable
on a shrinking interval need not determine how rapidly they
become distinguishable as the interval approaches the full circle.
In the language of quantum error correction, these two limits
describe two sources of coherent-information loss under erasure, Eq.~\eqref{eq:qec-exponent}. Either contribution can dominate the loss, as shown in Table~\ref{tab:qec}.

The leading contributions in both limits exhibit exchange symmetry,
which can be broken by subleading corrections, as the Ising lattice
data confirm. For the compact boson, the exchange symmetry holds
exactly, and the relative entropy for a pair of vertex states depends
only on the dimension of its transition operator. At
$\Delta_{L'}=1/2$, the problem reduces to a single fermionic mode,
which gives the exact answer Eq.~\eqref{eq:exact-integral} for
every interval size and mixing probability.

Several observations in the course of this work deserve further study.

\paragraph{The half-circle transition:} In the exact solution, the limit $y\to1$ is quadratic for $x<1/2$, logarithmically enhanced at $x=1/2$, and proportional to $(1-y)^{1/x}$ for $x>1/2$. The nonanalytic power follows from the modular spectral tail of the added fermion. For a general nonidentity primary and a vacuum source, Section~\ref{subsec:universality} gives a finite four-point representation of the Fisher metric for $x<1/2$, with dimension-dependent convergence at the endpoint. We conjecture the exponent $1/x$ above half the circle, with a dimension-dependent logarithmic factor. The general crossover function and the case of an excited source remain open.

\paragraph{Resummation near the endpoints in probability:} The large-interval expansion is nonuniform at both $y\to0$ and $y\to1$, where the kernel behaves as powers of $\log y$ and $\log(1-y)$. In the exact solution these logarithms are the first terms of a function that is analytic in $\epsilon$ at fixed $y$ and nonanalytic in $1-y$ at fixed $x$. The exact result shows that the competing OPE sectors, such as the four-junction words at $\Delta_{L'}=1/2$, reorganize into a single spectral integral. A direct resummation of the weighted replica sums in these limits would extend the exact result to pairs with $\Delta_{L'}\ne1/2$, where the rank-one Gaussian reduction is unavailable.

\paragraph{Modular Hamiltonians of mixtures:} For the rank-one problem the modular Hamiltonian of the interval mixture is quadratic in the fermion, but its kernel is nonlocal, because the added mode does not commute with the vacuum kernel. The relative entropy was computable through resolvents without diagonalizing it. A mixture of two coherent states is thus the simplest case in which the modular Hamiltonian of an interval is neither geometric nor a local deformation of the vacuum one. Its modular flow remains to be determined. The $y\leftrightarrow1-y$ symmetry of the mixture entropy, Eq.~\eqref{eq:ff-mixture-excess-entropy}, follows from the exchange symmetry of Section~\ref{subsec:chargediff}, under which the modular Hamiltonian transforms covariantly. Moreover, in the bosonic picture, the explicit form of the modular Hamiltonian of the reduced state corresponding to vertex operators in (\ref{eq:K-vertex-linear}) suggests that setting $e^{-K_{\gamma\bar{\gamma}}}=e^{-K_0}X$ and computing $X$ using the Baker--Campbell--Hausdorff (BCH) expansion might result in a better understanding of the modular Hamiltonian of the mixture for vertex operators.

\paragraph{A quantum information interpretation of the universal kernel:} A central result of this work is the universal function
$m_\Delta(\lambda)$ in Eq.~\eqref{eq:m-kernel},
\begin{equation*}
 m_\Delta(\lambda)
 =
 \frac{\sqrt{\lambda}}{\Gamma(2\Delta+2)}
 \left|\Gamma\left(\Delta+1+
 \frac{i\log\lambda}{2\pi}\right)\right|^2
 \left[
 \frac12+\frac1\pi\operatorname{Im}
 \psi\left(\Delta+1+\frac{i\log\lambda}{2\pi}\right)
 \right],
\end{equation*}
where $\psi$ is the digamma function. This function encodes
the full dependence of the leading large-interval deficit
on the ratio of component probabilities
$\lambda=(1-y)/y$. At equal mixing, it reduces to
$m_\Delta(1)=2^{-2\Delta}f_\Delta$, revealing a connection
between the small- and large-interval expansions.
The exact free-boson solution independently reproduces
this function at $\Delta=1/2$ for arbitrary mixing probabilities.
The appearance of the same function $f_\Delta$ in both limits at equal mixing suggests a common information-theoretic origin. It would be interesting to derive the general kernel
$m_\Delta(\lambda)$ directly from a perturbative expansion around perfectly distinguishable states, without invoking the replica trick.

\paragraph{Subleading contributions to the large-interval relative entropy:}
The subleading contributions calculated in this work are in good agreement with our high-precision numerical results.
For large intervals, the discrepancies between the analytical
and numerical subleading coefficients are within $4.2\%$ for the compact boson and $4.7\%$ for the Ising CFT at $l=12$, which we attribute to finite-size effects and higher-order corrections omitted from the fits. There are, in fact, additional subleading coefficients that we have computed numerically but not analytically. This happens already in the Ising CFT for the vacuum--spin and spin--energy pairs, for which our analysis predicts
\begin{equation}
\mathcal D_{\Psi\Vert\Phi}(\epsilon,1/2)
=c_0\epsilon^{\frac{1}{4}}+c_1\epsilon^{\frac{1}{2}}+\cdots.
\end{equation}
While $c_0$ is known analytically, the numerical results in Table~\ref{tab:num-ising-large} provide tentative predictions for $c_1$. It would be interesting to calculate these coefficients
analytically and test the numerical predictions in the future. In particular, it would be interesting to understand whether the apparent exchange asymmetry of the subleading coefficients for the spin--energy pair persists in the continuum limit.

\paragraph{Exchange symmetry:}
For any pair of compact-boson vertex states, charge conjugation followed
by a common charge shift exchanges their reduced density matrices on an
interval. It follows that $S_{\Psi\|\Phi}(x,y)=S_{\Phi\|\Psi}(x,y)$ for
every interval fraction $x$ and every mixing weight $y$ assigned to the
source. This equality has a simple consequence for the problem of
recognizing the CFT vacuum from wavefunction data, as studied in the
entanglement bootstrap~\cite{LinMcGreevy2023,KimEtAl2025}. Suppose we
are given the unlabeled wavefunctions of the compact-boson vacuum and a
charged vertex state. Either choice of source yields the same relative
entropy, so comparing the two orderings cannot tell us which state is
the vacuum. Preliminary calculations suggest that the Ising vacuum and
the spin primary $\sigma$ also exhibit exchange symmetry. We leave the
details of the Ising calculation and the question of which other pairs
share this symmetry to future work.

\paragraph{Chiral conformal field theories and topological edge codes:}
It would be interesting to extend our calculation of relative entropy to
two-dimensional gapped topological phases whose physical boundaries support
chiral CFTs. This question is particularly relevant to the chiral edge quantum error correction codes
in Ref.~\cite{song2026approximatequantumerrorcorrection}. In that setup, we hope to extend the
analysis of coherent-information loss in Section \ref{sec:qec} to an erased region that
reaches into the bulk from one edge of a cylinder.
A new ingredient, however, is the topological superselection structure:
charged primary fields that connect different anyon sectors need not belong
to the algebra of physical local observables.
Chern--Simons replica surgery~\cite{DongFradkinLeighNowling2008} and an edge
description of the entanglement cut~\cite{WenMatsuuraRyu2016} may provide a
starting point for a direct bulk calculation.

\paragraph{Acknowledgments}

ZW thanks Tom Faulkner and Marius Junge for many insightful conversations. NL and JM's work is supported by the DOE grant DE-SC0025547, and the Templeton Foundation grant 63670 on “Emergence of time from chaos in operator algebras”. ZW's work was supported by the DOE award number DE-SC0015655, and the Heising-Simons Foundation under Grant 2024-4848. BS is supported by the IQUIST fellowship at UIUC, the  faculty startup grant of J.Y.L at the UIUC, and the IBM-Illinois Discovery Accelerator Institute.
We have used AI to find the exact result in Section~\ref{sec:exact}, edit the draft, write code for the numerical calculations in Section~\ref{sec:numerics}, and make figures. This work made use of the Illinois Campus Cluster, a computing resource that is operated by the Illinois Campus Cluster Program (ICCP) in conjunction with the National Center for Supercomputing Applications (NCSA) and which is supported by funds from the University of Illinois at Urbana-Champaign.

\FloatBarrier
\appendix

\section{Pure state relative entropy}\label{app:pure}
This appendix presents exact results for pure global states, which serve as inputs and cross-checks for the OPE results of the main text. Section~\ref{app:modular-identities} derives two exact modular-Hamiltonian relations that need no OPE truncation. Section~\ref{app:benchmarks} lists the known exact relative entropies of vertex, current, and Ising states, with their small- and large-interval expansions.

\subsection{Modular Hamiltonians and complementary intervals}
\label{app:modular-identities}
This subsection derives two exact relations that need no OPE truncation. The first relates the relative entropy on
an interval to that on its complement for pure global states. For a vacuum reference, it fixes the large-interval
answer of any primary state from the small-interval one. The second splits the relative entropy
to a mixture into a universal vacuum part and a state-dependent remainder.
We write $A_x$ for an interval of fraction $x$, so that its complement is
$A_{1-x}$, and $S_{A_x}$ for the relative entropy of states reduced to it.
For any two reduced states, write $K_\phi=-\log\phi$ (the modular, or
entanglement, Hamiltonian \cite{Haag:1992hx,Li_2008,Calabrese_2008}) and 
$\delta S_{{\rm vN},A}=S_{\rm vN}(\psi_A)-S_{\rm vN}(\phi_A)$. Then
\begin{equation}
 S_A(\psi\|\phi)=\tr[(\psi_A-\phi_A)K_{\phi,A}]-\delta S_{{\rm vN},A}.
 \label{eq:modular-relative}
\end{equation}
This follows from $S(\psi\|\phi)=-S_{\rm vN}(\psi)+\tr\psi K_\phi$ and
$S_{\rm vN}(\phi)=\tr\phi K_\phi$.
If both global states are pure, $\ket{\Psi}$ and $\ket{\Phi}$, with reduced states $\psi_A,\psi_{A^c}$ and $\phi_A,\phi_{A^c}$ on $A$ and its complement, then $\delta S_{{\rm vN},A}=\delta S_{{\rm vN},A^c}$. 
We define the global modular Hamiltonian $\widehat K_{\phi,A}=K_{\phi,A}-K_{\phi,A^c}$ and find
\begin{equation}
 S_{A^c}(\psi\|\phi)-S_A(\psi\|\phi)
 =-\langle\Psi|\widehat K_{\phi,A}|\Psi\rangle.
 \label{eq:full-modular-identity}
\end{equation}
Here the corresponding term $\langle\Phi|\widehat K_{\phi,A}\ket{\Phi}$
in the pure reference state $\ket{\Phi}$ has been dropped: it vanishes
because the complementary entropies of a pure state agree.

For the vacuum on the circumference-$2\pi$ cylinder and
$A=(-\theta,\theta)$, $\theta=\pi x$, the geometric expression is
\begin{equation}
 K_{0,A}=2\pi\int_{-\theta}^{\theta}du\,
 \frac{\cos u-\cos\theta}{\sin\theta}\,T_{00}(u)
 +\hbox{normalization constant}.
 \label{eq:vacuum-modular-integral}
\end{equation}
Here $T_{00}=T+\bar T$ is the energy density on the cylinder, in the normalization of Eq.~\eqref{eq:K0-boson}.
For $\theta\to0$ the weight function reduces to the flat-space result for a small interval,
\begin{equation}
 K_{0,A}\to\pi\int_{-\theta}^{\theta}du\,\frac{\theta^2-u^2}{\theta}\,T_{00}(u),
\end{equation}
which is the standard form of the vacuum modular Hamiltonian of an interval.
A primary state of dimension $\Delta_\Psi$ has the uniform excess energy density $\Delta_\Psi/2\pi$ on the cylinder. Let $\Delta\langle K_{0,A}\rangle_\Psi=\langle K_{0,A}\rangle_\Psi-\langle K_{0,A}\rangle_0$ denote the resulting excess of the modular energy. The weight in Eq.~\eqref{eq:vacuum-modular-integral} integrates to $2(1-\theta\cot\theta)$, so
\begin{equation}
 \Delta\langle K_{0,A}\rangle_\Psi
 =2\Delta_\Psi F(x), \qquad F(x)\equiv1-\pi x\cot(\pi x).
 \label{eq:vacuum-modular-energy}
\end{equation}
Combining Eqs.~\eqref{eq:full-modular-identity} and \eqref{eq:vacuum-modular-energy}, that is, purity and the vacuum modular Hamiltonian, gives for any primary state the exact complement relation
\begin{equation}
 S_{A_{1-\epsilon}}(\rho_\Psi\|\rho_0)
 -S_{A_\epsilon}(\rho_\Psi\|\rho_0)
 =2\Delta_\Psi\pi\cot(\pi\epsilon).
 \label{eq:vacuum-complement}
\end{equation}
To see this, take $A$ to have fraction $\epsilon$. Then
$-\langle\Psi|\widehat K_{0,A}|\Psi\rangle=2\Delta_\Psi[F(1-\epsilon)-F(\epsilon)]$, and
$F(1-\epsilon)-F(\epsilon)=\pi\cot(\pi\epsilon)$.
The entropy differences cancel between complementary intervals, and only the modular-energy difference remains.
The relation fixes the large-interval expansion against the vacuum from the
small-interval result, including the leading divergence
$2\Delta_\Psi/\epsilon$.
 For another pure excited reference state, the complementary-interval identity Eq.~(\ref{eq:full-modular-identity}) remains valid, but the full corresponding modular Hamiltonian is not generally known. For a mixed global reference, the purity assumption underlying Eq.~(\ref{eq:full-modular-identity}) no longer applies. This argument gives no general
divergence formula for a different excited reference or for a reference
mixture, where the fixed-integer-replica OPE truncation can be
nonuniform near $n=1$.

We now turn to the second relation, which splits the relative entropy to a mixture into a vacuum part and a state-dependent remainder. For the binary reference $\rho_y$ of Eq.~\eqref{eq:binary-definition}, it reads
\begin{align}
 S_A(\rho_\Psi\|\rho_y)={}&
 S_{\rm vN}(\rho_0)-S_{\rm vN}(\rho_\Psi)
 +2\Delta_\Psi F(x)+\tr\rho_\Psi(K_{\rho_y}-K_0).
 \label{eq:mixture-modular-separation}
\end{align}
This follows from $S_A(\rho_\Psi\|\rho_y)=-S_{\rm vN}(\rho_\Psi)+\tr\rho_\Psi K_{\rho_y}$.
One writes $K_{\rho_y}=K_0+(K_{\rho_y}-K_0)$, and uses Eq.~\eqref{eq:vacuum-modular-energy} and
$\tr\rho_0K_0=S_{\rm vN}(\rho_0)$.
This form does not require the modular Hamiltonian of the mixture to be local.

\subsection{Exact results for pure state relative entropies}
\label{app:benchmarks}\label{app:component-expansions}
We list several known exact relative entropies between pure states of primaries, which serve as reference values for the
small- and large-interval expansions derived in this work \cite{Lashkari_2014,Lashkari_2016,S_rosi_2016,Ruggiero_2017,Nakagawa_2017}. Their small-interval limits provide independent
checks of the coefficients derived in
Sec.~\ref{sec:short}, while their large-interval
behavior illustrates the distinction between
pure-component and fixed-weight mixture
relative entropies derived in Sec.~\ref{sec:large}. 

For free-boson vertex states one has
\begin{equation}
 S_A(\rho_{\alpha,\bar\alpha}\|\rho_{\beta,\bar\beta})
 =2\Delta_{\alpha\beta}\,F(x),
 \qquad \Delta_{\alpha\beta}=\frac{1}{2}\big[(\alpha-\beta)^2+(\bar\alpha-\bar\beta)^2\big].
 \label{eq:vertex-component}
\end{equation}
For the special charge separation $\Delta_{\alpha\beta}=1/2$, Eq.~\eqref{eq:vertex-component} is also the $y\to0$ limit of the exact free-fermion result Eq.~\eqref{eq:exact-integral} at fixed interval size.
Expanding it in small $x$, we obtain
\begin{equation}
    S_A(\rho_{\alpha,\bar{\alpha}}\|\rho_{\beta,\bar{\beta}})=\frac{2\Delta_{\alpha\beta}(\pi x)^2}{3}+O(x^4).
\end{equation}
The leading term agrees with
Eq.~\eqref{eq:short-summary}: the dimension-one
currents $J$ and $\bar J$ have squared
OPE-coefficient differences summing to
$2\Delta_{\alpha\beta}$, and $f_1=1/3$. The correlators factorize into holomorphic and
antiholomorphic parts, which gives the two terms in
Eq.~\eqref{eq:vertex-component}. This additivity must not be applied separately to
the two chiral factors of an incoherent mixture, which need not be a tensor
product.

Let $\rho_J$ be the reduced state of the dimension-one current state $\ket{J}$, with $J=i\partial\varphi$ normalized as in Sec.~\ref{sec:exact}. With $\psi$ the digamma function, the current-state result is
\begin{align}
 S_A(\rho_J\|\rho_0)=2\Big[
 &F(x)+\log(2\sin\pi x)+\psi\bigl(\tfrac12\csc(\pi x)\bigr)+\sin(\pi x)\Big].
 \label{eq:current-component}
\end{align}
Let $\rho_\eps$ and $\rho_\sigma$ be the reduced states of the Ising energy and spin primaries. The energy state has the same relative entropy to the vacuum as the
chiral current, Eq.~\eqref{eq:current-component} \cite{Ruggiero_2017,Nakagawa_2017}. We then have
\begin{equation}
 S_A(\rho_J\|\rho_0) =S_A(\rho_\eps\|\rho_0)
 =\frac8{15}(\pi x)^4-\frac{32}{45}(\pi x)^6+O(x^8).
 \label{eq:ising-component-benchmark}
\end{equation}
This checks Eqs.~\eqref{eq:short-stress} and \eqref{eq:short-stress-six}, derived in
Appendix~\ref{app:stress-derivation}. 

For the Ising spin state,
\begin{align}
 S_A(\rho_\sigma\|\rho_0)&=S_A(\rho_0\|\rho_\sigma)
 =\tfrac14F(x),\nonumber\\
 S_A(\rho_\eps\|\rho_\sigma)
 &=S_A(\rho_\eps\|\rho_0)+S_A(\rho_0\|\rho_\sigma).
 \label{eq:ising-component-spin}
\end{align}
Expanding the above identities at small $x$,
we obtain
\begin{align}
S_A(\rho_\sigma\|\rho_0)
&=S_A(\rho_0\|\rho_\sigma)
=\frac{(\pi x)^2}{12}
+\frac{(\pi x)^4}{180}
+O(x^6)\\
S_A(\rho_\eps\|\rho_\sigma)&=\frac{(\pi x)^2}{12}+\frac{97}{180}(\pi x)^4+O(x^6).
\end{align}
The leading coefficients of both Ising spin
results agree with
Eq.~\eqref{eq:short-binary} in the
pure-reference limit $y\to0$.
Indeed, $\Delta_\eps=1$,
$C_{\sigma\sigma\eps}=1/2$, and
$C_{00\eps}=C_{\eps\eps\eps}=0$ give
$f_1(C_{\sigma\sigma\eps})^2=1/12$.

The exact results are also needed near $x=1$. Since $\cot(\pi(1-\epsilon))=-\cot(\pi\epsilon)$,
the function $F$ acquires a pole $1/\epsilon$ plus a regular series in $\epsilon$.
The exact results also determine the
large-interval behavior of the corresponding
pure-component relative entropies. With
$\epsilon=1-x$, we obtain
\begin{align}
S_A(\rho_{\alpha,\bar\alpha}\|
  \rho_{\beta,\bar\beta})
={}&\frac{2\Delta_{\alpha\beta}}{\epsilon}
-\frac{2\Delta_{\alpha\beta}\pi^2}{3}\epsilon
+\frac{2\Delta_{\alpha\beta}\pi^2}{3}\epsilon^2
+O(\epsilon^3),\\
S_A(\rho_J\|\rho_0)
=S_A(\rho_\eps\|\rho_0)
={}&\frac2\epsilon-\frac{2\pi^2}{3}\epsilon
+O(\epsilon^3),\\
S_A(\rho_\sigma\|\rho_0)
=S_A(\rho_0\|\rho_\sigma)
={}&\frac1{4\epsilon}
-\frac{\pi^2}{12}\epsilon
+\frac{\pi^2}{12}\epsilon^2
+O(\epsilon^3),\\
S_A(\rho_\eps\|\rho_\sigma)
={}&\frac9{4\epsilon}
-\frac{3\pi^2}{4}\epsilon
+\frac{\pi^2}{12}\epsilon^2
+O(\epsilon^3).
\end{align}
For vacuum reference, these expansions also
follow from the complementary-interval
identity~\eqref{eq:vacuum-complement}.
Unlike the fixed-probability mixture limit
studied in Sec.~\ref{sec:large} for which the relative entropy
approaches the finite value $-\log y$, these
pure-component relative entropies diverge
as $\epsilon\to0$.

\section{Relative entropy replica trick}
\label{app:normalization}
The replica construction of
Sec.~\ref{sec:setup} places the
state-creating operators on different
sheets. To evaluate their OPEs in a common
coordinate system, we map the branched
surface to the complex plane. Keeping
track of the conformal factors for each
insertion then fixes the normalization
of replica words. 
This appendix gives the explicit uniformizing map of Sec.~\ref{sec:setup}, the resulting same-state normalization factors $D_{i,n}$, and the weight ratio $\lambda_n$. These enter the replica sums of Secs.~\ref{sec:short} and \ref{sec:large} and of Appendices~\ref{app:short} and \ref{app:continuation}.

For the cylinder coordinate $u$, the uniformizing conformal map onto the complex plane is
\begin{equation}
 z_{k,n}(u)=e^{2\pi i k/n}
 \left[\frac{\sin((u-\pi x)/2)}{\sin((u+\pi x)/2)}\right]^{1/n}.
 \label{eq:uniformization}
\end{equation}
With $u=\xi+i\tau$, the limits $\tau\to-\infty$ and $\tau\to+\infty$ give
$z^-_{k,n}$ and $z^+_{k,n}$ of Eq.~\eqref{eq:replica-points}.
Concretely, the bracket tends to $e^{\pm i\pi x}$ as $\tau\to\pm\infty$, so
$z_{k,n}\to e^{i\pi(2k\pm x)/n}$. The distance between the two insertions of one sheet is then
$2\sin(\pi x/n)$, which gives the factor $2\pi x/n$ used in Sec.~\ref{sec:short}. The distance from $z^+_{k,n}$ to
$z^-_{k+1,n}$ is $2\sin(\pi\epsilon/n)$.
The two steps of this map, $\zeta$ followed by $z=\zeta^{1/n}$, are shown in Fig.~\ref{fig:uniformization} of Sec.~\ref{sec:setup}.

\begin{figure}[tb]\centering
\begin{tikzpicture}[scale=1.0,>=Stealth,font=\footnotesize]
\begin{scope}
 \draw[gray!55] (0,0) circle (1.4);
 \fill[black] (36:1.4) circle (2.4pt); \draw[fill=white] (-36:1.4) circle (2.4pt);
 \node[anchor=west] at (36:1.55) {$\Psi_i^*$ at $e^{i\pi x}$};
 \node[anchor=west] at (-36:1.55) {$\Psi_i$ at $e^{-i\pi x}$};
 \draw[blue!65!black,thick] (36:1.4)--(-36:1.4);
 \node[blue!65!black,anchor=east] at (1.05,0) {$2\sin\pi x$};
 \node at (0,-2.0) {(a) $n=1$};
\end{scope}
\begin{scope}[xshift=6.5cm]
 \draw[gray!55] (0,0) circle (1.4);
 \foreach \k in {0,1,2}{\draw[gray!40,dashed] (0,0)--({120*\k+60}:1.4);}
 \foreach \k in {0,1,2}{
  \fill[black] ({120*\k+12}:1.4) circle (2.4pt);
  \draw[fill=white] ({120*\k-12}:1.4) circle (2.4pt);
 }
 \node[anchor=west,font=\scriptsize] at (12:1.5) {$z^+_{0,n}$};
 \node[anchor=west,font=\scriptsize] at (-12:1.5) {$z^-_{0,n}$};
 \node[anchor=south,font=\scriptsize] at (108:1.5) {$z^-_{1,n}$};
 \draw[blue!65!black,thick] (12:1.4)--(-12:1.4);
 \node[blue!65!black,anchor=west] at (0:2.3) {$2\sin\frac{\pi x}{n}$};
 \draw[black,thick,dash pattern=on 2.5pt off 2pt] (12:1.4)--(108:1.4);
 \node[anchor=south west] at (60:1.3) {$2\sin\frac{\pi\epsilon}{n}$};
 \node at (0,-2.0) {(b) $n=3$};
\end{scope}
\end{tikzpicture}
\caption{The same-state normalization $D_{i,n}(x)$ of Eq.~\eqref{eq:same-state-factor}, for $x=0.2$. (a) On the one-sheeted surface the two insertions of a state sit at $e^{\mp i\pi x}$, at distance $2\sin\pi x$. (b) On $\Sigma_n$ the same pair sits at $z^\mp_{k,n}$, at distance $2\sin(\pi x/n)$, and the Jacobian of $z=\zeta^{1/n}$ supplies a factor $1/n$ per insertion. The ratio of the two configurations, raised to the power $\Delta_i$, is $D_{i,n}$. In the large-interval limit the insertions that approach each other are $z^+_{k,n}$ and $z^-_{k+1,n}$ (dashed), at distance $2\sin(\pi\epsilon/n)$, which is why $x$ is replaced by $\epsilon$ in Eq.~\eqref{eq:normalization-derivative}.}
\label{fig:normalization}
\end{figure}
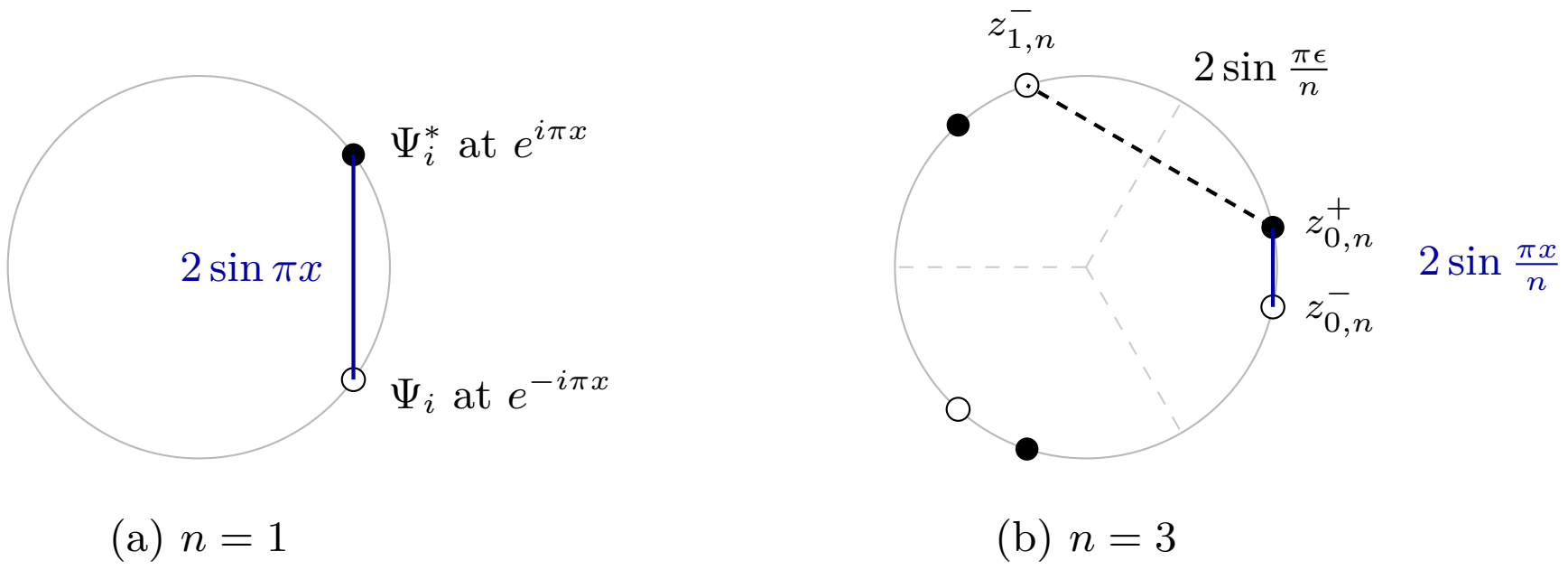

For a primary $(h_i,\bar h_i)$, every
insertion carries $(\partial_u z)^{h_i}(\partial_{\bar u}\bar z)^{\bar h_i}$,
where $\partial_uz\propto z\sin(\pi x)/[n\sin\frac{u-\pi x}{2}\sin\frac{u+\pi x}{2}]$;
the $\tau$-dependent part of this factor is independent of $n$ and cancels
against the one-sheeted normalization.
The normalization of each state is its two-point function on the
one-sheeted cylinder. These factors must be retained separately for
each letter of a replica word. A normalized same-state pair has identity
coefficient
\begin{equation}
 D_{i,n}(x)=\left[\frac{n\sin(\pi x/n)}{\sin(\pi x)}\right]^{-2\Delta_i},
 \qquad D_{i,1}(x)=1.
 \label{eq:same-state-factor}
\end{equation}
Figure~\ref{fig:normalization} shows the two configurations whose ratio defines $D_{i,n}$.

The exponent $\Delta_i$ is the dimension of the external state,
not that of an exchanged operator. In the large-interval limit, where transition OPEs dominate, replace $x$ by $\epsilon$, since $\sin\pi x=\sin\pi\epsilon$ and the distance
from $z^+_{k,n}$ to $z^-_{k+1,n}$ is $2\sin(\pi\epsilon/n)$. In particular,
\begin{equation}
 \left.\partial_nD_{i,n}(\epsilon)\right|_{n=1}
 =-2\Delta_iF(\epsilon),
 \label{eq:normalization-derivative}
\end{equation}
where $F$ is defined in Eq.~\eqref{eq:vacuum-modular-energy}.
The derivative Eq.~\eqref{eq:normalization-derivative} follows from
\begin{equation}
 \partial_n\log\big[n\sin(\pi x/n)\big]_{n=1}=1-\pi x\cot(\pi x)=F(x).
\end{equation}
Spin-dependent angular phases of the OPE contractions cancel the
corresponding Jacobian phases when the same branch convention is
used in the full word. One should not discard the phases in a plane
correlator before this cancellation.
For vertex states the cancellation is shown in Appendix~\ref{app:exact}.

For a binary word with source $\Psi$ on sheet zero, the weight of a
word with $m$ letters $\Phi$ is $y^{n-1-m}(1-y)^m$.
The large-interval ratio between the same-state normalization of this
block and the uniform source word is
$[D_{\Phi,n}(\epsilon)/D_{\Psi,n}(\epsilon)]^m$, since each letter $i$
contributes $D_{i,n}$.
Together with the probability ratio,
this defines the effective weight of
one block letter relative to the source,
\begin{equation}
 \lambda_n(\epsilon)=\frac{1-y}{y}
 \frac{D_{\Phi,n}(\epsilon)}{D_{\Psi,n}(\epsilon)},
 \qquad\lambda_1=(1-y)/y.
 \label{eq:lambda-definition}
\end{equation}

 \section{Small-interval expansion for relative entropy of mixtures}\label{app:short}
This appendix contains the derivations behind the universal terms in the small-interval relative entropy of mixtures in Sec.~\ref{sec:short}.
Section~\ref{app:short-twopoint} shows how summing over the ensemble before
continuing in $n$ reduces the two-point sector to $(C_{\mathbf p}^L-C_{\mathbf q}^L)^2$, which proves
Eq.~\eqref{eq:short-summary}. Section~\ref{app:short-cubic-kernel} derives the universal cubic term
Eq.~\eqref{eq:short-cubic-general}.
We derive the
midpoint OPE for arbitrary external weights
(Sec.~\ref{appendix: general midpoint OPE}), which also supplies the transition-OPE coefficients used in Appendix~\ref{app:ising-block}. Specializing to same-state OPEs in Appendix~\ref{appendix: level two descendants}, where we compute the level-two term
Eq.~\eqref{eq:descendant-two} and the mixed $T\mO_L\mO_L$ term, hence
Eq.~\eqref{eq:short-family}. The stress-tensor family through $x^6$,
Eq.~\eqref{eq:short-stress-six}, is verified in Sec.~\ref{app:stress-derivation}, and
Sec.~\ref{app:short-ordering} assembles all sectors into the ordering of
Table~\ref{tab:small-x-contributions}. 

\subsection{Leading order contribution}\label{app:short-twopoint}

Eq.~\eqref{eq:short-summary} follows from the two-point sector, which we treat at leading order in $x$. Corrections in $x$ are treated in Sec.~\ref{appendix: level two descendants}. Here $D_{i,n}(x)$ is the same-state factor Eq.~\eqref{eq:same-state-factor} and, for a fixed exchanged field $\mO_L$ of dimension $\Delta_L$, we set
\begin{equation}
 X_{\mathbf p}(n)=\sum_i p_iD_{i,n}(x),\qquad
 Z_{\mathbf p}(n)=\sum_i p_iD_{i,n}(x)C_i^L,
 \label{eq:XY}
\end{equation}
and define $X_{\mathbf q},Z_{\mathbf q}$ in the same way. Introduce
\begin{equation}
 \mathcal S_2(n,\Delta_L)=\frac n2\sum_{r=1}^{n-1}
 [2\sin(\pi r/n)]^{-2\Delta_L}.
 \label{eq:short-sine-sum-app}
\end{equation}
We first consider the numerator of Eq.~(\ref{eq:replica}). Expanding the
mixture into ordered replica words gives
\begin{equation}
\rho_{\mathbf p}^{\,n}
=
\sum_{w_0,\ldots,w_{n-1}}
\left(\prod_{k=0}^{n-1}p_{w_k}\right)
\rho_{w_0}\rho_{w_1}\cdots\rho_{w_{n-1}}.
\end{equation}
The identity contribution to the normalized
replica correlator factorizes over the sheets:
\begin{equation}
\sum_{\mathbf w}
\prod_{k=0}^{n-1}
p_{w_k}D_{w_k,n}
=
\left(\sum_i p_iD_{i,n}\right)^n
=X_{\mathbf p}^n.
\end{equation}
The first nonvanishing correction comes from
two insertions of the exchanged field
$\mO_L$ on distinct sheets $j$ and $k$.
Summing over all replica words gives
\begin{align}
\sum_{\mathbf w}
\left(\prod_{\ell=0}^{n-1}
p_{w_\ell}D_{w_\ell,n}\right)
C_{w_j}^L C_{w_k}^L
&=
\left(\sum_i p_iD_{i,n}\right)^{n-2}
\left(\sum_i p_iD_{i,n}C_i^L\right)^2
\nonumber\\
&=X_{\mathbf p}^{n-2}Z_{\mathbf p}^2.
\end{align}
Thus the dependence on the individual component
states enters only through the weighted averages
$X_{\mathbf p}$ and $Z_{\mathbf p}$.
Summing over the pairs of sheets with the
two-point kernel
$[2\sin(\pi(j-k)/n)]^{-2\Delta_L}$
then gives
\begin{align}
 \frac{\tr\rho_{\mathbf p}^n}{\tr \rho_0^n}&=X_{\mathbf p}^n
 \left[1+\left(\frac{2\pi x}{n}\right)^{2\Delta_L}
 \mathcal S_2(n,\Delta_L)\frac{Z_{\mathbf p}^2}{X_{\mathbf p}^2}
 +\cdots\right].\label{eq:short-numerator}
\end{align}
For the denominator of Eq.~(\ref{eq:replica}),
$\operatorname{tr}(\rho_{\mathbf p}
\rho_{\mathbf q}^{n-1})$,
the distinguished sheet $0$ belongs to
$\rho_{\mathbf p}$, whereas the remaining
$n-1$ sheets belong to $\rho_{\mathbf q}$.
The identity contribution is therefore
$X_{\mathbf p}X_{\mathbf q}^{n-1}$.
At the two-point level, there are two
possibilities: a pair containing sheet $0$,
or a pair entirely within the reference
ensemble.
The corresponding sums over sheet positions are
\begin{align}
\sum_{k=1}^{n-1}
\frac{1}{[2\sin(\pi k/n)]^{2\Delta_L}}
&=\frac{2}{n}\mathcal S_2(n,\Delta_L),
\\
\sum_{1\le j<k\le n-1}
\frac{1}{[2\sin(\pi(k-j)/n)]^{2\Delta_L}}
&=\left(1-\frac{2}{n}\right)
\mathcal S_2(n,\Delta_L).
\end{align}
The ensemble sums for these two cases
factorize as
$Z_{\mathbf p}Z_{\mathbf q}X_{\mathbf q}^{n-2}$
and
$X_{\mathbf p}Z_{\mathbf q}^2X_{\mathbf q}^{n-3}$,
respectively.
After dividing by the identity contribution,
we obtain
\begin{align}
 \frac{\tr(\rho_{\mathbf p}\rho_{\mathbf q}^{n-1})}{\tr\rho_0^n}&=X_{\mathbf p}X_{\mathbf q}^{n-1}
 \Bigg[1+\left(\frac{2\pi x}{n}\right)^{2\Delta_L}
 \mathcal S_2(n,\Delta_L)
 \left(\frac{2Z_{\mathbf p}Z_{\mathbf q}}{nX_{\mathbf p}X_{\mathbf q}}
       +\left(1-\frac2n\right)\frac{Z_{\mathbf q}^2}{X_{\mathbf q}^2}\right)
 +\cdots\Bigg].\label{eq:short-denominator}
\end{align}
Taking the ratio of the two replica traces
and expanding its logarithm, we find
\begin{align}
\log\mathcal F_n
={}&(n-1)\log\frac{X_{\mathbf p}}{X_{\mathbf q}}+\left(\frac{2\pi x}{n}\right)^{2\Delta_L}
\mathcal S_2(n,\Delta_L)
\Bigg[
\frac{Z_{\mathbf p}^2}{X_{\mathbf p}^2}
-\frac{2}{n}
\frac{Z_{\mathbf p}Z_{\mathbf q}}
{X_{\mathbf p}X_{\mathbf q}}
-\left(1-\frac{2}{n}\right)
\frac{Z_{\mathbf q}^2}{X_{\mathbf q}^2}
\Bigg]+\cdots.
\end{align}
At $n=1$, the normalization factors satisfy
$X_{\mathbf p}(1)=X_{\mathbf q}(1)=1$, while
$Z_{\mathbf p}(1)=C_{\mathbf p}^L$ and
$Z_{\mathbf q}(1)=C_{\mathbf q}^L$.
Furthermore,
$\mathcal S_2(1,\Delta_L)=0$.
Consequently, derivatives of the
normalization factors and of the coefficients
multiplying $\mathcal S_2$ do not contribute
to the replica derivative at this order.
The bracket evaluated at $n=1$ becomes
$(C_{\mathbf p}^L-C_{\mathbf q}^L)^2$.
Using
$\mathcal S_2'(1,\Delta_L)=2^{-2\Delta_L}f_{\Delta_L}$ (see \cite{calabrese2011entanglement, S_rosi_2018} and Appendix \ref{app:kernel} for details),
we finally obtain
\begin{align}
S_A(\rho_{\mathbf p}\|\rho_{\mathbf q})
={}&f_{\Delta_L}
(C_{\mathbf p}^L-C_{\mathbf q}^L)^2
(\pi x)^{2\Delta_L}+\cdots.
\end{align}
Summing over the primaries $\mO_L$ reproduces
Eq.~\eqref{eq:short-summary}.

\subsection{The cubic kernel}\label{app:short-cubic-kernel}
The cubic contribution in Eq.~\eqref{eq:short-cubic-general} comes from three nonidentity insertions on distinct replica sheets. We show how their replica sum reduces to an integral over modular time, determine its sign, and then evaluate the integral explicitly.
Let $\mathcal T_{n,LMN}$ be the replica sum for three insertions of nonidentity scalar primaries
$\mathcal O_L,\mathcal O_M,\mathcal O_N$, with the ordered-label conventions of Eq.~\eqref{eq:short-cubic-general}. 
Define
$\Sigma=\Delta_L+\Delta_M+\Delta_N$ and
\begin{equation}
\kappa_N=\Delta_L+\Delta_M-\Delta_N,\quad
\kappa_L=\Delta_M+\Delta_N-\Delta_L,\quad
\kappa_M=\Delta_N+\Delta_L-\Delta_M.
\end{equation}
The corresponding three-point replica sum is
\begin{equation}
\mathcal T_{n,LMN}
=\frac16
\sum_{\substack{k_1,k_2,k_3=0\\
k_a\ne k_b\ (a\ne b)}}^{n-1}
\frac{
1
}{
\left|\sin\frac{\pi(k_1-k_2)}n\right|^{\kappa_N}
\left|\sin\frac{\pi(k_2-k_3)}n\right|^{\kappa_L}
\left|\sin\frac{\pi(k_3-k_1)}n\right|^{\kappa_M}
}.
\end{equation}
The factor $1/6$ accounts for permutations of
the three sheet positions, consistently with
the ordered sum over field labels in
Eq.~\eqref{eq:short-cubic-general}.
Its derivative at $n=1$ determines the
universal cubic coefficient $f_{LMN}$.

To analytically continue the replica sum, we
use the modular-flow representation of
Ref.~\cite{S_rosi_2018}.
Writing $u=s_2-s_1$, the relevant regulated
three-point kernel is
\begin{align}
\mathcal H_{LM|N}(s_1,s_2)
={}&
\frac{i}{
\cosh^{\kappa_M+1}(s_1/2)
\cosh^{\kappa_L+1}(s_2/2)
\sinh(u/2)
[(i\sinh(u/2))^2]^{\kappa_N/2}}.
\end{align}
The auxiliary integral and the integral
containing the relative modular-time factor
are then
\begin{align}
\mathcal J_{LMN}
&=\int_{\mathbb R^2}ds_1\,ds_2\,
\mathcal H_{LM|N}(s_1,s_2),\\
\mathcal I_{LM|N}
&=\int_{\mathbb R^2}ds_1\,ds_2\,
\frac{iu}{2\pi}\,
\mathcal H_{LM|N}(s_1,s_2).
\end{align}
The latter factor arises in the replica
derivative. The singularity at $u=0$ is treated with the
regulated contour prescription below.
This prescription fixes
the branch for non-integer $\kappa_N$ and is
preserved under the contour deformation
$u\to u+i\pi$. We first work in the open
domain $\kappa_L,\kappa_M,\kappa_N>-1$, where these transforms and the
integration by parts converge. Outside this domain, the resulting
coefficient is defined by regulated analytic continuation in the dimensions (see  \cite{S_rosi_2018} for details).
The modular Fourier transform is
\begin{equation}
 \mathcal G_a(\omega)=\int_{-\infty}^{\infty}
 \frac{e^{i\omega s}\,ds}{\cosh^{a+1}(s/2)}
 =\frac{2^{a+1}\Gamma(\frac{a+1}{2}+i\omega)
 \Gamma(\frac{a+1}{2}-i\omega)}{\Gamma(a+1)}.
 \label{eq:fourier-kernel}
\end{equation}
To factorize the two modular-time integrals,
we introduce a Fourier representation of
$\delta(u-s_2+s_1)$.
Deforming the regulated relative-time contour
by $u\to u+i\pi$ converts the hyperbolic sine
kernel into a hyperbolic cosine kernel and
produces the factor $e^{-\pi\omega}$.
The three integrations then factorize into
the Fourier transforms $\mathcal G_a(\omega)$
defined above, giving
\begin{equation}
 \mathcal J_{LMN}
 =\int_{-\infty}^{\infty}\frac{d\omega}{2\pi}
 e^{-\pi\omega}\mathcal G_{\kappa_N}(\omega)
 \mathcal G_{\kappa_L}(\omega)\mathcal G_{\kappa_M}(\omega).
 \label{eq:J-three-Fourier}
\end{equation}
The relative modular-time factor $iu/(2\pi)$
in $\mathcal I_{LM|N}$ becomes a Fourier derivative,
giving
\begin{align}
\mathcal I_{LM|N}
={}&\frac{1}{2\pi}\int_{-\infty}^{\infty}
\frac{d\omega}{2\pi}\,
\mathcal G_{\kappa_M}(\omega)
\mathcal G_{\kappa_L}(\omega)
\partial_\omega\left[
e^{-\pi\omega}\mathcal G_{\kappa_N}(\omega)
\right].
\end{align}
Writing
$P(\omega)=\mathcal G_{\kappa_N}(\omega)
\mathcal G_{\kappa_L}(\omega)
\mathcal G_{\kappa_M}(\omega)$,
the three cyclic contributions satisfy
\begin{align}
\mathcal I_{LM|N}+\mathcal I_{MN|L}
+\mathcal I_{NL|M}
&=\frac{1}{2\pi}
\int_{-\infty}^{\infty}\frac{d\omega}{2\pi}
e^{-\pi\omega}
\left[P'(\omega)-3\pi P(\omega)\right]
\nonumber\\
&=-\mathcal J_{LMN},
\end{align}
where the last equality follows by integration
by parts, with vanishing boundary terms.
The cyclic identity therefore fixes the relative sign and reduces the
replica derivative to the single integral $\mathcal J_{LMN}$.
We next evaluate this integral to obtain the explicit cubic coefficient.

\paragraph{Evaluation of the three-point integral:}
\label{app:cubic-bessel-proof}
The Fourier representation of $\mathcal J_{LMN}$ can be evaluated using
Bessel transforms. We first take $\kappa_N$ to be an even nonnegative
integer, so that the regulated relative-time kernel has no additional
branch ambiguity. With $s_i=2\operatorname{arctanh}(2v_i)$, its contour
representation becomes
\begin{equation}
 \mathcal J_{LMN}=i^{\kappa_N+1}2^{3-\kappa_N}
 \int_{-1/2}^{1/2}dv_1\int_{-1/2}^{1/2}dv_2\,
 \frac{(1-4v_1^2)^{\Delta_L}(1-4v_2^2)^{\Delta_M}}
 {(v_2-v_1+i0^+)^{\kappa_N+1}}.
 \label{eq:cubic-v-contour}
\end{equation}
Fourier transforming the singular relative coordinate uses
\begin{equation}
 \int_{-\infty}^{\infty}du\,
 \frac{e^{ipu}}{(u+i0^+)^{\kappa_N+1}}
 =-\frac{2\pi i^{\kappa_N+1}}{\Gamma(\kappa_N+1)}p^{\kappa_N}\Theta(-p).
 \label{eq:cubic-singular-Fourier}
\end{equation}
For the remaining factors define
\begin{align}
 W_\Delta(p)&=\int_{-1/2}^{1/2}dv\,(1-4v^2)^\Delta e^{-ipv}
 \nonumber\\
 &=2^{2\Delta}\sqrt\pi\Gamma(\Delta+1)
 p^{-\Delta-1/2}J_{\Delta+1/2}(p/2).
 \label{eq:cubic-W-transform}
\end{align}
Here $J_\nu$ is the Bessel function of the first kind. The integral reduces to
\begin{equation}
 \mathcal J_{LMN}=\frac{2^{3-\kappa_N}}{\Gamma(\kappa_N+1)}
 \int_0^\infty dp\,p^{\kappa_N} W_{\Delta_L}(p)W_{\Delta_M}(p).
 \label{eq:cubic-Bessel-integral}
\end{equation}
Substituting $W_{\Delta_L}(p)$ and
$W_{\Delta_M}(p)$ into
Eq.~\eqref{eq:cubic-Bessel-integral},
and using
$\kappa_N-\Delta_L-\Delta_M=-\Delta_N$,
the change of variables $p=2t$ gives
\begin{align}
\mathcal J_{LMN}
={}&\frac{
2^{3+\Delta_L+\Delta_M}\pi
\Gamma(\Delta_L+1)\Gamma(\Delta_M+1)
}{\Gamma(\kappa_N+1)}\int_0^\infty dt\,
t^{-\Delta_N-1}
J_{\Delta_L+1/2}(t)
J_{\Delta_M+1/2}(t).
\end{align}
The remaining integral is of
Weber--Schafheitlin type,
\begin{equation}
 \int_0^\infty dt\,t^{-\Delta_N-1}
 J_{\Delta_L+1/2}(t)J_{\Delta_M+1/2}(t)
 =\frac{\Gamma(\Delta_N+1)\Gamma((\kappa_N+1)/2)}
 {2^{\Delta_N+1}\Gamma(1+\kappa_L/2)\Gamma(1+\kappa_M/2)
 \Gamma((\Sigma+3)/2)}.
 \label{eq:cubic-Weber-Schafheitlin}
\end{equation}
The duplication formula for $\Gamma(\kappa_N+1)$ now gives
\begin{equation}
\mathcal J_{LMN}
=4\pi^{3/2}
\frac{\Gamma(\Delta_L+1)\Gamma(\Delta_M+1)\Gamma(\Delta_N+1)}
{\Gamma(1+\kappa_N/2)\Gamma(1+\kappa_L/2)\Gamma(1+\kappa_M/2)
 \Gamma((\Sigma+3)/2)}.
\label{eq:J-three}
\end{equation}
Combining this result with the cyclic identity above, including the
modular-flow normalization and the cyclic average, we finally obtain
\begin{equation}
\left.\partial_n\mathcal T_{n,LMN}\right|_{n=1}
=\frac{1}{48\pi}\bigl(
\mathcal I_{LM|N}+\mathcal I_{MN|L}+\mathcal I_{NL|M}\bigr)
=-\frac{\mathcal J_{LMN}}{48\pi}=f_{LMN}.
\label{eq:cubic-replica-derivative}
\end{equation}
This reproduces Eq.~\eqref{eq:f-three}, including the negative sign of the
cubic kernel. The contour evaluation was carried out initially for even
nonnegative integer $\kappa_N$. Extension to general operator dimensions
uses the same regulated analytic prescription described in \cite{S_rosi_2018}. 

\subsection{General midpoint OPE and exchange parity}
\label{appendix: general midpoint OPE}
This section proves a lemma independent of the replica problem: it gives the midpoint OPE for arbitrary external weights and shows when odd-level descendants drop out. We distinguish same-state OPEs, such as $\Psi\times\Psi^*$, for which the two external operators have equal conformal weights, from transition OPEs, such as $\Psi\times\Phi^*$, for which the external weights can differ. This distinction determines whether odd-level descendants contribute. Same-state OPEs (Sec.~\ref{appendix: level two descendants}) are what the small-interval expansion needs. Transition OPEs, where odd levels survive, are used in Sec.~\ref{sec:large} and Appendix~\ref{app:continuation}.

Consider two primary operators $\mO_A\equiv(h_A,\bar h_A)$ and $\mO_B\equiv(h_B,\bar h_B),$
whose OPE contains a non-vacuum primary $\mO_L\equiv(h_L,\bar h_L).$
The standard endpoint OPE takes the form
\begin{align}
    \mO_A(z,\bar z)\mO_B(0,0)
    &=C_{AB}^{L}\,z^{h_L-h_A-h_B}\bar z^{\bar h_L-\bar h_A-\bar h_B}
    \Big[\mO_L+\beta_1 zL_{-1}\mO_L
    +z^2\big(\beta_{11}L_{-1}^2+\beta_2L_{-2}\big)\mO_L
    \nn\\
    &\qquad+z\bar z\,\beta_1\bar\beta_1L_{-1}\bar L_{-1}\mO_L+\text{anti-holomorphic part}+\cdots\Big].
    \label{eq: general endpoint OPE descendants}
\end{align}
For a non-null level-one descendant, the coefficients are fixed by conformal symmetry,
\begin{align}
    \beta_1
    &=
    \frac{h_L+h_A-h_B}{2h_L},
    \qquad
    \bar\beta_1
    =
    \frac{\bar h_L+\bar h_A-\bar h_B}{2\bar h_L}.
    \label{eq: beta1 general endpoint}
\end{align}
We now translate the OPE to the midpoint. We place the two operators at $z_{1,2} = \pm \ell/2$,
and expand the operator appearing at $z_2$ around the midpoint,
\begin{align}
    \mO_L\lb-\frac{\ell}{2}\rb
    &=
    \mO_L(0)
    -\frac{\ell}{2}L_{-1}\mO_L(0)
    +\frac{\ell^2}{8}L_{-1}^2\mO_L(0)
    +\cdots,
    \\
    L_{-1}\mO_L\lb-\frac{\ell}{2}\rb
    &=
    L_{-1}\mO_L(0)
    -\frac{\ell}{2}L_{-1}^2\mO_L(0)
    +\cdots.
\end{align}
The midpoint OPE therefore takes the form
\begin{align}
    \mO_A\lb\frac \ell2,\frac{\bar\ell}{2}\rb
    \mO_B\lb-\frac \ell2,-\frac{\bar\ell}{2}\rb
    &=C_{AB}^{L}\,\ell^{h_L-h_A-h_B}\bar\ell^{\bar h_L-\bar h_A-\bar h_B}
    \nn\\
    &\quad\times\Big[\mO_L+\ell\widetilde\beta_1L_{-1}\mO_L
    +\ell^2\lb\widetilde\beta_{11}L_{-1}^2+\beta_2L_{-2}\rb\mO_L
    \nn\\
    &\quad+\ell\bar\ell\,\widetilde\beta_1\widetilde{\bar\beta}_1L_{-1}\bar L_{-1}\mO_L+\text{anti-holomorphic part}+\cdots\Big],
    \label{eq: general midpoint OPE}
\end{align}
where
\begin{align}
    \widetilde\beta_1
    =
    \beta_1-\frac12
    =
    \frac{h_A-h_B}{2h_L}
    ,
    \qquad
    \widetilde{\bar\beta}_1
    =
    \frac{\bar h_A-\bar h_B}{2\bar h_L}
    ,
    \label{eq: midpoint beta1 general}
\end{align}
and
\begin{align}
    \widetilde\beta_{11}
    &=
    \beta_{11}
    -\frac{\beta_1}{2}
    +\frac18,
    \qquad
    \widetilde{\bar\beta}_{11}
    =
    \bar\beta_{11}
    -\frac{\bar\beta_1}{2}
    +\frac18.
    \label{eq: midpoint beta11 general}
\end{align}
Eq.~(\ref{eq: midpoint beta1 general}) already shows that a
level-one descendant drops out of a midpoint OPE exactly when the two
external operators have equal conformal weights. To understand the
general odd-level structure, consider the holomorphic part of the
three-point function $\braket{
    \mO_A(\ell/2)
    \mO_B(-\ell/2)
    \mO_L(w)
    }.$
Conformal invariance gives
\begin{align}
    \braket{
    \mO_A(\ell/2)
    \mO_B(-\ell/2)
    \mO_L(w)
    }
    &=
    C_{ABL}\,
    \ell^{h_L-h_A-h_B}
    \lb w-\frac \ell2\rb^{-h_L-h_A+h_B}
    \lb w+\frac \ell2\rb^{-h_L-h_B+h_A}.
    \label{eq: general midpoint 3pt}
\end{align}
Defining $u\equiv\frac{\ell}{w}$ and $
    \eta\equiv h_A-h_B,
$
we may rewrite the three-point function as
\begin{align}
    \braket{
    \mO_A(\ell/2)
    \mO_B(-\ell/2)
    \mO_L(w)
    }
    &=
    C_{ABL}\,
    \ell^{h_L-h_A-h_B}
    w^{-2h_L}
    \mathcal R_{AB|L}(u),
\end{align}
where
\begin{align}
    \mathcal R_{AB|L}(u)
    =
    \lb1-\frac{u^2}{4}\rb^{-h_L}
    \lb
    \frac{1+u/2}{1-u/2}
    \rb^{\eta}.
    \label{eq: midpoint kernel general}
\end{align}
Expanding around $u=0$ gives
\begin{align}
    \mathcal R_{AB|L}(u)
    =
    1
    +\eta\,u
    +\lb
    \frac{h_L}{4}
    +\frac{\eta^2}{2}
    \rb u^2
    +O(u^3).
    \label{eq: midpoint kernel expansion}
\end{align}
The antiholomorphic sector has the same structure with
$\eta\rightarrow\bar\eta\equiv\bar h_A-\bar h_B$.
Under exchange of the two external operators,
$A\leftrightarrow B$ and $\eta\rightarrow-\eta,$
one immediately finds,
\begin{align}
    \mathcal R_{BA|L}(u)
    =
    \mathcal R_{AB|L}(-u).
    \label{eq: midpoint exchange parity}
\end{align}
Therefore the net contribution of level $N$ in the midpoint
conformal-family expansion has exchange parity $(-1)^N$: even levels
are exchange-even, while odd levels are exchange-odd.
In particular, if the two external operators have equal holomorphic
and anti-holomorphic weights, $
    h_A=h_B$ and $
    \bar h_A=\bar h_B,$
then
\begin{align}
    \mathcal R_{AB|L}(u)\Big|_{h_A = h_B}
    =
    \lb1-\frac{u^2}{4}\rb^{-h_L},
\end{align}
and the midpoint expansion contains only even powers. Hence,
\begin{align}
    h_A=h_B,\quad
    \bar h_A=\bar h_B
    \quad\Longrightarrow\quad
    \text{the net contribution of every odd level vanishes.}
    \label{eq: equal weights odd levels vanish}
\end{align}
This is the situation for the same-state OPEs
$\Psi\times\Psi^*$ and $\Phi\times\Phi^*$ used in the
small-interval calculation. It is not, however, a general property
of midpoint OPEs: odd levels can survive in transition OPEs when the
external conformal weights differ.

\subsection{Level-two descendants}
\label{appendix: level two descendants}
We now specialize to the same-state OPE. For the small-interval replica calculation we use
the angular sheet centers
$z_{k,n}=e^{2\pi i k/n}$ as the OPE expansion points.\footnote{The two insertions are
$z_{k,n}^{\pm}=z_{k,n}e^{\pm i\pi x/n}$. Their arithmetic
midpoint in the complex plane is
$m_{k,n}=z_{k,n}\cos (\pi x/n)$, rather than
$z_{k,n}$. The plane-midpoint OPE derived
in the preceding subsection must therefore
be translated to $z_{k,n}$ before evaluating
the replica correlators. This changes the
separate geometric and descendant contributions
at relative order $x^2$, but leaves their net contribution unchanged in the $x\to 0$ limit.}
Since $h_\Psi=h_{\Psi^*},
    \bar h_\Psi=\bar h_{\Psi^*},$
Eq.~(\ref{eq: midpoint beta1 general}) gives
$\widetilde\beta_1=   \widetilde{\bar\beta}_1
    =0.$
Equivalently, the endpoint level-one coefficient is $\beta_1=\bar\beta_1=\frac12.$
The two-point contribution to the relative entropy may first be
Taylor expanded as
\begin{align}
    S_A(\rho_\Psi\|\rho_\Phi)
    \Big|_{\braket{\mO_L\mO_L}}
    &=
    \sum_L
    \lb C_\Psi^L-C_\Phi^L\rb^2
    f_{\Delta_L}\sin^{2\Delta_L}(\pi x)
    \\
    &=
    \sum_L
    \lb C_\Psi^L-C_\Phi^L\rb^2
    f_{\Delta_L}
    (\pi x)^{2\Delta_L}
    \left[
    1-\frac{\Delta_L}{3}(\pi x)^2+\cdots
    \right].
    \label{eq: two point Taylor level2}
\end{align}
For the endpoint OPE, the level-two coefficients obey the relation
\begin{align}
    2(2h_L+1)\beta_{11}+3\beta_2
    &=
    \frac{h_L+1}{2}.
    \label{eq: level2 beta relation one}
\end{align}
This relation follows from the standard Virasoro
Ward identities for the level-two OPE coefficients
\cite{yellowbook}.
Using Eq.~(\ref{eq: midpoint beta11 general}) together with
$\beta_1=1/2$, the coefficient of $L_{-1}^2\mO_L$ after translating
to the midpoint becomes
\begin{align}
    \widetilde\beta_{11}
    =
    \beta_{11}-\frac18.
\end{align}
The coefficient of the mixed descendant $L_{-1}\bar L_{-1}\mO_L$ also vanishes in the midpoint OPE. Thus, to level two and with the overall power of $\ell$ and $\bar\ell$ suppressed,
\begin{align}
    \Psi(\ell/2)\Psi^*(-\ell/2)
    &\simeq
    C_\Psi^L
    \Bigg[
    \mO_L
    +\ell^2
    \Bigg(
    \lb\beta_{11}-\frac18\rb
    L_{-1}^2
    +\beta_2L_{-2}
    \Bigg)\mO_L
    \nn\\
    &\quad+\bar\ell^2
    \Bigg(
    \lb\bar\beta_{11}-\frac18\rb
    \bar L_{-1}^2
    +\bar\beta_2\bar L_{-2}
    \Bigg)\mO_L
    +\cdots
    \Bigg].
    \label{eq: same-state midpoint level2 OPE}
\end{align}
We now evaluate the two descendant correlators needed at this order.
For the $L_{-1}^2$ descendant,
\begin{align}
    \braket{
    \mO_L(z,\bar z)
    L_{-1}^2\mO_L(0,0)
    }
    &=
    \p_0^2
    \braket{\mO_L(z,\bar z)\mO_L(0,0)}
    \\
    &=
    \frac{
    2h_L(2h_L+1)
    }{
    z^{2h_L+2}\bar z^{2\bar h_L}
    }.
    \label{eq: Lminus1 squared correlator}
\end{align}
For the $L_{-2}$ descendant, using
\begin{align}
    L_{-2}\mO_L(0)
    =
    \oint_0\frac{dw}{2\pi i}\,
    \frac{T(w)\mO_L(0)}{w},
\end{align}
and the conformal Ward identity, we obtain
\begin{align}
    \braket{
    \mO_L(z,\bar z)
    L_{-2}\mO_L(0,0)
    }
    &=
    \frac{
    3h_L
    }{
    z^{2h_L+2}\bar z^{2\bar h_L}
    }.
    \label{eq: Lminus2 correlator}
\end{align}
Combining the two descendants with their OPE coefficients gives
\begin{align}
    2\Bigg[
    \lb\beta_{11}-\frac18\rb
    \braket{\mO_LL_{-1}^2\mO_L}
    +
    \beta_2
    \braket{\mO_LL_{-2}\mO_L}
    \Bigg]
    &=
    \frac{
    h_L/2
    }{
    z^{2h_L+2}\bar z^{2\bar h_L}
    }.
    \label{eq: combined level2 correlator}
\end{align}
The factor of $2$ accounts for placing the level-two descendant in either of the two OPEs entering the two-point function. From the relation above, the left-hand side equals $h_L(h_L+1)-\tfrac12h_L(2h_L+1)=h_L/2$ for any $h_\Psi$ and $c$. The result therefore extends from $C_\Psi^L-C_\Phi^L$ to $C_{\mathbf p}^L-C_{\mathbf q}^L$ for ensembles, as in Sec.~\ref{app:short-twopoint}. The antiholomorphic descendants contribute $\bar h_L/2$ in the same way, so the total weight is $(h_L+\bar h_L)/2=\Delta_L/2$.

The corresponding contribution to the relative entropy is therefore
\begin{align}
    S_A(\rho_\Psi\|\rho_\Phi)
    \Big|_{[\mO_L\mO_L]_{\text{level-2}}}
    &=
    \sum_L
    \frac{\Delta_L}{2}
    \lb C_\Psi^L-C_\Phi^L\rb^2
    \frac{
    \sqrt\pi\,\Gamma(\Delta_L+2)
    }{
    4\Gamma(\Delta_L+5/2)
    }
    (\pi x)^{2\Delta_L+2}
    +\cdots
    \\
    &=
    \sum_L
    \frac{
    \Delta_L(\Delta_L+1)
    }{
    2\Delta_L+3
    }
    f_{\Delta_L}
    \lb C_\Psi^L-C_\Phi^L\rb^2
    (\pi x)^{2\Delta_L+2}
    +\cdots.
    \label{eq: level2 descendant relative entropy}
\end{align}
Adding the Taylor correction in
Eq.~(\ref{eq: two point Taylor level2}), the level-two descendant contribution at order
$x^{2\Delta_L+2}$ becomes
\begin{align}
    S_A(\rho_\Psi\|\rho_\Phi)
    \Big|_{2\Delta_L+2}
    =
    \sum_L
    \frac{
    \Delta_L^2
    }{
    3(2\Delta_L+3)
    }
    f_{\Delta_L}
    \lb C_\Psi^L-C_\Phi^L\rb^2
    (\pi x)^{2\Delta_L+2}
    +\cdots.
    \label{eq: complete level2 family correction}
\end{align}
However, the same-state OPE also contains $T$ and $\bar T$ exchange at this order, evaluated with the cubic kernel of Sec.~\ref{app:short-cubic-kernel}. Here $T$ is not unit-normalized: $\langle TT\rangle=c/2$, so its averaged coefficient in the same-state OPE is $a_T=2h_{\mathbf p}/c$. The three-point coefficients are $C_{TLL}=h_L$ and $C_{TTT}=c$. The corresponding kernel is
\begin{equation}
 f_{TLL}=f_{\bar TLL}
 =-\frac{4\Delta_L}{3(2\Delta_L+3)}f_{\Delta_L},
 \qquad C_{TLL}=h_L,\quad C_{\bar TLL}=\bar h_L.
 \label{eq:mixed-stress-kernel}
\end{equation}
The three ordered placements of $T$ contribute $3f_{TLL}h_LB_{TLL}$, and likewise for $\bar T$. Adding these terms to Eq.~(\ref{eq: complete level2 family correction}) gives Eq.~\eqref{eq:short-family}.

\subsection{The stress-tensor family through order \texorpdfstring{$x^6$}{x6}}
\label{app:stress-derivation}
We verify Eq.~\eqref{eq:short-stress-six} by computing its three sources separately. In the
holomorphic midpoint OPE, after suppressing the common leading
two-point prefactor, the vacuum family is
\begin{equation}
 1+\frac{2h_\Psi}{c}\ell^2T
 +\ell^4\left[\frac{h_\Psi}{20c}\partial^2T
 +\frac{2h_\Psi(5h_\Psi+1)}{c(5c+22)}\Lambda\right]+\cdots,
 \qquad \Lambda=:TT:-\frac3{10}\partial^2T.
 \label{eq:stress-midpoint-vacuum-family}
\end{equation}
The quasiprimary $\Lambda$ is orthogonal to $T$, so
$\langle T\Lambda\rangle=0$
\cite{Zamolodchikov:1985wn,Mathieu_2007,Chen_2014}.
One-point functions of nonidentity plane fields vanish. The required
two-point contractions are
\begin{equation}
 \langle T(z)T(w)\rangle=\frac{c}{2(z-w)^4},\qquad
 \langle T(z)\partial^2T(w)\rangle=\frac{10c}{(z-w)^6}.
 \label{eq:stress-descendant-correlators}
\end{equation}
Writing $\delta h=h_{\mathbf p}-h_{\mathbf q}$, the terms are
\begin{align}
 S_{TT}&=\frac{8\delta h^2}{15c}(\pi x)^4
          -\frac{16\delta h^2}{45c}(\pi x)^6+O(x^8),
 \label{eq:stress-TT-separate}\\
 S_{T\partial^2T}&=\frac{16\delta h^2}{35c}(\pi x)^6+O(x^8),
 \label{eq:stress-desc-separate}\\
 S_{TTT}&=-\frac{256\delta h^2(h_{\mathbf p}+2h_{\mathbf q})}{315c^2}
 (\pi x)^6+O(x^8).
 \label{eq:stress-TTT-separate}
\end{align}
These are separate contributions in the midpoint convention of Sec.~\ref{appendix: level two descendants}. The first line contains the expansion of $\sin^4(\pi x)$. 
In the second line both descendant
placements and their displacement phases are included.
The last line follows from
$C_{TTT}=c$ and the cubic kernel: $S_{TTT}=-K_2\,c\,(2/c)^3\delta h^2(h_{\mathbf p}+2h_{\mathbf q})$ with $K_2=32/315$. The first two sixth-order
coefficients add to $32\delta h^2/(315c)$. Adding the anti-holomorphic sector
gives Eq.~\eqref{eq:short-stress-six}. The result applies to mixtures by
averaging the external weights before forming the displayed polynomial.
An independent check is the exact current and Ising-energy result Eq.~\eqref{eq:ising-component-benchmark} of Appendix~\ref{app:benchmarks} ($h=c=1$ and $h=c=\tfrac12$ respectively).

\subsection{A complete ordering of the retained small-interval sectors}
\label{app:short-ordering}
Here we assemble all the contributions derived above. 
Let $\Delta_L$ be the lowest non-vacuum primary dimension occurring
in the retained same-state OPEs, and set $\gamma=\min(4\Delta_L,8)$.
If there is no such primary, set $\gamma=8$.
The symbols $S_{LL}^{[2\Delta_L]}$ and $S_{LMN}^{[\Sigma]}$
denote the corresponding individual summands of
Eqs.~\eqref{eq:short-summary} and \eqref{eq:short-cubic-general}.
The vacuum and conformal-family terms
$S_{\rm vac}^{[4]}$, $S_{L,\rm fam}^{[2\Delta_L+2]}$, and
$S_{\rm vac}^{[6]}$ are given in
Eqs.~\eqref{eq:short-stress}, \eqref{eq:short-family},
and \eqref{eq:short-stress-six}.

Before the first unevaluated four-point order, the retained sectors
are organized as
\begin{align}
 S_A(\rho_{\mathbf p}\|\rho_{\mathbf q})={}&
 \sum_{2\Delta_L<\gamma}S_{LL}^{[2\Delta_L]}
 +\sum_{\substack{L,M,N\ {\rm ordered}\\
              \Delta_L+\Delta_M+\Delta_N<\gamma}}
 S_{LMN}^{[\Delta_L+\Delta_M+\Delta_N]}
 \nonumber\\
 &+\mathbf1_{4<\gamma}S_{\rm vac}^{[4]}
 +\sum_{2\Delta_L+2<\gamma}S_{L,\rm fam}^{[2\Delta_L+2]}
 +\mathbf1_{6<\gamma}S_{\rm vac}^{[6]}+O(x^\gamma).
 \label{eq:complete-short-ordering}
\end{align}
Here $\mathbf1_{4<\gamma}$ equals $1$ if $4<\gamma$ and $0$ otherwise, and likewise for $\mathbf1_{6<\gamma}$. These are indicators, not the identity operator. The inequalities are strict: sectors at the cutoff are not evaluated
within this truncation. The ranges for a single lightest dimension are
summarized in Table~\ref{tab:small-x-contributions}.

\section{Weighted replica sums and large-interval corrections}\label{app:continuation}\label{analytic continuation of theta or mu(n)}
This appendix contains the derivations of replica sums in Sec.~\ref{sec:large}. Subsection~\ref{app:kernel} analytically continues the weighted two-point sum $M_{n,\Delta}(\lambda)$ of Eq.~\eqref{eq:weighted-sum} to $n\to1$, which gives the kernel $m_\Delta(\lambda)$ of Eq.~\eqref{eq:m-kernel} and its asymptotics. Subsection~\ref{app:muG} analytically continues its three-point generalization, which supplies the sub-leading contribution from current that is used in Appendix~\ref{app:boson}. Subsection~\ref{app:ising-block} applies the machinery to the Ising vacuum--energy pair, where the sub-leading correction comes from level-one transition descendants.

\subsection{The weighted two-point kernel}\label{app:kernel}
For a pair of components
$i,j$ and a transition field of dimension $\Delta=\Delta_{L'_{ij}}$, the
two-junction sum at finite $n$ is
\begin{equation}
 M_{n,\Delta} \big(\lambda_{i|j,n}(\epsilon)\big)= \sum_{r=1}^{n-1}
 \frac{(n-r)\lb\lambda_{i|j,n}(\epsilon)\rb^r}{\lb 2\sin(\pi r/n)\rb^{2\Delta}},
 \qquad
 \lambda_{i|j,n}(\epsilon)=\frac{p_iD_{i,n}(\epsilon)}{p_jD_{j,n}(\epsilon)}.
\end{equation}
Here the replica words consist of two
consecutive sequences of components $i$ and $j$,
with a transition OPE at each of their two
junctions, as illustrated in
Fig.~\ref{fig:blocks}. The ratio
$\lambda_{i|j,n}$ gives the relative
normalized weight of the two components.
For the binary mixture, it reduces to
$\lambda_n(\epsilon)$ of
Eq.~\eqref{eq:lambda-definition}.
We analytically continue the derivative of $M_{n,\Delta}$ in $n$ at $n=1$ with the
modular-flow representation of \cite{S_rosi_2018}, which extends the unweighted
continuation of \cite{calabrese2011entanglement} to $\lambda\neq1$.
In doing so, the chain-rule term involving $\partial_n\lambda_{i|j,n}$ vanishes because the replica sum is zero at $n=1$ for every fixed $\lambda$. Only the value $\lambda_{i|j,n}(\epsilon)\big|_{n=1} = \frac{p_i }{p_j}$ therefore enters the final result.

Define the auxiliary replica sum,
\begin{align}
    A_{n,\Delta}(\lambda) &= \sum_{r=1}^{n-1}\frac{\lambda^r}{\lb2\sin(\pi r/n)\rb^{2\Delta}}.
\end{align}
Then, the replica sum in Eq.~(\ref{eq:weighted-sum}) can be written as
\begin{align}\label{eq: Mn and An lambda relation}
    M_{n,\Delta}(\lambda) &= (n-\lambda \p _\lambda)A_{n,\Delta}(\lambda).
\end{align}
Ref.~\cite{S_rosi_2018} gives
\begin{align}
    \lim_{n\to 1}\frac{1}{2(n-1)}\sum_{k\neq m} \braket{\mO _k \mO_m} &= \int_{-\infty}^\infty \frac{ds}{8\cosh^2 (s/2)} \braket{\mO(\pi - is) \mO(0)}
\end{align}
where $s$ is the modular time and $\mO_k$ is the primary $\mO$ inserted on sheet $k$.
At $\lambda=1$, the symmetry
$r\to n-r$ of the sine kernel in
Eq.~\eqref{eq:weighted-sum} gives $M_{n,\Delta}(1) = \mathcal S_2(n,\Delta).$
Its analytic continuation using the standard Euler beta-function integral (see \cite{S_rosi_2018} for details), yields
\begin{align}
\left.\partial_n M_{n,\Delta}(1)\right|_{n=1}
&=\frac{2^{-2\Delta}}{8}
\int_{-\infty}^{\infty}
\frac{ds}{\cosh^{2\Delta+2}(s/2)}
\nonumber\\
&=\frac{\sqrt{\pi}\,\Gamma(\Delta+1)}
{2^{2\Delta+2}\Gamma(\Delta+3/2)},
\label{eq:Cardy Tonni analytic continuation}
\end{align}
which is also the result obtained by Calabrese, Cardy and Tonni~\cite{calabrese2011entanglement}.

From \cite{S_rosi_2018}, the distance between the two operators in the hyperbolic cylinder $S^1 \times H^{d-1}$ in $d$-dimensional CFT, which is $\pi - is$, is to be identified with $2\pi r/n$. In other words, $\sin (\pi r/n) $ becomes $\sin( \pi /2 - is/2) = \cosh(s/2)$. Then, 
\begin{align}\label{eq: modular flow mapping}
    \lambda^r = \lambda^{\frac{n}{2\pi}(\pi - is)} = \lambda^{\frac{n}{2}-\frac{i n s}{2\pi}}.
\end{align}
Define $\nu=\frac{\log\lambda}{2\pi}$, so that  
\begin{align}\label{eq: lambda nu relation}
    \lambda\p_\lambda=\frac1{2\pi}\p_\nu,\qquad\lambda^{1/2 - is/2\pi} =\sqrt \lambda e^{-i\nu s}.
\end{align}
Then Eq.~(\ref{eq:fourier-kernel}) gives
\begin{align}\label{eq: integral form of derivative of An(lambda,Delta)}
    \lim_{n\to1} \frac{A_{n,\Delta}(\lambda)}{n-1} = \p_n A_{n,\Delta}(\lambda)|_{n=1} &=  \frac{2^{-2\Delta}}{4}\int_{-\infty}^\infty ds \, \frac{\lambda^{\frac{1}{2}- \frac{is}{2\pi}}}{\cosh^{2\Delta +2}(s/2)}\\
    &=\frac{\sqrt{\lambda}}{\Gamma(2\Delta +2)} \Gamma(\Delta + 1 + i\nu) \Gamma(\Delta + 1 -i\nu).
\end{align}
Then
\begin{align}\label{eq: integral form of derivative of Sn(lambda,Delta)}
    \p_n M_{n,\Delta}(\lambda)|_{n=1} 
    &= (1-\lambda\p_\lambda)\,\p_nA_{n,\Delta}|_{n=1}\\
    &= \frac{2^{-2\Delta}}{4}\int_{-\infty}^\infty ds\, \lb\frac{1}{2}+ \frac{is}{2\pi}\rb\frac{\lambda^{\frac{1}{2}- \frac{is}{2\pi}}}{\cosh^{2\Delta +2}(s/2)}
\end{align}
Using Eqs.~(\ref{eq: lambda nu relation}),(\ref{eq: integral form of derivative of An(lambda,Delta)}),(\ref{eq: integral form of derivative of Sn(lambda,Delta)}) and 
\begin{align}
    \p_\nu\log|\Gamma(\Delta+1+i\nu)|^2=-2\,\mathrm{Im}\,\psi(\Delta+1+i\nu),
\end{align} we obtain,
\begin{align}\label{eq: partial n Sn(lambda ,Delta)}
    m_\Delta(\lambda)\equiv\p_n M_{n,\Delta}(\lambda)|_{n=1} &= \frac{\sqrt{\lambda}}{\Gamma(2\Delta +2)} \Bigg|\Gamma\lb \Delta + 1 +\frac{i\log \lambda }{2\pi}\rb \Bigg|^2\nn\\&\qquad\qquad\qquad\times\Bigg[\frac{1}{2}+ \frac{1}{\pi} \operatorname{Im}\psi\lb\Delta + 1 + \frac{i\log \lambda}{2\pi}\rb\Bigg]
\end{align}
At $\lambda =1$ this reproduces Eq.~(\ref{eq:Cardy Tonni analytic continuation}).

This completes the derivation of Eq.~(\ref{eq:m-kernel}).

\paragraph{Asymptotics of the kernel:}\label{app:kernel-asymptotics}

We derive Eqs.~\eqref{eq:small-y-kernel} and \eqref{eq:near-one-kernel-restored} from Eq.~\eqref{eq:m-kernel}. Put $\nu=\log\lambda/2\pi$. At fixed $\Delta$ and $|\nu|\to\infty$, Stirling's formula gives
$|\Gamma(\Delta+1+i\nu)|^2\simeq2\pi|\nu|^{2\Delta+1}e^{-\pi|\nu|}$ and
$\mathrm{Im}\,\psi(\Delta+1+i\nu)=\mathrm{sgn}(\nu)\big[\tfrac\pi2-(\Delta+\tfrac12)/|\nu|\big]+O(\nu^{-2})$.
For $\nu\to+\infty$ ($y\to0$), $\sqrt\lambda=e^{\pi\nu}$ and the bracket in Eq.~\eqref{eq:m-kernel} tends to $1$, so
\begin{equation}
 m_\Delta(\lambda)\simeq\frac{2\pi\nu^{2\Delta+1}}{\Gamma(2\Delta+2)}
 =\frac{(\log\lambda)^{2\Delta+1}}{(2\pi)^{2\Delta}\Gamma(2\Delta+2)},
\end{equation}
which is Eq.~\eqref{eq:small-y-kernel}.
In the opposite limit $\nu\to-\infty$ ($y\to1$),
the leading terms in the square bracket of
Eq.~\eqref{eq:m-kernel} cancel. Keeping the
first nonvanishing term, we obtain
\begin{equation}
 m_\Delta(\lambda)\simeq\frac{\lambda|\nu|^{2\Delta}(2\Delta+1)}{\Gamma(2\Delta+2)}
 =\frac{\lambda|\nu|^{2\Delta}}{\Gamma(2\Delta+1)}.
\end{equation}
With $\lambda\simeq1-y$ and
$|\nu|\simeq|\log(1-y)|/(2\pi)$,
this reproduces Eq.~\eqref{eq:near-one-kernel-restored}.

\subsection{Three-point function contribution}\label{app:muG}\label{Appendix: analytic continuation of muG three point mixture}
We now continue the weighted three-point sum associated with
$\langle\mathcal O_{L'}\mathcal O_L\mathcal O_{L'}\rangle$ for a general 2d CFT.
Here $\mathcal O_{L'}$ is a transition primary of dimension $\Delta_{L'}$,
while $\mathcal O_L$ comes from a same-state OPE and has dimension
$\Delta_L$. This sector enters at order
$\epsilon^{2\Delta_{L'}+\Delta_L}$.
For the binary source $\Psi$ and block label $\Phi$, define
\begin{align}
 G^L_{p,n}
 &=\sum_{m=1}^{p-1}
 \frac{1}{[\sin(\pi m/n)\sin(\pi(p-m)/n)]^{\Delta_L}},\\
 \mu_{G,n}^{\Psi|\Phi;L'|L}(\lambda)
 &=\sum_{p=1}^{n-1}
 \frac{(n-p)\lambda^p}{\sin^{2\Delta_{L'}-\Delta_L}(\pi p/n)}
\left(C_\Phi^L G^L_{p,n}+C_\Psi^L G^L_{n-p,n}\right),
 \qquad \lambda=\lambda_n(\epsilon).
 \label{eq: definition of muG q and Gp(n)}
\end{align}
\paragraph{Reduction to one weighted sum:}
Introduce the auxiliary sum,
\begin{equation}
 A_n^{L'|L}(\lambda)
 =\sum_{p=1}^{n-1}\sum_{m=1}^{p-1}
 \frac{\lambda^p}{
 \sin^{\Delta_L}(\pi m/n)
 \sin^{\Delta_L}(\pi(p-m)/n)
 \sin^{2\Delta_{L'}-\Delta_L}(\pi p/n)}.
 \label{eq: definition of An(lambdalDektaL';DeltaL}
\end{equation}
Here $\lambda$ is a free parameter, to be set to $\lambda_n(\epsilon)$ of Eq.~\eqref{eq:lambda-definition} at the end. In the $G_{n-p,n}^L$ term
we change variables $p\mapsto n-p$ and put $z=\lambda^{-1}$.
Thus
\begin{align}
 \mu_{G,n}^{\Psi|\Phi;L'|L}(\lambda)
 &=C_\Phi^L(n-\lambda\partial_\lambda)A_n^{L'|L}(\lambda)
 +C_\Psi^L\lambda^n
 \left[z\partial_z A_n^{L'|L}(z)\right]_{z=\lambda^{-1}},
 \label{eq: three point first contribution}\\
 \left.\partial_n\mu_{G,n}^{\Psi|\Phi;L'|L}\right|_1
 &=C_\Phi^L(1-\lambda\partial_\lambda)
 \left.\partial_n A_n^{L'|L}(\lambda)\right|_1+C_\Psi^L\lambda
 \left[z\partial_z\left.\partial_n A_n^{L'|L}(z)\right|_1
 \right]_{z=\lambda^{-1}}.
\end{align}
Here the derivative of $\lambda_n(\epsilon)$ drops out since
$A_1^{L'|L}(\lambda)=0$ for every fixed $\lambda$,
as in Appendix~\ref{app:kernel}.

\paragraph{Modular-flow continuation:}

To continue the ordered sum $A_n^{L'|L}(\lambda)$,
we set $t=n-p$, $r=p-m$, and $s=m$, so that
$t+r+s=n$ and $\lambda^p=\lambda^{r+s}$.
For distinct positive transfer factors $X,Y,Z$,
the corresponding composition sum satisfies
\begin{align}
 \sum_{\substack{t,r,s\geq1\\t+r+s=n}}X^tY^rZ^s
 &=XYZ\sum_{W\in\{X,Y,Z\}}
   \frac{W^{n-1}}{\prod_{V\in\{X,Y,Z\},\,V\ne W}(W-V)},
 \nonumber\\
 \partial_n\sum_{\substack{t,r,s\geq1\\t+r+s=n}}
 X^tY^rZ^s\Big|_1
 &=-XYZ\int_0^\infty\frac{dq}{(q+X)(q+Y)(q+Z)}.
 \label{eq:ordered-composition-derivative}
\end{align}
The second line follows by differentiating
the first with respect to $n$ at $n=1$
and using the resolvent trick, followed by partial fractions. To apply this identity
to $A_n^{L'|L}$, we use the Fourier representation
\begin{equation}
 \frac{1}{\sin^\gamma(\pi k/n)}
 =\int_{-\infty}^{\infty}
 \frac{d\omega}{2\pi}\,
 \mathcal G_{\gamma-1}(\omega)
 e^{\pi\omega(1-2k/n)},
 \qquad 0<k<n,
\end{equation}
with $\mathcal G_a$ defined in
Eq.~\eqref{eq:fourier-kernel}.
Applying this representation to the three
sine factors in $A_n^{L'|L}$ gives
$X=1$ and
\begin{align}
 Y_n&=\lambda
 e^{-2\pi(\omega_2+\omega_3)/n},
 \nonumber\\
 Z_n&=\lambda
 e^{-2\pi(\omega_1+\omega_3)/n}.
\end{align}
Since the continued composition sum vanishes
at $n=1$ for arbitrary $X,Y,Z$, derivatives
of these transfer factors do not contribute.
Using Mellin--Barnes representations for the
resolvents and performing the Fourier integrals,
we obtain
\begin{align}
 \left.\partial_n A_n^{L'|L}(\lambda)\right|_1
 &=-\pi^3\int_{\Re\zeta_1=c_1}\frac{d\zeta_1}{2\pi i}
 \int_{\Re\zeta_2=c_2}\frac{d\zeta_2}{2\pi i}
 \nonumber\\
 &\quad\times
 \frac{\lambda^{\zeta_1+\zeta_2}}{
 \sin^{\Delta_L+1}(\pi\zeta_1)
 \sin^{\Delta_L+1}(\pi\zeta_2)}
 \frac{1}{\sin^{2\Delta_{L'}-\Delta_L+1}[\pi(\zeta_1+\zeta_2)]}
 \nonumber\\
 &=-\frac{\mathcal J_{L'|L}(\lambda)}{16\pi}.
 \label{eq: relation of A_n and I_lamnbda}
\end{align}
The second equality follows by deforming
the contours to $\zeta_1=0^+-iu/(2\pi)$
and $\zeta_2=1/2-is_1/(2\pi)$, where
$u=s_2-s_1$. The sine factors become the
hyperbolic functions defining
$\mathcal J_{L'|L}$, while the Jacobian
supplies the factor $1/(16\pi)$.
The regulated branch prescription is
understood as in Ref.~\cite{S_rosi_2018}.

Here $\nu=\log\lambda/(2\pi)$, and
$\mathcal J_{L'|L}(\lambda)$ is the modular
integral
\begin{align}
 \mathcal J_{L'|L}(\lambda)
 &=\sqrt\lambda\int_{\mathbb R^2}ds_1\,ds_2\,
 \frac{i e^{-i\nu s_2}}{
 \cosh^{\Delta_L+1}(s_1/2)
 \cosh^{2\Delta_{L'}-\Delta_L+1}(s_2/2)}
 \nonumber\\
 &\quad\times
 \frac{1}{
 \sinh(u/2)
 [(i\sinh(u/2))^2]^{\Delta_L/2}}.
\end{align}
With the same regulated prescription, its
Fourier representation is
\begin{equation}
 \mathcal J_{L'|L}(\lambda)
 =\sqrt\lambda\int_{-\infty}^{\infty}
 \frac{d\omega}{2\pi}\,e^{-\pi\omega}
 \mathcal G_{\Delta_L}(\omega)^2
 \mathcal G_{2\Delta_{L'}-\Delta_L}(\omega+\nu).
\end{equation}
As in the cubic modular-flow calculation of
Ref.~\cite{S_rosi_2018}, we also define
$\mathcal I_{L'|L}(\lambda)$ by inserting
$iu/(2\pi)$ into the integrand of
$\mathcal J_{L'|L}(\lambda)$.
Fourier transformation and integration by
parts give
\begin{equation}
 \mathcal I_{L'|L}(\lambda)
 =-\frac{1}{4\pi}
 \partial_\nu\mathcal J_{L'|L}(\lambda)
 =-\frac12\lambda\partial_\lambda
 \mathcal J_{L'|L}(\lambda).
 \label{eq: relation between I and J lambda}
\end{equation}
Thus $\mathcal I_{L'|L}$ is determined once
$\mathcal J_{L'|L}$ is evaluated below.
At $\lambda=1$, the latter reduces to the
unweighted three-point integral of
Eq.~\eqref{eq:J-three}.

\paragraph{General evaluation:}
We use the regulated continuation in $\Delta_L$ of the relative-time contour.
Using $s_i=2\operatorname{arctanh}(2v_i)$, followed by
$t=v_2+1/2$, $w=v_1+1/2$, yields
\begin{align}
 \mathcal J_{L'|L}(\lambda)
 &=\mathcal N_{L'|L}\sqrt\lambda
 \int_0^1 dt\,t^{\varsigma_--1}(1-t)^{\varsigma_+-1}\int_0^1dw\,\frac{[w(1-w)]^{\Delta_L}}
 {(t-w+i0^+)^{\Delta_L+1}},\\
 \varsigma_\pm&=\Delta_{L'}+1\pm i\nu,\\
 \mathcal N_{L'|L}&=i^{\Delta_L+1}2^{3+\Delta_L+2\Delta_{L'}}.
\end{align}
The Legendre integral representation
\begin{equation}
 Q_a(z)=\frac1{2^{a+1}}
 \int_{-1}^1\frac{(1-u^2)^a}{(z-u)^{a+1}}\,du
\end{equation}
converts the inner $w$ integral to
$2Q_{\Delta_L}(2t-1+i0^+)$.
For noninteger $a$, using the boundary value
\begin{equation}
 2Q_a(x+i0^+)=\frac{\pi}{\sin(\pi a)}
 \left[e^{-i\pi a}P_a(x)-P_a(-x)\right],
\end{equation}
with integer dimensions understood as limits, we obtain
\begin{align}
 \mathcal J_{L'|L}(\lambda)
 &=\mathcal N_{L'|L}\sqrt\lambda\frac{\pi}{\sin(\pi\Delta_L)}
 \int_0^1dt\,t^{\varsigma_--1}(1-t)^{\varsigma_+-1}\left[e^{-i\pi\Delta_L}P_{\Delta_L}(2t-1)
 -P_{\Delta_L}(1-2t)\right].
 \label{eq: Legendre representation of J_lambda}
\end{align}
The hypergeometric representation
$P_a(1-2t)={}_2F_1(-a,a+1;1;t)$ and the Euler beta
integral reduce the result to the function
\begin{align}
 \mathcal H_{L'|L}(\nu)
 &\equiv\frac{\pi B(\varsigma_-,\varsigma_+)}{\sin(\pi\Delta_L)}
 \Bigg[e^{-i\pi\Delta_L}
 {}_3F_2\!\left(\begin{matrix}
 -\Delta_L,\Delta_L+1,\varsigma_+\\
 1,2\Delta_{L'}+2
 \end{matrix};1\right)-{}_3F_2\!\left(\begin{matrix}
 -\Delta_L,\Delta_L+1,\varsigma_-\\
 1,2\Delta_{L'}+2
 \end{matrix};1\right)\Bigg].
 \label{eq: H_DeltaLDeltaL' (nu)}
\end{align}
Thus $\mathcal J_{L'|L}(\lambda)=\mathcal N_{L'|L}
 e^{\pi\nu}\mathcal H_{L'|L}(\nu)$.
Combining Eq.~\eqref{eq: relation of A_n and I_lamnbda}
with the finite-replica reduction
Eq.~\eqref{eq: three point first contribution} gives
\begin{align}
 \left.\partial_n\mu_{G,n}^{\Psi|\Phi;L'|L}(\lambda)\right|_{n=1}
 &=-\frac{\mathcal N_{L'|L}e^{\pi\nu}}{32\pi}
 \Bigg\{ C_\Phi^L\left[\mathcal H_{L'|L}(\nu)
 -\frac{\mathcal H'_{L'|L}(\nu)}{\pi}\right]\nonumber\\
 &\qquad+C_\Psi^L\left[\mathcal H_{L'|L}(-\nu)
 +\frac{\mathcal H'_{L'|L}(-\nu)}{\pi}\right]\Bigg\}.
 \label{eq: analytic continuation of muG three point large x mixture}
\end{align}
For general dimensions the continuation is understood with the
branch prescription inherited from the regulated modular-time integral.

\paragraph{The current, $\Delta_L=1$:}
The hypergeometric expression Eq.~(\ref{eq: H_DeltaLDeltaL' (nu)}) has a removable integer-dimension
singularity at $\Delta_L=1$. We evaluate its limit within the same
continuation, rather than dropping the regulator.
We write $L=J$ for the current, so $\mathcal J_{L'|J}$ denotes $\mathcal J_{L'|L}$ at $\Delta_L=1$. Let $\mathsf M=\Delta_{L'}+1$ and define
\begin{align}
 \mathsf F_z(\Delta)
 &={}_3F_2\!\left(\begin{matrix}-\Delta,\Delta+1,z\\1,2\mathsf M
 \end{matrix};1\right),\\
 N(\Delta)&=e^{-i\pi\Delta}\mathsf F_{\varsigma_+}(\Delta)
 -\mathsf F_{\varsigma_-}(\Delta).
\end{align}
Because $P_1(-x)=-P_1(x)$, the numerator satisfies
$N(1)=0$. Applying l'H\^opital's rule to the
$\sin(\pi\Delta)$ denominator gives
\begin{equation}
 \mathcal J_{L'|J}(\lambda)
 =2^{4+2\Delta_{L'}}\sqrt\lambda
 B(\varsigma_-,\varsigma_+)N'(1).
\end{equation}
The needed derivative is obtained from
\begin{align}
 \mathsf F'_z(1)
 &=\frac1{B(z,2\mathsf M-z)}\int_0^1
 dt\,t^{z-1}(1-t)^{2\mathsf M-z-1}
 \left.\partial_\Delta P_\Delta(1-2t)\right|_{\Delta=1}\nonumber\\
 &=\frac1{B(z,2\mathsf M-z)}\int_0^1
 dt\,t^{z-1}(1-t)^{2\mathsf M-z-1}
 \left[(1-2t)\log(1-t)-2t\right].
\end{align}
Beta-function differentiation then yields
\begin{align}
 \mathsf F'_z(1)
 &=\psi(2\mathsf M-z)-\psi(2\mathsf M)
 -\frac{z}{\mathsf M}\left[
 \psi(2\mathsf M-z)-\psi(2\mathsf M+1)
 \right]-\frac{z}{\mathsf M},\\
 N'(1)
 &=i\pi\mathsf F_{\varsigma_+}(1)
 -\mathsf F'_{\varsigma_+}(1)
 -\mathsf F'_{\varsigma_-}(1)\nonumber\\
 &=2-\frac1{\mathsf M}+\frac{\pi\nu}{\mathsf M}
 +\frac{i\nu}{\mathsf M}
 \left[\psi(\varsigma_-)-\psi(\varsigma_+)\right].
\end{align}
Consequently,
\begin{align}
 \mathcal J_{L'|J}(\lambda)
 &=2^{4+2\Delta_{L'}}\sqrt\lambda\,
 B(\mathsf M-i\nu,\mathsf M+i\nu)\nonumber\\
 &\quad\times\Bigg[2-\frac1{\mathsf M}
 +\frac{\pi\nu}{\mathsf M}
 +\frac{i\nu}{\mathsf M}
 \left(\psi(\mathsf M-i\nu)-\psi(\mathsf M+i\nu)\right)
 \Bigg].
 \label{eq: J lambda current general y}
\end{align}

\subsection{Example of Ising vacuum--energy pair}\label{app:ising-block}
We derive the first correction to the large-interval relative entropy
for the vacuum and energy states of the Ising CFT. We write
$\epsilon=1-x$. The transition field is $\eps$ itself, of dimension
$\Delta_\eps=1$. The first correction beyond the two-junction
term comes from the level-one transition descendants. Its sign
changes when the source state is exchanged.

\paragraph{Transition OPE and replica geometry:}
\label{app:ising-fusion-data}
For the Ising energy field, $h_\eps=\bar h_\eps=1/2$ and
$\eps\times\eps=\mathbf1$. The structure constant
$C_{\sigma\sigma\eps}=1/2$ used in Sec.~\ref{sec:numerics}
is included here for reference. The midpoint coefficient
$\widetilde\beta_1=(h_A-h_B)/(2h_L)$ from
Eq.~\eqref{eq: midpoint beta1 general} gives opposite signs for
the two orientations:
\begin{align}
\mathbf1(z_m+\ell/2)\,\eps(z_m-\ell/2)
&=\eps(z_m)-\frac{\ell}{2}\partial\eps(z_m)
 -\frac{\bar\ell}{2}\bar\partial\eps(z_m)+\cdots,
\nonumber\\
\eps(z_m+\ell/2)\,\mathbf1(z_m-\ell/2)
&=\eps(z_m)+\frac{\ell}{2}\partial\eps(z_m)
 +\frac{\bar\ell}{2}\bar\partial\eps(z_m)+\cdots.
\label{eq:ising-transition-midpoint}
\end{align}
For a contiguous block of $p$ energy sheets (Figure~\ref{fig:blocks}), the internal
$\eps\times\eps$ fusions select the identity, leaving two
transition junctions, labelled $k$ and $k+p$. Their angular centers, chord midpoints,
and separations are
\begin{align}
 w_{k,n}=e^{i\pi(2k+1)/n},\qquad z_{m,k}=w_{k,n}\cos\frac{\pi\epsilon}{n},\qquad \ell_k&=-2iw_{k,n}\sin\frac{\pi\epsilon}{n}.
\end{align}
Since $z_{m,k}=w_{k,n}+O(\epsilon^2)$, the level-one
term can be evaluated at the angular centers to the order needed.
Using $\langle\eps(z_1)\eps(z_2)\rangle
=(z_{12}\bar z_{12})^{-1}$, the holomorphic descendant
contribution is fixed by
\begin{equation}
 \frac{\ell_k+\ell_{k+p}}
 {2(w_{k,n}-w_{k+p,n})}
 =\sin\frac{\pi\epsilon}{n}
 \cot\frac{\pi p}{n}.
\end{equation}
The antiholomorphic term is identical. Since the primary
two-point function differs from its $\epsilon=0$ value only at
$O(\epsilon^2)$, the transition correlator is
\begin{align}
&\big\langle (\mathbf1\!\times\!\eps)_k
 (\eps\!\times\!\mathbf1)_{k+p}\big\rangle=\frac{1}{[2\sin(\pi p/n)]^2}
 \left[1+2\sin\frac{\pi\epsilon}{n}\cot\frac{\pi p}{n}
 +O(\epsilon^2)\right].
\label{eq:ising-desc-correlator}
\end{align}

\paragraph{Analytic continuation of the weighted sum:}
\label{appendix: sub leading term for Ising CFT}
Let $\lambda_n(\epsilon)$ be the block weight of
Eq.~\eqref{eq:lambda-definition}, and define the weighted
cotangent sum
\begin{equation}
 \mathcal C_n(\lambda)=\sum_{p=1}^{n-1}
 \frac{(n-p)\lambda^p\cot(\pi p/n)}
 {[2\sin(\pi p/n)]^2}.
\end{equation}
The primary and descendant contributions then give
\begin{align}
\mathcal F_n=y^{1-n}\Bigg[1
&-\left(2\sin\frac{\pi\epsilon}{n}\right)^2
 M_{n,1}(\lambda_n)
-\left(2\sin\frac{\pi\epsilon}{n}\right)^3
 \mathcal C_n(\lambda_n)+O(\epsilon^4)\Bigg].
\label{eq:ising-subleading-Fn}
\end{align}
The modular continuation of Subsection~\ref{app:kernel}
sends $n-p\mapsto\tfrac12+\frac{is}{2\pi}$ and
$\cot(\pi p/n)\mapsto i\tanh(s/2)$. Thus
\begin{align}
\left.\partial_n\mathcal C_n(\lambda)\right|_{n=1}
&=\frac{i}{16}\int_{-\infty}^{\infty}ds\,
 \left(\frac12+\frac{is}{2\pi}\right)
 \frac{\lambda^{1/2-is/(2\pi)}\tanh(s/2)}
 {\cosh^4(s/2)}
\nonumber\\
&=\frac{1}{4\pi}\left[
 \log\lambda\left.\partial_nM_{n,1}(\lambda)\right|_{n=1}
 -\left.\partial_nA_{n,1}(\lambda)\right|_{n=1}
 \right]
\nonumber\\
&=\frac{\log\lambda\,m_1(\lambda)-a(\lambda)}{4\pi}.
\label{eq:ising-desc-continuation}
\end{align}
The second equality follows by integration
by parts, with a vanishing boundary term.
In the last equality, we use
\begin{equation}
\left.\partial_n M_{n,1}(\lambda)\right|_{n=1}
=m_1(\lambda),\qquad
\left.\partial_n A_{n,1}(\lambda)\right|_{n=1}
=a(\lambda),
\end{equation}
where $a(\lambda)$ is given explicitly
in Eq.~\eqref{eq:ising-b}.

Both replica sums, $M_{n,1}$ and $\mathcal C_n$, vanish at $n=1$ for fixed $\lambda$,
so derivatives of $\lambda_n(\epsilon)$ do not contribute.
Setting $\lambda=(1-y)/y$ after continuation, we find
\begin{align}
S_{0\|\eps}(1-\epsilon,y)
={}&-\log y-(2\pi\epsilon)^2m_1(\lambda)
\nonumber\\
&+\frac{(2\pi\epsilon)^3}{4\pi}
 \big[a(\lambda)-\log\lambda\,m_1(\lambda)\big]
 +O(\epsilon^4).
\label{eq:ising-subleading-general}
\end{align}
Exchanging the two states reverses the sign of the
cubic term, reproducing Eqs.~\eqref{eq:ising-cubic-vac} and
\eqref{eq:ising-cubic-energy}. At $y=1/2$ this gives the
opposite $\pm\pi^2\epsilon^3/3$ coefficients in
Eq.~\eqref{eq:ising-cubic-half}, as verified numerically in Section~\ref{sec:num-representative} and Fig.~\ref{fig:num-directional-cancellation}.
This is the complete order-$\epsilon^3$ correction for this
pair: same-state stress exchange, level-two transition
descendants, and four-junction words begin at $O(\epsilon^4)$.

\section{Coherent-state current corrections at large interval}
\label{app:boson}\label{appendix: sub leading term for coherent states}
We derive the first subleading large-interval contribution to
$S_A(\rho_\alpha\|y\rho_\alpha+(1-y)\rho_\beta)$ for compact-boson
vertex states, and then extend the result to finite coherent-state
ensembles. Throughout, we take $\epsilon=1-x\to0$ at fixed $0<y<1$ and use $\lambda=(1-y)/y$,
$\nu=\log\lambda/(2\pi)$, and
\begin{equation}
 2\Delta_{L'}=(\alpha-\beta)^2+(\bar\alpha-\bar\beta)^2.
\end{equation}
The weighted replica continuation, including its regular limit for a
current insertion of dimension one, is derived in
Appendix~\ref{app:continuation}, Subsec.~\ref{app:muG}.

\subsection{Vertex OPE and the contiguous-block contribution}
\label{app:boson-master}
For a chiral free boson with $J=i\partial\varphi$ and
$\langle J(z)J(w)\rangle=(z-w)^{-2}$, the exact vertex OPE is
\begin{equation}
 V_\beta(z)V_\gamma(w)
 =(z-w)^{\beta\gamma}:
 \exp\!\left(\beta\int_w^zJ(u)\,du\right)
 V_{\beta+\gamma}(w):\,.
 \label{eq:vertex-ope-general}
\end{equation}
Thus a junction between charges $\alpha$ and $\beta$ has transition
primary $V_{\alpha-\beta}$. The same-state OPEs generate current
insertions between the two transition junctions.
For a neutral set of charges, Wick's theorem gives
\begin{equation}
 \left\langle\prod_u V_{q_u}(z_u)\right\rangle
 =\prod_{u<v}(z_u-z_v)^{q_uq_v},\qquad \sum_u q_u=0.
 \label{eq:vertex-neutral-product}
\end{equation}
Including the antiholomorphic factors and normalizing by the vacuum
replica trace, we use the sine-product identity
$\prod_{r=1}^{n-1}\mathcal P_r(n,x)=
[n\sin(\pi x/n)/\sin(\pi x)]^2$. This distributes the same-sheet
normalization over pairs of sheets. This gives an exact word formula for
charges $(a_j,\bar a_j)$ on sheets $j=0,\ldots,n-1$:
\begin{align}
 \mathcal W(a_0,\ldots,a_{n-1})
 &=\prod_{j<k}\mathcal P_{k-j}(n,x)^{-\frac12[(a_j-a_k)^2+(\bar a_j-\bar a_k)^2]},
 \label{eq:vertex-word-difference-restored}\\
 \mathcal P_r(n,x)
 &=\frac{\sin^2(\pi r/n)}
 {\sin(\pi(r-x)/n)\sin(\pi(r+x)/n)}.
 \label{eq:vertex-P-restored}
\end{align}
Here the phases cancel against the conformal Jacobians, as detailed
in Appendix~\ref{app:exact}, Subsec.~\ref{app:exact-charge}.
The formula also shows directly that only charge differences enter.

Consider a contiguous block of $p$ sheets
carrying the charge $\beta$ in a background
of charge $\alpha$. The two junctions contain
the transition operators $V_\delta$ and
$V_{-\delta}$, with $\delta=\alpha-\beta$ and $\bar\delta=\bar\alpha-\bar\beta$.
Their leading two-point contribution is
\begin{equation}
\mathcal W_p^{(0)}
=\left(\frac{2\pi\epsilon}{n}\right)^{2\Delta_{L'}}
\frac{1}{[2\sin(\pi p/n)]^{2\Delta_{L'}}}.
\end{equation}
The first correction comes from current
insertions in the same-state OPEs and the
descendants at the transition endpoints.
To specify the current normalization, put the two transition insertions
at $z_0=1$ and $z_p=e^{2\pi i p/n}$, with $z_k=e^{2\pi i k/n}$. The normalized three-point function on sheet $k\neq 0,p$ gives
\begin{equation}
\widehat J_k \equiv i z_k\,
\frac{\langle V_\delta(z_0)J(z_k)V_{-\delta}(z_p)\rangle}{\langle V_\delta(z_0)V_{-\delta}(z_p)\rangle}
=
\frac{\delta}{2}
\left[
\cot\frac{\pi k}{n}
-\cot\frac{\pi(k-p)}{n}
\right].
\end{equation}
Summing the current contributions over the
sheets inside and outside the block, and
including the endpoint contributions, gives
\begin{align}
\widehat L_p^{\rm sum}
&=\frac{4\pi\epsilon \Delta_{L'}}{n}
\sum_{r=1}^{p-1}\cot\frac{\pi r}{n},
\nonumber\\
\widehat L_p^{\rm div}
&=\frac{2\pi\epsilon \Delta_{L'}}{n}
\cot\frac{\pi p}{n}.
\label{eq:current-insertion}
\end{align}
Both chiralities are already included
in these expressions through
$2\Delta_{L'}=\delta^2+\bar\delta^2$. Therefore,
\begin{equation}
\mathcal W_p
=\mathcal W_p^{(0)}
\left[
1+\widehat L_p^{\rm sum}
+\widehat L_p^{\rm div}
+O(\epsilon^2)
\right].
\label{eq:boson-block-expansion}
\end{equation}
For binary words, a contiguous block has two
transition junctions and contributes at order
$\epsilon^{2\Delta_{L'}}$, whereas two separated blocks have
four junctions and begin at order
$\epsilon^{4\Delta_{L'}}$. Thus the combined current and endpoint-descendant correction
at order $\epsilon^{2\Delta_{L'}+1}$ is the complete
next-to-leading contribution when $\Delta_{L'}>1/2$.
At $\Delta_{L'}=1/2$, the four-junction sector contributes
at the same order, as captured by the exact
free-fermion result of Sec.~\ref{sec:exact}.

\subsection{Binary mixtures: continuation of the weighted block sum}
\label{app:boson-binary}
For $\rho_y=y\rho_\alpha+(1-y)\rho_\beta$, the source letter on sheet
$0$ is fixed to $\alpha$ and the other sheets are summed with their
probability weights. With the normalized replica ratio of
Sec.~\ref{sec:setup}, write
\begin{equation}
 \mathcal F_n^{-1}=y^{n-1}\mathcal Z_n,\qquad
 \mathcal Z_n=\sum_{S\subset\{1,\ldots,n-1\}}
 \lambda^{|S|}\mathcal W(S).
 \label{eq:binary-replica-sum}
\end{equation}
Here $\mathcal W(S)$ is the word of Eq.~\eqref{eq:vertex-word-difference-restored} with $a_j=\beta$ for $j\in S$ and $a_j=\alpha$ otherwise. The normalization ratio in the general weighted kernel is
$\lambda_n(\epsilon)=\lambda[1+O(\epsilon^2)]$, so its correction
starts beyond the current order. The deficit of Eq.~\eqref{eq:deficit} is
$\mathcal D_{\alpha\|\beta}=-\log y-S_A(\rho_\alpha\|\rho_y)
=\left.\partial_n\log\mathcal Z_n\right|_{n=1}$.
Among the $n-1$ reference sheets, a contiguous block of $p$ letters
$\beta$ has $n-p$ possible placements. Thus, to two-junction order,
\begin{equation}
 \log\mathcal Z_n=\sum_{p=1}^{n-1}
 (n-p)\lambda^p\mathcal W_p+O(\epsilon^{4\Delta_{L'}}).
\end{equation}
At leading order, this reproduces
$(2\pi\epsilon/n)^{2\Delta_{L'}}
M_{n,\Delta_{L'}}(\lambda)$
of Eq.~\eqref{eq:weighted-sum}.

To continue the first current correction, use the weighted three-point
sum of Subsec.~\ref{app:muG}. For the current insertion, set
\begin{equation}
 G_{p,n}^{J}=\sum_{r=1}^{p-1}
 \frac{1}{\sin(\pi r/n)\sin(\pi(p-r)/n)},\qquad
 A_n(\lambda)=\sum_{p=1}^{n-1}
 \frac{\lambda^pG_{p,n}^J}{\sin^{2\Delta_{L'}-1}(\pi p/n)}.
 \label{eq:boson-A-current}
\end{equation}
The elementary identity
$\cot A+\cot B=\sin(A+B)/(\sin A\sin B)$ and the
reflection $p\leftrightarrow n-p$ give
\begin{equation}
 G_{p,n}^{J}=\frac{2}{\sin(\pi p/n)}
 \sum_{r=1}^{p-1}\cot\frac{\pi r}{n},\qquad
 G_{n-p,n}^{J}-G_{p,n}^{J}
 =\frac{2\cot(\pi p/n)}{\sin(\pi p/n)}.
 \label{eq: Gp(n) identity}
\end{equation}
The two structures in Eq.~\eqref{eq:current-insertion} therefore
combine into one weighted sum:
\begin{align}
 \left.\log\mathcal Z_n\right|_{\rm current}
=\frac{\Delta_{L'}\pi\epsilon}{n}\lb\sin\frac{\pi\epsilon}{n}\rb^{2\Delta_{L'}}
 \Big[&(n-\lambda\partial_\lambda)A_n(\lambda)+\lambda^n z\partial_zA_n(z)\big|_{z=\lambda^{-1}}\Big] + O(\epsilon^{2\Delta_{L'}+2}).
 \label{eq:boson-current-weighted}
\end{align}
In the second term we changed variables from $p$ to $n-p$. This is
why its weight becomes $\lambda^n$ with $z=\lambda^{-1}$.

The ordered weighted continuation of Subsec.~\ref{app:muG}
applies to this sum.
Since $A_1(\lambda)=0$, differentiating Eq.~\eqref{eq:boson-current-weighted}
at $n=1$ does not differentiate its prefactors. Write
$\mathcal J(\nu)=\mathcal J_{L'|J}(\lambda)$ as in
Eq.~\eqref{eq: J lambda current general y}. Then
\begin{equation}
 \left.\partial_nA_n(\lambda)\right|_{n=1}
 =-\frac{\mathcal J(\nu)}{16\pi},\qquad
 \lambda\partial_\lambda=\frac1{2\pi}\partial_\nu.
 \label{eq:boson-current-continuation}
\end{equation}
Adding both contributions yields
\begin{align}
 \left.\mathcal D_{\alpha\|\beta}\right|_{\rm current}
 =-\frac{\Delta_{L'}}{16\pi}(\pi\epsilon)^{2\Delta_{L'}+1}
 \Big[\mathcal J(\nu)-\frac{\mathcal J'(\nu)}{2\pi}
 +\frac{e^{2\pi\nu}}{2\pi}\mathcal J'(-\nu)\Big]
 +O(\epsilon^{2\Delta_{L'}+2}).
 \label{eq:boson-J-combination}
\end{align}
To evaluate the bracket in
Eq.~\eqref{eq:boson-J-combination},
we use the current continuation
Eq.~\eqref{eq: J lambda current general y}.
Writing
\begin{equation}
\mathsf M=1+\Delta_{L'},\qquad
B_\nu=B(\mathsf M-i\nu,\mathsf M+i\nu),
\end{equation}
and using
\begin{equation}
B_\nu'=-2B_\nu\,\operatorname{Im}
\psi(\mathsf M+i\nu),
\end{equation}
their exact combination becomes
\begin{align}
 &\mathcal J(\nu)-\frac{\mathcal J'(\nu)}{2\pi}
 +\frac{e^{2\pi\nu}}{2\pi}\mathcal J'(-\nu)
 =\frac{2^{2\Delta_{L'}+4}}{\Delta_{L'}}\,m_{\Delta_{L'}}(\lambda)\,\mathcal R_{\Delta_{L'}}(\lambda),
 \label{eq:boson-J-cancellation}
\end{align}
where the explicit relative current coefficient is
\begin{align}
\mathcal R_{\Delta}(\lambda)
={}&\frac{2\Delta}{\Delta+1}
\Bigg[
2\Delta+1
+2\nu\operatorname{Im}\psi(1+\Delta+i\nu)
\nonumber\\
&\quad
-\frac{
2\big[
\operatorname{Im}\psi(1+\Delta+i\nu)
+\nu\operatorname{Re}\psi^{(1)}(1+\Delta+i\nu)
\big]
}{
\pi+2\operatorname{Im}\psi(1+\Delta+i\nu)
}
\Bigg].
\label{eq:corrected-current-ratio}
\end{align}
Here $\psi^{(1)}$ is the trigamma function.
Combining this correction with the leading
two-junction contribution in Eq.~(\ref{eq:large-binary}), we obtain
\begin{equation}
 \mathcal D_{\alpha\|\beta}(\epsilon,y)
 =(2\pi\epsilon)^{2\Delta_{L'}} m_{\Delta_{L'}}(\lambda)
 \left[1-\mathcal R_{\Delta_{L'}}(\lambda)\epsilon\right]
 +o(\epsilon^{2\Delta_{L'}+1}),\qquad \Delta_{L'}>1/2.
 \label{eq: coherent state general y subleading}
\end{equation}
This is Eq.~\eqref{eq:boson-current}. At equal weights, 
\begin{equation}
 \mathcal R_\Delta(1)=\frac{2\Delta(2\Delta+1)}{\Delta+1}.
 \label{eq:boson-current-ratio-half}
\end{equation}
The $\Delta_{L'}=1/2$ case is not covered
because four-junction words contribute at
order $\epsilon^2$.

\subsection{General coherent-state mixtures}
\label{app:boson-general}
Let the source be $\rho_\alpha$ and the reference ensemble of distinct vertex states be
$\rho_{\mathbf p}=p_\alpha\rho_\alpha+
\sum_{i\ne\alpha}p_i\rho_{\alpha_i}$ with $p_\alpha>0$.
Write $2\Delta_{L'_i}=(\alpha-\alpha_i)^2+(\bar\alpha-\bar\alpha_i)^2$
and $\lambda_i=p_i/p_\alpha$. A single contiguous block of
component $i$ is exactly the preceding binary word with
$(2\Delta_{L'},\lambda)\to(2\Delta_{L'_i},\lambda_i)$. The sum of these one-block
contributions is therefore
\begin{align}
 S_A(\rho_\alpha\|\rho_{\mathbf p})\big|_{\rm one\,block}
 =-\log p_\alpha
 -\sum_{i\ne\alpha}(2\pi\epsilon)^{2\Delta_{L'_i}}
 m_{\Delta_{L'_i}}(\lambda_i)
 \left[1-\mathcal R_{\Delta_{L'_i}}(\lambda_i)\epsilon\right]+\cdots.
 \label{eq: coherent state general mixture explicit}
\end{align}
This includes only the pairwise sectors, not all words in a general
ensemble. 
For a general ensemble, words involving
three or more distinct component labels may
contribute at comparable or lower orders
than subleading pairwise terms. Thus the
displayed expression includes only the
one-block sectors and is not necessarily the
complete next-to-leading correction.

For two ensembles supported on the same set of distinct vertex states, with $p_i,q_i>0$ on that support, the exact
ensemble identity of Eq.~\eqref{eq:ensemble-identity} gives
\begin{equation}
 S_A(\rho_{\mathbf p}\|\rho_{\mathbf q})
 =\sum_i p_i\left[S_A(\rho_{\alpha_i}\|\rho_{\mathbf q})
                  -S_A(\rho_{\alpha_i}\|\rho_{\mathbf p})\right].
 \label{eq: mixture mixture relative entropy identity}
\end{equation}
Consequently, writing
$2\Delta_{L'_{ij}}=(\alpha_i-\alpha_j)^2+(\bar\alpha_i-\bar\alpha_j)^2$,
the single-block contributions read
\begin{align}
 S_A(\rho_{\mathbf p}\|\rho_{\mathbf q})\big|_{\rm one\,block}
 ={}&D_{\rm KL}(\mathbf p\|\mathbf q)
 +\sum_i p_i\sum_{j\ne i}(2\pi\epsilon)^{2\Delta_{L'_{ij}}}
\Bigg\{m_{\Delta_{L'_{ij}}}\!\left(\frac{p_j}{p_i}\right)
 \left[1-\mathcal R_{\Delta_{L'_{ij}}}\!\left(\frac{p_j}{p_i}\right)\epsilon\right]
 \nonumber\\[-0.3ex]
 &\qquad\qquad-m_{\Delta_{L'_{ij}}}\!\left(\frac{q_j}{q_i}\right)
 \left[1-\mathcal R_{\Delta_{L'_{ij}}}\!\left(\frac{q_j}{q_i}\right)\epsilon\right]
 \Bigg\}+\cdots.
 \label{eq: coherent mixture mixture final}
\end{align}
The same multi-label qualification applies here. In particular,
Eq.~\eqref{eq: coherent mixture mixture final} is not an unconditional
expansion through the highest power shown for an arbitrary ensemble.

\section{Exact free-fermion spectral calculation}\label{app:exact}

This appendix contains the derivations behind Subsec.~\ref{sec:rank-one}. Subsection~\ref{app:exact-charge} shows that a vertex pair enters the relative entropy only through $\Delta_{L'}$. Subsection~\ref{app:exact-resolvent} finds the spectrum of the vacuum kernel and the function $v_0$, and describes the kernel of the mixture. Subsection~\ref{app:exact-contour} moves the integral for the relative entropy from the resolvent set onto the spectrum, and derives the entropy of the mixture. Subsection~\ref{app:exact-asymptotics} derives the expansions used in Subsecs.~\ref{subsec:asymptcoeff} and \ref{subsec:nonuniform}. We use the variables of Table~\ref{tab:ff-variables}: $g$ and $\omega$ label the spectrum of the kernels, and $z$ and $t$ label its complement, the resolvent set.

\subsection{Vertex phases and charge-difference dependence}\label{app:exact-charge}

We start by proving the statement of Subsec.~\ref{sec:rank-one} that in the replica trick for the relative entropy of vertex operators in free boson theory, a vertex pair enters only through $\Delta_{L'}$. A replica word of vertex states is a correlator of vertex operators, and such a correlator is a product of complex factors. The only part of it that could depend on more than the charge differences between sheets is its phase. We show that this phase cancels exactly against the phase of the conformal Jacobians. What remains is a positive product, to which the word formula of Appendix~\ref{app:boson} applies. We work in the chiral sector, since the antichiral one is the complex conjugate.

Let the letter on sheet $j$ be a vertex state of chiral charge $a_j$, $j=0,\ldots,n-1$. Its two insertions $V_{a_j}(z_j^+)$ and $V_{-a_j}(z_j^-)$ sit at the points of Eq.~\eqref{eq:replica-points} on the unit circle, so the word is neutral. We label all $2n$ insertions by $u$, with charges $q_u$ obeying $\sum_uq_u=0$ and positions $z_u=e^{i\theta_u}$. The chiral correlator is the neutral product of Eq.~\eqref{eq:vertex-neutral-product}, $\prod_{u<v}z_{uv}^{q_uq_v}$, and on the unit circle each factor splits into a phase and a modulus,

\begin{equation}
 z_{uv}=z_u-z_v=e^{i(\theta_u+\theta_v)/2}\;2i\sin\frac{\theta_u-\theta_v}{2}.
\end{equation}
Neutrality fixes the total phase in terms of the single-insertion data, since each $\theta_u$ multiplies $q_u\sum_{v\neq u}q_v$ and $\sum_uq_u=0$ gives

\begin{equation}
 \sum_{u<v}q_uq_v(\theta_u+\theta_v)=-\sum_uq_u^2\theta_u,
 \qquad
 \sum_{u<v}q_uq_v=-\frac12\sum_uq_u^2 .
\end{equation}
The phase of the correlator is therefore
\begin{equation}
 \exp\Big[-\frac i2\sum_uq_u^2\theta_u\Big]\;i^{-\frac12\sum_uq_u^2}.
\end{equation}
A vertex operator $V_{q_u}$ is a primary of weight $q_u^2/2$. Writing the insertion at $z_u=e^{i\theta_u}$ in terms of the angle $\theta_u$ rather than $z_u$ gives the Jacobian
\begin{equation}
 \Big(\frac{dz_u}{d\theta_u}\Big)^{q_u^2/2}=\big(ie^{i\theta_u}\big)^{q_u^2/2},
\end{equation}
whose phase is $\exp[\tfrac i2q_u^2\theta_u]\,i^{q_u^2/2}$. The product over $u$ of these Jacobians has exactly the inverse phase of the correlator, so the two cancel. In the antichiral sector $d\bar z/d\theta=-ie^{-i\theta}$ and the correlator phase is complex conjugated, so the cancellation holds there independently. No phase survives, even for words with $\delta^2\neq\bar\delta^2$.

The remaining factors are the moduli $|2\sin\frac{\theta_u-\theta_v}2|^{q_uq_v}$, with branches fixed continuously from small $x$, and the moduli of the Jacobians. They combine into a positive product that depends only on the charge differences between sheets (Appendix~\ref{app:boson}), and for a binary word only on $\delta^2+\bar\delta^2=2\Delta_{L'}$. This is the statement used in Subsec.~\ref{sec:rank-one}.

\subsection{Spectrum of the vacuum kernel and the resolvent of the added mode}\label{app:exact-resolvent}
This subsection derives the three inputs of Subsec.~\ref{sec:rank-one}: the spectrum of the vacuum kernel, Eq.~\eqref{eq:ff-vac-spectrum}, the spectral measure of the added mode, Eq.~\eqref{eq:ff-spectral-measure-main}, and its resolvent, Eq.~\eqref{eq:ff-resolvent-main}. It then describes the kernel of the mixture in the same terms.

\paragraph{Eigenfunctions and spectrum:}
We diagonalize $G_{{\rm vac},A}$ by mapping the interval to a half-line, where the modular Hamiltonian is a boost~\cite{Casini_2009,CasiniHuerta2009multi}. With $u$ the angle on the circle, the maps are
\begin{equation}
 w=\tan\frac u2,\qquad \chi=\frac{a+w}{a-w},\qquad s=\log \chi,\qquad a=\tan\frac{\pi x}{2}.
 \label{eq:ff-maps}
\end{equation}
The first sends the circle to the real line and $A$ to $(-a,a)$. The second is a Möbius map that sends $(-a,a)$ to the half-line $\chi>0$, with the endpoints of $A$ at $\chi=0$ and $\chi=\infty$. On the half-line the vacuum modular flow is the boost of the Rindler wedge (Bisognano--Wichmann~\cite{Bisognano1976,Haag:1992hx}). A boost acts on a chiral field as the dilation $\chi\to e^{\tau}\chi$ of its light-cone coordinate, which is the translation $s\to s+\tau$. The generator of the flow is $\hat\omega=-i\partial_s$, with delta-normalized eigenfunctions $e^{i\omega s}/\sqrt{2\pi}$, and the vacuum kernel is its Fermi function,
\begin{equation}
 G_{{\rm vac},A}=\frac{1}{1+e^{2\pi\hat\omega}} .
 \label{eq:ff-vac-fermi}
\end{equation}
For the antichiral fermion the dilation is $\chi\to e^{-\tau}\chi$, and $\omega\to-\omega$ below.

The operator $\hat\omega$ has the whole real line as its spectrum, and the Fermi function takes every value between $0$ and $1$ once. The spectrum of $G_{{\rm vac},A}$ is therefore the interval $[0,1]$, it is continuous, and it is the same for every $x$. The chiral fermion has weight $\tfrac12$, so returning to the coordinate $u$ multiplies the eigenfunctions by the Jacobian $\sqrt{ds/du}$. The modular eigenfunctions are plane waves in $s$,
\begin{equation}
 \phi_\omega(u)=\sqrt{\frac{s'(u)}{2\pi}}\,e^{i\omega s(u)},\qquad s'(u)=\frac{a(1+w^2)}{a^2-w^2},
 \qquad \int_Adu\,\phi_\omega^*\phi_{\omega'}=\delta(\omega-\omega').
 \label{eq:ff-eigenfunctions}
\end{equation}
These are the modes $\phi_l$ of Eq.~\eqref{eq:ff-product-modes} for the vacuum kernel. The discrete label $l$ is replaced by the modular frequency $\omega$, the eigenvalue $\epsilon_l$ by $2\pi\omega$, and the occupation $g_l$ by $g(\omega)=(1+e^{2\pi\omega})^{-1}$. This is Eq.~\eqref{eq:ff-vac-spectrum}. The dependence on $x$ is carried by the map $s(u)$ alone.

\paragraph{Spectral measure of the added mode:}
The added mode is $\zeta(u)=e^{iu/2}/\sqrt{2\pi}$. Its overlaps with the eigenfunctions give its spectral measure,
\begin{equation}
 \varrho(\omega)=|\langle\phi_\omega|\zeta_A\rangle|^2
 =\left|\frac1{2\pi}\int_{-\pi x}^{\pi x}du\,\sqrt{s'(u)}\,
 e^{-i\omega s(u)+iu/2}\right|^2
 =\frac{\sin\pi x}{2}\frac{e^{2\pi x\omega}}{\cosh^2\pi\omega}.
 \label{eq:ff-spectral-measure}
\end{equation}
Its normalization and first modular moment are
\begin{equation}
 \int d\omega\,\varrho(\omega)=x,\qquad
 \int d\omega\,2\pi\omega\,\varrho(\omega)=1-\pi x\cot(\pi x).
\end{equation}
The normalization reproduces $\|\zeta_A\|^2=x$. The first moment is the excess modular energy $2\Delta F(x)$ of Eq.~\eqref{eq:vacuum-modular-energy} with $\Delta=1/2$.

Two other forms of the same measure are useful. The first separates the vacuum weight. Since $g(1-g)=1/4\cosh^2\pi\omega$,
\begin{equation}
 \varrho(\omega)=2\sin(\pi x)\;e^{2\pi x\omega}\;g(\omega)\big(1-g(\omega)\big).
 \label{eq:ff-likelihood}
\end{equation}
The added fermion is distributed over the one-particle modular energy as $e^{2\pi x\omega}$ relative to the vacuum weight $g(1-g)$, which decays as $e^{-2\pi\omega}$ at large $\omega$. On the spectrum, these are the ratio $v_0=e^{xt}$ and the weight $e^{-t}$ of the scaling argument of Subsec.~\ref{subsec:nonuniform}. The second form is the density with respect to the eigenvalue $g$ instead of $\omega$. With $|dg|=2\pi g(1-g)\,d\omega$ and $e^{2\pi\omega}=(1-g)/g$,
\begin{equation}
 \varrho(g)=\frac{\sin\pi x}{\pi}\,g^{-x}(1-g)^x,\qquad 0<g<1 .
 \label{eq:ff-spectral-measure-g}
\end{equation}
We use the same symbol $\varrho$ for the two densities, and the argument indicates which one is meant.

\paragraph{The resolvent of the added mode:}
For $z$ outside $[0,1]$, inserting the eigenfunctions in the definition Eq.~\eqref{eq:ff-v-def} gives an integral over the spectrum,
\begin{equation}
 v_0(z)=1+\langle\zeta_A|(G_{{\rm vac},A}-z)^{-1}|\zeta_A\rangle=1+\int_0^1dg\,\frac{\varrho(g)}{g-z} .
 \label{eq:ff-v0-stieltjes-def}
\end{equation}
The integral is the Stieltjes transform of the measure $\varrho(g)\,dg$. To evaluate it, consider the function
\begin{equation}
 V(z)=\left(\frac{z-1}{z}\right)^x ,
\end{equation}
with the branch that is real on the two half-lines $z<0$ and $z>1$. It is analytic on $\mathbb C\setminus[0,1]$, and $V(z)-1$ vanishes as $-x/z$ at infinity. On the two sides of the segment $[0,1]$ the ratio $(z-1)/z$ tends to $e^{\pm i\pi}(1-g)/g$, so
\begin{equation}
 V(g\pm i0)=e^{\pm i\pi x}\left(\frac{1-g}{g}\right)^x,
 \qquad
 V(g+i0)-V(g-i0)=2\pi i\,\varrho(g).
\end{equation}
The singularities of $V$ at the ends of the segment are integrable for $x<1$. Cauchy's theorem, applied to a contour that surrounds the segment, then expresses $V(z)-1$ through its discontinuity, which is exactly the integral in Eq.~\eqref{eq:ff-v0-stieltjes-def}. Therefore
\begin{equation}
 v_0(z)=\left(\frac{z-1}{z}\right)^x,\qquad z\notin[0,1].
 \label{eq:ff-stieltjes}
\end{equation}
This is Eq.~\eqref{eq:ff-resolvent-main} of the main text. The branch cut of $v_0$ is the spectrum, and its discontinuity is the spectral measure. At $x=1$ the measure collapses to a delta function at $g=0$, and $v_0=1-1/z$.

\paragraph{The kernel of the mixture:}
The rank-one resolvent identity (Sherman--Morrison) gives the resolvent of $G_{y,A}$ in the added mode,
\begin{equation}
 \langle\zeta_A|(G_{y,A}-z)^{-1}|\zeta_A\rangle
 =\frac{v_0(z)-1}{v_y(z)},\qquad v_y(z)=y+(1-y)\,v_0(z).
 \label{eq:ff-perturbed-resolvent}
\end{equation}
Everything about $G_{y,A}$ that we need follows from the boundary values of $v_y$ on the spectrum. By Eq.~\eqref{eq:ff-stieltjes},
\begin{equation}
 v_y\big(g(\omega)\pm i0\big)=y+(1-y)\,e^{\pm i\pi x}\,e^{2\pi x\omega}.
 \label{eq:ff-vy-boundary}
\end{equation}
The modulus and the phase of this boundary value have separate meanings. The discontinuity of Eq.~\eqref{eq:ff-perturbed-resolvent} is the spectral measure of the added mode with respect to $G_{y,A}$, and it involves the modulus,
\begin{equation}
 \varrho_y(g)=\frac{\varrho(g)}{|v_y(g+i0)|^2},
 \qquad
 |v_y|^2=y^2+2y(1-y)\cos(\pi x)\,e^{2\pi x\omega}+(1-y)^2e^{4\pi x\omega}.
 \label{eq:ff-perturbed-measure}
\end{equation}
The phase is the spectral shift function~\cite{BirmanYafaev1993},
\begin{equation}
 \xi_y(\omega)=\frac1\pi\arg v_y\big(g(\omega)+i0\big)
 =\frac1\pi\arg\Big[y+(1-y)\,e^{i\pi x}\,e^{2\pi x\omega}\Big].
 \label{eq:ff-spectral-shift}
\end{equation}
Since $v_y$ has no zero on the two half-lines, the rank-one term does not move the spectrum as a set, which is again $[0,1]$. It moves the levels inside it. In a regularization with discrete levels, $\xi_y$ counts the number of level spacings by which the levels near $g$ are raised. It determines the perturbation determinant on the whole resolvent set, and the change of the trace of any smooth function $\vartheta$,
\begin{equation}
 \log v_y(z)=\int_0^1dg\,\frac{\xi_y(g)}{g-z},
 \qquad
 \tr\big[\vartheta(G_{y,A})-\vartheta(G_{{\rm vac},A})\big]=\int_0^1dg\,\vartheta'(g)\,\xi_y(g).
 \label{eq:ff-krein-app}
\end{equation}
The first relation is the same Cauchy argument as above, applied to $\log v_y$, whose discontinuity across the segment is $2\pi i\,\xi_y$. At $y=0$ the boundary value is $e^{i\pi x}e^{2\pi x\omega}$, so $\xi_0=x$ for all $\omega$, and the first relation reduces to $\log v_0=x\log[(z-1)/z]$. Adding the fermion raises every level by the fraction $x$ of the local level spacing. With $\vartheta(g)=g$ the charge in $A$ increases by $x$, and with $\vartheta=\mathsf H$ the entropy changes by $x\,[\mathsf H(1)-\mathsf H(0)]=0$, so the vertex state has the entanglement entropy of the vacuum, as found in Subsection~\ref{subsec:chargediff}.

For the mixture, $\xi_y(\omega)$ increases monotonically from $0$ at $\omega\to-\infty$ to $x$ at $\omega\to+\infty$. The crossover is at the modular frequency $\omega_*$ where the two terms in Eq.~\eqref{eq:ff-spectral-shift} have equal size,
\begin{equation}
 e^{2\pi x\omega_*}=\frac{y}{1-y}.
 \label{eq:ff-crossover}
\end{equation}
The kernel of the mixture resembles that of the vacuum for modes below $\omega_*$, and that of the state $\ket1$ for modes above it. As $y\to1$ the crossover moves to large modular frequency, where the vacuum weight $g(1-g)\simeq e^{-2\pi\omega_*}$ is of order $(1-y)^{1/x}$. This is the frequency selected by the measurement of Subsec.~\ref{subsec:universality}.

\begin{figure}[tb]\centering
\begin{tikzpicture}[>=Stealth]
 \draw[blue!65!black,line width=1.3pt] (-3.0,0) -- (0,0);
 \draw[orange!85!black,line width=1.3pt] (1.7,0) -- (4.7,0);
 \draw[black,line width=3pt] (0,0) -- (1.7,0);
 \fill (0,0) circle (0.07); \fill (1.7,0) circle (0.07);
 \node[below,font=\footnotesize] at (0,-0.12) {$0$};
 \node[below,font=\footnotesize] at (1.7,-0.12) {$1$};
 \node[above,font=\footnotesize] at (0.85,0.12) {spectrum, $g$};
 \node[above,font=\footnotesize,blue!65!black] at (-1.6,0.12) {$z<0$};
 \node[below,font=\footnotesize,blue!65!black] at (-1.6,-0.12) {$t>0$};
 \node[above,font=\footnotesize,orange!85!black] at (3.3,0.12) {$z>1$};
 \node[below,font=\footnotesize,orange!85!black] at (3.3,-0.12) {$t<0$};
 \node[font=\footnotesize] at (0.85,-1.35) {$z$ plane};
\end{tikzpicture}
\hspace{1.0cm}
\begin{tikzpicture}[>=Stealth]
 \fill[gray!12] (-2.6,-0.8) rectangle (2.6,0.8);
 \draw[black,line width=3pt] (-2.6,0.8) -- (2.6,0.8);
 \draw[black,line width=3pt] (-2.6,-0.8) -- (2.6,-0.8);
 \draw[orange!85!black,line width=1.3pt] (-2.6,0) -- (0,0);
 \draw[blue!65!black,line width=1.3pt] (0,0) -- (2.6,0);
 \fill (0,0) circle (0.06);
 \node[above,font=\scriptsize] at (0,0.02) {$t=0$};
 \node[above,font=\footnotesize] at (0,0.88) {spectrum, $t=2\pi\omega+i\pi$};
 \node[below,font=\footnotesize] at (0,-0.88) {spectrum, $t=2\pi\omega-i\pi$};
 \node[font=\footnotesize,blue!65!black] at (1.5,-0.25) {$z<0$};
 \node[font=\footnotesize,orange!85!black] at (-1.5,-0.25) {$z>1$};
 \node[font=\footnotesize] at (0,-1.75) {$t$ plane};
\end{tikzpicture}
\caption{Left: the spectrum of a fermion kernel is contained in $[0,1]$ (thick segment), and the real part of its resolvent set consists of the two half-lines $z<0$ and $z>1$, over which the relative entropy is integrated in Eq.~\eqref{eq:ff-z-integral}. Right: the variable $t$ of Eq.~\eqref{eq:ff-t-variable} maps the resolvent set $\mathbb C\setminus[0,1]$ to the strip $|\operatorname{Im}t|<\pi$. The two half-lines become the real $t$ axis, joined at $t=0$, which is $z=\infty$. The spectrum becomes the two edges of the strip, where $\operatorname{Re}t$ is the modular energy $2\pi\omega$.}
\label{fig:resolvent-set}
\end{figure}
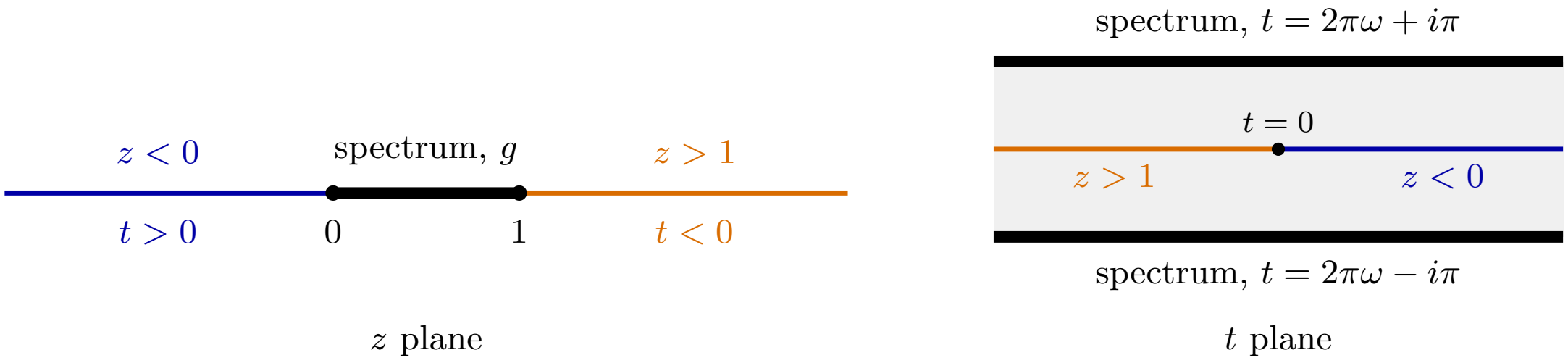

\paragraph{The variable $t$:}
The map $t=\log[(z-1)/z]$ sends the resolvent set $\mathbb C\setminus[0,1]$ to the strip $|\operatorname{Im}t|<\pi$ (Fig.~\ref{fig:resolvent-set}). The two real half-lines of $z$ become the real $t$ axis, which is the integration contour of Eq.~\eqref{eq:exact-integral}. The two sides of the spectrum become the two edges of the strip. Indeed, at an eigenvalue $g(\omega)$ one has $(g-1)/g=-e^{2\pi\omega}$, so that
\begin{equation}
 t=2\pi\omega\pm i\pi .
\end{equation}
The variable $t$ of Eq.~\eqref{eq:exact-integral} is therefore the one-particle vacuum modular energy $2\pi\omega$, over which the added mode is distributed with the weight $\varrho(\omega)$, continued by $i\pi$ from the spectrum to the middle of the strip. Under the same continuation the measure $dt/4\sinh^2(t/2)$ becomes $-g(1-g)\,dt$, which is the vacuum weight of Eq.~\eqref{eq:ff-likelihood}, and $e^{xt}$ becomes the boundary value in Eq.~\eqref{eq:ff-vy-boundary}.

\subsection{From the resolvent set to the spectrum}\label{app:exact-contour}
The main text writes the relative entropy as an integral over the real resolvent set, Eq.~\eqref{eq:ff-z-integral}. Here we move this integral onto the spectrum. This expresses it through the spectral shift and the spectral measure of the mixture, separates the two terms of the Gaussian formula, and gives the entropy of the mixture.

\paragraph{Deforming the contour:}
We write the integrand of Eq.~\eqref{eq:ff-z-integral} as
\begin{equation}
 f\Big(\frac1{v_y(z)}\Big)=\log v_y(z)+\frac{1}{v_y(z)}-1,
 \qquad v_y(z)=y+(1-y)\left(\frac{z-1}{z}\right)^x .
 \label{eq:ff-U-def}
\end{equation}
As a function of complex $z$ it is analytic on $\mathbb C\setminus[0,1]$, because $v_y$ is analytic there and never takes a value on the negative real axis. It decays as $1/z^2$ at infinity. To deform the contour we need a second function, which is analytic in the upper and lower half-planes and jumps by a constant across the two half-lines. Such a function is
\begin{equation}
 \ell(z)=\log\frac{z}{1-z},
\end{equation}
with the principal branch of the logarithm. It is continuous across the segment $(0,1)$, where its argument is positive, and it jumps by $2\pi i$ across $z<0$ and $z>1$, where its argument is negative. Equation~\eqref{eq:ff-z-integral} can therefore be written as
\begin{equation}
 S_A(\rho_{\rm vac}\|\rho_y)=\frac{1}{2\pi i}\int_{\mathbb R\setminus[0,1]}dz\,
 \big[\ell(z+i0)-\ell(z-i0)\big]\,f\Big(\frac1{v_y(z)}\Big).
\end{equation}
Consider the term with $\ell(z+i0)$. Together with the segment $[0,1]$, the two half-lines form the whole real axis, approached from above. The integral of the analytic function $\ell\,f(1/v_y)$ along this line vanishes, because the contour can be closed in the upper half-plane, where the integrand decays as $1/z^2$. The integral over the two half-lines thus equals minus the integral over the segment. The same holds for the term with $\ell(z-i0)$ in the lower half-plane. On the segment $\ell$ is continuous and only $f(1/v_y)$ jumps, between complex conjugate values. The result is an integral over the spectrum,
\begin{equation}
 S_A(\rho_{\rm vac}\|\rho_y)=-\frac1\pi\int_0^1dg\,\log\frac{g}{1-g}\;
 \operatorname{Im}\,f\Big(\frac{1}{v_y(g+i0)}\Big).
 \label{eq:ff-cut-integral}
\end{equation}
The prefactor is the modular energy, $-\log[g/(1-g)]=\mathsf H'(g)=2\pi\omega$. The imaginary part follows from Eq.~\eqref{eq:ff-U-def} and the boundary value Eq.~\eqref{eq:ff-vy-boundary},
\begin{equation}
 \frac1\pi\operatorname{Im}\,f\Big(\frac{1}{v_y(g+i0)}\Big)
 =\frac1\pi\arg v_y-\frac{\operatorname{Im}v_y}{\pi\,|v_y|^2}
 =\xi_y(g)-(1-y)\,\varrho_y(g),
\end{equation}
where we used $\operatorname{Im}v_y(g+i0)=(1-y)\,\pi\varrho(g)$ and Eq.~\eqref{eq:ff-perturbed-measure}. The relative entropy is therefore
\begin{equation}
 S_A(\rho_{\rm vac}\|\rho_y)=\int_0^1dg\;\mathsf H'(g)\,\Big[\xi_y(g)-(1-y)\,\varrho_y(g)\Big].
 \label{eq:ff-spectrum-integral}
\end{equation}
In terms of the modular frequency, with $dg\,\mathsf H'(g)=-\pi^2\omega\,d\omega/\cosh^2\pi\omega$, the explicit form is
\begin{equation}
 S_{0,0\|1,0}(x,y)=\int_{-\infty}^{\infty}d\omega\,\frac{\pi\omega}{\cosh^2\pi\omega}
 \left[\pi\,\xi_y(\omega)-\frac{(1-y)\sin(\pi x)\,e^{2\pi x\omega}}
 {y^2+2y(1-y)\cos(\pi x)\,e^{2\pi x\omega}+(1-y)^2e^{4\pi x\omega}}\right],
 \label{eq:ff-omega-integral}
\end{equation}
with $\xi_y(\omega)$ given in Eq.~\eqref{eq:ff-spectral-shift}. We have checked numerically that Eqs.~\eqref{eq:exact-integral} and \eqref{eq:ff-omega-integral} agree.

\paragraph{The two terms of the Gaussian formula:}
The two terms of Eq.~\eqref{eq:ff-spectrum-integral} can be identified directly, without the contour argument. Since $G_{{\rm vac},A}-G_{y,A}=-(1-y)|\zeta_A\rangle\langle\zeta_A|$, the Gaussian formula Eq.~\eqref{eq:ff-gaussian-relative} reads
\begin{equation}
 S_A(\rho_{\rm vac}\|\rho_y)
 =\tr\!\left[\mathsf H(G_{y,A})-\mathsf H(G_{{\rm vac},A})\right]
 -(1-y)\langle\zeta_A|\mathsf H'(G_{y,A})|\zeta_A\rangle .
 \label{eq:ff-gaussian-relative-rank-one}
\end{equation}
The first term is a difference of traces, given by Eq.~\eqref{eq:ff-krein-app} with $\vartheta=\mathsf H$. The second is a matrix element in the added mode, given by its spectral measure with respect to $G_{y,A}$, Eq.~\eqref{eq:ff-perturbed-measure}. Hence
\begin{align}
 \tr\big[\mathsf H(G_{y,A})-\mathsf H(G_{{\rm vac},A})\big]
 &=\int_0^1dg\,\mathsf H'(g)\,\xi_y(g),\nonumber\\
 -(1-y)\langle\zeta_A|\mathsf H'(G_{y,A})|\zeta_A\rangle
 &=-(1-y)\int_0^1dg\,\mathsf H'(g)\,\varrho_y(g),
 \label{eq:ff-two-cut-terms}
\end{align}
and their sum is Eq.~\eqref{eq:ff-spectrum-integral}. The first term is the excess entropy $E(x,y)$ of the mixture, and the second is the modular-energy difference $\Delta\langle K_y\rangle$, both defined in Subsec.~\ref{sec:rank-one}.

\paragraph{The entropy of the mixture:}
Each of the two terms can be moved back to the resolvent set by the contour argument in reverse. The first becomes the integral of $\log v_y$ over the two half-lines, and the second the integral of $1/v_y-1$. There is one difference from the sum. Separately, the two integrands decay only as $1/z$ at infinity, and the contributions of the arcs at infinity cancel between the upper and lower half-planes only if the two half-lines are cut off symmetrically at large $|z|$. In the variable $t$ this is a principal value at $t=0$, which pairs $t$ with $-t$. Since
\begin{equation}
 v_y(t)\,v_y(-t)=1+4y(1-y)\sinh^2\!\left(\frac{xt}{2}\right),
\end{equation}
with $v_y(t)$ given in Eq.~\eqref{eq:ff-vy-t}, the excess entropy is
\begin{equation}
 E(x,y)=\int_0^\infty\frac{dt}{4\sinh^2(t/2)}
 \log\!\left[1+4y(1-y)\sinh^2\!\left(\frac{xt}{2}\right)\right].
 \label{eq:ff-mixture-excess-entropy}
\end{equation}
In the same way, the modular-energy difference is
\begin{equation}
 \Delta\langle K_y\rangle=\int_0^\infty\frac{dt}{4\sinh^2(t/2)}
 \left[\frac{1}{v_y(t)}+\frac{1}{v_y(-t)}-2\right].
 \label{eq:ff-modular-energy-difference}
\end{equation}
The sum of the two is Eq.~\eqref{eq:exact-integral}.

The excess entropy is symmetric under $y\leftrightarrow1-y$. The second relation in Eq.~\eqref{eq:ff-entropy-split} follows by differentiating the entropy of the mixture. Since $\partial_y\rho_{y,A}=\rho_{{\rm vac},A}-\rho_{1,A}$ and $\rho_{{\rm vac},A}-\rho_{y,A}=(1-y)(\rho_{{\rm vac},A}-\rho_{1,A})$,
\begin{equation}
 \partial_yE(x,y)=\tr\big[(\rho_{{\rm vac},A}-\rho_{1,A})K_{y,A}\big]
 =\frac{\Delta\langle K_y\rangle}{1-y}.
 \label{eq:ff-excess-entropy-derivative}
\end{equation}
The symmetry of $E$ then gives $\Delta\langle K_{1/2}\rangle=0$ for every interval size. For $y=1/2$ the odd part of the integrand of Eq.~\eqref{eq:exact-integral} drops out, which gives the first line of Eq.~\eqref{eq:exact-half}. Integration by parts then gives the second line.

\subsection{Expansions and the nonperturbative scaling at large intervals}\label{app:exact-asymptotics}

\paragraph{Small intervals:} Expanding the bracket of Eq.~\eqref{eq:exact-integral} in $x$ at fixed $y$ leaves the even moments
\begin{equation}
 \int_{-\infty}^\infty\frac{dt\,t^{2k}}{4\sinh^2(t/2)}=(2\pi)^{2k}|B_{2k}|
\end{equation}
and the odd ones cancel. The first two are $2\pi^2/3$ and $8\pi^4/15$.  With $\tau=t_y(e^{xt}-1)$, $t_y=1-y$, and
\begin{equation}
 f\Big(\frac{1}{1+\tau}\Big)=\frac{\tau^2}{2}-\frac{2\tau^3}{3}+\frac{3\tau^4}{4}+\cdots,
\end{equation}
this gives Eq.~\eqref{eq:exact-small}, and for $y=1/2$ the first two terms of Eq.~\eqref{eq:exact-small-half}. For $y\to0$ the two coefficients reduce to $1/3$ and $7/45-8/15+2/5=1/45$, the expansion of $F(x)=1-\pi x\cot\pi x$. This is the factor multiplying $\gamma^2+\bar\gamma^2$ in Eq.~\eqref{eq:K-vertex-linear}.

\paragraph{Large intervals:} Expanding at $x=1$ gives Eqs.~\eqref{eq:exact-c0} and \eqref{eq:exact-c1}. As $y\to1$ the leading coefficient behaves as $c_0\simeq(1-y)|\log(1-y)|$, which is the limit of $2\pi m_{1/2}(\lambda)$ treated in Appendix~\ref{app:kernel-asymptotics}.

\paragraph{The limit $y\to1$:} The two regimes of Subsec.~\ref{subsec:nonuniform} are justified as follows. Since $\tau=t_y(e^{xt}-1)\ge-t_y$, and $0\le f(1/(1+\tau))\le C\tau^2$ for $\tau\ge-1/2$, that is for $y\ge1/2$, the integrand of Eq.~\eqref{eq:exact-integral} divided by $t_y^2$ is bounded by $C(e^{xt}-1)^2/4\sinh^2(t/2)$, which is integrable for $x<1/2$. Dominated convergence then gives Eq.~\eqref{eq:fisher-exact}, with
\begin{equation}
 \int_{-\infty}^\infty\frac{dt\,(e^{xt}-1)^2}{4\sinh^2(t/2)}=\frac{2\pi x}{\sin(2\pi x)}-1
\end{equation}
and a remainder that is $o(t_y^2)$.

For $x>1/2$ the integral is dominated by the crossover $t_ye^{xt}\sim1$, and the substitution $s=t_ye^{xt}$ of the main text leaves the integral of Eq.~\eqref{eq:c-closed}. It is a Mellin transform. For $0<a<1$,
\begin{equation}
 \int_0^\infty ds\,s^{-1-a}\log(1+s)=\frac{\pi}{a\sin\pi a},\qquad
 \int_0^\infty ds\,\frac{s^{-a}}{1+s}=\frac{\pi}{\sin\pi a},
\end{equation}
and the two combine into
\begin{equation}
 \int_0^\infty ds\,s^{-1-a}\,f\Big(\frac{1}{1+s}\Big)=\frac{\pi(1-a)}{a\sin\pi a},
 \label{eq:ff-mellin}
\end{equation}
which converges for $0<a<2$. With $a=1/x$ this is the closed form of Eq.~\eqref{eq:c-closed}, and its continuation past $a=2$ is the coefficient of $t_y^{1/x}$ for $x<1/2$ when $1/x$ is noninteger. At $x=1/2$, the integrand is $t_y^2/2$ for $1\ll t\ll2|\log t_y|$, giving the leading term $t_y^2|\log t_y|$ of Eq.~\eqref{eq:fisher-half-circle}. Since the integral equals $1$ at $x=1$, expanding $t_y^{1/x}/x$ about $x=1$ gives the deficit $-\log y-S_{0,0\|1,0}\simeq\epsilon\,t_y|\log t_y|$ to leading logarithmic accuracy. This is the $y\to1$ limit of $c_0$ above.

At $x=1/n$ with integer $n\ge3$, the pole of this continuation produces a $t_y^n\log(1/t_y)$ term rather than a pure power. For example, at $x=1/3$ the first correction to Eq.~\eqref{eq:fisher-exact} is $-2t_y^3\log(1/t_y)+O(t_y^3)$. This is a curious phenomenon which deserves further study.

\section{Numerical methods and fitting data}
\label{app:num-methods}
This appendix details the lattice constructions, numerical algorithms, and fitting procedures underlying Section~\ref{sec:numerics}. Subsections~\ref{app:num-ising} and~\ref{app:num-boson} construct the subsystem reduced density and transition matrices for the critical Ising and compact-boson chains. Subsection~\ref{app:num-gram} reduces the large-interval deficit to a small Gram matrix, and Subsection~\ref{app:num-precision} formulates a cancellation-free evaluation of the relative entropy and deficit. Subsections~\ref{app:num-fitting}--\ref{app:num-lengths} specify the regression models and compile the fit data across subsystem lengths. We retain $A$ for the observed interval and denote the short computational block of $l$ sites by $B$. For a small interval, $B=A$ and $x=l/N$. For a large interval, $B=A^c$, so the observed region is $B^c=A$ and $\epsilon=1-x=l/N$.

\subsection{Exact Ising primary states and interval matrices}
\label{app:num-ising}
The Hamiltonian of the critical Ising chain used here is
\begin{equation}
 H=-\sum_{j=0}^{N-1}X_jX_{j+1}-\sum_{j=0}^{N-1}Z_j,
 \qquad X_N=X_0,\qquad P=\prod_{j=0}^{N-1} Z_j,
 \label{eq:num-ising-H}
\end{equation}
where $X_j,Y_j,Z_j$ are the Pauli matrices at site $j$ and $P$ is the $\mathbb{Z}_2$ parity. The Jordan--Wigner transformation introduces $2N$ Majorana modes $\gamma_{2j}=(\prod_{k<j}Z_k)X_j$ and $\gamma_{2j+1}=(\prod_{k<j}Z_k)Y_j$ with $\{\gamma_r,\gamma_s\}=2\delta_{rs}$, transforming $H$ into a quadratic form in each parity sector~\cite{numPeschelEisler}. On the even-$N$ chains used here, let $k_m$ be the Fourier momentum for the Majorana index $r$ and $q_m=2k_m\bmod 2\pi$ the physical lattice momentum for the site index $j$. In the even parity sector ($P=+1$, antiperiodic boundary conditions), $k_m=\pi(m+1/2)/N$ for $m=0,\ldots,2N-1$. The vacuum $\ket0$ associated with the identity primary $\mathbf 1$ has signed Fourier weights $w_m=-\operatorname{sgn}(\sin k_m)$. The energy state $\ket\eps$ occupies the lowest quasiparticle pair at $q=\pm\pi/N$, reversing $w_m$ at $m\in\{0,N-1,N,2N-1\}$. In the odd parity sector ($P=-1$, periodic boundary conditions), the spin state $\ket\sigma$ has $k_m=\pi m/N$ and the same vacuum weights for $m\ne 0,N$. We set $w_0=w_N=0$ in the Fourier sum and include the zero-mode covariance fixed by odd parity separately below.

With the convention $(G_\Psi)_{rs}=(i/2)\bra\Psi[\gamma_r,\gamma_s]\ket\Psi$, the real antisymmetric Majorana covariance is
\begin{equation}
 (G_{\Psi})_{rs}=-\frac{1}{2N}\sum_{m=0}^{2N-1}w_m \sin\left[k_m(r-s)\right]
 +\begin{cases}\frac{(-1)^r-(-1)^s}{2N},&\Psi=\sigma,\\0,&\Psi=0,\eps,
 \end{cases}
 \label{eq:num-covariance}
\end{equation}
which vanishes on the diagonal. Restricting $G_\Psi$ to the first $2l$ Majoranas gives the block $G_{\Psi,B}$ for the contiguous subsystem $B=\{0,\ldots,l-1\}$. An orthogonal transformation $O \in \mathrm{O}(2l)$ brings it to $O^T G_{\Psi,B} O = \bigoplus_{j=0}^{l-1} \left(\begin{smallmatrix}0&g_j\\-g_j&0\end{smallmatrix}\right)$ with $g_j \in [0,1]$. In terms of the rotated Majorana basis $b_r = \sum_s O_{sr}\gamma_s$, the subsystem density matrix is
\begin{equation}
 \rho_{\Psi,B}=2^{-l}\prod_{j=0}^{l-1}
       (\mathbb{I}+i g_j b_{2j}b_{2j+1}).
 \label{eq:num-ising-rdm}
\end{equation}
Because the Jordan--Wigner strings of sites in $B=\{0,\ldots,l-1\}$ lie entirely within $B$, Eq.~\eqref{eq:num-ising-rdm} reproduces the physical spin reduced density matrix on $B$. Though each $\rho_{\Psi,B}$ is Gaussian, the mixture $\rho_{y,B} = y\rho_{\Psi,B}+(1-y)\rho_{\Phi,B}$ is non-Gaussian. Because every primary density matrix commutes with the subsystem $\mathbb{Z}_2$ parity $P_B=\prod_{j=0}^{l-1}Z_j$, we diagonalize $\rho_{y,B}$ separately in its two $2^{l-1}\times 2^{l-1}$ parity sectors.

\subsection{Compact-boson states and exact environment contraction}
\label{app:num-boson}
In the compact free-boson CFT at radius $R=\sqrt2$, the vertex operators $V_{\alpha,\bar\alpha}$ in Eq.~\eqref{eq:boson-vertex-operator} have conformal weights $(h,\bar h)=(\alpha^2/2,\bar\alpha^2/2)$~\cite{Thorngren2021}. We use the three mutually orthogonal primary states $\ket{0,0}$, $\ket{s,s}$, and $\ket{3s,s}$, with $s=1/\sqrt2$. On $N$ sites with coordinates $z_j=e^{2\pi i j/N}$, conformal-block wavefunctions with an insertion at $W \gg 1$ regularizing spatial infinity in radial quantization ($W=10^8$ in our calculations) yield hard-core boson lattice states of Jastrow form~\cite{numHerwerth}. In the particle number basis $\ket{\mathbf n}=\bigotimes_{j=0}^{N-1}\ket{n_j}$ ($n_j\in\{0,1\}$), the wavefunction coefficient of the normalized state $\psi_{\alpha,\bar\alpha}(\mathbf n)=\braket{\mathbf n|\alpha,\bar\alpha}$ is
\begin{align}
 \psi_{\alpha,\bar\alpha}(\mathbf n)&=\frac{1}{\sqrt{\mathcal Z_{\alpha,\bar\alpha}}}
 \prod_{j=0}^{N-1}\left[z_j^{\sqrt2\alpha+1}(1-z_j/W)^{\sqrt2\bar\alpha}\right]^{n_j}
 \prod_{0\leq j<k<N}(z_k-z_j)^{2n_j n_k},\nonumber\\
 \sum_{j=0}^{N-1}n_j&=\frac{N-\sqrt2(\alpha+\bar\alpha)}{2}.
 \label{eq:num-boson-wavefunction}
\end{align}
This coefficient vanishes for other particle numbers.

Let $\mathbf n_B,\mathbf n'_B\in\{0,1\}^l$ and $\mathbf m\in\{0,1\}^{N-l}$ denote occupation configurations on $B$ and $B^c$, respectively. Label the ordered pair $(\Psi,\Phi)$ by $a=1,2$ ($\Psi_1=\Psi$, $\Psi_2=\Phi$), with charges $(\alpha_a,\bar\alpha_a)$ and total particle numbers $M_a$. Thus $(\delta,\bar\delta)=(\alpha_2-\alpha_1,\bar\alpha_2-\bar\alpha_1)$ in Eq.~\eqref{eq:charge-reduction}. The reduced transition matrix $\mathsf T_{B}^{\Psi\Phi}=\tr_{B^c}\ket\Psi\bra\Phi$ on $B$ has matrix elements
\begin{equation}
 \bra{\mathbf n_{B}}\mathsf T_{B}^{\Psi\Phi}\ket{\mathbf n'_{B}}
 =\sum_{\mathbf m}\psi_1(\mathbf n_{B},\mathbf m)
       \psi_2^*(\mathbf n'_{B},\mathbf m).
 \label{eq:num-boson-transition}
\end{equation}
The matrix element vanishes unless $0\leq M_{B^c} = M_1 - \sum_{j\in B}n_j = M_2 - \sum_{j\in B}n'_j \leq N-l$, which fixes the environment particle number $M_{B^c}$. Factoring the wavefunction into subsystem and environment contributions, the local factor associated with $B$ is
\begin{equation}
 L_a(\mathbf n_{B})=\frac{1}{\sqrt{\mathcal Z_a}}
 \prod_{j\in B}\left[z_j^{\sqrt2\alpha_a+1}(1-z_j/W)^{\sqrt2\bar\alpha_a}\right]^{n_j}
 \prod_{j<k\in B}(z_k-z_j)^{2n_j n_k},
 \label{eq:num-boson-local-factor}
\end{equation}
and the full wavefunction can be written as
\begin{align}
 \psi_a(\mathbf n_{B},\mathbf m)
 &=L_a(\mathbf n_{B})
   \prod_{k\in B^c}\left[z_k^{\sqrt2\alpha_a+1}(1-z_k/W)^{\sqrt2\bar\alpha_a}\right]^{m_k}\nonumber\\
 &\quad\times\prod_{k<r\in B^c}(z_r-z_k)^{2m_km_r}
   \prod_{\substack{j\in B\\k\in B^c}}(z_k-z_j)^{2n_jm_k}.
 \label{eq:num-boson-factorization}
\end{align}
Using $z^*=z^{-1}$ on the unit circle, the environment weight is
\begin{equation}
 w(z)=z^{\sqrt2(\alpha_1-\alpha_2)-2M_2+2}
 (1-z/W)^{\sqrt2\bar\alpha_1}(1-z^*/W)^{\sqrt2\bar\alpha_2}.
 \label{eq:num-environment-weight}
\end{equation}
For a subsystem site $j$, let $\mu_j = n_j+n'_j \in \{0,1,2\}$ denote its multiplicity. The transition matrix element then becomes
\begin{equation}
 \bra{\mathbf n_{B}}\mathsf T_{B}^{\Psi\Phi}\ket{\mathbf n'_{B}}
 =L_1(\mathbf n_{B})L_2^*(\mathbf n'_{B})
   \left(\prod_{j\in B}z_j^{-2M_{B^c} n'_j}\right)\mathcal B,
 \label{eq:num-boson-contracted-transition}
\end{equation}
where $\mathcal B$ denotes the environment sum
\begin{equation}
 \mathcal B=\sum_{\substack{\mathbf m\\\sum_{k\in B^c}m_k=M_{B^c}}}
       \prod_{k<r\in B^c}(z_r-z_k)^{4m_k m_r}
       \prod_{k\in B^c}\left[w(z_k)\prod_{j\in B}(z_k-z_j)^{2\mu_j}\right]^{m_k}.
 \label{eq:num-environment}
\end{equation}

The environment sum $\mathcal B$ can be evaluated in polynomial time via confluent Vandermonde Pfaffians~\cite{numStephan}. Let $f(z)=(1,z,\ldots,z^{M_1+M_2-1})^T$ be the monomial vector. Let $V_{B}$ be the $(M_1+M_2)\times M_{B}^{\mathrm{tot}}$ subsystem matrix (where $M_{B}^{\mathrm{tot}}=\sum_{j\in B}\mu_j$) whose columns are $f(z_j)$ for $\mu_j=1$ and the pair $f(z_j),f'(z_j)$ for $\mu_j=2$. By de Bruijn's integration theorem~\cite{numDeBruijn}, summing the confluent Vandermonde determinant over environment configurations contracts it into the skew-symmetric moment matrix
\begin{equation}
 \mathsf M_{B^c}=\sum_{k\in B^c}w(z_k)
 [f(z_k)f'(z_k)^T-f'(z_k)f(z_k)^T],
 \label{eq:num-moment}
\end{equation}
yielding the exact contracted sum as a bordered Pfaffian:
\begin{equation}
 \mathcal B=\frac{(-1)^{M_{B}^{\mathrm{tot}}(M_{B}^{\mathrm{tot}}-1)/2}}{\prod_{j<k\in B}(z_k-z_j)^{\mu_j\mu_k}}
   \operatorname{Pf}\begin{pmatrix}\mathsf M_{B^c}&V_{B}\\-V_{B}^T&0\end{pmatrix}.
 \label{eq:num-bordered-pf}
\end{equation}
Because the full-chain moment sum $\mathsf M_{\rm full}=\sum_{j=0}^{N-1}w(z_j)[ff'^T-f'f^T]$ is sparse by discrete Fourier orthogonality, $\mathsf M_{B^c}=\mathsf M_{\rm full}-\sum_{j\in B}w(z_j)[ff'^T-f'f^T]$ is obtained by a rank-$2l$ update in $O(l(M_1+M_2)^2)$ operations rather than $O(N(M_1+M_2)^2)$.

\subsection{Large intervals from a small Gram matrix}
\label{app:num-gram}
Because the pure states $\ket\Psi$ and $\ket\Phi$ have Schmidt rank across $B:B^c$ bounded by $\dim\mathcal H_{B} = 2^l$, the complement mixture $\rho_{y,B^c}$ has rank at most $2^{l+1}$. Expanding $\ket\Psi=\sum_{u,v}\mathcal C_{\Psi}(v,u)\ket u_{B}\ket v_{B^c}$ with $\mathcal C_\Psi$ a $(2^{N-l})\times 2^l$ matrix, we define $\mathbf W = \frac{1}{\sqrt2}(\mathcal C_{\Psi},\,\mathcal C_{\Phi})$ at equal mixing $y=1/2$. The nonzero eigenvalues of $\rho_{1/2,B^c}=\mathbf W\mathbf W^\dagger$ coincide with those of the Gram matrix
\begin{equation}
 \mathcal G=\mathbf W^\dagger\mathbf W=\frac12
 \begin{pmatrix}(\rho_{\Psi,B})^T&(\mathsf T_{B}^{\Psi\Phi})^*\\
 (\mathsf T_{B}^{\Psi\Phi})^T&(\rho_{\Phi,B})^T\end{pmatrix},
 \label{eq:num-gram}
\end{equation}
which has dimension $(2^{l+1})\times(2^{l+1})$. In the occupation basis, $*$ denotes entrywise conjugation, $T$ transposition, and $\mathsf T_B^{\Phi\Psi}=(\mathsf T_B^{\Psi\Phi})^\dagger$. Let $\lambda_k > 0$ denote the nonzero eigenvalues and $v_k$ denote normalized eigenvectors of $\mathcal G$. The corresponding eigenvectors of $\rho_{1/2,B^c}$ are $\ket{w_k} = \mathbf W v_k/\sqrt{\lambda_k}$. With projector $P_\Psi = \operatorname{diag}(\mathbb{I}_{2^l}, 0)$ onto the first block of $\mathcal G$, one has $\bra{w_k}\rho_{\Psi,B^c}\ket{w_k} = 2\lambda_k v_k^\dagger P_\Psi v_k$. Since $\tr(\rho_{\Psi,B^c}\log\rho_{\Psi,B^c}) = \tr(\rho_{\Psi,B}\log\rho_{\Psi,B})$ by global purity, the relative entropy on the large complement evaluates exactly to
\begin{equation}
 S_{B^c}(\rho_\Psi\|\rho_{1/2})=\tr(\rho_{\Psi,B}\log\rho_{\Psi,B})
 -2\sum_{\lambda_k>0}\lambda_k(v_k^\dagger P_{\Psi}v_k)\log\lambda_k.
 \label{eq:num-gram-entropy}
\end{equation}
The reversed orientation follows by replacing $P_\Psi \to P_\Phi = \operatorname{diag}(0, \mathbb{I}_{2^l})$ and $\rho_{\Psi,B}\to\rho_{\Phi,B}$.

For the compact boson, $\mathsf T_{B}^{\Psi\Phi}$ is given by Eq.~\eqref{eq:num-boson-contracted-transition}. For the critical Ising chain, global orthogonality $\langle\Psi|\Phi\rangle=0$ is handled by applying a local unitary anchor $U_{B}$ on site $0\in B$ ($U_{B}=X_0$ for pairs involving $\sigma$, or $U_{B}=-Z_0$ for $(0,\eps)$). Then $\ket{\Phi'}=U_{B}\ket\Phi$ has $\langle\Psi|\Phi'\rangle \neq 0$. Applying Majorana Gaussian product identities~\cite{numBravyi,numSurace} gives
\begin{align}
 K&=\mathbb{I}-G_{\Psi}G_{\Phi'},&
 \kappa&=2^{-N/2}|\det K|^{1/4},\nonumber\\
 K Y_{B}&=(\mathbb{I}-iG_{\Psi})\Pi_{B},&
 G_{*,B}&=i\left[\Pi_{B}^T(\mathbb{I}-iG_{\Phi'})Y_{B}-\mathbb{I}_{2l}\right],
 \label{eq:num-anchor-solve}
\end{align}
where $\Pi_{B}$ selects the $2l$ Majoranas in $B$. Choose the relative phase of the states so that $\langle\Phi'|\Psi\rangle=\kappa>0$. Then $\mathsf T_{B}^{\Psi\Phi'}=\tr_{B^c}\ket\Psi\bra{\Phi'}$ has trace $\kappa$. Since $\{\gamma_r,\gamma_s\}=2\delta_{rs}$, $G_{*,B}$ is antisymmetric with off-diagonal entries ($r<s$)
\begin{equation*}
 (G_{*,B})_{rs}
 =\frac{\langle\Phi'|i\gamma_r\gamma_s|\Psi\rangle}{\kappa}.
\end{equation*}
Expanding $\mathsf T_{B}^{\Psi\Phi'}/\kappa$ in Majorana monomials on $B$, only even products contribute because $\ket\Psi$ and $\ket{\Phi'}$ have the same fermion parity. The identity and quadratic terms are $2^{-l}\mathbb{I}$ and $2^{-l}(G_{*,B})_{rs}\,i\gamma_r\gamma_s$ ($r<s$), while higher products follow from Wick's theorem as Pfaffians:
\begin{equation}
 \frac{\mathsf T_{B}^{\Psi\Phi'}}{\kappa}
 =\frac{1}{2^l}\left[\mathbb{I}+
 \sum_{m=1}^{l}\ \sum_{0\le r_1<\cdots<r_{2m}<2l}
 \operatorname{Pf}\!\left((G_{*,B})_{r_1,\ldots,r_{2m}}\right)
 i^m\gamma_{r_1}\cdots\gamma_{r_{2m}}\right],
 \label{eq:num-wick}
\end{equation}
where the Pfaffian uses the rows and columns with indices $r_1,\ldots,r_{2m}$. Finally, since $\bra{\Phi'}U_{B}=\bra\Phi$ and $U_{B}$ acts only on $B$, the matrix entering Eq.~\eqref{eq:num-gram} is $\mathsf T_{B}^{\Psi\Phi}=\mathsf T_{B}^{\Psi\Phi'}U_{B}$.

\subsection{Entropy evaluation and control of cancellation}
\label{app:num-precision}
In the limits $x=l/N \to 0$ or $\epsilon=l/N \to 0$, $S_{\Psi\|\Phi}(x,1/2)$ and $\mathcal D_{\Psi\|\Phi}(\epsilon,1/2)$ vanish as $x^{r_0}$ or $\epsilon^{r_0}$. On the grids of Eq.~\eqref{eq:num-fixed-l-data} (defined in Subsection~\ref{app:num-fitting}), the smallest small-interval relative entropy is $5.9\times10^{-11}$ (Ising), and the smallest large-interval deficit is $1.6\times10^{-14}$ (boson). Evaluating $S(\rho\|\sigma)=-\tr(\rho\log\sigma)-S_{\rm vN}(\rho)$ or the deficit $-\log y-S(\rho\|\sigma)$ by directly subtracting $O(1)$ entropies incurs catastrophic floating-point cancellation.

To avoid this cancellation, we evaluate both quantities via matrix divided differences~\cite{numHigham}. Let $f(t)=t\log t$ with $f(0)=0$. In the applications below, $\operatorname{supp}M\subseteq\operatorname{supp}D$. Work on the positive support of $D$ in its eigenbasis, so $D=\operatorname{diag}(d_i)$ with $d_i>0$; numerically, we retain eigenvalues above $10^{-15}$ in the equal-weight operators (and apply this threshold to the component spectra of $\rho_{\Psi,B}$ and $\rho_{\Phi,B}$ before weighting by $y$ and $1-y$ below). For $M=D+E=V\operatorname{diag}(\lambda_k)V^\dagger\geq0$, $[f(M)-f(D)]_{ii}-f'(d_i)E_{ii}$ can be written exactly as
\begin{equation}
 \mathcal K_i(M,D)=\sum_k|(V^\dagger E)_{ki}|^2
 \frac{\lambda_k\log(\lambda_k/d_i)-\lambda_k+d_i}
      {(\lambda_k-d_i)^2}
 =\sum_k|(V^\dagger E)_{ki}|^2 \frac1{d_i}h(\lambda_k/d_i),
 \label{eq:num-stable-remainder}
\end{equation}
in which $h(v)=\frac{v\log v-v+1}{(v-1)^2}$, with the continuous values $h(0)=1$ and $h(1)=1/2$. For small deviations $u=(\lambda-d)/d$ (writing $\lambda=\lambda_k$ and $d=d_i$), we evaluate $h(1+u)/d$ through the Taylor series
\begin{equation}
 \frac1d\frac{(1+u)\log(1+u)-u}{u^2}
 =\frac1d\sum_{n=0}^{\infty}\frac{(-u)^n}{(n+1)(n+2)},
 \label{eq:num-scalar-remainder}
\end{equation}
truncated at ten terms for $|u|<0.02$.

This remainder computes both small-interval relative entropies and large-interval deficits directly:
\begin{enumerate}
 \item \emph{Small intervals}: Setting $D$ to be the diagonalized mixture $\rho_{1/2,B}$ and $M=\rho_{\Psi,B}$, the linear term satisfies $\sum_i f'(d_i)E_{ii} = \tr(E\log D) = \tr(M\log D) - \tr(D\log D)$ (since $\tr E=0$), which cancels the unperturbed entropy and yields
 \begin{equation}
  S_B(\rho_\Psi\|\rho_{1/2})=\sum_i\mathcal K_i.
 \end{equation}
 \item \emph{Large intervals}: In terms of the unweighted Gram operator
 \begin{equation}
  \mathcal H=\begin{pmatrix}\rho_{\Psi,B}&\mathsf T_{B}^{\Psi\Phi}\\
  (\mathsf T_{B}^{\Psi\Phi})^\dagger&\rho_{\Phi,B}\end{pmatrix}=2\mathcal G^*,
  \label{eq:num-unweighted-gram}
 \end{equation}
 we set $D$ to be its block-diagonal part. We diagonalize each block of $D$ separately and express $\mathcal H$ in the same basis, preserving the projectors $P_\Psi$ and $P_\Phi$. The perturbation $E=\mathcal H-D$ then has strictly vanishing diagonal entries ($E_{ii}\equiv 0$), so $f'(d_i)E_{ii}=0$ and $[f(\mathcal H)-f(D)]_{ii} = \mathcal K_i$. Equation~\eqref{eq:num-gram-entropy} then yields
 \begin{equation}
  \mathcal D_{\Psi\|\Phi}(\epsilon,1/2)=\sum_i(P_{\Psi})_{ii}\mathcal K_i,
  \qquad
  \mathcal D_{\Phi\|\Psi}(\epsilon,1/2)=\sum_i(P_{\Phi})_{ii}\mathcal K_i.
  \label{eq:num-stable-deficit}
 \end{equation}
\end{enumerate}
The same construction extends directly to general mixing $y \in (0,1)$ via the weighted Gram operator
\begin{equation}
 \mathcal H_y=\begin{pmatrix}
 y\rho_{\Psi,B}&\sqrt{y(1-y)}\,\mathsf T_{B}^{\Psi\Phi}\\
 \sqrt{y(1-y)}\,(\mathsf T_{B}^{\Psi\Phi})^\dagger&(1-y)\rho_{\Phi,B}
 \end{pmatrix}.
 \label{eq:num-weighted-gram}
\end{equation}
At equal mixing, $\mathcal H_{1/2}=\mathcal H/2=\mathcal G^*$. For general $y$, write $D_y$ for the block-diagonal part of $\mathcal H_y$ in the eigenbasis of its two diagonal blocks, retaining eigenvalues of $\rho_{\Psi,B}$ and $\rho_{\Phi,B}$ above $10^{-15}$ before weighting the two blocks by $y$ and $1-y$. For the same mixture $\rho_{y,B^c}=y\rho_{\Psi,B^c}+(1-y)\rho_{\Phi,B^c}$, the two source weights in Eq.~\eqref{eq:deficit} are $y$ and $1-y$, respectively. The deficits are
\begin{equation}
 \mathcal D_{\Psi\|\Phi}(\epsilon,y)
 =\frac1y\sum_{i}(P_\Psi)_{ii}\mathcal K_i(\mathcal H_y,D_y),
 \qquad
 \mathcal D_{\Phi\|\Psi}(\epsilon,1-y)
 =\frac1{1-y}\sum_{i}(P_\Phi)_{ii}\mathcal K_i(\mathcal H_y,D_y).
 \label{eq:num-weighted-deficit}
\end{equation}

\subsection{Fixed-length fitting models and coefficient comparisons}
\label{app:num-fitting}
At equal mixing $y=1/2$ and each fixed small-subsystem length $l \in \{6,\dots,12\}$, let $v_N$ denote either $S_{\Psi\|\Phi}(l/N, 1/2)$ (small intervals, $x=l/N$) or $\mathcal D_{\Psi\|\Phi}(l/N, 1/2)$ (large intervals, $\epsilon=l/N$) for an ordered pair $(\Psi,\Phi)$. We fit the finite-$N$ data to two regression models:
\begin{equation}
 v_N\simeq C(l)(l/N)^{r(l)},\qquad
 v_N\simeq c_0(l)(l/N)^{r_0}+c_1(l)(l/N)^{r_1}.
 \label{eq:num-fits}
\end{equation}
The single-term \emph{free-exponent fit} estimates the effective exponent $r(l)$ and prefactor $C(l)>0$. The \emph{two-term fixed-exponent fit} uses the leading and first allowed subleading powers $(r_0,r_1)$ listed in Table~\ref{tab:num-powers} and extracts both coefficients $c_0(l)$ and $c_1(l)$.

\begin{table}[htbp]\centering\small
\begin{tabular}{llrrrr}\toprule
 & & \multicolumn{2}{c}{Small interval} & \multicolumn{2}{c}{Large interval}\\
CFT & Pair  & $r_0$ & $r_1$ & $r_0$ & $r_1$\\\midrule
Ising & $(0,\sigma)$ & 2 & 4 & $1/4$ & $1/2$\\
Ising & $(0,\eps)$ & 4 & 6 & 2 & $3$\\
Ising & $(\sigma,\eps)$ & 2 & 4 & $1/4$ & $1/2$\\
Boson & $((0,0),(s,s))$ & 2 & 4 & 1 & 2\\
Boson & $((0,0),(3s,s))$ & 2 & 4 & 5 & 6\\
Boson & $((s,s),(3s,s))$ & 2 & 4 & 2 & 3\\\bottomrule
\end{tabular}
\caption{Exponents $(r_0,r_1)$ used in the two-term fixed-exponent fits. The leading exponent $r_0$ matches Table~\ref{tab:predictions}. For small intervals, $(r_0,r_1)=(2,4)$ when a dimension-$1$ primary distinguishes the states ($J,\bar J$ for the boson; $\eps$ for Ising pairs involving $\sigma$) and $(4,6)$ for Ising $(0,\eps)$, where the stress-tensor family leads (Eqs.~\eqref{eq:ising-small-vac}--\eqref{eq:ising-small-energy}). For large intervals, $r_0=2\Delta_{L'}$ from Eq.~\eqref{eq:large-half}; for the boson, Eq.~\eqref{eq:exact-large-half} ($\Delta_{L'}=1/2$) and Eqs.~\eqref{eq:boson-current} and~\eqref{eq:boson-current-ratio-half} ($\Delta_{L'}>1/2$) give $r_1=2\Delta_{L'}+1$; for Ising $(0,\eps)$, Eq.~\eqref{eq:ising-cubic-half} gives $r_1=3$; and for Ising pairs involving $\sigma$, four-junction words give $r_1=4\Delta_\sigma=1/2$ (Section~\ref{sec:large}).}
\label{tab:num-powers}
\end{table}

At each fixed $l$, the chain lengths $N$ are sampled in steps of four,
\begin{equation}
\mathcal N_l=\bigl\{N_{\min}(l)+4k \,\big|\,
 k=0,1,\ldots,\bigl\lfloor (N_{\max}(l)-N_{\min}(l))/4\bigr\rfloor\bigr\}.
 \label{eq:num-fixed-l-data}
\end{equation}
With $N_{\max}(12)=8192$ for Ising and $16384$ for the boson, we denote by $\mathcal N_l(W)$ the subset of the $\Delta N=4$ chain-length sequence at block size $l$ satisfying $l/N\in W$ for a dimensionless window $W$. For the main equal-weight fits of Eq.~\eqref{eq:num-fixed-l-data}, we take $W=[12/N_{\max}(12),\,0.02]$ at small intervals and $W=[12/N_{\max}(12),\,0.0025]$ at large intervals. For small intervals, $N_{\min}(l)$ across $l=6,\ldots,12$ is $(300,352,400,450,500,552,600)$ for Ising and $(306,354,408,450,512,572,600)$ for the boson, while $N_{\max}(l)$ is the largest value on the $N_{\min}(l)+4\mathbb Z_{\ge 0}$ grid obeying $N\le (l/12)N_{\max}(12)$, namely $(4096,\allowbreak 4776,\allowbreak 5460,\allowbreak 6142,\allowbreak 6824,\allowbreak 7508,\allowbreak 8192)$ (Ising) and $(8190,\allowbreak 9554,\allowbreak 10920,\allowbreak 12286,\allowbreak 13652,\allowbreak 15016,\allowbreak 16384)$ (boson). For large intervals, both endpoints scale with $l/12$: $N_{\min}(l)=400l\in\{2400,2800,\ldots,4800\}$ and $N_{\max}(l)=(4096,\allowbreak 4776,\allowbreak 5460,\allowbreak 6144,\allowbreak 6824,\allowbreak 7508,\allowbreak 8192)$ (Ising) or $(8192,\allowbreak 9556,\allowbreak 10920,\allowbreak 12288,\allowbreak 13652,\allowbreak 15016,\allowbreak 16384)$ (boson). These grids contain $1\,899$ (Ising) and $3\,947$ (boson) chain lengths at $l=12$ for small intervals ($950$ to $1\,899$ and $1\,972$ to $3\,947$ across $l=6,\ldots,12$), and $849$ (Ising) and $2\,897$ (boson) at $l=12$ for large intervals ($425$ to $849$ and $1\,449$ to $2\,897$ across $l=6,\ldots,12$).

\paragraph{Thermodynamic-limit rescaling across subsystem lengths.}\label{par:num-thermo-scaling}
Testing the small-$z$ CFT expansion ($z=l/N$) on the lattice requires $1\ll l\ll N$. Comparing the seven block lengths $l=6,\ldots,12$ tracks finite-$l$ lattice corrections, provided the fitting interval in $z$ is held fixed as $l$ varies. If instead $N_{\min}$ or $N_{\max}$ were fixed in lattice units, the corresponding endpoint of the dimensionless interval $[l/N_{\max}(l),\,l/N_{\min}(l)]$ would drift linearly with $l$ (for instance, keeping $N_{\min}=2400$ fixed doubles $\epsilon_{\max}=l/2400$ from $0.0025$ at $l=6$ to $0.005$ at $l=12$). Because the two-term and single-term regressions (Eqs.~\eqref{eq:num-fixed-l-objective} and~\eqref{eq:num-fixed-l-free-objective} below) omit higher-order terms of order $z^{r_2}$ and $z^{r_1}$, this drift of the fitting window with $l$ introduces an $l$-dependent truncation shift that mixes with genuine finite-$l$ convergence.

To avoid this endpoint drift, we hold the continuum target windows $W=[12/N_{\max}(12),\,0.02]$ and $[12/N_{\max}(12),\,0.0025]$ fixed across all $l$, which rescales both $N_{\min}(l)$ and $N_{\max}(l)$ proportionally with $l$, subject to $\Delta N=4$ discretization and grid availability (at $l=11$ for the small-interval boson, the sampled chain lengths begin at $N=572$, giving $x_{\max}=11/572\simeq 0.01923$). While fixing a common target window removes the linear endpoint drift, omitted higher-order terms over a nonzero window still leave a finite-window truncation bias that can vary with $l$ (for example, an unweighted cubic fit to $Az^3+Bz^4+\cdots$ yields $A+B\sum_i z_i^7/\sum_i z_i^6+\cdots$), so the approach to the CFT values across $l=6,\ldots,12$ need not be strictly monotonic in every channel (Subsection~\ref{app:num-lengths}).

The coefficients in fixed-exponent fits minimize
\begin{equation}
 \min_{c_0(l),c_1(l)}\sum_{N\in\mathcal N_l}
 \left[\frac{v_N}{(l/N)^{r_0}}-c_0(l)-c_1(l)(l/N)^{r_1-r_0}\right]^2,
 \label{eq:num-fixed-l-objective}
\end{equation}
which weights the data by $(l/N)^{-2r_0}$ to balance residuals across orders of magnitude in $N$. The free-exponent fits minimize the residuals
\begin{equation}
 \min_{C(l)>0,\,r(l)}\sum_{N\in\mathcal N_l}
 \left[v_N-C(l)(l/N)^{r(l)}\right]^2,
 \label{eq:num-fixed-l-free-objective}
\end{equation}
where the optimal prefactor $C(r;l)$ for a trial exponent $r$ is~\cite{numGolubPereyra}
\begin{equation}
 C(r;l)=\frac{\sum_{N\in\mathcal N_l}v_N(l/N)^r}
 {\sum_{N\in\mathcal N_l}(l/N)^{2r}}.
 \label{eq:num-profile}
\end{equation}
At the fitted exponent $r(l)$, Eq.~\eqref{eq:num-profile} gives $C(l)=C(r(l);l)$. For the coefficients $c_j(l)$, $j=0,1$, and the exponent $r(l)$, we define the signed percentage discrepancies
\begin{equation}
 \eta_j(l)=100\left(\frac{c_j(l)}{c_j^{\rm CFT}}-1\right),
 \qquad
 \eta_r(l)=100\left(\frac{r(l)}{r_0}-1\right).
 \label{eq:num-residuals}
\end{equation}
The subleading discrepancy $\eta_1(l)$ is omitted for the large-interval Ising channels involving $\sigma$, where the four-junction coefficient at order $\epsilon^{1/2}$ is not known analytically.

\paragraph{Directional subtraction and cubic discrepancy.}\label{par:num-subtraction}
To isolate the subleading $O(\epsilon^3)$ source--reference asymmetry for the two pairs sharing $\mathcal D=(\pi^2/3)\epsilon^2+\cdots$ at $y=1/2$, we evaluate the matched-$(l,N)$ half-differences
\begin{equation*}
 \Delta\mathcal D(\epsilon)=
 \begin{cases}
  \tfrac{1}{2}\bigl[\mathcal D_{\eps\|0}(\epsilon,1/2)-\mathcal D_{0\|\eps}(\epsilon,1/2)\bigr]=\tfrac{1}{2}(S_{0\|\eps}-S_{\eps\|0}), & \text{Ising }(0,\eps),\\[2pt]
  \tfrac{1}{2}\bigl[\mathcal D_{(s,s)\|(3s,s)}(\epsilon,1/2)-\mathcal D_{(3s,s)\|(s,s)}(\epsilon,1/2)\bigr], & \text{boson }((s,s),(3s,s)).
 \end{cases}
\end{equation*}
Because subtracting matched-$(l,N)$ pairs cancels the common continuum $(\pi^2/3)\epsilon^2$ background, we extract the cubic coefficient $\Delta c_1(l)$ from an unweighted single-term fit $\Delta\mathcal D(\epsilon)=\Delta c_1\,\epsilon^3$ minimizing $\sum_{N\in\mathcal N_l(W)}[\Delta\mathcal D(l/N)-\Delta c_1(l/N)^3]^2$. In Figure~\ref{fig:num-directional-cancellation}(a), we plot representative points at $l\in\{8,10,12\}$ on the proportionally rescaled wide windows $W=[12/N_{\max}(12),\,0.005]$ ($N\in[200l,\lfloor (l/12)N_{\max}(12)\rfloor]$, comprising $966,1\,207,1\,449$ Ising and $2\,331,2\,914,3\,497$ boson lengths; unweighted cubic fits yield $\Delta c_1=3.1214,\,3.1555,\,3.1751$ for Ising and $0.1129,\,0.0697,\,0.0470$ for the boson). In Figure~\ref{fig:num-directional-cancellation}(b), we fit across $l=6,\ldots,12$ on the rescaled windows $W=[12/N_{\max}(12),\,0.0025]$ of Eq.~\eqref{eq:num-fixed-l-data} ($425$--$849$ Ising and $1\,449$--$2\,897$ boson lengths).

In Figure~\ref{fig:num-directional-cancellation}(b), we define the normalized discrepancy $\eta_1(l)=100[\Delta c_1(l)-\Delta c_1^{\rm CFT}]/c_1^{\rm scale}$, taking $c_1^{\rm scale}=\Delta c_1^{\rm CFT}=\pi^2/3$ for Ising (Eq.~\eqref{eq:ising-cubic-half}) and $c_1^{\rm scale}=\pi^2$ (Eq.~\eqref{eq:num-boson-large-current-half}) for the compact boson, where Eq.~\eqref{eq:boson-symmetry} gives $\Delta c_1^{\rm CFT}=0$. Because $c_1^{\rm CFT}=-\pi^2$ is negative while $c_1^{\rm scale}>0$, and because $\Delta c_1(l)$ comes from an unweighted cubic fit rather than separate $\epsilon^{-4}$-weighted two-term fits, this $\eta_1(l)$ differs in sign and slightly in magnitude from half the difference of the single-orientation discrepancies in Eq.~\eqref{eq:num-residuals} (at $l=12$ on the narrow window, $\eta_1(12)=+0.483\%$ whereas $\tfrac{1}{2}[\eta_1^{(s,s)\|(3s,s)}(12)-\eta_1^{(3s,s)\|(s,s)}(12)]=-0.480\%$).

\paragraph{Weight-dependent large-interval kernel fits.}\label{par:num-kernel}
To test the CFT curve $\widetilde m_\Delta(y)\equiv m_\Delta\bigl((1-y)/y\bigr)$ in Figure~\ref{fig:num-kernel-m-delta},
we evaluate $\mathcal D_{\Psi\|\Phi}(\epsilon,y)$ at complement length $l=10$ over $57$ source weights $y\in[0.1,0.9]$ ($16$ rational fractions spanning $[0.1,0.9]$, $40$ points clustered near $y=1/2$, and $y=1/2$ itself). Using the rescaled windows of Eq.~\eqref{eq:num-fixed-l-data} ($707$ Ising lengths in $N\in[4000,6824]$ and $2\,414$ boson lengths in $N\in[4000,13652]$, sampled in steps of $4$ so that $12/N_{\max}(12)\le\epsilon\le 0.0025$), the two-term fixed-exponent fit of Eq.~\eqref{eq:num-fixed-l-objective} with the powers $(r_0,r_1)$ of Table~\ref{tab:num-powers} gives $c_0(10;y)$ (reproducing Table~\ref{tab:num-fixed-length-c0} at $y=1/2$).
The fitted kernel and its percentage deviation from the CFT prediction of Eq.~\eqref{eq:m-kernel} are
\begin{equation*}
 \widehat m_\Delta(y)=\frac{c_0(10;y)}{|C_{\Psi\Phi^*}^{L'}|^2(2\pi)^{2\Delta}},
 \qquad
 \delta_{m_\Delta}(y)=100\left[\frac{\widehat m_\Delta(y)}{\widetilde m_\Delta(y)}-1\right],
\end{equation*}
where $|C_{\Psi\Phi^*}^{L'}|^2=1/4$ for $\sigma\leftrightarrow\eps$ and $1$ for the other pairs. As noted in Section~\ref{sec:num-kernel}, exchanging $\Psi$ and $\Phi$ at fixed $y$ leaves the leading coefficient in Eq.~\eqref{eq:large-binary} invariant,
whereas choosing the other component as the source of the same mixture changes the theoretical prediction from $\widetilde m_\Delta(y)$ to $\widetilde m_\Delta(1-y)$. The kernel $\widetilde m_\Delta(y)$ decreases monotonically with the source weight $y$.

\paragraph{Small-interval quartic coefficients for the compact boson.}
At $y=1/2$, exchange symmetry in Eq.~\eqref{eq:boson-symmetry} makes $S_{\Psi\|\Phi}$ equal to the average over both orientations, namely the entropy of the mixture minus the common component entropy. We average the normalized vertex word $\mathcal W$ in Eqs.~\eqref{eq:vertex-word-difference-restored} and~\eqref{eq:vertex-P-restored} over independent, equally probable sheet labels. Expanding $-\left.\partial_n\log\mathbb E[\mathcal W]\right|_{n=1}$ through $x^4$, with $\Delta_{L'}=(\delta^2+\bar\delta^2)/2$ as in Eq.~\eqref{eq:d-charge}, gives
\begin{equation}
 S_{\Psi\|\Phi}(x,1/2)=\frac{\Delta_{L'}\pi^2}{6}x^2+c_1^{\rm CFT}(\Delta_{L'})x^4+O(x^6),\quad c_1^{\rm CFT}(\Delta_{L'})=\frac{\pi^4 \Delta_{L'}(1-3\Delta_{L'})}{90}.
 \label{eq:num-boson-quartic}
\end{equation}
For $\Delta_{L'}=1/2$ the quartic coefficient $-\pi^4/360$ agrees with the exact expansion in Eq.~\eqref{eq:exact-small-half}.

\paragraph{Small-interval quartic coefficients for Ising pairs involving \texorpdfstring{$\sigma$}{the spin state}.}
At fourth order, four insertions of $\eps$ contribute $K(C_{\mathbf p}^{\eps})^4(\pi x)^4$ to the negative entropy of $\rho_{\mathbf p}$ (Appendix~\ref{app:short-ordering}). For $S_A(\rho_\sigma\|\rho_0)$, the stress and energy-family terms in Eqs.~\eqref{eq:short-stress} and~\eqref{eq:short-family} give $-1/360$ as the coefficient of $(\pi x)^4$, and the four insertions give $K(C_\sigma^\eps)^4=K/16$. Matching their sum to the exact result $F(x)/4$ in Eq.~\eqref{eq:ising-component-spin} gives $1/180=-1/360+K/16$, hence $K=2/15$. For the equal-weight mixture, we add the Bregman divergence of this quartic term (Section~\ref{sec:cubic}) to the family terms. The coefficients of $x^4$, with the source listed first, are
\begin{equation}
 c_1^{\rm CFT}(\Psi,\Phi)=
 \begin{cases}
 \pi^4/1152, & (\Psi,\Phi)=(0,\sigma)\ \text{or}\ (\sigma,0),\\
 773\pi^4/5760, & (\Psi,\Phi)=(\sigma,\eps),\\
 581\pi^4/5760, & (\Psi,\Phi)=(\eps,\sigma).
 \end{cases}
 \label{eq:num-ising-spin-quartic}
\end{equation}

\subsection{Fitting results}\label{app:num-tables}
Tables~\ref{tab:num-boson-small}--\ref{tab:num-ising-large} compile the $l=12$ fit parameters $(r(12),C(12))$ from Eq.~\eqref{eq:num-fixed-l-free-objective} and $(c_0(12),c_1(12))$ from Eq.~\eqref{eq:num-fixed-l-objective} (using the powers in Table~\ref{tab:num-powers}), together with the percentage discrepancies $\eta_0(12)$ and $\eta_1(12)$ of Eq.~\eqref{eq:num-residuals}. All coefficients include the factors of $\pi$. The representative large-interval pairs with $r_0=2,r_1=3$ are discussed in Section~\ref{sec:num-representative}, and the full $l\in\{6,\ldots,12\}$ dependence is presented in Subsection~\ref{app:num-lengths}.

\begin{center}\begin{minipage}{\linewidth}\centering\footnotesize
\setlength{\tabcolsep}{2.5pt}
\resizebox{\linewidth}{!}{
\begin{tabular}{lrrrrrrrr}\toprule
$(\Psi,\Phi)$ & $r(12)$ & $C(12)$ & $c_0^{\rm CFT}$ & $c_0(12)$ & $\eta_0(12)$ & $c_1^{\rm CFT}$ & $c_1(12)$ & $\eta_1(12)$\\\midrule
$((0,0),(s,s))$ & $1.9999045$ & $0.795235$ & 0.822467 & $0.795621$ & $-3.2641$ & $-\pi^4/360$ & $-0.261026$ & $-3.5312$\\
$((s,s),(0,0))$ & $1.999905$ & $0.795237$ & 0.822467 & $0.795621$ & $-3.2641$ & $-\pi^4/360$ & $-0.259914$ & $-3.9422$\\
$((0,0),(3s,s))$ & $1.9987687$ & $3.99992$ & 4.11234 & $4.02498$ & $-2.1241$ & $-13\pi^4/72$ & $-17.0495$ & $-3.0603$\\
$((3s,s),(0,0))$ & $1.9987823$ & $4.00019$ & 4.11234 & $4.02498$ & $-2.1241$ & $-13\pi^4/72$ & $-16.8664$ & $-4.1013$\\
$((s,s),(3s,s))$ & $1.9996151$ & $1.63493$ & 1.64493 & $1.63812$ & $-0.41412$ & $-\pi^4/45$ & $-2.16665$ & $0.092783$\\
$((3s,s),(s,s))$ & $1.999637$ & $1.63511$ & 1.64493 & $1.63812$ & $-0.41412$ & $-\pi^4/45$ & $-2.04481$ & $-5.5363$\\
\bottomrule\end{tabular}}
\captionof{table}{Compact-boson small-interval fits at $y=1/2$, $l=12$ ($3\,947$ chain lengths in $12/16384\leq x\leq 0.02$). The analytical values $c_0^{\rm CFT}$ and $c_1^{\rm CFT}$ follow from Eq.~\eqref{eq:num-boson-quartic}.}
\label{tab:num-boson-small}
\end{minipage}\end{center}

\begin{table}[ht]\centering\footnotesize
\setlength{\tabcolsep}{2.5pt}
\resizebox{\linewidth}{!}{
\begin{tabular}{lrrrrrrrr}\toprule
$(\Psi,\Phi)$ & $r(12)$ & $C(12)$ & $c_0^{\rm CFT}$ & $c_0(12)$ & $\eta_0(12)$ & $c_1^{\rm CFT}$ & $c_1(12)$ & $\eta_1(12)$\\\midrule
$((0,0),(s,s))$ & $0.99949505$ & $1.24778$ & 1.2337 & $1.25256$ & $1.5286$ & $-\pi^2/24$ & $-0.428174$ & $4.1195$\\
$((s,s),(0,0))$ & $0.99951$ & $1.24792$ & 1.2337 & $1.25256$ & $1.5286$ & $-\pi^2/24$ & $-0.41549$ & $1.035$\\
$((0,0),(3s,s))$ & $4.9830326$ & $67.8706$ & 75.1085 & $76.7037$ & $2.1238$ & $-75\pi^6/112$ & $-635.51$ & $-1.2857$\\
$((3s,s),(0,0))$ & $4.9829361$ & $67.8234$ & 75.1085 & $76.7037$ & $2.1238$ & $-75\pi^6/112$ & $-639.081$ & $-0.73105$\\
$((s,s),(3s,s))$ & $1.99522$ & $3.1613$ & 3.28987 & $3.27615$ & $-0.41706$ & $-\pi^2$ & $-9.59071$ & $-2.8258$\\
$((3s,s),(s,s))$ & $1.9951726$ & $3.16018$ & 3.28987 & $3.27615$ & $-0.4171$ & $-\pi^2$ & $-9.68544$ & $-1.866$\\
\bottomrule\end{tabular}}
\caption{Compact-boson large-interval fits at $y=1/2$, $l=12$ ($2\,897$ chain lengths in $12/16384\leq\epsilon\leq0.0025$). Here $c_0^{\rm CFT}$ is from Eq.~\eqref{eq:large-half}, while $c_1^{\rm CFT}$ follows from Eq.~\eqref{eq:exact-large-half} for $\Delta_{L'}=1/2$ and Eq.~\eqref{eq:num-boson-large-current-half} for $\Delta_{L'}=1,5/2$.}
\label{tab:num-boson-large}
\end{table}

\begin{table}[ht]\centering\footnotesize
\setlength{\tabcolsep}{2.5pt}
\resizebox{\linewidth}{!}{
\begin{tabular}{lrrrrrrrr}\toprule
$(\Psi,\Phi)$ & $r(12)$ & $C(12)$ & $c_0^{\rm CFT}$ & $c_0(12)$ & $\eta_0(12)$ & $c_1^{\rm CFT}$ & $c_1(12)$ & $\eta_1(12)$\\\midrule
$(0,\sigma)$ & $2.0001286$ & $0.205787$ & 0.205617 & $0.205653$ & $0.017488$ & 0.0845565 & $0.0923097$ & $9.1692$\\
$(\sigma,0)$ & $2.0001219$ & $0.205779$ & 0.205617 & $0.205652$ & $0.017323$ & 0.0845565 & $0.0850388$ & $0.57041$\\
$(0,\eps)$ & $3.9936707$ & $12.5637$ & 12.9879 & $12.9428$ & $-0.3472$ & -170.914 & $-168.809$ & $-1.2317$\\
$(\eps,0)$ & $3.9865839$ & $12.1518$ & 12.9879 & $12.9427$ & $-0.34758$ & -366.244 & $-359.162$ & $-1.9335$\\
$(\sigma,\eps)$ & $2.0183503$ & $0.225646$ & 0.205617 & $0.205648$ & $0.015042$ & 13.0724 & $12.851$ & $-1.6942$\\
$(\eps,\sigma)$ & $2.0136755$ & $0.22038$ & 0.205617 & $0.205648$ & $0.015423$ & 9.82547 & $9.58206$ & $-2.4773$\\
\bottomrule\end{tabular}}
\caption{Ising small-interval fits at $y=1/2$, $l=12$ ($1\,899$ chain lengths in $12/8192\leq x\leq 0.02$). The analytical coefficients follow from Eqs.~\eqref{eq:ising-small-vac} and~\eqref{eq:ising-small-energy} for $0\leftrightarrow\eps$, and from Eqs.~\eqref{eq:short-binary} and~\eqref{eq:num-ising-spin-quartic} for pairs involving $\sigma$.}
\label{tab:num-ising-small}
\end{table}

\begin{table}[ht]\centering\footnotesize
\setlength{\tabcolsep}{2.5pt}
\resizebox{\linewidth}{!}{
\begin{tabular}{lrrrrrrrr}\toprule
$(\Psi,\Phi)$ & $r(12)$ & $C(12)$ & $c_0^{\rm CFT}$ & $c_0(12)$ & $\eta_0(12)$ & $c_1^{\rm CFT}$ & $c_1(12)$ & $\eta_1(12)$\\\midrule
$(0,\sigma)$ & $0.26630167$ & $0.727724$ & 0.619653 & $0.614242$ & $-0.87322$ & --- & $0.204949$ & ---\\
$(\sigma,0)$ & $0.26630285$ & $0.72773$ & 0.619653 & $0.61424$ & $-0.87359$ & --- & $0.204964$ & ---\\
$(0,\eps)$ & $1.9980543$ & $3.24444$ & 3.28987 & $3.29042$ & $0.016865$ & $-\pi^2/3$ & $-3.22209$ & $-2.0603$\\
$(\eps,0)$ & $2.0018851$ & $3.33573$ & 3.28987 & $3.29053$ & $0.020257$ & $+\pi^2/3$ & $3.13666$ & $-4.6571$\\
$(\sigma,\eps)$ & $0.24949825$ & $0.155871$ & 0.154913 & $0.15667$ & $1.1338$ & --- & $-0.00147159$ & ---\\
$(\eps,\sigma)$ & $0.25664165$ & $0.164171$ & 0.154913 & $0.153303$ & $-1.0397$ & --- & $0.0199883$ & ---\\
\bottomrule\end{tabular}}
\caption{Ising large-interval fits at $y=1/2$, $l=12$ ($849$ chain lengths in $12/8192\leq\epsilon\leq0.0025$). Here $c_0^{\rm CFT}$ comes from Eq.~\eqref{eq:large-half}, and the $(0,\eps),(\eps,0)$ cubic coefficients follow from Eq.~\eqref{eq:ising-cubic-half}. Dashes mark the Ising spin channels, where the order-$\epsilon^{1/2}$ four-junction coefficient is not known analytically.}
\label{tab:num-ising-large}
\end{table}

\clearpage

\begin{landscape}
\subsection{Comparison across fixed small-subsystem lengths}\label{app:num-lengths}
Tables~\ref{tab:num-fixed-length-c0}--\ref{tab:num-fixed-length-Cfree} report the fit parameters across $l \in \{6,\ldots,12\}$ on the rescaled grids of Eq.~\eqref{eq:num-fixed-l-data} (Subsection~\ref{app:num-fitting}), holding the dimensionless fitting windows fixed across $l$ as summarized below Table~\ref{tab:num-fixed-length-Cfree}.
\begin{center}\footnotesize
\setlength{\tabcolsep}{3pt}
\begin{tabular}{lllrrrrrrrrr}\toprule
Model & Regime & $(\Psi,\Phi)$ & $c_0(6)$ & $c_0(7)$ & $c_0(8)$ & $c_0(9)$ & $c_0(10)$ & $c_0(11)$ & $c_0(12)$ & $c_0^{\rm CFT}$ & $\eta_0(12)$\\\midrule
Ising & small & $(0,\sigma)$ & $0.205761$ & $0.205723$ & $0.205698$ & $0.205681$ & $0.205669$ & $0.20566$ & $0.205653$ & $0.205617$ & $0.017488$\\
Ising & small & $(\sigma,0)$ & $0.205758$ & $0.205721$ & $0.205697$ & $0.20568$ & $0.205668$ & $0.205659$ & $0.205652$ & $0.205617$ & $0.017323$\\
Ising & small & $(0,\eps)$ & $12.8077$ & $12.8555$ & $12.8865$ & $12.9077$ & $12.923$ & $12.9342$ & $12.9428$ & $12.9879$ & $-0.3472$\\
Ising & small & $(\eps,0)$ & $12.8077$ & $12.8554$ & $12.8864$ & $12.9077$ & $12.9229$ & $12.9342$ & $12.9427$ & $12.9879$ & $-0.34758$\\
Ising & small & $(\sigma,\eps)$ & $0.205717$ & $0.205695$ & $0.205679$ & $0.205668$ & $0.205659$ & $0.205653$ & $0.205648$ & $0.205617$ & $0.015042$\\
Ising & small & $(\eps,\sigma)$ & $0.20572$ & $0.205697$ & $0.205681$ & $0.205669$ & $0.20566$ & $0.205654$ & $0.205648$ & $0.205617$ & $0.015423$\\
\addlinespace[3pt]
Boson & small & $((0,0),(s,s))$ & $0.766032$ & $0.774843$ & $0.781217$ & $0.786108$ & $0.789944$ & $0.793058$ & $0.795621$ & $0.822467$ & $-3.2641$\\
Boson & small & $((s,s),(0,0))$ & $0.766031$ & $0.774843$ & $0.781217$ & $0.786108$ & $0.789944$ & $0.793058$ & $0.795621$ & $0.822467$ & $-3.2641$\\
Boson & small & $((0,0),(3s,s))$ & $3.91431$ & $3.94871$ & $3.97287$ & $3.99094$ & $4.00485$ & $4.01596$ & $4.02498$ & $4.11234$ & $-2.1241$\\
Boson & small & $((3s,s),(0,0))$ & $3.91431$ & $3.94871$ & $3.97287$ & $3.99094$ & $4.00485$ & $4.01596$ & $4.02498$ & $4.11234$ & $-2.1241$\\
Boson & small & $((s,s),(3s,s))$ & $1.61622$ & $1.62418$ & $1.62922$ & $1.63262$ & $1.63502$ & $1.63679$ & $1.63812$ & $1.64493$ & $-0.41412$\\
Boson & small & $((3s,s),(s,s))$ & $1.61622$ & $1.62418$ & $1.62922$ & $1.63262$ & $1.63502$ & $1.63679$ & $1.63812$ & $1.64493$ & $-0.41412$\\
\addlinespace[3pt]
Ising & large & $(0,\sigma)$ & $0.613895$ & $0.614022$ & $0.614103$ & $0.614157$ & $0.614194$ & $0.614221$ & $0.614242$ & $0.619653$ & $-0.87322$\\
Ising & large & $(\sigma,0)$ & $0.613884$ & $0.614014$ & $0.614097$ & $0.614152$ & $0.61419$ & $0.614219$ & $0.61424$ & $0.619653$ & $-0.87359$\\
Ising & large & $(0,\eps)$ & $3.29212$ & $3.29152$ & $3.29113$ & $3.29086$ & $3.29067$ & $3.29053$ & $3.29042$ & $3.28987$ & $0.016865$\\
Ising & large & $(\eps,0)$ & $3.29223$ & $3.29163$ & $3.29124$ & $3.29098$ & $3.29078$ & $3.29064$ & $3.29053$ & $3.28987$ & $0.020257$\\
Ising & large & $(\sigma,\eps)$ & $0.156618$ & $0.156638$ & $0.15665$ & $0.156657$ & $0.156663$ & $0.156667$ & $0.15667$ & $0.154913$ & $1.1338$\\
Ising & large & $(\eps,\sigma)$ & $0.153181$ & $0.153224$ & $0.153253$ & $0.153272$ & $0.153285$ & $0.153295$ & $0.153303$ & $0.154913$ & $-1.0397$\\
\addlinespace[3pt]
Boson & large & $((0,0),(s,s))$ & $1.26762$ & $1.26988$ & $1.26058$ & $1.26173$ & $1.25588$ & $1.25658$ & $1.25256$ & $1.2337$ & $1.5286$\\
Boson & large & $((s,s),(0,0))$ & $1.26762$ & $1.26988$ & $1.26058$ & $1.26173$ & $1.25588$ & $1.25658$ & $1.25256$ & $1.2337$ & $1.5286$\\
Boson & large & $((0,0),(3s,s))$ & $74.3822$ & $75.3233$ & $76.1177$ & $76.3556$ & $76.5915$ & $76.6404$ & $76.7037$ & $75.1085$ & $2.1238$\\
Boson & large & $((3s,s),(0,0))$ & $74.3819$ & $75.3231$ & $76.1175$ & $76.3555$ & $76.5914$ & $76.6403$ & $76.7037$ & $75.1085$ & $2.1238$\\
Boson & large & $((s,s),(3s,s))$ & $3.23235$ & $3.24828$ & $3.25834$ & $3.26514$ & $3.26995$ & $3.27348$ & $3.27615$ & $3.28987$ & $-0.41706$\\
Boson & large & $((3s,s),(s,s))$ & $3.23234$ & $3.24827$ & $3.25834$ & $3.26514$ & $3.26995$ & $3.27348$ & $3.27615$ & $3.28987$ & $-0.4171$\\
\bottomrule\end{tabular}
\captionof{table}{Leading coefficients $c_0(l)$ from the fixed-exponent fits~\eqref{eq:num-fixed-l-objective} at $y=1/2$ across $l=6,\ldots,12$, compared with Table~\ref{tab:predictions} via $\eta_0(12)$ of Eq.~\eqref{eq:num-residuals}.}
\label{tab:num-fixed-length-c0}
\end{center}
\end{landscape}

\begin{landscape}
\begin{center}\footnotesize
\setlength{\tabcolsep}{3pt}
\resizebox{\linewidth}{!}{\begin{tabular}{lllrrrrrrrrr}\toprule
Model & Regime & $(\Psi,\Phi)$ & $c_1(6)$ & $c_1(7)$ & $c_1(8)$ & $c_1(9)$ & $c_1(10)$ & $c_1(11)$ & $c_1(12)$ & $c_1^{\rm CFT}$ & $\eta_1(12)$\\\midrule
Ising & small & $(0,\sigma)$ & $0.146033$ & $0.123665$ & $0.110704$ & $0.102945$ & $0.0979661$ & $0.0946603$ & $0.0923097$ & $0.0845565$ & $9.1692$\\
Ising & small & $(\sigma,0)$ & $0.0871079$ & $0.086239$ & $0.0857578$ & $0.0854648$ & $0.0852717$ & $0.085137$ & $0.0850388$ & $0.0845565$ & $0.57041$\\
Ising & small & $(0,\eps)$ & $-165.84$ & $-166.899$ & $-167.568$ & $-168.036$ & $-168.371$ & $-168.627$ & $-168.809$ & $-170.914$ & $-1.2317$\\
Ising & small & $(\eps,0)$ & $-352.529$ & $-354.917$ & $-356.389$ & $-357.435$ & $-358.184$ & $-358.772$ & $-359.162$ & $-366.244$ & $-1.9335$\\
Ising & small & $(\sigma,\eps)$ & $11.8725$ & $12.2717$ & $12.5057$ & $12.6489$ & $12.7423$ & $12.8059$ & $12.851$ & $13.0724$ & $-1.6942$\\
Ising & small & $(\eps,\sigma)$ & $8.65288$ & $9.0328$ & $9.25461$ & $9.39051$ & $9.47912$ & $9.5396$ & $9.58206$ & $9.82547$ & $-2.4773$\\
\addlinespace[3pt]
Boson & small & $((0,0),(s,s))$ & $-0.258026$ & $-0.251928$ & $-0.258457$ & $-0.256281$ & $-0.259772$ & $-0.258887$ & $-0.261026$ & $-0.270581$ & $-3.5312$\\
Boson & small & $((s,s),(0,0))$ & $-0.251454$ & $-0.245501$ & $-0.255049$ & $-0.253083$ & $-0.257877$ & $-0.25716$ & $-0.259914$ & $-0.270581$ & $-3.9422$\\
Boson & small & $((0,0),(3s,s))$ & $-16.4225$ & $-16.5585$ & $-16.7504$ & $-16.8274$ & $-16.9344$ & $-16.986$ & $-17.0495$ & $-17.5878$ & $-3.0603$\\
Boson & small & $((3s,s),(0,0))$ & $-15.5417$ & $-15.9192$ & $-16.2919$ & $-16.4682$ & $-16.6577$ & $-16.76$ & $-16.8664$ & $-17.5878$ & $-4.1013$\\
Boson & small & $((s,s),(3s,s))$ & $-2.21428$ & $-2.19274$ & $-2.18145$ & $-2.17512$ & $-2.17105$ & $-2.16843$ & $-2.16665$ & $-2.16465$ & $0.092783$\\
Boson & small & $((3s,s),(s,s))$ & $-1.63441$ & $-1.78596$ & $-1.88034$ & $-1.94383$ & $-1.98826$ & $-2.02074$ & $-2.04481$ & $-2.16465$ & $-5.5363$\\
\addlinespace[3pt]
Ising & large & $(0,\sigma)$ & $0.20531$ & $0.205188$ & $0.205103$ & $0.205044$ & $0.205005$ & $0.204973$ & $0.204949$ & --- & ---\\
Ising & large & $(\sigma,0)$ & $0.205377$ & $0.205236$ & $0.205139$ & $0.205072$ & $0.205028$ & $0.204992$ & $0.204964$ & --- & ---\\
Ising & large & $(0,\eps)$ & $-3.10013$ & $-3.14094$ & $-3.16855$ & $-3.18814$ & $-3.20258$ & $-3.21355$ & $-3.22209$ & $-3.28987$ & $-2.0603$\\
Ising & large & $(\eps,0)$ & $3.01405$ & $3.05506$ & $3.08283$ & $3.10254$ & $3.11704$ & $3.12807$ & $3.13666$ & $3.28987$ & $-4.6571$\\
Ising & large & $(\sigma,\eps)$ & $-0.00167461$ & $-0.00160635$ & $-0.00155849$ & $-0.00152523$ & $-0.00150365$ & $-0.0014855$ & $-0.00147159$ & --- & ---\\
Ising & large & $(\eps,\sigma)$ & $0.0202302$ & $0.0201488$ & $0.0200922$ & $0.0200528$ & $0.0200265$ & $0.0200049$ & $0.0199883$ & --- & ---\\
\addlinespace[3pt]
Boson & large & $((0,0),(s,s))$ & $-0.443336$ & $-0.414677$ & $-0.436242$ & $-0.417427$ & $-0.431477$ & $-0.418224$ & $-0.428174$ & $-0.411234$ & $4.1195$\\
Boson & large & $((s,s),(0,0))$ & $-0.406576$ & $-0.467865$ & $-0.412208$ & $-0.451411$ & $-0.414496$ & $-0.441928$ & $-0.41549$ & $-0.411234$ & $1.035$\\
Boson & large & $((0,0),(3s,s))$ & $-577.041$ & $-604.734$ & $-615.506$ & $-625.541$ & $-629.454$ & $-633.85$ & $-635.51$ & $-643.787$ & $-1.2857$\\
Boson & large & $((3s,s),(0,0))$ & $-595.649$ & $-611.387$ & $-624.62$ & $-629.947$ & $-634.848$ & $-636.978$ & $-639.081$ & $-643.787$ & $-0.73105$\\
Boson & large & $((s,s),(3s,s))$ & $-9.1496$ & $-9.31604$ & $-9.41608$ & $-9.48409$ & $-9.53075$ & $-9.56521$ & $-9.59071$ & $-9.8696$ & $-2.8258$\\
Boson & large & $((3s,s),(s,s))$ & $-9.57775$ & $-9.61918$ & $-9.64367$ & $-9.66005$ & $-9.67118$ & $-9.67938$ & $-9.68544$ & $-9.8696$ & $-1.866$\\
\bottomrule\end{tabular}}
\captionof{table}{Subleading coefficients $c_1(l)$ from the fixed-exponent fits~\eqref{eq:num-fixed-l-objective} at $y=1/2$ across $l=6,\ldots,12$, compared with the analytical values in Tables~\ref{tab:num-boson-small}--\ref{tab:num-ising-large} via $\eta_1(12)$ of Eq.~\eqref{eq:num-residuals}. Dashes mark the large-interval Ising spin channels, where the order-$\epsilon^{1/2}$ four-junction coefficient is not known analytically.}
\label{tab:num-fixed-length-c1}
\end{center}
\end{landscape}
\clearpage
\begin{landscape}
\begin{center}\footnotesize
\setlength{\tabcolsep}{3pt}
\begin{tabular}{lllrrrrrrrrr}\toprule
Model & Regime & $(\Psi,\Phi)$ & $r(6)$ & $r(7)$ & $r(8)$ & $r(9)$ & $r(10)$ & $r(11)$ & $r(12)$ & $r_0$ & $\eta_r(12)$\\\midrule
Ising & small & $(0,\sigma)$ & $2.0001813$ & $2.0001577$ & $2.0001467$ & $2.0001391$ & $2.0001342$ & $2.00013$ & $2.0001286$ & $2$ & $0.00643238$\\
Ising & small & $(\sigma,0)$ & $2.0001253$ & $2.0001226$ & $2.0001233$ & $2.0001228$ & $2.0001224$ & $2.0001213$ & $2.0001219$ & $2$ & $0.00609687$\\
Ising & small & $(0,\eps)$ & $3.993676$ & $3.9937426$ & $3.9936694$ & $3.9936689$ & $3.9936692$ & $3.9937154$ & $3.9936707$ & $4$ & $-0.158231$\\
Ising & small & $(\eps,0)$ & $3.9866059$ & $3.9867417$ & $3.9865856$ & $3.986583$ & $3.9865824$ & $3.9866782$ & $3.9865839$ & $4$ & $-0.335403$\\
Ising & small & $(\sigma,\eps)$ & $2.0174724$ & $2.0176443$ & $2.0180551$ & $2.0181816$ & $2.0182618$ & $2.0181849$ & $2.0183503$ & $2$ & $0.917515$\\
Ising & small & $(\eps,\sigma)$ & $2.0128031$ & $2.0130227$ & $2.0133787$ & $2.0135049$ & $2.0135854$ & $2.0135428$ & $2.0136755$ & $2$ & $0.683773$\\
\addlinespace[3pt]
Boson & small & $((0,0),(s,s))$ & $1.9999052$ & $1.9999071$ & $1.9999072$ & $1.9999049$ & $1.9999086$ & $1.9999121$ & $1.9999045$ & $2$ & $-0.00477253$\\
Boson & small & $((s,s),(0,0))$ & $1.9999079$ & $1.9999096$ & $1.9999085$ & $1.9999062$ & $1.9999094$ & $1.9999128$ & $1.999905$ & $2$ & $-0.00474859$\\
Boson & small & $((0,0),(3s,s))$ & $1.9988199$ & $1.9988026$ & $1.998818$ & $1.9987716$ & $1.9988261$ & $1.9988624$ & $1.9987687$ & $2$ & $-0.0615666$\\
Boson & small & $((3s,s),(0,0))$ & $1.9988849$ & $1.9988501$ & $1.9988513$ & $1.9987986$ & $1.9988459$ & $1.998878$ & $1.9987823$ & $2$ & $-0.060883$\\
Boson & small & $((s,s),(3s,s))$ & $1.9996137$ & $1.9996137$ & $1.999624$ & $1.9996113$ & $1.9996309$ & $1.9996433$ & $1.9996151$ & $2$ & $-0.019246$\\
Boson & small & $((3s,s),(s,s))$ & $1.9997156$ & $1.999686$ & $1.9996764$ & $1.999653$ & $1.9996623$ & $1.9996678$ & $1.999637$ & $2$ & $-0.0181505$\\
\addlinespace[3pt]
Ising & large & $(0,\sigma)$ & $0.26633741$ & $0.26632617$ & $0.26631716$ & $0.26631091$ & $0.26630784$ & $0.26630435$ & $0.26630167$ & $1/4$ & $6.52067$\\
Ising & large & $(\sigma,0)$ & $0.26634264$ & $0.26632994$ & $0.26632$ & $0.26631311$ & $0.2663096$ & $0.26630578$ & $0.26630285$ & $1/4$ & $6.52114$\\
Ising & large & $(0,\eps)$ & $1.9981287$ & $1.9981033$ & $1.9980867$ & $1.9980749$ & $1.9980659$ & $1.9980593$ & $1.9980543$ & $2$ & $-0.0972873$\\
Ising & large & $(\eps,0)$ & $2.0018109$ & $2.0018362$ & $2.0018528$ & $2.0018645$ & $2.0018736$ & $2.0018801$ & $2.0018851$ & $2$ & $0.0942575$\\
Ising & large & $(\sigma,\eps)$ & $0.24942983$ & $0.24945284$ & $0.24946898$ & $0.24948019$ & $0.24948745$ & $0.24949356$ & $0.24949825$ & $1/4$ & $-0.2007$\\
Ising & large & $(\eps,\sigma)$ & $0.25672527$ & $0.25669748$ & $0.25667767$ & $0.25666386$ & $0.25665508$ & $0.25664749$ & $0.25664165$ & $1/4$ & $2.65666$\\
\addlinespace[3pt]
Boson & large & $((0,0),(s,s))$ & $0.99948327$ & $0.99951752$ & $0.99948871$ & $0.99951125$ & $0.99949246$ & $0.99950831$ & $0.99949505$ & $1$ & $-0.0504952$\\
Boson & large & $((s,s),(0,0))$ & $0.99952609$ & $0.99945563$ & $0.99951686$ & $0.99947146$ & $0.99951242$ & $0.99948044$ & $0.99951$ & $1$ & $-0.049$\\
Boson & large & $((0,0),(3s,s))$ & $4.9841142$ & $4.9835565$ & $4.98344$ & $4.9832213$ & $4.9831694$ & $4.9830622$ & $4.9830326$ & $5$ & $-0.339347$\\
Boson & large & $((3s,s),(0,0))$ & $4.9835967$ & $4.9833747$ & $4.9831919$ & $4.9831023$ & $4.9830235$ & $4.9829779$ & $4.9829361$ & $5$ & $-0.341277$\\
Boson & large & $((s,s),(3s,s))$ & $1.9953769$ & $1.9953161$ & $1.9952806$ & $1.9952568$ & $1.9952406$ & $1.9952286$ & $1.99522$ & $2$ & $-0.238999$\\
Boson & large & $((3s,s),(s,s))$ & $1.9951597$ & $1.995163$ & $1.995166$ & $1.9951685$ & $1.9951701$ & $1.9951714$ & $1.9951726$ & $2$ & $-0.241369$\\
\bottomrule\end{tabular}
\captionof{table}{Effective exponents $r(l)$ from the free-exponent fits~\eqref{eq:num-fixed-l-free-objective} at $y=1/2$ across $l=6,\ldots,12$, compared with the leading CFT exponents $r_0$ via $\eta_r(12)$ of Eq.~\eqref{eq:num-residuals}.}
\label{tab:num-fixed-length-r}
\end{center}
\end{landscape}
\clearpage
\begin{landscape}
\begin{center}\footnotesize
\setlength{\tabcolsep}{3pt}
\begin{tabular}{lllrrrrrrr}\toprule
Model & Regime & $(\Psi,\Phi)$ & $C(6)$ & $C(7)$ & $C(8)$ & $C(9)$ & $C(10)$ & $C(11)$ & $C(12)$\\\midrule
Ising & small & $(0,\sigma)$ & $0.205953$ & $0.205889$ & $0.205852$ & $0.205827$ & $0.205809$ & $0.205796$ & $0.205787$\\
Ising & small & $(\sigma,0)$ & $0.205889$ & $0.205849$ & $0.205825$ & $0.205808$ & $0.205795$ & $0.205785$ & $0.205779$\\
Ising & small & $(0,\eps)$ & $12.4331$ & $12.4829$ & $12.5091$ & $12.5296$ & $12.5444$ & $12.5577$ & $12.5637$\\
Ising & small & $(\eps,0)$ & $12.0268$ & $12.0783$ & $12.0993$ & $12.1191$ & $12.1332$ & $12.1486$ & $12.1518$\\
Ising & small & $(\sigma,\eps)$ & $0.224655$ & $0.224875$ & $0.225319$ & $0.22546$ & $0.225549$ & $0.225474$ & $0.225646$\\
Ising & small & $(\eps,\sigma)$ & $0.219429$ & $0.219687$ & $0.220063$ & $0.220199$ & $0.220286$ & $0.220245$ & $0.22038$\\
\addlinespace[3pt]
Boson & small & $((0,0),(s,s))$ & $0.765662$ & $0.774477$ & $0.780848$ & $0.785729$ & $0.789576$ & $0.792702$ & $0.795235$\\
Boson & small & $((s,s),(0,0))$ & $0.765672$ & $0.774487$ & $0.780853$ & $0.785734$ & $0.789579$ & $0.792705$ & $0.795237$\\
Boson & small & $((0,0),(3s,s))$ & $3.89087$ & $3.92476$ & $3.94903$ & $3.96615$ & $3.98097$ & $3.99268$ & $3.99992$\\
Boson & small & $((3s,s),(0,0))$ & $3.89216$ & $3.9257$ & $3.9497$ & $3.96669$ & $3.98137$ & $3.99299$ & $4.00019$\\
Boson & small & $((s,s),(3s,s))$ & $1.61304$ & $1.621$ & $1.6261$ & $1.6294$ & $1.63195$ & $1.63381$ & $1.63493$\\
Boson & small & $((3s,s),(s,s))$ & $1.61388$ & $1.6216$ & $1.62654$ & $1.62975$ & $1.63221$ & $1.63401$ & $1.63511$\\
\addlinespace[3pt]
Ising & large & $(0,\sigma)$ & $0.727586$ & $0.727647$ & $0.727676$ & $0.727693$ & $0.727712$ & $0.727719$ & $0.727724$\\
Ising & large & $(\sigma,0)$ & $0.727613$ & $0.727667$ & $0.727691$ & $0.727705$ & $0.727721$ & $0.727726$ & $0.72773$\\
Ising & large & $(0,\eps)$ & $3.24786$ & $3.24667$ & $3.2459$ & $3.24536$ & $3.24496$ & $3.24466$ & $3.24444$\\
Ising & large & $(\eps,0)$ & $3.33565$ & $3.33566$ & $3.33566$ & $3.33568$ & $3.3357$ & $3.33572$ & $3.33573$\\
Ising & large & $(\sigma,\eps)$ & $0.155711$ & $0.155767$ & $0.155805$ & $0.15583$ & $0.155848$ & $0.155861$ & $0.155871$\\
Ising & large & $(\eps,\sigma)$ & $0.164183$ & $0.164182$ & $0.164178$ & $0.164176$ & $0.164174$ & $0.164172$ & $0.164171$\\
\addlinespace[3pt]
Boson & large & $((0,0),(s,s))$ & $1.26266$ & $1.26524$ & $1.2557$ & $1.25706$ & $1.25106$ & $1.2519$ & $1.24778$\\
Boson & large & $((s,s),(0,0))$ & $1.26307$ & $1.26465$ & $1.25597$ & $1.25668$ & $1.25125$ & $1.25164$ & $1.24792$\\
Boson & large & $((0,0),(3s,s))$ & $66.3323$ & $66.9018$ & $67.5504$ & $67.6548$ & $67.8383$ & $67.8291$ & $67.8706$\\
Boson & large & $((3s,s),(0,0))$ & $66.0849$ & $66.814$ & $67.4296$ & $67.5966$ & $67.7669$ & $67.7878$ & $67.8234$\\
Boson & large & $((s,s),(3s,s))$ & $3.1227$ & $3.13666$ & $3.14554$ & $3.15155$ & $3.15581$ & $3.15893$ & $3.1613$\\
Boson & large & $((3s,s),(s,s))$ & $3.11763$ & $3.13307$ & $3.14285$ & $3.14947$ & $3.15415$ & $3.15758$ & $3.16018$\\
\bottomrule\end{tabular}
\captionof{table}{Prefactors $C(l)$ accompanying the effective exponents $r(l)$ of Table~\ref{tab:num-fixed-length-r} in the single-term fits $C(l)(l/N)^{r(l)}$ at $y=1/2$.}
\label{tab:num-fixed-length-Cfree}
\end{center}
Across Tables~\ref{tab:num-fixed-length-c0}--\ref{tab:num-fixed-length-Cfree}, holding the fitting windows fixed gives stable $r(l)$ and smooth $l$-dependence in most channels, including all four orientations of $(0,\eps)$ and $((s,s),(3s,s))$ in Table~\ref{tab:num-fixed-length-c1}. Because a fixed nonzero window retains omitted higher-order terms alongside finite-$l$ lattice effects, however, convergence across $l=6,\ldots,12$ is not strictly monotonic in every channel: at large intervals, boson $((0,0),(3s,s))$ crosses $c_0^{\rm CFT}=75.1085$ between $l=6$ and $l=7$ ($74.3822,75.3233,76.1177,\ldots,76.7037$), boson $((0,0),(s,s))$ shows even--odd alternation in $l$, and Ising $(\sigma,\eps)$ drifts slightly above $c_0^{\rm CFT}$ ($0.156618$ to $0.156670$).
\end{landscape}
\clearpage

\FloatBarrier
\bibliographystyle{JHEP}
\bibliography{submission}
\end{document}